\documentclass[12pt,a4paper,reqno]{amsart}
\usepackage{mathtools}
\usepackage{unicode-math}
\usepackage{booktabs}
\usepackage{etoolbox}
\usepackage{needspace}
\usepackage[hidelinks]{hyperref}
\hypersetup{pdftitle={Online portfolio selection with regret O(d log T) in memory and time per round independent of T},
  pdfauthor={Vincent Jouanne, Maria Laura Santoni, Matthew L. Scullin}}
\numberwithin{equation}{section}
\theoremstyle{plain}
\newtheorem{theorem}{Theorem}[section]
\newtheorem{proposition}[theorem]{Proposition}
\newtheorem{lemma}[theorem]{Lemma}
\theoremstyle{definition}
\newtheorem{remark}[theorem]{Remark}
\newtheorem{definition}[theorem]{Definition}

\newcommand\R{\mathbb{R}}
\newcommand\one{\mathbf{1}}
\newcommand\ip[2]{\langle #1, #2 \rangle}
\newcommand\cA{\mathcal{A}}
\newcommand\cC{\mathcal{C}}
\newcommand\cF{\mathcal{F}}
\newcommand\cG{\mathcal{G}}
\DeclareMathOperator{\tr}{tr}
\DeclareMathOperator{\diag}{diag}
\DeclareMathOperator{\cert}{cert}

\makeatletter
\patchcmd{\@makecaption}{\ifnum\@tempcnta<64 }{\iftrue}{}{\errmessage{caption patch failed}}
\makeatother

\begin{document}

\title[Online portfolio selection at a cost per round independent of $T$]{Online portfolio selection with regret $O(d \log T)$ in memory and time per round independent of $T$}
\author[V. Jouanne]{Vincent Jouanne}
\author[M. L. Santoni]{Maria Laura Santoni}
\author[M. L. Scullin]{Matthew L. Scullin}

% affiliation and addresses under the names of the authors, on the first page; the space above the title and
% above the authors is reduced by the height of these two lines, so that the abstract stays on the first page
\makeatletter
\patchcmd{\@maketitle}{\global\topskip42\p@}{\global\topskip24\p@}{}{\errmessage{title patch failed}}
\patchcmd{\@setauthors}{\@topsep30\p@}{\@topsep18\p@}{}{\errmessage{authors patch failed}}
\apptocmd{\@setauthors}{\begingroup\parskip\z@\parindent\z@\centering\footnotesize
  Minerva (\texttt{minerva1.com})\\
  \texttt{vincent@minerva1.com}\quad \texttt{matt@minerva1.com}\par
  \endgroup}{}{\errmessage{authors append failed}}
\makeatother

\date{December 2026}
\subjclass[2020]{Primary 68W27; Secondary 68T05, 91G10, 68V20}
\keywords{Online portfolio selection, universal portfolio, regret, online learning, formal verification}

\begin{abstract}
In online portfolio selection with $d$ assets and $T$ rounds, Cover's
universal portfolio attains the regret $O(d \log T)$ against the best
constantly rebalanced portfolio, for arbitrary returns, and this order is
optimal. In the algorithms known to attain it for arbitrary returns, the
memory and the cost of a round grow with the number of rounds. We describe an
algorithm whose regret is at most $(200 d + 9(d-1)) \log T$ plus a term that
does not depend on $T$, for every sequence of returns and every $T \geq 2$,
which does not need to know $T$, and whose memory and number of arithmetic
operations per round are bounded by polynomials in $d$, whatever $T$. The
algorithm replaces the loss of each past round by a convex function that is
quadratic below a threshold and logarithmic above it, merges the rounds of
small leverage into a matrix, keeps a bounded number of the other rounds
individually, discounts the merged part by soft restarts, and moves by twelve
steps of a scaled gradient iteration instead of solving a minimization
problem. The main theorem has been checked with the proof assistant Lean 4,
the memory and the operations being counted on a machine with real registers
that runs one program and never divides by zero: at most $10^{20} (d-1)^{14}$
instructions and comparisons in a round, at most $2.5 \cdot 10^{14}
(d-1)^{10}$ on average, and at most $7 \cdot 10^{6} (d-1)^{5}$ registers.
These constants are very large; the statement is about orders of growth.
Two variants keep this regret bound, checked in Lean with their numbers of
rounds kept: one keeps at most $57\,000\,(d-1)^2$ rounds, the other a round
only if an asset beat the portfolio played by more than $25\,\%$ in it. The
first takes $O(d^5)$ operations per round. A simpler
algorithm, with $d^2 + 2d$ numbers in memory and $O(d^3)$ operations per
round, has regret $O(d^2 \log T)$. The Lean development accompanies the
paper.
\end{abstract}

\maketitle

\section{Introduction}

\subsection{The problem}
Let $d \geq 2$. In round $t = 1, \dots, T$ of online portfolio selection, the
player chooses $w_t$ in the simplex
$\Delta \coloneqq \{ u \in \R^d_{\geq 0} : \ip{\one}{u} = 1 \}$, then observes
a vector of returns $x_t \in \R^d_{\geq 0} \setminus \{0\}$ and suffers the
loss $\ell_t(w_t)$, where $\ell_t(u) \coloneqq -\log \ip{x_t}{u}$. The regret
against a fixed portfolio $u \in \Delta$ is
$$ \mathrm{Reg}_T(u) \coloneqq \sum_{t=1}^T \ell_t(w_t) - \sum_{t=1}^T \ell_t(u). $$
Cover's universal portfolio \cite{Cov91} has regret $O(d \log T)$ for
arbitrary returns \cite{CO96}, which is optimal \cite{OC98}. Its exact
evaluation takes of the order of $t^{d-1}$ operations in round $t$, and the
randomized implementation of \cite{KV02} is polynomial in $d$ and $T$, with
a cost per round that is a large power of $T$; for two assets a recent
method computes the plays of $T$ rounds with a number of operations and a
memory of the order of $T$, up to logarithmic factors \cite{Ora26}. Whether
a fast algorithm, follow-the-regularized-leader with the logarithmic
barrier, attains the optimal regret was asked in \cite{EHKK20} and answered
in the negative in \cite{ZAK22}. Among the algorithms whose memory and
number of operations per round do not depend on $T$, the best known regret
is $O(d^2 \log^2 T)$ \cite{ZAK22}, for $T \geq 110\, d^2$ and with $T$ given
to the algorithm; the algorithm of \cite{MR22} has regret $O(d^2 \log^5 T)$
with $O(d^3 \log^2 T)$ operations per round and $O(d^2 \log^2 T)$ numbers in
memory, and the earlier algorithm of \cite{LWZ18} has a cost per round that
grows with $T$. Several algorithms with a small cost per round have a regret
of the order of $\sqrt{dT}$ in the worst case, up to logarithmic factors
\cite{OLL17,GM23}, with better bounds on favourable sequences in
\cite{TLL23,PA25}. J\'ez\'equel, Ostrovskii and Gaillard \cite{JOG22}
obtained the optimal regret $O(d \log(T+d))$ with the algorithm VB-FTRL,
which keeps all past returns in memory and has a cost
$\widetilde O(d^2 T + d^3)$ per round. It is still described as the best
known algorithm in \cite{LT26}, where the dependence of its cost per round
on $T$ is named as its drawback, and as one of the two Pareto-optimal
results in \cite{ZWZJ26}, the other one being that of \cite{MR22}.

The question behind these works is old. Cover's paper dates from 1991, and
the cost of his algorithm was named as an obstacle soon afterwards
\cite{CO96,HSSW98}. Luo, Wei and Zheng \cite{LWZ18} ask for the optimal
regret at the cost of the Online Newton Step \cite{HAK07}, which does not
depend on $T$, and \cite{TLL23,LT26} describe an algorithm that is optimal
both in regret and in computation as an open problem of more than three
decades. Zimmert, Agarwal and Kale \cite{ZAK22} write that a trade-off
between regret and computational complexity is widely assumed to be
unavoidable, and their chart of the known algorithms
\cite[Figure 1]{ZAK22}, which plots the worst-case regret against the cost
per round, shows no algorithm with a regret of the order of $d \log T$ at a
cost polynomial in $d$. In every algorithm known to attain the optimal
regret for arbitrary returns, the memory and the cost of a round grow with
the number of rounds. This note gives one in which they do not: both are
bounded by a polynomial in $d$, whatever $T$, so that a regret of the order
of $d \log T$ is attained at a cost per round polynomial in $d$. The degree
of this polynomial and its constants are large; two variants (Sections
\ref{v:sec:variants} and \ref{v:sec:bounded}) lower the degree. The note
therefore settles the dependence on $T$, and
it leaves open an algorithm that would also be cheap in $d$ (see the
limitations below).

\subsection{Results}
We write $R(u) \coloneqq -\sum_i \log u_i$ and use two regularization
parameters $\lambda, \mu > 0$. Throughout, the numerical values are
\begin{equation}\label{params}
 \eta = \tfrac{7}{10}, \quad c = \tfrac54, \quad \varepsilon = \tfrac1{10}, \quad \lambda = 200, \quad \mu = 2 ,
\end{equation}
where $\eta$, $c$ and $\varepsilon$ are shape parameters introduced in Section
\ref{sec:potential}.

The main result is the following statement, which is Theorem
\ref{thm:nomin}.

\begin{theorem}[Memory and time independent of $T$]\label{thm:nomin-intro}
Let $d \geq 2$. Algorithm $\hat{\mathrm R}$ of Section \ref{sec:nomin},
which does not need to know $T$ and performs no minimization, satisfies
for every $T \geq 2$, every sequence $x_1, \dots, x_T$ and every
$u \in \Delta$
$$ \mathrm{Reg}_T(u) \leq \big( \lambda d + (3\mu + 3)(d-1) \big) \log T + (d-1)\big( (4\mu+6)\log d + 4 \big) + 2 . $$
At all
times it keeps at most $M_{\rm cap} + 1$ past rounds individually, where
$M_{\rm cap} \leq 9 \cdot 10^5 (d-1)^4$ is given in \eqref{Nconst2}, and
its state consists of at most $(M_{\rm cap} + 1)\, d + 3d^2 + 4d + 2$ real
numbers, with a working memory of $O(d^2 + M_{\rm cap})$ numbers. Each
round takes
$O(M_{\rm cap}^3 d^2 + M_{\rm cap}^2 d^3) = O(d^{14})$ arithmetic operations
and comparisons of real numbers and $O(M_{\rm cap}^2) = O(d^8)$ evaluations
of a logarithm or an exponential, and the first $n$ rounds together take
$O\big( n\, (M_{\rm cap}^2 d^2 + M_{\rm cap} d^3) \big) = O(n\, d^{10})$
operations. These bounds do not depend on $T$.
\end{theorem}

Thus the optimal order of the regret is attained with a memory and a
number of operations per round that depend on $d$ only. With the values
\eqref{params} the bound on the regret is
$(200\, d + 9\,(d-1)) \log T + (d-1)(14 \log d + 4) + 2$. The constants of
this theorem are very large; see the limitations below.

Theorem \ref{thm:nomin-intro} has been checked in full with the proof
assistant Lean 4. For the memory and the number of operations, the
algorithm is written as one program for a machine with real registers,
defined in the formal development; the machine runs this program in every
round and keeps nothing but its registers from one round to the next. The
statement that is checked is the following (Section \ref{sec:lean}). For
every sequence of non-zero return vectors with non-negative entries, the
points held by the machine are portfolios with positive entries, and their
regret satisfies the bound above; the machine never divides by zero and
never takes the logarithm of a number that is not positive; each round
executes at most $10^{20} (d-1)^{14}$ instructions and comparisons of real
numbers, and the first $T$ rounds together at most
$2.5 \cdot 10^{14} (d-1)^{10}\, T$, for every $T$; and the machine has at
most $7 \cdot 10^{6} (d-1)^{5}$ registers. The regret bound of Theorem
\ref{thm:regret-intro} below has been checked as well.

\emph{Two variants.} Sections \ref{v:sec:variants} and \ref{v:sec:bounded}
describe two variants of Algorithm $\hat{\mathrm R}$ with the same regret
bound, which lower the degrees in $d$. The first one (Theorem
\ref{v:thm:second}) keeps at most $57\,000\,(d-1)^2$ past rounds, and its
rounds take $O(d^5)$ arithmetic operations. The second one (Theorem
\ref{v:thm:third}) has the same regret bound and the same cap, and it keeps
a past round only if some asset beat the portfolio played by more than
$25\,\%$ in that round; on a sequence
without such a round its state consists of $O(d^2)$ numbers, and a round
takes $O(d^3)$ arithmetic operations unless it contains a common restart.
For both variants the regret bound and the bound on the number of rounds
kept have been checked in Lean 4, and so has the property of the rounds kept
by the second one; their numbers of operations are counted by hand (Section
\ref{v:sec:ops}). Proposition \ref{v:prop:fine} records what the proofs
give before their last step: against a portfolio whose weights are all at
least $\delta/d$, the regret is at most
$\lambda\, d \log\frac1\delta + (3\mu+3)(d-1)\log T$ plus a term that does
not depend on $T$ and $\delta$.

The other results of the note lead to this theorem or complement it. The
first one is the regret bound of the algorithm from which the others are
derived.

\begin{theorem}[Regret]\label{thm:regret-intro}
Algorithm A of Section \ref{sec:algoA}, which does not need to know $T$,
satisfies for every $T \geq 2$, every sequence $x_1, \dots, x_T$ and every
$u \in \Delta$
$$ \mathrm{Reg}_T(u) \leq (\lambda d + 3\mu (d-1)) \log T + 2 \mu (d-1) \log d + \mu (d-1) \log 2 + 2 . $$
\end{theorem}

Algorithm A keeps all past returns, as VB-FTRL does. Its interest is that it
can be compressed.

\begin{theorem}[Compression]\label{thm:memory-intro}
Let $T \geq 200$ be known in advance. Algorithm $\tilde{\mathrm B}$ of Section
\ref{sec:inexact} satisfies, for every sequence $x_1, \dots, x_T$ and every
$u \in \Delta$,
$$ \mathrm{Reg}_T(u) \leq (\lambda d + 3\mu (d-1)) \log T + 2 \mu (d-1) \log d + \mu (d-1) \log 2 + 4 . $$
At all times its memory consists of $O(d\, \tilde\rho_{\max} + d^2)$ real
numbers, where
$$ \tilde\rho_{\max} = O\big( d^2 \log^2 (dT) \big) $$
is given explicitly in \eqref{rhomaxt}, and it performs
$O(d^6 \log^4(dT))$ arithmetic operations in each round. Here an arithmetic
operation, a logarithm, an exponential or a square root of real numbers
counts as one operation, and no exact minimization is assumed.
\end{theorem}

Thus the optimal regret is attained with a memory and a cost per round that
are polynomial in $d$ and $\log T$. The proof has two parts. With exact
minimization, the compressed Algorithm B of Section \ref{sec:compress} makes
exactly the same plays as a variant of Algorithm A with restarts (Theorem
\ref{thm:compress}). Section \ref{sec:inexact} then shows that approximate
minimizers suffice and that they can be computed by the ellipsoid method;
Theorem \ref{thm:memory-intro} is Theorem \ref{thm:final}.

The dependence on $T$ can be removed from the memory, for every $d$, when
exact minimizers are available. The following statement is Theorem
\ref{thm:store}.

\begin{theorem}[Memory independent of $T$]\label{thm:store-intro}
Let $d \geq 2$. Algorithm R of Section \ref{sec:store}, which does not need
to know $T$, satisfies for every $T \geq 2$, every sequence
$x_1, \dots, x_T$ and every $u \in \Delta$ the regret bound of Theorem \ref{thm:nomin-intro}. At all times it keeps at most $M_{\rm cap} + 1$ past rounds individually,
where $M_{\rm cap} \leq 5 \cdot 10^5 (d-1)^4$ is given in \eqref{Rconst}, and
its memory consists of at most $(M_{\rm cap} + 1)\, d + 3d^2 + 3d + 2$ real
numbers. In each round it computes the exact minimizers of at most
$M_{\rm cap} + 4$ strictly convex functions on the simplex, each described
by these numbers.
\end{theorem}

Thus the optimal order of the regret is attained with a memory that does
not depend on $T$, when the minimizers are exact. Theorem
\ref{thm:nomin-intro} removes the minimizations: Algorithm
$\hat{\mathrm R}$ is Algorithm R in which each minimization is replaced by
twelve steps of a scaled gradient iteration.

For two assets no past round needs to be kept individually. The
following statement is Theorem \ref{thm:two}; its parameters are not those
of \eqref{params}.

\begin{theorem}[Two assets]\label{thm:two-intro}
Let $d = 2$. Algorithm S of Section \ref{sec:soft}, which does not need to
know $T$ and whose memory consists of $22$ real numbers at all times,
satisfies for every $T \geq 2$, every sequence $x_1, \dots, x_T$ and every
$u \in \Delta$
$$ \mathrm{Reg}_T(u) \leq 5006 \log T + 4 . $$
In each round it computes the exact minimizers of one or two strictly
convex functions of one real variable, each described by four numbers.
\end{theorem}

Finally, for every $d$, a much simpler algorithm, whose plays are
solutions of linear systems, has a memory of $d^2 + 2d$ numbers and a cost
$O(d^3)$ per round, at the price of a factor $d$ in the regret. The
following statement is Theorem \ref{thm:quad}.

\begin{table}[t]
\centering
\begin{tabular}{llll}
\toprule
Algorithm & Regret & Memory & Operations per round \\
\midrule
Universal portfolio \cite{Cov91,KV02} & $O(d \log T)$ & grows with $T$ & polynomial in $d$ and $T$ \\
Soft-Bayes \cite{OLL17} & $O(\sqrt{dT \log d})$ & $O(d)$ & $O(d)$ \\
Ada-BARRONS \cite{LWZ18} & $O(d^2 \log^4 T)$ & grows with $T$ & $\widetilde O(d^{2.5}\, T)$ \\
BISONS \cite{ZAK22} & $O(d^2 \log^2 T)$ & $\widetilde O(\mathrm{poly}(d))$ & $\widetilde O(\mathrm{poly}(d))$ \\
Algorithm of \cite{MR22} & $O(d^2 \log^5 T)$ & $O(d^2 \log^2 T)$ & $O(d^3 \log^2 T)$ \\
VB-FTRL \cite{JOG22} & $O(d \log(T+d))$ & $O(dT + d^2)$ & $\widetilde O(d^2 T + d^3)$ \\
\midrule
Algorithm Q (Theorem \ref{thm:quad-intro}) & $O(d^2 \log T)$ & $d^2 + 2d$ & $O(d^3)$ \\
Algorithm $\hat{\mathrm R}$ (Theorem \ref{thm:nomin-intro}) & $O(d \log T)$ & $O(d^5)$ & $O(d^{14})$ \\
$\hat{\mathrm R}_2$, $\hat{\mathrm R}_3$ (Theorems \ref{v:thm:second}, \ref{v:thm:third}) & $O(d \log T)$ & $O(d^3)$ & $O(d^5)$ \\
\bottomrule
\end{tabular}
\caption{Algorithms for arbitrary non-negative returns: order of the
regret, memory, and operations per round; below the line, those of this
note. $\widetilde O$ hides factors logarithmic in $T$ and $d$. The bound of
\cite{ZAK22} holds for $T \geq 110\, d^2$, with $T$ given to the algorithm.
For Algorithm $\hat{\mathrm R}$ the three entries have been checked in
Lean 4; for $\hat{\mathrm R}_2$ and $\hat{\mathrm R}_3$ the regret bound
and the number of rounds kept have, and the number of operations is
counted by hand (Section \ref{v:sec:ops}).}\label{tab:compare}
\end{table}

\begin{theorem}[Every $d$]\label{thm:quad-intro}
Let $d \geq 2$. Algorithm Q of Section \ref{sec:quad}, which does not need
to know $T$, satisfies for every $T \geq 2$, every sequence
$x_1, \dots, x_T$ and every $u \in \Delta$
$$ \mathrm{Reg}_T(u) \leq \big( 700\,(d-1)^2 + \tfrac{39}{10} (d-1) \big) \log T + 4d . $$
At all times its memory consists of at most $d^2 + 2d$ real numbers,
and each round takes $O(d^3)$ additions, multiplications and divisions of
real numbers and one comparison; no minimization is needed.
\end{theorem}

For arbitrary non-negative returns, and with all portfolios as comparators,
we do not know of an earlier algorithm with a memory and a time per round
independent of $T$ whose regret is $O(\log T)$ for a fixed number of
assets. Special cases are classical. When every $x_t$ is a multiple of a
basis vector, the problem is the sequential assignment of probabilities to
$d$ symbols, and the counts of the symbols suffice \cite{KT81}. The Online
Newton Step \cite{HAK07} has such a regret when the returns are bounded
away from zero, with a constant that depends on this bound, and so does the
algorithm of \cite{HK09}, whose regret is logarithmic in the variation of
the returns. In the general
case the bound of \cite{ZAK22} is $O(d^2 \log^2 T)$ and that of \cite{MR22}
is $O(d^2 \log^5 T)$; and the lower bound on the wealth of the universal
portfolio for two assets that \cite{RB22} computes in constant time per
round, for confidence sequences, does not come, as far as we could see,
with a regret bound; neither does the study of these lower bounds in
\cite{Gup26}. In \cite{CP26} an interval that contains the difference
between the log wealth of the universal portfolio and that of a given
strategy is computed on a recorded sequence of returns, with $O(d^2)$
numbers and operations per day in its streaming form. This bounds the
regret of that strategy on that sequence, after the fact, and it is not a
bound for every sequence. Theorem \ref{thm:quad-intro} improves the order of
the bound of \cite{ZAK22} by a factor $\log T$, with a larger constant, and
it is a factor $d$ above the optimal regret. Theorem
\ref{thm:nomin-intro} has the optimal order $d \log T$, with constants and
a degree in $d$ that make it a statement about orders of growth. Table
\ref{tab:compare} places these statements among the earlier algorithms for
arbitrary returns.

\subsection{Limitations}
We state them plainly.
\begin{itemize}
\item \emph{What is obtained and what is not.} The optimal order
$O(d \log T)$ of the regret is obtained in three settings. First, with a
memory and a number of operations per round that are polylogarithmic in
$T$, approximate minimizers included (Theorem \ref{thm:memory-intro}).
Second, with a memory independent of $T$, for every $d$, when the
minimizers are exact (Theorem \ref{thm:store-intro}, and Theorem
\ref{thm:two-intro} for two assets). Third, with a memory and a number of
operations per round that depend on $d$ only, without any minimization
(Theorem \ref{thm:nomin-intro}). In this third statement the degree in $d$
is high, $d^{14}$ operations in the worst round and $d^{10}$ on average,
and the constants are very large (next item). The coefficient of $\log T$
in the regret bound is $\lambda d + (3\mu+3)(d-1) < 209\, d$, far above the constant
$\frac{d-1}{2}$ of the universal portfolio with the Dirichlet
$(\frac12, \dots, \frac12)$ prior \cite{CO96} (the uniform prior of
\cite{Cov91} gives $d - 1$, see \cite[Theorem 1]{CO96}). As in
\cite{JOG22}, the bounds contain a term of the order of $d \log d$, so that
the order $d \log T$ is meant for $\log d = O(\log T)$. The variants of
Sections \ref{v:sec:variants} and \ref{v:sec:bounded} lower the degrees in
$d$: $O(d^2)$ rounds kept individually and $O(d^5)$ operations per round,
and, for the second one, no round kept on the sequences without extreme
return. Whether the
order $d \log T$ can be attained at a cost independent of $T$ with constants
of a reasonable size, or with a number of rounds kept individually of the
order of $d$, is open (Remark \ref{rem:remains}). The simple
algorithm of Theorem \ref{thm:quad-intro} has regret $O(d^2 \log T)$, a
factor $d$ above the optimum (Remark \ref{rem:factord}).
\item \emph{Constants.} With the parameters \eqref{params}, the bound
$\tilde\rho_{\max}$ is between $1.2 \cdot 10^{6}$ and $2.2 \cdot 10^{6}$
times $d^2 \log^2(dT)$ for $2 \leq d \leq 10$ and $10^6 \leq T \leq 10^{15}$,
which is smaller than $T$ only for very large $T$: from about
$T = 2.6 \cdot 10^{9}$ when $d = 2$, and from about $T = 1.7 \cdot 10^{11}$
when $d = 10$. Theorem
\ref{thm:memory-intro} is therefore a statement about the order of growth;
no attempt was made to optimize the constants. In Theorems
\ref{thm:store-intro} and \ref{thm:nomin-intro} the number $M_{\rm cap}$ of
rounds kept individually is $(d-1)^4$ times a number between
$3 \cdot 10^4$ and $6 \cdot 10^5$ (for $2 \leq d \leq 1000$): it
does not depend on $T$, and it is large. For two assets Algorithm
$\hat{\mathrm R}$ can be run with these constants, and Section
\ref{sec:num} reports such a run, in which the cap is reached; for more
assets the cap is beyond the horizons that we could simulate, on which
these algorithms keep all the rounds that are not merged by the folding
rule. These theorems too are statements
about orders. In particular the number of operations per round of Theorem
\ref{thm:nomin-intro} is below the cost $d^2 T$ of a round of VB-FTRL only
when $T$ exceeds a large multiple of $d^{12}$, or of $d^{8}$ on average.
The coefficient of $\log T$ in the regret bound, which lies between
$200\, d$ and $209\, d$, is also larger than the
constant $30(d-1)$ that \cite{JOG22} obtains with exact minimizers; with
approximate minimizers the bound of \cite{JOG22} has the constant $564\, d$
(Theorems 2.1 and 4.1 of the arXiv version). The constants of Theorems
\ref{thm:two-intro} and \ref{thm:quad-intro} are larger still.
\item \emph{Model of computation.} The memory is counted in real numbers
and the time in operations on real numbers, which are exact, including the
logarithms and exponentials used by Algorithms $\tilde{\mathrm B}$ and
$\hat{\mathrm R}$. For Algorithm $\hat{\mathrm R}$ this model is a machine
with real registers defined in the formal development, and the counts are
theorems about one program for this machine, a finite tree of instructions
and comparisons, which keeps nothing but its registers from one round to the
next and never divides by zero (Section \ref{sec:machine}). The
costs of the algorithms quoted above are also counted in operations on
real numbers. The
effect of finite precision is not analyzed. With a
memory counted in bits, a dependence on $T$ cannot be avoided: a machine
with a fixed number of states has a regret that grows linearly with $T$,
already for two assets and returns in $\{(1,0), (0,1)\}$ \cite{MF04};
universal portfolios computed by finite-state machines are studied in
\cite{TF08}.
The ellipsoid method is used for the simplicity of its guarantee, not for
its speed.
\item \emph{Knowledge of $T$.} Algorithm $\tilde{\mathrm B}$ uses $T$ in its restart rule and in the
accuracy of its minimizations.
\item This note has not been refereed.
\end{itemize}

\subsection{The idea}
VB-FTRL plays the minimizer of the cumulative loss plus the logarithmic
barrier $\lambda R$ plus a volumetric term $\mu \log\det$ of the Hessian;
evaluating this function requires all the past returns, at every point. The
algorithms derived from the Online Newton Step replace each loss by a
quadratic lower bound taken at the point $w_s$ where the loss was incurred,
so that the sum is described by a matrix and a vector; the price is that
such a bound is only valid for the portfolios $u$ whose return
$\ip{x_s}{u}$ in round $s$ is at most a constant times
$\ip{x_s}{w_s}$; a heuristic discussion of why this leads to the factor
$d^2$ in their regret is given in
\cite[Appendix E of the arXiv version]{JOG22}.

Here the loss of round $s$ is replaced by a function of the \emph{ratio}
$m = \ip{x_s}{u} / \ip{x_s}{w_s}$ which is the quadratic
$-(m-1) + \frac{\eta}{2}(m-1)^2$ for $m \leq c$, and which continues as
$-\omega \log m$ plus a constant for $m \geq c$, with $\omega$ slightly
larger than $1$. This function is convex and lies below $-\log m$ on the
whole half-line (Lemma \ref{lem:scalar}). The comparison with the best
portfolio is then immediate, and the only work is to show that each round
is paid for by the increase of a volumetric term (Lemma \ref{lem:insert}).
This gives Theorem \ref{thm:regret-intro}.

A past round whose ratio at the current iterate is below $c$ is seen by the
algorithm only through a quadratic, so that such rounds can be summed into a
matrix, provided their ratio is guaranteed to stay below $c$ in the future.
For a round of small \emph{leverage} with respect to the rounds already
merged, the Cauchy-Schwarz inequality bounds the future variation of its
ratio by the variation of the ratios of all the merged rounds, measured by
the single number $S_2 = \sum_s (m_s - 1)^2$. Finally, when $S_2$ is large,
every fixed portfolio is far behind the algorithm (Lemma \ref{lem:cert}), so
that the algorithm can forget everything and start again at no cost. The
rounds of large leverage are few, by the usual determinant argument, and
these are the only ones kept individually. Finally the whole argument is
stable under small errors on the minimizers (Section \ref{sec:inexact}),
which gives Theorem \ref{thm:memory-intro}.

Algorithm S of Section \ref{sec:soft} keeps no round individually. Every
round is merged at once as a quadratic, and when the minimizer has moved by
a fixed amount, measured in a norm that contains the barrier, the
curvature of the merged quadratic is multiplied by a constant
$\vartheta < 1$ while its value and its gradient at the minimizer are kept.
Such a \emph{soft restart} stretches by $1/\vartheta$ the range in which
every merged quadratic has a tangent below the true loss (Lemma
\ref{lem:stretch}), and it decreases the potential by an amount proportional
to the share of the merged rounds in the Hessian. On the other hand the
comparison with a fixed portfolio only uses these tangents, and their
margin grows with the squared displacements of the ratios (Lemma
\ref{lem:bank}). For two assets the tangent space is a line and the margin
pays for the restarts (Lemma \ref{lem:finance}).

Algorithm R of Section \ref{sec:store} combines the two mechanisms. The
rounds of large leverage are kept individually, with the convex function
described above, and the others are merged as quadratics. A soft restart
of the merged quadratics is triggered when the sum of the squared
displacements of their ratios reaches a threshold proportional to $d$; by
Lemma \ref{lem:bank} their margin has then grown by more than the cost of
the restart, whatever the weight of the barrier, which can therefore be
taken independent of $d$. As in Algorithm B, a merged round has a small
leverage among the merged rounds, so that its own displacement is a small
part of this sum, and its tangent stays below the true loss. Finally the
number of rounds kept individually is capped: when the cap is reached, the
round of smallest leverage is merged with a reduced curvature. Each such
eviction costs little, and it increases a determinant by a fixed factor,
so that the total cost of the evictions is bounded by the growth of this
determinant, which is of the order of $d \log T$.

Algorithm $\hat{\mathrm R}$ of Section \ref{sec:nomin} is Algorithm R in
which each minimization is replaced by twelve steps of a gradient
iteration scaled by the matrix of the volumetric term. On a box of fixed
relative size around the current point, the second derivative of the
potential lies between two fixed multiples of this matrix (Lemma
\ref{lem:hess}), so that each step divides the excess of the potential
over its minimum by a constant. An operation of the algorithm at most
doubles this excess and adds a bounded amount to it, so the excess stays
below a fixed small number. A play that is not the minimizer loses at most
the geometric mean of this excess and of the leverage of the new round
(Lemma \ref{lem:insertv}). The excess is itself a small multiple of the
earlier leverages, and the sum of these losses is paid by the part of the
volumetric gain of the insertions that the proof of Theorem
\ref{thm:store-intro} does not use.

In Algorithm Q of Section \ref{sec:quad} the barrier $\lambda R$ is treated
like the losses: it is replaced by its expansion of degree two at the
point of the last restart. The potential becomes a polynomial of degree
two, whose minimizer is given by a linear system. When the barrier is
expanded again at the next restart, the potential increases by an amount
proportional to the squared relative displacement of the minimizer (Lemma
\ref{lem:qrestart}), because a quadratic of curvature $\eta < 1$
underestimates the logarithm. This gain pays for a soft restart in all
directions as soon as the threshold of the restarts is proportional to
$d$.

\section{The substitute and the potential}\label{sec:potential}

\subsection{Scalar functions}
Fix $\eta \in (0,1)$, a threshold $c$ with
\begin{equation}\label{crange}
 \frac{1+\eta}{2\eta} \leq c \leq \frac1\eta ,
\end{equation}
and $\varepsilon \in (0, \frac12]$. For $m > 0$ let
$$ \varphi(m) \coloneqq -(m-1) + \frac{\eta}{2}(m-1)^2, \quad \gamma(m) \coloneqq m - 1 - \log m - \frac{\eta}{2}(m-1)^2, \quad \omega \coloneqq c\,(1 - \eta(c-1)), $$
\begin{equation}\label{defh}
 h(m) \coloneqq \begin{cases} \varphi(m), & 0 < m \leq c, \\ \varphi(c) - \omega \log(m/c), & m \geq c, \end{cases}
 \qquad
 \kappa(m) \coloneqq \exp\big( - \zeta(\log (m/c)) \big),
\end{equation}
where $\zeta(t) \coloneqq 0$ for $t \leq 0$, $\zeta(t) \coloneqq t^2/(2\varepsilon)$ for
$0 \leq t \leq 2\varepsilon$ and $\zeta(t) \coloneqq 2t - 2\varepsilon$ for
$t \geq 2\varepsilon$. We call $c$ and $c e^{2\varepsilon}$ the
\emph{breakpoints}. Finally let
$$ c_\gamma \coloneqq \frac{\gamma(c)}{(c-1)^2}, \qquad \omega_{\max} \coloneqq \frac{(1+\eta)^2}{4\eta}, \qquad c_{\rm lo} \coloneqq \min\big( \eta,\ \omega c^{-2} e^{-2\varepsilon} \big). $$

\begin{lemma}[Scalar facts]\label{lem:scalar}
\begin{itemize}
\item[(a)] $h$ is convex and of class $C^1$ on $(0,\infty)$, with $h(1) = 0$,
$h'(1) = -1$, $h'' = \eta$ on $(0,c)$ and $h''(m) = \omega/m^2$ on
$(c, \infty)$. Moreover $1 \leq \omega \leq \omega_{\max}$ and
$0 < -m\,h'(m) \leq \omega_{\max}$ for all $m > 0$.
\item[(b)] $-\log m - h(m) \geq 0$ for all $m > 0$. More precisely this
difference equals $\gamma(m)$ on $(0,c]$ and
$\gamma(c) + (\omega - 1)\log(m/c)$ on $[c, \infty)$, and $\gamma(c) > 0$.
\item[(c)] $\gamma(m) \geq c_\gamma (m-1)^2$ for $0 < m \leq c$.
\item[(d)] $\varphi(m) \geq h(m)$ for $m \geq c$.
\item[(e)] $\kappa$ is of class $C^1$, non-increasing, $0 < \kappa \leq 1$, and
$\kappa = 1$ on $(0,c]$. For all $m > 0$, $-m \kappa'(m) \leq 2 \kappa(m)$;
consequently $\kappa(m') \geq \kappa(m) (m/m')^2$ for $m' \geq m$. For
all $m > 0$, $\kappa(m)\, m^2 \leq c^2 e^{2\varepsilon}$. Away from the
breakpoints, $(\log\kappa)''(m) \geq -1/(\varepsilon m^2)$ if
$c < m < c e^{2\varepsilon}$ and $(\log \kappa)''(m) \geq 0$ otherwise.
\item[(f)] $h''(m) \geq c_{\rm lo}\, \kappa(m)$ away from the breakpoints.
\end{itemize}
\end{lemma}

\begin{proof}
(a) At $m = c$ the two expressions of $h$ agree, and their derivatives are
$-1 + \eta(c-1)$ and $-\omega/c$, which are equal by the definition of
$\omega$. Both pieces are convex, so $h$ is convex. Since
$\omega - 1 = (c-1)(1 - \eta c) \geq 0$ by \eqref{crange}, we have
$\omega \geq 1$. The function $m \mapsto m(1 - \eta(m-1))$ is positive on
$(0, 1 + 1/\eta)$ and attains its maximum $\omega_{\max}$ at
$m = (1+\eta)/(2\eta)$; this gives $\omega \leq \omega_{\max}$ and the bounds
on $-m h'(m)$, which equals $m(1 - \eta(m-1))$ for $m \leq c$ and $\omega$ for
$m \geq c$.

(b) For $m \leq c$ the difference is $\gamma(m)$ by definition. We have
$\gamma(1) = 0$ and $\gamma'(m) = (m-1)(1/m - \eta)$, which is negative on
$(0,1)$ and positive on $(1, 1/\eta)$; hence $\gamma \geq 0$ on
$(0, 1/\eta]$ and $\gamma(c) > 0$. For $m \geq c$,
$-\log m - h(m) = -\log c - \varphi(c) + (\omega - 1) \log(m/c)$ and
$-\log c - \varphi(c) = \gamma(c)$.

(c) By Taylor's formula,
$m - 1 - \log m = (m-1)^2 \int_0^1 (1-s)(1 + s(m-1))^{-2}\, ds$, and the
integral is a decreasing function of $m$. Hence $\gamma(m)/(m-1)^2$ is
decreasing on $(0, \infty)$, and it equals $c_\gamma$ at $m = c$.

(d) The function $\varphi - h$ vanishes at $c$ together with its derivative,
and for $m > c$ its second derivative is
$\eta - \omega/m^2 \geq \eta - \omega/c^2 = (2\eta c - 1 - \eta)/c \geq 0$ by
\eqref{crange}.

(e) With $t = \log(m/c)$ we have $-m \kappa'(m)/\kappa(m) = \zeta'(t) \in [0,2]$,
and $\zeta$ is of class $C^1$. Integrating gives
$\log \kappa(m') - \log \kappa(m) \geq -2 \log(m'/m)$. For $m \geq c$,
$\log(\kappa(m) m^2/c^2) = 2t - \zeta(t)$ is non-decreasing in $t$ and equals
$2\varepsilon$ for $t \geq 2\varepsilon$; for $m \leq c$,
$\kappa(m) m^2 = m^2 \leq c^2$. Finally
$(\log \kappa)''(m) = (\zeta'(t) - \zeta''(t))/m^2$, which is $(t-1)/(\varepsilon m^2)$
for $0 < t < 2\varepsilon$, $2/m^2$ for $t > 2\varepsilon$, and $0$ for
$t < 0$.

(f) For $m < c$ this is $\eta \geq c_{\rm lo}$. For $m > c$,
$h''(m)/\kappa(m) = \omega c^{-2} \exp(\zeta(t) - 2t)$, and $\zeta(t) - 2t$ is
non-increasing with limit $-2\varepsilon$.
\end{proof}

\subsection{Configurations}
Let $\Delta^\circ$ be the relative interior of $\Delta$, let
$A \in \R^{d \times (d-1)}$ have orthonormal columns spanning
$\{ v : \ip{\one}{v} = 0 \}$, and write $D_u \coloneqq \diag(u)$.

\begin{definition}
A \emph{configuration} $\cC$ consists of a number $K$ and of a finite family
of \emph{rows} $y_s \in \R^d_{\geq 0} \setminus \{0\}$, $s \in S$, each of which
is either \emph{active} or \emph{frozen}. For an active row we put
$h_s \coloneqq h$ and $\kappa_s \coloneqq \kappa$; for a frozen row,
$h_s \coloneqq \varphi$ and $\kappa_s \coloneqq 1$. The \emph{ratio} of the row
$s$ at $u$ is $m_s(u) \coloneqq \ip{y_s}{u}$. For $u \in \Delta^\circ$ let
$$ G(u) \coloneqq K + \sum_{s} h_s(m_s(u)) + \mu V(u), \qquad V(u) \coloneqq \log\det N(u), $$
$$ N(u) \coloneqq A^\top \Big( \sum_s \kappa_s(m_s(u))\, y_s y_s^\top + \lambda D_u^{-2} \Big) A , \qquad F(u) \coloneqq G(u) + \lambda R(u). $$
We write $w(\cC)$ for the minimizer of $F$ on $\Delta^\circ$ and
$\Psi(\cC) \coloneqq F(w(\cC))$.
\end{definition}

The frozen rows enter $F$ only through their number, through their sum
$\sum y_s$ and through the matrix $\sum y_s y_s^\top$. For $y \in \R^d$
and $u \in \Delta^\circ$ we call
$$ \ell_y(u) \coloneqq (A^\top y)^\top N(u)^{-1} A^\top y $$
the \emph{leverage} of $y$ at $u$. Let
\begin{equation}\label{theta}
 \theta \coloneqq \frac{\mu\, c^2 e^{2\varepsilon}}{\varepsilon\, \omega\, \lambda} ,
\end{equation}
and assume $\theta \leq 1$ from now on.

\begin{lemma}[Structure]\label{lem:structure}
Let $\cC$ be a configuration.
\begin{itemize}
\item[(i)] For $y \in \R^d_{\geq 0}$ and $u \in \Delta^\circ$,
$\ell_y(u) \leq \ip{y}{u}^2/\lambda$.
\item[(ii)] $G$ is of class $C^1$ on $\Delta^\circ$, and for
$u, w \in \Delta^\circ$
\begin{equation}\label{breg}
 G(u) - G(w) - \ip{\nabla G(w)}{u - w} \geq (1 - \theta) \sum_s B_s(u,w),
\end{equation}
where
$B_s(u,w) \coloneqq h_s(m_s(u)) - h_s(m_s(w)) - h_s'(m_s(w)) \ip{y_s}{u-w} \geq 0$.
\item[(iii)] $G$ is convex, $F$ is strictly convex and tends to $+\infty$ at
the relative boundary of $\Delta$. Hence $w = w(\cC)$ exists and is unique,
$\ip{\nabla F(w)}{\delta} = 0$ whenever $\ip{\one}{\delta} = 0$, and for
$u \in \Delta^\circ$, with $r_i \coloneqq (u_i - w_i)/w_i$ and
$\psi(r) \coloneqq r - \log(1+r)$,
\begin{equation}\label{lower}
 F(u) - F(w) \geq (1-\theta) \sum_s B_s(u,w) + \lambda \sum_i \psi(r_i) .
\end{equation}
\end{itemize}
\end{lemma}

\begin{proof}
(i) For a positive definite matrix $K_0$ one has
$(A^\top y)^\top (A^\top K_0 A)^{-1} A^\top y \leq y^\top K_0^{-1} y$. With
$K_0 = \sum_s \kappa_s y_s y_s^\top + \lambda D_u^{-2} \succeq \lambda D_u^{-2}$
this gives $\ell_y(u) \leq \lambda^{-1} \sum_i u_i^2 y_i^2 \leq \lambda^{-1} \ip{y}{u}^2$,
as $y, u \geq 0$.

(ii) Since $h_s$ and $\kappa_s$ are of class $C^1$, so is $G$. Fix
$w, u \in \Delta^\circ$, put $\delta = u - w$ and
$g(\tau) \coloneqq G(w + \tau\delta)$ for $\tau \in [0,1]$. Write
$\dot z_s \coloneqq \ip{y_s}{\delta}$ and, at the point
$\bar u = w + \tau\delta$, $r_i \coloneqq \delta_i / \bar u_i$. Apart from
finitely many values of $\tau$ (those where the ratio of an active row with
$\dot z_s \neq 0$ crosses a breakpoint), $g$ is twice differentiable; we
compute $g''$ at such a $\tau$. An active row with $\dot z_s = 0$ has a
constant ratio along the segment; its weight $\kappa_s$ is then constant,
and its terms below are zero, even if its ratio is a breakpoint.

We index by $j$ the rows $s$ and the coordinates $i$, with
$v_j \coloneqq A^\top y_s$, $k_j \coloneqq \kappa_s(m_s(\bar u))$ for a row and
$v_j \coloneqq A^\top e_i$, $k_j \coloneqq \lambda \bar u_i^{-2}$ for a coordinate,
so that $N = \sum_j k_j v_j v_j^\top$ along the segment. Denote by a dot the
derivative in $\tau$. Then
$$ \frac{d^2}{d\tau^2} \log\det N = \tr( N^{-1} \ddot N ) - \tr( N^{-1} \dot N N^{-1} \dot N )
 = \sum_j \ddot k_j\, v_j^\top N^{-1} v_j - \sum_{j,j'} \dot k_j \dot k_{j'} (v_j^\top N^{-1} v_{j'})^2 . $$
Let $\Pi$ be the matrix with entries
$\Pi_{jj'} \coloneqq \sqrt{k_j k_{j'}}\, v_j^\top N^{-1} v_{j'}$. It is
symmetric, and $\Pi^2 = \Pi$ because $\sum_j k_j v_j v_j^\top = N$. Using
$a a' \leq \frac12 (a^2 + a'^2)$ with $a_j = \dot k_j / k_j$,
$$ \sum_{j,j'} \dot k_j \dot k_{j'} (v_j^\top N^{-1} v_{j'})^2 = \sum_{j,j'} a_j a_{j'} \Pi_{jj'}^2 \leq \sum_j a_j^2 (\Pi^2)_{jj} = \sum_j a_j^2 \Pi_{jj}, $$
and therefore
\begin{equation}\label{Vsecond}
 \frac{d^2}{d\tau^2} V \geq \sum_j \Pi_{jj} \Big( \frac{\ddot k_j}{k_j} - \frac{\dot k_j^2}{k_j^2} \Big)
 = \sum_s \Pi_{ss}\, (\log \kappa_s)''(m_s)\, \dot z_s^2 + 2 \sum_i \Pi_{ii}\, r_i^2 ,
\end{equation}
since $\log k_i = \log\lambda - 2 \log \bar u_i$ for a coordinate. By Lemma
\ref{lem:scalar}(e) the terms of the first sum are non-negative, except for
the active rows with $c < m_s < c e^{2\varepsilon}$, for which
$(\log\kappa)''(m_s) \geq -1/(\varepsilon m_s^2)$ and, by (i) and Lemma
\ref{lem:scalar}(e),
$\Pi_{ss} = \kappa(m_s)\, \ell_{y_s}(\bar u) \leq \kappa(m_s) m_s^2/\lambda \leq c^2 e^{2\varepsilon}/\lambda$.
For these rows $h''(m_s) = \omega/m_s^2$, so that by \eqref{theta}
$$ \mu\, \Pi_{ss}\, (\log\kappa)''(m_s)\, \dot z_s^2 \geq - \frac{\mu c^2 e^{2\varepsilon}}{\varepsilon \lambda} \frac{\dot z_s^2}{m_s^2} = -\theta\, h''(m_s)\, \dot z_s^2 . $$
As $\frac{d^2}{d\tau^2} \sum_s h_s(m_s) = \sum_s h_s''(m_s) \dot z_s^2$, we get
$g''(\tau) \geq (1-\theta) \sum_s h_s''(m_s(w + \tau\delta))\, \dot z_s^2$
outside of finitely many $\tau$. Since $g'$ is continuous and piecewise of
class $C^1$,
$$ g(1) - g(0) - g'(0) = \int_0^1 (1-\tau)\, g''(\tau)\, d\tau \geq (1-\theta) \sum_s \int_0^1 (1-\tau)\, h_s''(m_s(w+\tau\delta))\, \dot z_s^2 \, d\tau , $$
and the last integral is $B_s(u,w)$, which is non-negative because $h_s$ is
convex.

(iii) Convexity of $G$ follows from \eqref{breg}, and $R$ is strictly convex.
Each $h_s$ is bounded below on bounded subsets of $(0,\infty)$, and
$V \geq (d-1) \log\lambda$ on $\Delta^\circ$ because $D_u^{-2} \succeq I$;
since $R \to +\infty$ at the relative boundary, so does $F$. The inequality
\eqref{lower} is the sum of \eqref{breg} and of the identity
$R(u) - R(w) - \ip{\nabla R(w)}{u-w} = \sum_i \psi(r_i)$, using
$\ip{\nabla F(w)}{u-w} = 0$.
\end{proof}

\begin{lemma}[The minimizer stays inside]\label{lem:inside}
Let $\cC$ be a configuration with $n$ rows, all active, and $w = w(\cC)$. Then
$$ \min_i w_i \geq \frac{\lambda}{\omega_{\max}\, n + \lambda d + 2 \mu (d-1)} . $$
\end{lemma}

\begin{proof}
With the notation of the previous proof at $\bar u = w$,
$$ \partial_i V(w) = \sum_s \kappa'(m_s)\, \ell_{y_s}(w)\, y_s(i) - \frac{2 \Pi_{ii}}{w_i} \leq 0, $$
$$ \sum_i w_i\, \partial_i V(w) = \sum_s \kappa'(m_s) m_s\, \ell_{y_s}(w) - 2\sum_i \Pi_{ii} \geq -2 \tr \Pi = -2(d-1), $$
where we used $-m \kappa'(m) \leq 2\kappa(m)$ and
$\Pi_{ss} = \kappa(m_s) \ell_{y_s}(w)$. Let $H \coloneqq \sum_s h(m_s(\cdot))$.
Then $\partial_i H(w) = \sum_s h'(m_s) y_s(i) \leq 0$ and
$\sum_i w_i\, \partial_i H(w) = \sum_s m_s h'(m_s) \geq -\omega_{\max} n$
by Lemma \ref{lem:scalar}(a). By Lemma \ref{lem:structure}(iii) there is a
number $\vartheta$ with $\partial_i F(w) = \vartheta$ for all $i$. Multiplying
by $w_i$ and summing gives
$\vartheta \geq -\omega_{\max} n - \lambda d - 2\mu(d-1)$, and then
$\lambda/w_i = \partial_i H(w) + \mu\, \partial_i V(w) - \vartheta \leq -\vartheta$.
\end{proof}

\section{Algorithm A and the insertion lemma}\label{sec:algoA}

\emph{Algorithm A.} Start from the empty configuration $\cC_0$ (no row,
$K = 0$). In round $t$, play $w_t \coloneqq w(\cC_{t-1})$, observe $x_t$, put
$a_t \coloneqq \ip{x_t}{w_t}$, and let $\cC_t$ be $\cC_{t-1}$ with the
additional active row $y_t \coloneqq x_t/a_t$ and with $K$ increased by
$-\log a_t = \ell_t(w_t)$.

The algorithm is unchanged if $x_t$ is multiplied by a positive number. All
rows of $\cC_t$ are active, and, writing $F_t$, $V_t$, $\Psi_t$ for the objects
attached to $\cC_t$ and $L_t \coloneqq \sum_{s \leq t} \ell_s$,
\begin{equation}\label{Fdecomp}
 F_t(u) = L_t(u) - \sum_{s \leq t} \big[ -\log m_s(u) - h(m_s(u)) \big] + \lambda R(u) + \mu V_t(u) ,
\end{equation}
because $\ell_s(u) = -\log a_s - \log m_s(u)$.

In the next lemma the new row is allowed to be anchored slightly away from
the return of the minimizer; this is needed in Section \ref{sec:inexact},
and in Algorithm A the anchor is exact ($m_0 = 1$ below). We fix
$r_0 \in (0,1)$ and $\epsilon_0 \in [0, c-1)$, and define
\begin{equation}\label{consts}
\begin{aligned}
 \eta_1 &\coloneqq \min\Big( \frac{(1-\theta)\, c_{\rm lo}}{(1+r_0)^2},\ \frac{1}{1+r_0} \Big), &
 \beta &\coloneqq 1 + \eta \epsilon_0 + \frac{2\mu (1+\epsilon_0)}{\lambda}, \\
 \rho &\coloneqq \frac{\beta^2}{2 \eta_1 \mu}, &
 X_0 &\coloneqq \frac{4\beta^2 (1+\epsilon_0)^2}{\lambda \eta_1^2} .
\end{aligned}
\end{equation}
With \eqref{params}, $r_0 = \frac{3}{100}$ and $\epsilon_0 = \frac{1}{100}$ one
finds $\omega = 1.03125$, $c_{\rm lo} > 0.5403$, $\theta < 0.1851$,
$\eta_1 > 0.4150$, $\beta < 1.0273$, $\rho < 0.6356$ and $X_0 < 0.1250$. These
are the values used in the whole note.

\begin{lemma}[Insertion]\label{lem:insert}
Assume $\theta < 1$, $\lambda r_0 \eta_1 > 2\beta(1+\epsilon_0)$ and
$\rho < 1$. Let $\cC$ be a configuration, $w = w(\cC)$,
$x \in \R^d_{\geq 0} \setminus \{0\}$, and let $a > 0$ be such that
$$ m_0 \coloneqq \frac{\ip{x}{w}}{a} \in [1 - \epsilon_0, 1 + \epsilon_0] . $$
Put $y \coloneqq x/a$, let $\cC^+$ be $\cC$ with the additional active row
$y$ and with $K$ replaced by $K - \log a$; denote by $F^+$, $w^+$, $\Psi^+$
the corresponding objects, and let $\sigma \coloneqq \ell_y(w)$. Then
$\sigma \leq (1+\epsilon_0)^2/\lambda$,
\begin{equation}\label{insert-id}
 F^+(w) = \Psi(\cC) - \log a + h(m_0) + \mu \log(1 + \sigma),
\end{equation}
\begin{equation}\label{insert-lag}
 \Psi^+ \geq F^+(w) - \rho\, \mu \log(1+\sigma) ,
\end{equation}
and, with $\delta \coloneqq w^+ - w$,
\begin{equation}\label{insert-disp}
 \sum_{s \in \cC^+} \kappa_s(m_s(w))\, \ip{y_s}{\delta}^2 + \lambda \sum_i \frac{\delta_i^2}{w_i^2} \leq X_0 .
\end{equation}
In particular $\Psi^+ \geq \Psi(\cC) - \log a + h(m_0)$, which is
$\Psi(\cC) - \log a$ when $a = \ip{x}{w}$.
\end{lemma}

\begin{proof}
\emph{Step 1.} As $\ip{y}{w} = m_0$, Lemma \ref{lem:structure}(i) gives
$\sigma \leq m_0^2/\lambda \leq (1+\epsilon_0)^2/\lambda$. Let $N$ refer to
$\cC$. By the matrix determinant lemma, the objects of $\cC^+$ satisfy
$$ F^+(u) = F(u) - \log a + h(\ip{y}{u}) + \mu\, I(u), \qquad I(u) \coloneqq \log\big( 1 + \kappa(\ip{y}{u})\, \ell_y(u) \big), $$
where $\ell_y$ is the leverage in $\cC$. Since $m_0 < c$ we have
$\kappa(m_0) = 1$, and this gives \eqref{insert-id}.

\emph{Step 2: the gradient of $I$ at $w$.} Near $w$ we have
$\ip{y}{u} < c$, so $I = \log(1 + \ell_y)$ there. Let
$\ip{\one}{\delta} = 0$, $r \coloneqq \delta/w$ and
$\dot z_s \coloneqq \ip{y_s}{\delta}$. With the notation of the proof of
Lemma \ref{lem:structure}, the derivative of $\ell_y$ at $w$ in the direction
$\delta$ is $-\sum_j \dot k_j (v^\top N^{-1} v_j)^2$ with $v = A^\top y$. For
a row, $|\dot k_s| = |\kappa_s'(m_s) \dot z_s| \leq 2 \kappa_s(m_s) |\dot z_s|/m_s \leq 2 k_s \|r\|_\infty$,
because $|\dot z_s| = |\sum_i y_s(i) w_i r_i| \leq m_s \|r\|_\infty$; for a
coordinate, $|\dot k_i| = 2 k_i |r_i|$. Hence the derivative is at most
$2 \|r\|_\infty \sum_j k_j (v^\top N^{-1} v_j)^2 = 2\|r\|_\infty\, \sigma$ in
absolute value, and
\begin{equation}\label{gradI}
 | \ip{\nabla I(w)}{\delta} | \leq \frac{2 \sigma}{1+\sigma}\, \|r\|_\infty .
\end{equation}

\emph{Step 3: a lower bound near $w$.} Let $\sigma_1 \coloneqq \sigma/(1+\sigma)$,
let $u \in \Delta^\circ$, $\delta = u - w$, and suppose
$\|r\|_\infty \leq r_0$. Put
$$ X \coloneqq \sum_{s \in \cC^+} \kappa_s(m_s(w))\, \dot z_s^2 + \lambda \|r\|_2^2 . $$
We apply \eqref{breg} to $\cC^+$ at the point $w$ (which is not its
minimizer), add the identity for $R$, and use
$\nabla F^+(w) = \nabla F(w) + h'(m_0)\, y + \mu \nabla I(w)$,
$\ip{\nabla F(w)}{\delta} = 0$ and
$h'(m_0) = -\chi$ with $\chi \coloneqq 1 - \eta(m_0 - 1) \in (0, 1 + \eta\epsilon_0]$:
\begin{equation}\label{step3}
 F^+(u) - F^+(w) \geq - \chi \ip{y}{\delta} - 2\mu \sigma_1 \|r\|_\infty + (1-\theta) \sum_{s \in \cC^+} B_s(u,w) + \lambda \sum_i \psi(r_i) .
\end{equation}
Along the segment from $w$ to $u$ the ratio of a row stays in
$[m_s(w)(1-r_0), m_s(w)(1+r_0)]$. By Lemma \ref{lem:scalar}(f) and (e), for
$m'$ in this interval
$h_s''(m') \geq c_{\rm lo}\, \kappa_s(m') \geq c_{\rm lo} (1+r_0)^{-2} \kappa_s(m_s(w))$,
hence $B_s(u,w) \geq \frac12 c_{\rm lo} (1+r_0)^{-2} \kappa_s(m_s(w))\, \dot z_s^2$.
Also $\psi(r) \geq r^2/(2(1+r_0))$ for $|r| \leq r_0$, because
$\psi(r) = \int_0^r \frac{s}{1+s}\, ds$. Therefore the last two terms of
\eqref{step3} are at least $\frac{\eta_1}{2} X$.

Next, $\ip{y}{\delta} = (A^\top y)^\top (A^\top \delta)$. Let
$N^+(w) \coloneqq N(w) + A^\top y y^\top A$. For this matrix the leverage of
$y$ is $\sigma_1$, and $(A^\top\delta)^\top N^+(w) A^\top \delta = X$, so the
Cauchy-Schwarz inequality gives $\ip{y}{\delta}^2 \leq \sigma_1 X$. Finally
$\|r\|_\infty \leq \|r\|_2 \leq \sqrt{X/\lambda}$ and
$\sigma_1 \leq \sigma \leq (1+\epsilon_0)^2/\lambda$, so that
$2\mu\sigma_1 \|r\|_\infty \leq 2\mu (1+\epsilon_0) \lambda^{-1} \sqrt{\sigma_1 X}$.
Altogether
\begin{equation}\label{step3b}
 F^+(w) - F^+(u) \leq \beta \sqrt{\sigma_1 X} - \frac{\eta_1}{2} X \qquad \text{whenever } \|r\|_\infty \leq r_0 .
\end{equation}

\emph{Step 4.} If $\|r\|_\infty = r_0$ then $X \geq \lambda r_0^2$, and the
right-hand side of \eqref{step3b} is negative as soon as
$\sqrt{X} > 2\beta\sqrt{\sigma_1}/\eta_1$, which holds because
$\sqrt{\lambda}\, r_0 > 2\beta(1+\epsilon_0)/(\eta_1 \sqrt\lambda)$. Thus $F^+ > F^+(w)$ on
the relative boundary of the convex set
$\{ u \in \Delta : |u_i - w_i| \leq r_0 w_i \text{ for all } i \}$. Since
$F^+$ is convex, its minimizer $w^+$ lies in this set. Maximizing the
right-hand side of \eqref{step3b} over $X \geq 0$ gives
$F^+(w) - \Psi^+ \leq \sigma_1 \beta^2/(2\eta_1)$, and
$\sigma_1 \leq \log(1+\sigma)$ gives \eqref{insert-lag}. At $u = w^+$ the
left-hand side of \eqref{step3b} is non-negative, hence
$\sqrt{X} \leq 2\beta\sqrt{\sigma_1}/\eta_1$ and
$X \leq 4\beta^2(1+\epsilon_0)^2/(\lambda\eta_1^2) = X_0$, which is
\eqref{insert-disp}. The
last claim follows from \eqref{insert-id}, \eqref{insert-lag} and
$\rho < 1$.
\end{proof}

\section{The regret of Algorithm A}\label{sec:regretA}

\begin{theorem}\label{thm:regret}
Assume $\theta < 1$, $\lambda r_0 \eta_1 > 2\beta(1+\epsilon_0)$,
$\rho < 1$, $\lambda \geq 2 c^2 e^{2\varepsilon}$ and $T \geq 2$. For every sequence
$x_1, \dots, x_T$ and every $u \in \Delta$, Algorithm A satisfies
$$ \mathrm{Reg}_T(u) \leq (\lambda d + 3\mu (d-1)) \log T + 2 \mu (d-1) \log d + \mu (d-1) \log 2 + 2 . $$
\end{theorem}

\begin{proof}
By Lemma \ref{lem:insert}, $\Psi_t \geq \Psi_{t-1} + \ell_t(w_t)$ for all $t$,
so $\sum_{t \leq T} \ell_t(w_t) \leq \Psi_T - \Psi_0$. Let
$\bar u \coloneqq (1 - \frac1T) u + \frac{1}{dT} \one$. By \eqref{Fdecomp} and
Lemma \ref{lem:scalar}(b),
$$ \Psi_T \leq F_T(\bar u) \leq L_T(\bar u) + \lambda R(\bar u) + \mu V_T(\bar u) . $$
We bound the four quantities involved. First,
$\ip{x_t}{\bar u} \geq (1 - \frac1T) \ip{x_t}{u}$, so
$L_T(\bar u) - L_T(u) \leq -T \log(1 - \frac1T) \leq 2$. Second,
$\bar u_i \geq 1/(dT)$ gives $R(\bar u) \leq d \log (dT)$. Third, for the
empty configuration $F = \lambda R + \mu \log\det( \lambda A^\top D_u^{-2} A)$
with $R \geq d \log d$ and $A^\top D_u^{-2} A \succeq I$ on $\Delta^\circ$, so
$\Psi_0 \geq \lambda d \log d + \mu (d-1) \log \lambda$.

Fourth, we bound $V_T(\bar u)$. By homogeneity we may assume
$\max_i x_s(i) = 1$ for every $s$, so that $\|x_s\|^2 \leq d$ and
$\ip{x_s}{\bar u} \geq \min_i \bar u_i \geq 1/(dT)$. We claim that
$\kappa(m_s(\bar u))\, \|y_s\|^2 \leq c^2 e^{2\varepsilon} d^3 T^2$ for every
$s$. Indeed, if $m_s(\bar u) \leq c$ then
$a_s \geq \ip{x_s}{\bar u}/c \geq 1/(c\,dT)$ and
$\|y_s\|^2 = \|x_s\|^2/a_s^2 \leq c^2 d^3 T^2$; and if $m_s(\bar u) \geq c$,
then by Lemma \ref{lem:scalar}(e)
$\kappa(m_s) \|y_s\|^2 \leq c^2 e^{2\varepsilon} \|y_s\|^2/m_s^2 = c^2 e^{2\varepsilon} \|x_s\|^2 / \ip{x_s}{\bar u}^2 \leq c^2 e^{2\varepsilon} d^3 T^2$.
Since $\sum_i \bar u_i^{-2} \leq d^3 T^2$, the trace of $N_T(\bar u)$ is at
most $(T c^2 e^{2\varepsilon} + \lambda)\, d^3 T^2$, and by the inequality
between the arithmetic and geometric means of its eigenvalues,
$$ V_T(\bar u) \leq (d-1) \log \frac{(T c^2 e^{2\varepsilon} + \lambda)\, d^3 T^2}{d-1} . $$
As $\lambda \geq 2 c^2 e^{2\varepsilon}$ and $T \geq 2$, we have
$T c^2 e^{2\varepsilon}/\lambda + 1 \leq \frac{T}{2} + 1 \leq T$, and we obtain
$$ \mu V_T(\bar u) - \mu (d-1) \log \lambda \leq \mu (d-1) \Big( 3 \log T + 2 \log d + \log \frac{d}{d-1} \Big) . $$
Collecting the four bounds, and using $d/(d-1) \leq 2$,
$$ \sum_{t \leq T} \ell_t(w_t) - L_T(u) \leq 2 + \lambda d \log T + \mu(d-1) ( 3 \log T + 2 \log d + \log 2 ). \qedhere $$
\end{proof}

Theorem \ref{thm:regret-intro} is the case \eqref{params}, for which the
hypotheses hold with $r_0 = \frac{3}{100}$ and $\epsilon_0 = \frac1{100}$:
$\theta < 0.1851$, $\lambda r_0 \eta_1 > 2.49 > 2.08 > 2\beta(1+\epsilon_0)$
and $\rho < 0.6356$.

\begin{remark}
The quantity that the proof bounds in each round is the ``lag''
$F^+(w) - \Psi^+$, by $\rho$ times the volumetric gain $\mu\log(1+\sigma)$.
The same structure, a lag paid by a volumetric term, is the one of
\cite{JOG22}; the difference is that here the rows whose ratio is below $c$
contribute a constant matrix to $N(u)$.
\end{remark}

\section{A certificate and the restart rule}\label{sec:cert}

For $m > 0$ let $q(m) \coloneqq (m-1)^2$ if $m \leq c$ and
$q(m) \coloneqq (c-1)^2$ if $m > c$, and let
\begin{equation}\label{cprime}
 c' \coloneqq \frac{a_1 c_\gamma}{a_1 + c_\gamma}, \qquad a_1 \coloneqq (1-\theta)\, \frac{\eta}{2} .
\end{equation}
With \eqref{params}, $c_\gamma > 0.0797$ and $c' > 0.0622$.

\begin{lemma}[Certificate]\label{lem:cert}
Assume $\theta \leq 1$. Let $\cC$ be a configuration whose rows are all
active, and $w = w(\cC)$. Then for every $u \in \Delta^\circ$
\begin{equation}\label{cert}
 K - \sum_s \log m_s(u) + \lambda R(u) + \mu V(u) \ \geq\ \Psi(\cC) + c' \sum_s q(m_s(w)) .
\end{equation}
\end{lemma}

For a configuration produced by Algorithm A, the first two terms on the
left are the cumulative loss of the portfolio $u$. Thus \eqref{cert} says
that every fixed portfolio, penalized by the regularizers, is behind the
potential by at least $c' \sum_s q(m_s(w))$.

\begin{proof}
Write $D(m) \coloneqq -\log m - h(m) \geq 0$ and
$B(m', m) \coloneqq h(m') - h(m) - h'(m)(m' - m) \geq 0$. The left-hand side
of \eqref{cert} is $F(u) + \sum_s D(m_s(u))$, and by \eqref{lower}
$F(u) \geq \Psi(\cC) + (1-\theta) \sum_s B(m_s(u), m_s(w))$. Hence it
suffices to prove that for all $m_u, m_w > 0$
\begin{equation}\label{scal}
 (1-\theta)\, B(m_u, m_w) + D(m_u) \geq c'\, q(m_w) .
\end{equation}
We use three elementary facts. First, since $h$ is convex, $B(m', m)$ is
non-decreasing in $m'$ on $[m, \infty)$, and non-decreasing in $m$ on
$[m', \infty)$; the second claim follows from the identity
$B(m', b) - B(m', b') = B(b', b) + (h'(b) - h'(b'))(b' - m')$ for
$m' \leq b' \leq b$. Second, $B(m', m) = \frac{\eta}{2} (m' - m)^2$ when
$m', m \leq c$. Third, for real $x, y$,
$a_1 (x - y)^2 + c_\gamma (x - 1)^2 \geq c' (y-1)^2$.

\emph{Case $m_w \leq c$ and $m_u \leq c$.} By Lemma \ref{lem:scalar}(b,c),
$D(m_u) = \gamma(m_u) \geq c_\gamma (m_u - 1)^2$, and the left-hand side of
\eqref{scal} is at least
$a_1 (m_u - m_w)^2 + c_\gamma (m_u - 1)^2 \geq c' (m_w - 1)^2$.

\emph{Case $m_w \leq c < m_u$.} Then
$B(m_u, m_w) \geq B(c, m_w) = \frac{\eta}{2}(c - m_w)^2$ and
$D(m_u) \geq \gamma(c) = c_\gamma (c-1)^2$, so the left-hand side is at
least $a_1 (c - m_w)^2 + c_\gamma (c-1)^2 \geq c' (m_w - 1)^2$.

\emph{Case $m_w > c$.} Here $q(m_w) = (c-1)^2$. If $m_u \geq c$, then
$D(m_u) \geq c_\gamma (c-1)^2 \geq c' (c-1)^2$. If $m_u < c$, then
$B(m_u, m_w) \geq B(m_u, c) = \frac{\eta}{2}(c - m_u)^2$ and
$D(m_u) \geq c_\gamma (m_u - 1)^2$, so the left-hand side is at least
$a_1 (m_u - c)^2 + c_\gamma (m_u - 1)^2 \geq c' (c-1)^2$.
\end{proof}

\emph{Algorithm A$'$.} Fix a threshold $B^* > 0$. Proceed as in Algorithm A,
and after the insertion of round $t$ compute, at the new minimizer
$w = w(\cC_t)$, the number
$$ \cert \coloneqq c' \sum_s q(m_s(w)) . $$
If $\cert \geq B^*$, replace $\cC_t$ by the empty configuration; we call
this a \emph{restart}. The rounds between two restarts form an \emph{epoch}.

We take
\begin{equation}\label{Bstar}
 B^* \coloneqq \lambda d \log T + \mu(d-1) \big( 3 \log T + 2 \log d + \log 2 \big) .
\end{equation}

\begin{proposition}\label{prop:restart}
Under the hypotheses of Theorem \ref{thm:regret}, Algorithm A$'$ with the
threshold \eqref{Bstar} satisfies $\mathrm{Reg}_T(u) \leq B^* + 2$ for every
$u \in \Delta$.
\end{proposition}

\begin{proof}
Let $\bar u$ be as in the proof of Theorem \ref{thm:regret}. Consider an
epoch, let $E$ be its set of rounds, $\cC$ its configuration after its last
round, and $L_E \coloneqq \sum_{t \in E} \ell_t$. By Lemma \ref{lem:insert},
$\sum_{t \in E} \ell_t(w_t) \leq \Psi(\cC) - \Psi_0$, and the left-hand side
of \eqref{cert} at $u = \bar u$ is
$L_E(\bar u) + \lambda R(\bar u) + \mu V(\bar u)$. The estimates of the
proof of Theorem \ref{thm:regret}, applied to the at most $T$ rows of
$\cC$, give $\lambda R(\bar u) + \mu V(\bar u) - \Psi_0 \leq B^*$.

If the epoch ends with a restart, then $\cert \geq B^*$ and Lemma
\ref{lem:cert} gives
$\Psi(\cC) + B^* \leq L_E(\bar u) + \lambda R(\bar u) + \mu V(\bar u)$,
hence $\sum_{t \in E} \ell_t(w_t) \leq L_E(\bar u)$. For the last epoch we
only use \eqref{Fdecomp}:
$\sum_{t \in E} \ell_t(w_t) \leq L_E(\bar u) + \lambda R(\bar u) + \mu V(\bar u) - \Psi_0 \leq L_E(\bar u) + B^*$.
Summing over the epochs,
$\sum_{t \leq T} \ell_t(w_t) \leq L_T(\bar u) + B^* \leq L_T(u) + 2 + B^*$.
\end{proof}

\section{Compression}\label{sec:compress}

\subsection{Algorithm B}
Fix $c_0 \in (1, c)$, $\varsigma > 0$ and $\tau_0 > 0$. Algorithm B keeps a
point $w \in \Delta^\circ$, a set of \emph{stored} rows, and an aggregate
$(C_0, b_0, n_0)$ of \emph{folded} rows, where $C_0 = \sum y_s y_s^\top$,
$b_0 = \sum y_s$ and $n_0$ is the number of folded rows. To this state we
associate the configuration $\cC_q$ in which the folded rows are frozen and
the stored rows are active; its potential $F_q$ can be evaluated from the
state, since
$\sum_{s \text{ folded}} \varphi(m_s(u)) = -(\ip{b_0}{u} - n_0) + \frac{\eta}{2} ( u^\top C_0 u - 2\ip{b_0}{u} + n_0 )$
and $\sum_{s \text{ folded}} y_s y_s^\top = C_0$. The constant $K$ plays no role
in the minimization and is not kept. We also put
$$ S_2(u) \coloneqq \sum_{s \text{ folded}} (m_s(u) - 1)^2 = u^\top C_0 u - 2 \ip{b_0}{u} + n_0 . $$
A set $\cF$ of stored rows is \emph{admissible} if every $s \in \cF$
satisfies
\begin{equation}\label{admissible}
 m_s(w) \leq c_0 \qquad \text{and} \qquad (A^\top y_s)^\top \Big[ A^\top \Big( C_0 + \sum_{s' \in \cF} y_{s'} y_{s'}^\top + \varsigma I \Big) A \Big]^{-1} A^\top y_s \leq \tau_0 .
\end{equation}
The union of two admissible sets is admissible, because the quadratic form
in \eqref{admissible} decreases when $\cF$ grows. Hence there is a largest
admissible set. It is obtained by starting from the set of all stored rows
with $m_s(w) \leq c_0$ and by removing, as long as there is one, a row
that violates the second condition of \eqref{admissible} for the current
set: an admissible set is contained in the current set at every stage, by
induction, and the final set is admissible.

\emph{Algorithm B.} Initially there is no row and $w = \frac1d \one$. In
each round:
\begin{itemize}
\item[1.] play $w$, observe $x$, put $a \coloneqq \ip{x}{w}$ and add the
stored row $y \coloneqq x/a$;
\item[2.] replace $w$ by the minimizer $w(\cC_q)$ of $F_q$;
\item[3.] compute
$\cert_q \coloneqq c' \big[ S_2(w) + \sum_{s \text{ stored}} q(m_s(w)) \big]$;
\item[4.] if $\cert_q \geq B^*$, restart: erase all rows and the aggregate,
and put $w = \frac1d \one$;
\item[5.] otherwise, fold the largest admissible set: remove its rows from
the stored rows and add them to the aggregate.
\end{itemize}

We use $B^*$ from \eqref{Bstar} and
\begin{equation}\label{tau0}
 S^* \coloneqq \frac{B^*}{c'}, \qquad \tau_0 \coloneqq \frac{(c - c_0)^2}{\big( 2\sqrt{S^*} + \sqrt{X_0} \big)^2 + 2 \varsigma} ,
\end{equation}
\begin{equation}\label{rhomax}
 \rho_{\max} \coloneqq \frac{S^*}{(c_0 - 1)^2} + \frac{2(d-1)}{\tau_0} \log\Big( 1 + \frac{2 Y^2}{\varsigma\, \tau_0} \Big) + 1, \qquad
 Y^2 \coloneqq \frac{d\, \big( \omega_{\max} T + \lambda d + 2\mu(d-1) \big)^2}{\lambda^2} .
\end{equation}

\begin{theorem}\label{thm:compress}
Assume the hypotheses of Theorem \ref{thm:regret}. With the parameters
\eqref{Bstar}, \eqref{tau0}, Algorithm B makes the same plays and the same
restarts as Algorithm A$'$. In particular
$\mathrm{Reg}_T(u) \leq B^* + 2$ for every $u \in \Delta$. Moreover the
number of stored rows is at most $\rho_{\max}$ at all times.
\end{theorem}

For fixed $\eta, c, \varepsilon, \lambda, \mu, c_0, \varsigma$ one has
$B^* = O(d \log(dT))$, hence $S^* = O(d \log (dT))$,
$1/\tau_0 = O(d \log (dT))$ and $\rho_{\max} = O(d^2 \log^2(dT))$.

% keeps the heading with the statement that follows it
\needspace{7\baselineskip}
\subsection{Three lemmas}

\begin{lemma}[Consistency]\label{lem:consistent}
Let $\cC$ be a configuration whose rows are all active, let $\cA$ be a subset
of its rows, and let $\cC_q$ be the configuration obtained by freezing the
rows of $\cA$. Then $F_q \geq F$ on $\Delta^\circ$, with equality at every
$u$ such that $m_s(u) \leq c$ for all $s \in \cA$. If $m_s(w(\cC)) < c$ for
all $s \in \cA$, then $w(\cC_q) = w(\cC)$.
\end{lemma}

\begin{proof}
By Lemma \ref{lem:scalar}(d), $\varphi \geq h$, with equality on $(0,c]$;
and $1 \geq \kappa$, with equality on $(0,c]$, so that
$N_q(u) \succeq N(u)$ and $V_q \geq V$. This proves the first two claims. If
$m_s(w(\cC)) < c$ for all $s \in \cA$, then $F_q = F$ in a neighbourhood of
$w(\cC)$, so $w(\cC)$ is a local minimizer of $F_q$. As $F_q$ is strictly
convex by Lemma \ref{lem:structure}(iii), $w(\cC)$ is its minimizer.
\end{proof}

In the next statement we consider an epoch of Algorithm B, we number its
rounds $1, 2, \dots$, and we denote by $\cC_j$ the configuration with all
rows active formed by the rows of the first $j$ rounds of the epoch, by
$w^j \coloneqq w(\cC_j)$ its minimizer, and by $\cA_j$ the set of rows
folded after the processing of round $j$. For a set $\cA$ of rows we write
$S_2^{\cA}(u) \coloneqq \sum_{s \in \cA} (m_s(u) - 1)^2$.

\begin{lemma}[Folded rows stay below the threshold]\label{lem:folded}
Assume the hypotheses of Theorem \ref{thm:regret} and \eqref{tau0}. Let
$j \geq 0$ be such that Algorithm B does not restart in the rounds
$1, \dots, j$ of the epoch. Then after round $j$:
\begin{itemize}
\item[(a)] the point of Algorithm B is $w^j$;
\item[(b)] $m_s(w^j) < c$ for every $s \in \cA_j$;
\item[(c)] $\cert_q = c' \sum_{s \in \cC_j} q(m_s(w^j)) < B^*$, and in
particular $S_2^{\cA_j}(w^j) < S^*$.
\end{itemize}
Moreover, in round $j+1$, the point computed in step 2 is $w^{j+1}$ and the
number computed in step 3 is $c' \sum_{s \in \cC_{j+1}} q(m_s(w^{j+1}))$.
\end{lemma}

\begin{proof}
We argue by induction on $j$. For $j = 0$ there is no row, and the
minimizer of the empty configuration is $\frac1d \one$ by symmetry and
uniqueness, so (a), (b), (c) hold. Assume that they hold for all indices up
to some $j$, and consider round $j+1$. By (a) the row added
in step 1 is the one of Algorithm A, so the rows of Algorithm B are those
of $\cC_{j+1}$, and $\cC_q$ is $\cC_{j+1}$ with the rows of $\cA_j$ frozen.

We claim that $m_s(w^{j+1}) < c$ for every $s \in \cA_j$. Let
$\delta \coloneqq w^{j+1} - w^j$. By \eqref{insert-disp} applied to
$\cC_j$ and $\cC_{j+1}$, and since $\kappa(m_s(w^j)) = 1$ for $s \in \cA_j$
by (b),
$$ \sum_{s \in \cA_j} \ip{y_s}{\delta}^2 \leq X_0 . $$
By Minkowski's inequality and (c),
\begin{equation}\label{S2step}
 S_2^{\cA_j}(w^{j+1})^{1/2} \leq S_2^{\cA_j}(w^j)^{1/2} + \Big( \sum_{s \in \cA_j} \ip{y_s}{\delta}^2 \Big)^{1/2} < \sqrt{S^*} + \sqrt{X_0} .
\end{equation}
Now let $s \in \cA_j$, and let $i \leq j$ be the round after which $s$ was
folded, so that $s \in \cA_i \subseteq \cA_j$, $m_s(w^i) \leq c_0$ and, with
$M \coloneqq A^\top ( \sum_{s' \in \cA_i} y_{s'} y_{s'}^\top + \varsigma I ) A$,
$(A^\top y_s)^\top M^{-1} A^\top y_s \leq \tau_0$ by \eqref{admissible} and
(a) for $i$. Put $\delta' \coloneqq w^{j+1} - w^i$. Since
$\delta' = A A^\top \delta'$, the Cauchy-Schwarz inequality gives
$$ \ip{y_s}{\delta'}^2 \leq \tau_0 \, (A^\top\delta')^\top M A^\top \delta' = \tau_0 \Big( \sum_{s' \in \cA_i} \ip{y_{s'}}{\delta'}^2 + \varsigma \|\delta'\|^2 \Big) . $$
Here $\|\delta'\|^2 \leq 2$, and by Minkowski's inequality, \eqref{S2step}
and (c) for $i$,
$$ \Big( \sum_{s' \in \cA_i} \ip{y_{s'}}{\delta'}^2 \Big)^{1/2} \leq S_2^{\cA_i}(w^{j+1})^{1/2} + S_2^{\cA_i}(w^i)^{1/2} < \big( \sqrt{S^*} + \sqrt{X_0} \big) + \sqrt{S^*} , $$
where we used $S_2^{\cA_i} \leq S_2^{\cA_j}$. By \eqref{tau0},
$\ip{y_s}{\delta'}^2 < (c - c_0)^2$, hence
$m_s(w^{j+1}) < c_0 + (c - c_0) = c$, which proves the claim.

By the claim and Lemma \ref{lem:consistent}, $w(\cC_q) = w^{j+1}$: the point
computed in step 2 is $w^{j+1}$. By the claim again, $q(m_s) = (m_s-1)^2$
for the folded rows at this point, so the number computed in step 3 is
$c' \sum_{s \in \cC_{j+1}} q(m_s(w^{j+1}))$. This proves the last sentence
of the lemma. If there is no restart in round $j+1$, this number is below
$B^*$, which is (c) for $j+1$ because folding does not change it, and
$c' S_2^{\cA_{j+1}}(w^{j+1})$ is at most this number as all folded rows
have a ratio below $c$; (a) holds; and (b) holds for the rows of $\cA_j$ by
the claim and for the rows folded in round $j+1$ by \eqref{admissible},
since $c_0 < c$.
\end{proof}

\begin{lemma}[Counting]\label{lem:count}
In the situation of Lemma \ref{lem:folded}, after a round without restart
the number of stored rows is at most $\rho_{\max} - 1$.
\end{lemma}

\begin{proof}
Let $w = w^j$ be the current point. The stored rows are of two kinds.

\emph{Rows with $m_s(w) > c_0$.} Each of them has
$q(m_s(w)) \geq (c_0 - 1)^2$, so by Lemma \ref{lem:folded}(c) their number
is less than $B^*/(c' (c_0-1)^2) = S^*/(c_0-1)^2$.

\emph{Rows with $m_s(w) \leq c_0$.} Let $\mathcal{R}$ be the set of these
rows after step 5, $k$ its cardinality, and
$M_0 \coloneqq A^\top (C_0 + \varsigma I) A$ with the aggregate after step
5. No non-empty subset $\cF'$ of $\mathcal{R}$ is admissible for this
aggregate: otherwise the union of $\cF'$ with the set $\cF^*$ folded in
step 5 would have been admissible before step 5, because the quadratic
forms of the rows of $\cF'$ are unchanged and those of the rows of $\cF^*$
can only decrease; this contradicts the maximality of $\cF^*$. Hence we
can enumerate $\mathcal{R}$ as $s_1, \dots, s_k$ in such a way that, for
each $p$, the row $s_p$ violates the second condition of
\eqref{admissible} for the set $\{ s_p, \dots, s_k \}$: this set is not
admissible and all its rows satisfy the first condition. With
$v_p \coloneqq A^\top y_{s_p}$ and
$M_p \coloneqq M_0 + \sum_{p' \geq p} v_{p'} v_{p'}^\top$ this reads
$v_p^\top M_p^{-1} v_p > \tau_0$, and since
$\det M_{p+1} = \det M_p \cdot (1 - v_p^\top M_p^{-1} v_p)$, with
$M_{k+1} \coloneqq M_0$,
$$ k\, \tau_0 < \sum_{p=1}^k - \log\big( 1 - v_p^\top M_p^{-1} v_p \big) = \log \frac{\det M_1}{\det M_0} \leq (d-1) \log\Big( 1 + \frac{k\, Y_0^2}{(d-1)\, \varsigma} \Big), $$
where $Y_0 \coloneqq \max_p \|y_{s_p}\|$; the last step uses
$M_0 \succeq \varsigma I$, $\|v_p\| \leq \|y_{s_p}\|$ and the inequality
between the arithmetic and geometric means. Let
$Z \coloneqq Y_0^2/\varsigma$. If $Z < \tau_0$, the displayed inequality
and $\log(1+a) \leq a$ give $k \tau_0 < k Z < k \tau_0$, which is impossible
for $k \geq 1$; so $k = 0$ in this case. If $Z \geq \tau_0$, the elementary
computation below, applied to $x = k/(d-1)$, gives
$k \leq \frac{2(d-1)}{\tau_0} \log(1 + \frac{2 Y_0^2}{\varsigma \tau_0})$.

It remains to bound $Y_0$. Each row is $y_s = x_s/\ip{x_s}{w_s}$ where $w_s$
is, by Lemma \ref{lem:folded}, the minimizer of a configuration with fewer
than $T$ rows, all active. Assuming $\max_i x_s(i) = 1$, Lemma
\ref{lem:inside} gives
$\ip{x_s}{w_s} \geq \min_i w_s(i) \geq \lambda/(\omega_{\max} T + \lambda d + 2\mu(d-1))$,
and $\|x_s\|^2 \leq d$, so $\|y_s\|^2 \leq Y^2$ and $Y_0 \leq Y$.
\end{proof}

\emph{The elementary computation.} We show that if $Z \geq \tau_0$ and
$x \tau_0 < \log(1 + xZ)$, then
$x < \frac{2}{\tau_0} \log(1 + \frac{2Z}{\tau_0})$. Let
$f(x) \coloneqq x\tau_0 - \log(1 + xZ)$ and
$x_1 \coloneqq \frac{2}{\tau_0} \log(1 + \frac{2Z}{\tau_0})$. For
$x \geq 1/\tau_0$ one has $f'(x) = \tau_0 - Z/(1+xZ) \geq \tau_0 - 1/x \geq 0$.
As $Z \geq \tau_0$ we have $\log(1 + 2Z/\tau_0) \geq \log 3 \geq \frac12$, so
$x_1 \geq 1/\tau_0$. With $\xi \coloneqq 2Z/\tau_0$,
$f(x_1) = 2\log(1+\xi) - \log(1 + \xi \log(1+\xi)) \geq 0$, because
$(1+\xi)^2 \geq 1 + \xi \log(1+\xi)$. Hence $f \geq 0$ on
$[x_1, \infty)$, and $f(x) < 0$ implies $x < x_1$.

\subsection{Proof of Theorem \ref{thm:compress}, and operation counts}
By Lemma \ref{lem:folded}, in every round of every epoch the point of
Algorithm B is the minimizer $w(\cC_j)$ of the configuration of Algorithm
A$'$, and the number $\cert_q$ equals the number $\cert$ of Algorithm
A$'$. Hence both algorithms make the same plays and restart in the same
rounds, and Proposition \ref{prop:restart} gives the regret bound. By Lemma
\ref{lem:count} the number of stored rows is at most $\rho_{\max} - 1$
after each round, hence at most $\rho_{\max}$ during a round. This proves
Theorem \ref{thm:compress}.

We now count the operations of one round of Algorithm B, apart from the
minimization of step 2; these counts are used in Section \ref{sec:inexact}.
The memory consists of $C_0$, $b_0$, $n_0$, $w$ and the
stored rows. The value of $F_q$ at a point requires the ratios of the
stored rows, the matrix $N$ and its determinant, that is
$O(\rho_{\max} d^2 + d^3)$ operations; the gradient requires in addition
$N^{-1}$ and the leverages of the stored rows and of the coordinates, for
the same cost. Step 3 costs $O(\rho_{\max} d + d^2)$ operations. In step 5,
each removal requires the inverse of a $(d-1) \times (d-1)$ matrix and the
quadratic forms of the remaining rows, and there are at most
$\rho_{\max}$ removals, for a total of
$O(\rho_{\max}^2 d^2 + \rho_{\max} d^3)$ operations. \qed

\section{Inexact minimization}\label{sec:inexact}

In Algorithms A, A$'$ and B the minimizer of a convex function is computed
exactly. In this section we show that an approximate minimizer suffices,
and that it can be computed in polynomial time. We work in the model where
arithmetic operations on real numbers, logarithms, exponentials and square
roots have unit cost. We assume $T \geq 200$ and put
\begin{equation}\label{eps}
 \epsilon \coloneqq \frac1T, \qquad \epsilon' \coloneqq \frac{\lambda}{3 T^2} .
\end{equation}

\begin{lemma}[Approximate minimizers]\label{lem:approx}
Assume $\theta \leq 1$. Let $\cC$ be a configuration, $w = w(\cC)$, and let
$\hat w \in \Delta^\circ$ satisfy $F(\hat w) \leq \Psi(\cC) + \epsilon'$ with
$\epsilon' \leq \lambda/11$. Then $|\hat w_i - w_i| \leq \sqrt{3\epsilon'/\lambda}\; w_i$
for all $i$.
\end{lemma}

\begin{proof}
By \eqref{lower}, $\lambda \sum_i \psi(r_i) \leq \epsilon'$ with
$r_i = (\hat w_i - w_i)/w_i$. The function $\psi$ is decreasing on $(-1,0]$
and increasing on $[0,\infty)$, with $\psi(\frac12) > 0.0945$ and
$\psi(-\frac12) > 0.19$; since $\epsilon'/\lambda < 0.0945$, we get
$|r_i| \leq \frac12$. For $|r| \leq \frac12$ we have $\psi(r) \geq r^2/3$, as
in Step 3 of the proof of Lemma \ref{lem:insert}. Hence
$r_i^2 \leq 3\epsilon'/\lambda$.
\end{proof}

\emph{Algorithm $\tilde{\mathrm B}$.} Proceed as in Algorithm B, with two
changes:
\begin{itemize}
\item[2$'$.] replace $w$ by any point $\hat w \in \Delta^\circ$ such that
$F_q(\hat w) \leq \min F_q + \epsilon'$;
\item[4$'$.] restart if $\cert_q \geq B^* + 1$.
\end{itemize}
The other steps are unchanged and are carried out at the point $\hat w$:
the anchor of step 1, the number $\cert_q$ of step 3 and the first
condition of \eqref{admissible} in step 5 are computed with $\hat w$ in
place of $w$, and \eqref{admissible} is used with the threshold
$\tilde\tau_0$ defined below.
The parameters are $B^*$ from \eqref{Bstar} and, with $X_0$ as in
\eqref{consts} for $\epsilon_0 = \frac{1}{100}$,
\begin{equation}\label{tau0t}
 \tilde S^* \coloneqq \frac{B^* + 2}{c'}, \qquad \hat c_0 \coloneqq \frac{c_0}{1 - \epsilon}, \qquad
 \tilde\tau_0 \coloneqq \frac{(c - \hat c_0)^2}{\big( 2\sqrt{\tilde S^*} + \sqrt{X_0} \big)^2 + 2 \varsigma} ,
\end{equation}
where we assume $\hat c_0 < c$, and
\begin{equation}\label{rhomaxt}
\begin{aligned}
 \tilde\rho_{\max} &\coloneqq \frac{\tilde S^*}{(c_0/(1+\epsilon) - 1)^2} + \frac{2(d-1)}{\tilde\tau_0} \log\Big( 1 + \frac{2 \tilde Y^2}{\varsigma\, \tilde\tau_0} \Big) + 1, \\
 \tilde Y^2 &\coloneqq \frac{d\, \big( \omega_{\max} T + \lambda d + 2\mu(d-1) \big)^2}{(1-\epsilon)^2 \lambda^2} .
\end{aligned}
\end{equation}

\begin{theorem}\label{thm:inexact}
Assume the hypotheses of Lemma \ref{lem:insert} with
$\epsilon_0 = \frac{1}{100}$, $\lambda \geq 2c^2 e^{2\varepsilon}$,
$2 c^2 c' \leq \frac12$, $1 + \epsilon < c_0$, $\hat c_0 < c \leq T$ and
$T \geq 200$. Then Algorithm
$\tilde{\mathrm B}$ satisfies $\mathrm{Reg}_T(u) \leq B^* + 4$ for every
$u \in \Delta$, and it never stores more than $\tilde\rho_{\max}$ rows.
\end{theorem}

All these hypotheses hold for the parameters \eqref{params} with
$c_0 = \frac{11}{10}$ and $\varsigma = 1$; in particular $2c^2 c' < 0.2$.
As before, $\tilde\rho_{\max} = O(d^2 \log^2(dT))$.

We consider an epoch of Algorithm $\tilde{\mathrm B}$ and number its rounds
$1, 2, \dots$. Let $\hat w^j$ be the point of the algorithm after round $j$
(with $\hat w^0 = \frac1d \one$), let $\cC_j$ be the configuration, with all
rows active, formed by the rows of the first $j$ rounds, that is
$y_j = x_j / \ip{x_j}{\hat w^{j-1}}$, let $w^j \coloneqq w(\cC_j)$, and let
$\cA_j$ be the set of rows folded after round $j$. Note that $w^j$ is not
computed by the algorithm.

\begin{lemma}\label{lem:folded-inexact}
Under the hypotheses of Theorem \ref{thm:inexact}, let $j \geq 0$ be such
that there is no restart in the rounds $1, \dots, j$ of the epoch. Then
after round $j$:
\begin{itemize}
\item[(a)] $|\hat w^j_i - w^j_i| \leq \epsilon\, w^j_i$ for all $i$;
\item[(b)] $m_s(w^j) < c$ for every $s \in \cA_j$;
\item[(c)] $c' \sum_{s \in \cC_j} q(m_s(w^j)) < B^* + 2$, and in particular
$S_2^{\cA_j}(w^j) < \tilde S^*$.
\end{itemize}
Moreover, in round $j+1$, $\min F_q = \Psi(\cC_{j+1})$, and the number
computed in step 3 differs from
$c' \sum_{s \in \cC_{j+1}} q(m_s(w^{j+1}))$ by at most $1$.
\end{lemma}

\begin{proof}
By induction on $j$. For $j = 0$ there is no row and
$\hat w^0 = w^0 = \frac1d \one$. Assume (a), (b), (c) for all indices up to
$j$ and consider round $j+1$. The row added in step 1 is $y = x/a$ with
$a = \ip{x}{\hat w^j}$. By (a),
$m_0 \coloneqq \ip{x}{w^j}/a \in [\frac{1}{1+\epsilon}, \frac{1}{1-\epsilon}] \subseteq [1 - \epsilon_0, 1 + \epsilon_0]$,
so Lemma \ref{lem:insert} applies to $\cC_j$ and $\cC_{j+1}$, and
\eqref{insert-disp} holds for $\delta = w^{j+1} - w^j$.

\emph{Claim: $m_s(w^{j+1}) < c$ for every $s \in \cA_j$.} The proof is the
one of Lemma \ref{lem:folded}, with two changes. First, $S^*$ is replaced by
$\tilde S^*$, according to (c). Second, if $s$ was folded after round $i$,
the first condition of \eqref{admissible} was tested at $\hat w^i$, so
$m_s(\hat w^i) \leq c_0$; since $\hat w^i \geq (1-\epsilon) w^i$
coordinatewise by (a), $m_s(w^i) \leq c_0/(1-\epsilon) = \hat c_0$. The
second condition of \eqref{admissible} does not involve the point. We
obtain $\ip{y_s}{w^{j+1} - w^i}^2 < (c - \hat c_0)^2$ by \eqref{tau0t}, and
$m_s(w^{j+1}) < c$.

By the claim and Lemma \ref{lem:consistent}, $w(\cC_q) = w^{j+1}$ and
$F_q(w^{j+1}) = F_{j+1}(w^{j+1})$, where $F_{j+1}$ is the potential of
$\cC_{j+1}$; hence $\min F_q = \Psi(\cC_{j+1})$. The point $\hat w^{j+1}$
chosen in step 2$'$ satisfies $F_q(\hat w^{j+1}) \leq \min F_q + \epsilon'$,
and Lemma \ref{lem:approx}, applied to the configuration $\cC_q$, gives (a)
for $j+1$, because $\sqrt{3\epsilon'/\lambda} = \epsilon$.

\emph{The number computed in step 3.} Write $\hat w = \hat w^{j+1}$ and
$w = w^{j+1}$. For every row, $|m_s(\hat w) - m_s(w)| \leq \epsilon\, m_s(w)$
by (a). The function $q$ is constant on $[c, \infty)$, and on $(0,c]$ its
derivative $2(m-1)$ is at most $2c$ in absolute value. We claim that
$|q(m') - q(m)| \leq 2 c^2 \epsilon/(1-\epsilon)$ whenever
$|m' - m| \leq \epsilon m$. If $m, m' \leq c$ this follows from
$|m' - m| \leq \epsilon c$; if $m, m' \geq c$ the difference is zero; if
$m \leq c < m'$ then $|q(m') - q(m)| = |q(c) - q(m)| \leq 2c (m' - m) \leq 2c^2\epsilon$;
and if $m' \leq c < m$ then $m \leq c/(1-\epsilon)$ and
$|q(m') - q(m)| = |q(m') - q(c)| \leq 2c (m - m') \leq 2c^2 \epsilon/(1-\epsilon)$.
For a folded row the algorithm uses $(m_s(\hat w) - 1)^2$ in place of
$q(m_s(\hat w))$; as $m_s(w) < c$ by the claim and
$m_s(\hat w) \leq (1+\epsilon) c \leq c + 1$ (because $\epsilon c \leq 1$),
$$ |(m_s(\hat w) - 1)^2 - (m_s(w)-1)^2| = |m_s(\hat w) - m_s(w)| \cdot |m_s(\hat w) + m_s(w) - 2| \leq \epsilon c \cdot 2c . $$
There are at most $T$ rows. Hence, if $\nu$ denotes the number computed
in step 3,
$$ \Big| \nu - c' \sum_{s \in \cC_{j+1}} q(m_s(w)) \Big| \leq \frac{2 c^2 c'\, T \epsilon}{1-\epsilon} \leq 1 . $$

Suppose that there is no restart in round $j+1$. Then the computed number
is below $B^* + 1$, hence $c' \sum_s q(m_s(w)) < B^* + 2$. Property (b)
holds for the rows of $\cA_j$ by the claim, and for a row folded in round
$j+1$ because $m_s(\hat w) \leq c_0$ implies $m_s(w) \leq \hat c_0 < c$.
Once (b) is known, the terms of the folded rows in the sum above add up to
$c' S_2^{\cA_{j+1}}(w)$, which gives (c).
\end{proof}

\begin{proof}[Proof of Theorem \ref{thm:inexact}]
\emph{Regret.} Let $\bar u$ be as in the proof of Theorem \ref{thm:regret}.
Consider an epoch with set of rounds $E$ and final configuration $\cC$. In
each of its rounds, Lemma \ref{lem:insert} gives
$\Psi^+ \geq \Psi - \log a + h(m_0)$, where $-\log a$ is the loss of the
point played, and
$h(m_0) \geq -(m_0 - 1) \geq -\frac{\epsilon}{1-\epsilon} \geq -2\epsilon$
by convexity of $h$. Hence
$\sum_{t \in E} \ell_t(\hat w_t) \leq \Psi(\cC) - \Psi_0 + 2\epsilon |E|$. The
left-hand side of \eqref{cert} at $\bar u$ is again
$L_E(\bar u) + \lambda R(\bar u) + \mu V(\bar u)$, and
$\lambda R(\bar u) + \mu V(\bar u) - \Psi_0 \leq B^*$, because the estimates
of the proof of Theorem \ref{thm:regret} do not depend on the anchors. If
the epoch ends with a restart, the number computed in step 3 is at least
$B^* + 1$, so $c' \sum_s q(m_s(w(\cC))) \geq B^*$ by Lemma
\ref{lem:folded-inexact}, and Lemma \ref{lem:cert} gives
$\sum_{t \in E} \ell_t(\hat w_t) \leq L_E(\bar u) + 2\epsilon |E|$. For the
last epoch,
$\sum_{t \in E} \ell_t(\hat w_t) \leq L_E(\bar u) + B^* + 2\epsilon |E|$.
Summing, the total loss is at most
$L_T(\bar u) + B^* + 2\epsilon T \leq L_T(u) + B^* + 4$.

\emph{Stored rows.} We argue as in Lemma \ref{lem:count}, after a round $j$
without restart. A stored row with $m_s(\hat w^j) > c_0$ has
$m_s(w^j) > c_0/(1+\epsilon)$, hence $q(m_s(w^j)) \geq (c_0/(1+\epsilon) - 1)^2$,
and by (c) there are fewer than
$\tilde S^*/(c_0/(1+\epsilon) - 1)^2$ such rows. For the stored rows with
$m_s(\hat w^j) \leq c_0$ the determinant argument is unchanged, with
$\tilde\tau_0$ in place of $\tau_0$. Finally each row is
$x_s/\ip{x_s}{\hat w_s}$ with $\hat w_s \geq (1-\epsilon) w_s$ for a
minimizer $w_s$ to which Lemma \ref{lem:inside} applies, so
$\|y_s\|^2 \leq \tilde Y^2$.
\end{proof}

\begin{proposition}[Cost of step 2$'$]\label{prop:ellipsoid}
In the situation of Theorem \ref{thm:inexact}, a point $\hat w$ as in step
2$'$ can be computed by the ellipsoid method with $O(d^2 \log(dT))$
iterations, each of which requires one evaluation of $F_q$ and of its
gradient and $O(d^2)$ further operations. The constant in $O(\cdot)$
depends only on $\eta, c, \varepsilon, \lambda, \mu$.
\end{proposition}

\begin{proof}
Let $u_{\rm lo} \coloneqq \lambda/(\omega_{\max} T + \lambda d + 2\mu(d-1))$
and $\mathcal{K} \coloneqq \{ u \in \Delta : u_i \geq u_{\rm lo} \text{ for all } i \}$.
By Lemma \ref{lem:folded-inexact} the minimizer of $F_q$ is the minimizer
$w^{j+1}$ of a configuration with at most $T$ rows, all active, which lies
in $\mathcal{K}$ by Lemma \ref{lem:inside}. We identify the hyperplane
$\{ \ip{\one}{u} = 1 \}$ with $\R^{d-1}$ by $u = \frac1d \one + A v$. Then
$\mathcal{K}$ is a convex body contained in the ball of radius $R = 1$
around the origin and containing the ball of radius
$r = (1 - d\, u_{\rm lo})/\sqrt{d(d-1)}$; membership in $\mathcal{K}$ is
tested, and a separating hyperplane is found, in $O(d)$ operations.

We bound $F_q - K$ on $\mathcal{K}$. Every row satisfies
$\ip{y_s}{\hat w_s} = 1$ at a point $\hat w_s \geq (1-\epsilon) u_{\rm lo} \one$,
so $1 \leq \max_i y_s(i) \leq 2/u_{\rm lo}$ and, for $u \in \mathcal{K}$,
$u_{\rm lo} \leq m_s(u) \leq 2/u_{\rm lo}$. On this interval
$|\varphi| \leq 3/u_{\rm lo}^2$ and $|h| \leq (3 + \omega_{\max})/u_{\rm lo}^2$.
Indeed, with $M \coloneqq 2/u_{\rm lo} \geq 4$ we have, for $m \leq M$,
$|\varphi(m)| \leq M + \frac12 M^2 \leq \frac34 M^2$, and for
$c \leq m \leq M$,
$|h(m)| \leq |\varphi(c)| + \omega \log M \leq \frac34 M^2 + \frac{\omega_{\max}}{4} M^2$.
Also
$0 \leq R \leq d \log(1/u_{\rm lo})$, and
$(d-1) \log\lambda \leq V \leq (d-1) \log( (4T + \lambda)\, d / u_{\rm lo}^2 )$
by the trace bound, as $\|y_s\|^2 \leq 4d/u_{\rm lo}^2$. Hence
$|F_q - K| \leq B_F$ on $\mathcal{K}$ with
$B_F \coloneqq (3+\omega_{\max}) T/u_{\rm lo}^2 + \lambda d \log(1/u_{\rm lo}) + \mu (d-1) \log( (4T+\lambda) d/u_{\rm lo}^2 )$,
and $\log B_F = O(\log(dT))$, $\log(1/r) = O(\log d)$.

We apply \cite[Theorem 2.4]{Bub15} in dimension $d - 1$ to the convex
function $F_q - K$. Provided $t \geq 2(d-1)^2 \log(R/r)$, the ellipsoid
method returns after $t$ iterations a point $\hat w \in \mathcal{K}$ with
$$ F_q(\hat w) - \min_{\mathcal{K}} F_q \leq \frac{2 B_F R}{r} \exp\Big( - \frac{t}{2(d-1)^2} \Big) . $$ This is at most $\epsilon'$ for
$t = \lceil 2 (d-1)^2 \log( 2 B_F R/(r \epsilon') ) \rceil = O(d^2 \log(dT))$.
Each iteration uses one membership test and, at a point of $\mathcal{K}$,
the value and the gradient of $F_q$, followed by an update of the ellipsoid
in $O(d^2)$ operations.

The ellipsoid method requires dimension $d - 1 \geq 2$. For $d = 2$ the set
$\mathcal{K}$ is a segment, and one uses bisection on the sign of the
derivative of $F_q$ along it: after $t$ steps the minimizer is located in
an interval of length $\sqrt2\, 2^{-t}$, and since the derivative of $F_q$
on $\mathcal{K}$ is bounded by a polynomial in $T$ (each of the at most $T$
rows contributes at most $(1 + 2\eta/u_{\rm lo}) \cdot 2\sqrt2/u_{\rm lo}$,
the barrier at most $\sqrt2\, \lambda/u_{\rm lo}$ and the volumetric term at
most $2\sqrt2\, \mu/u_{\rm lo}$), $O(\log T)$ steps give the accuracy
$\epsilon'$.
\end{proof}

Combining Theorem \ref{thm:inexact}, Proposition \ref{prop:ellipsoid} and
the operation counts of Section \ref{sec:compress}, we obtain the following
statement, in which nothing is assumed about the minimization.

\begin{theorem}\label{thm:final}
Let $T \geq 200$ be known. With the parameters \eqref{params},
$c_0 = \frac{11}{10}$ and $\varsigma = 1$, Algorithm $\tilde{\mathrm B}$,
with step 2$'$ carried out by the ellipsoid method, satisfies
$\mathrm{Reg}_T(u) \leq B^* + 4$ for every sequence and every $u \in \Delta$,
uses a memory of $O(d\, \tilde\rho_{\max} + d^2) = O(d^3 \log^2(dT))$ real
numbers, and performs in each round
$$ O\big( d^2 \log(dT)\, ( \tilde\rho_{\max}\, d^2 + d^3 ) + \tilde\rho_{\max}^2 d^2 + \tilde\rho_{\max} d^3 \big) = O\big( d^6 \log^4(dT) \big) $$
arithmetic operations.
\end{theorem}

\section{Soft restarts, and two assets with a memory independent of $T$}\label{sec:soft}

In this section no past round is kept individually. Every loss is replaced
by the quadratic $\varphi$ as soon as it is observed, and the validity of
these quadratics is maintained by \emph{soft restarts}: from time to time
the curvature of the whole aggregate is multiplied by a constant
$\vartheta < 1$, its value and its gradient at the current minimizer being
kept. The memory is then a fixed number of $d \times d$ matrices. We prove
that for $d = 2$ this algorithm has regret $O(\log T)$ (Theorem
\ref{thm:two}). Remark \ref{rem:dge3} explains which step of the proof is
missing for $d \geq 3$.

In this section $\eta$ denotes an arbitrary number in $[\frac12, 1)$, not
necessarily the value of \eqref{params}, and
$\varphi(m) = -(m-1) + \frac\eta2 (m-1)^2$ as before. The hybrid function $h$
is not used, and the letter $c$ no longer denotes the threshold of Section
\ref{sec:potential}.

% keeps the heading with the statement that follows it
\needspace{7\baselineskip}
\subsection{Soft configurations}

\begin{definition}
A \emph{soft configuration} $\cC$ consists of a number $K$ and of finitely
many rows $y_s \in \R^d_{\geq 0} \setminus \{0\}$, each with a \emph{weight}
$\varpi_s \in (0,1]$ and a quadratic polynomial $q_s$ such that
$q_s'' = \eta \varpi_s$. With $m_s(u) = \ip{y_s}{u}$ and
$C \coloneqq \sum_s \varpi_s y_s y_s^\top$ we put, for $u \in \Delta^\circ$,
$$ N(u) \coloneqq A^\top ( C + \lambda D_u^{-2} ) A, \quad V \coloneqq \log\det N, \quad
 F(u) \coloneqq K + \sum_s q_s(m_s(u)) + \lambda R(u) + \mu V(u), $$
and $w(\cC)$, $\Psi(\cC)$, $\ell_y(u)$ are defined as in Section
\ref{sec:potential}. The \emph{slack} of the row $s$ at a point $u$ where
$\chi \coloneqq -q_s'(m_s(u)) > 0$ is, with $z = m_s(u)$,
\begin{equation}\label{slackdef}
 f_s(u) \coloneqq 1 + \log \chi - q_s(z) - \chi z
 = \min_{z' > 0} \big[ -\log z' - q_s(z) - q_s'(z)(z' - z) \big] .
\end{equation}
\end{definition}

Thus $f_s(u) \geq 0$ means that the tangent line of $q_s$ at the current
ratio lies below $-\log$ on the whole half-line. A frozen row of Section
\ref{sec:potential} is the case $q_s = \varphi$, $\varpi_s = 1$.

\begin{lemma}[Soft configurations]\label{lem:softstruct}
Let $\cC$ be a soft configuration.
\begin{itemize}
\item[(i)] $F$ is strictly convex and tends to $+\infty$ at the relative
boundary of $\Delta$, and for $u, w \in \Delta^\circ$, with
$r_i = (u_i - w_i)/w_i$,
\begin{equation}\label{softbreg}
 F(u) - F(w) - \ip{\nabla F(w)}{u-w} \geq \frac\eta2 (u-w)^\top C (u-w) + \lambda \sum_i \psi(r_i) .
\end{equation}
\item[(ii)] Let $r_0 \in (0,1)$, and let
\begin{equation}\label{softconsts}
 \eta_1 \coloneqq \min\Big( \eta, \frac{1}{1+r_0} \Big), \quad \beta \coloneqq 1 + \frac{2\mu}{\lambda}, \quad
 \rho \coloneqq \frac{\beta^2}{2\eta_1 \mu}, \quad X_0 \coloneqq \frac{4\beta^2}{\lambda \eta_1^2} .
\end{equation}
Assume $\lambda r_0 \eta_1 > 2\beta$ and $\rho < 1$. Let $w = w(\cC)$,
$x \in \R^d_{\geq 0} \setminus \{0\}$, $a \coloneqq \ip{x}{w}$,
$y \coloneqq x/a$, and let $\cC^+$ be $\cC$ with the additional row $y$, with
$q = \varphi$ and weight $1$, and with $K$ replaced by $K - \log a$. Then
$\sigma \coloneqq \ell_y(w) \leq 1/\lambda$,
\begin{equation}\label{softinsert}
 \Psi(\cC^+) \geq \Psi(\cC) - \log a + (1 - \rho)\, \mu \log(1 + \sigma),
\end{equation}
and $\delta \coloneqq w(\cC^+) - w$ satisfies
$\delta^\top (C + y y^\top) \delta + \lambda \sum_i \delta_i^2 / w_i^2 \leq X_0$.
\item[(iii)] Assume that $K = - \sum_s \log a_s$ and $y_s = x_s / a_s$ for
some $a_s > 0$, where $x_s$ are the returns of the rounds $s \leq n$, so
that $L_n(u) = K - \sum_s \log m_s(u)$. Let $w = w(\cC)$ and assume
$q_s'(m_s(w)) < 0$ for all $s$. Then for every $u \in \Delta^\circ$
\begin{equation}\label{softcompare}
 L_n(u) + \lambda R(u) + \mu V(u) \geq \Psi(\cC) + \sum_s f_s(w) .
\end{equation}
\end{itemize}
\end{lemma}

\begin{proof}
(i) We repeat the proof of Lemma \ref{lem:structure}(ii) and (iii). Along a
segment the weights of the rows are constant, so that the first sum of
\eqref{Vsecond} vanishes and $\frac{d^2}{d\tau^2} V \geq 0$; and
$\frac{d^2}{d\tau^2} \sum_s q_s(m_s) = \eta \sum_s \varpi_s \dot z_s^2$. This
gives \eqref{softbreg} after adding the identity for $R$.

(ii) We repeat the proof of Lemma \ref{lem:insert} with $m_0 = 1$,
$\epsilon_0 = 0$ and $\theta = 0$, the new row being frozen. Step 1 is
unchanged, with $F^+ = F - \log a + \varphi(\ip{y}{\cdot}) + \mu \log(1 + \ell_y)$.
In Step 2 only the coordinates contribute, and \eqref{gradI} holds. In Step
3 we use \eqref{softbreg} for $\cC^+$ at the point $w$: here
$\varphi'(1) = -1$, the term of a row in \eqref{softbreg} is exactly
$\frac\eta2 \varpi_s \dot z_s^2$, and with
$X \coloneqq \delta^\top (C + y y^\top) \delta + \lambda \|r\|_2^2$ we obtain
\eqref{step3b} with the constants \eqref{softconsts}. Step 4 is unchanged.

(iii) By \eqref{slackdef}, for every row and every $u$,
$-\log m_s(u) \geq q_s(z_s) + q_s'(z_s)(m_s(u) - z_s) + f_s(w)$ with
$z_s = m_s(w)$, and the first two terms equal
$q_s(m_s(u)) - \frac\eta2 \varpi_s (m_s(u) - z_s)^2$. Summing over $s$,
$$ L_n(u) + \lambda R(u) + \mu V(u) \geq F(u) - \frac\eta2 (u-w)^\top C (u-w) + \sum_s f_s(w) , $$
and $F(u) - \frac\eta2 (u-w)^\top C (u-w) \geq F(w) = \Psi(\cC)$ by
\eqref{softbreg}, since $\ip{\nabla F(w)}{u-w} = 0$.
\end{proof}

\subsection{A row through soft restarts}
Fix $\vartheta \in (0,1)$. The \emph{soft restart} of a quadratic $q$ at a
ratio $z_1$ is
$$ \tilde q \coloneqq \vartheta\, q + (1 - \vartheta) \big( q(z_1) + q'(z_1)(\cdot - z_1) \big) . $$
For a quadratic $q$ and $z$ with $q'(z) < 0$ we write
$f_q(z) \coloneqq 1 + \log(-q'(z)) - q(z) + q'(z) z$, as in
\eqref{slackdef}. For $e < 1/\eta$ let
$$ f_0(e) \coloneqq f_\varphi(1+e) = \log(1 - \eta e) + \eta e + \frac\eta2 e^2 , \qquad
 E(a) \coloneqq \frac{a (1-\vartheta)}{2 a \vartheta + 1 - \vartheta} . $$

\begin{lemma}\label{lem:stretch}
Let $q$ be a quadratic with $q'' = \bar\kappa > 0$, and $\tilde q$ its soft
restart at $z_1$.
\begin{itemize}
\item[(a)] $\tilde q(z_1) = q(z_1)$, $\tilde q'' = \vartheta \bar\kappa$, and
for all $t$, $\tilde q'(z_1 + t) = q'(z_1 + \vartheta t)$ and, when this number is
negative,
\begin{equation}\label{stretch}
 f_{\tilde q}(z_1 + t) = f_q(z_1 + \vartheta t) + \frac{\bar\kappa\, \vartheta (1 - \vartheta)}{2}\, t^2 .
\end{equation}
\item[(b)] Assume that $f_q(z) \geq B + a\, \bar\kappa\, (z - \zeta)^2$ for all
$z$ in an interval $J$, where $a \in (0, \frac12]$. Then for all $z$ such that
$z_1 + \vartheta(z - z_1) \in J$,
$$ f_{\tilde q}(z) \geq B + \bar\kappa\, E(a) (\zeta - z_1)^2 + a' \vartheta \bar\kappa\, (z - \zeta')^2,
 \qquad a' \coloneqq \vartheta a + \frac{1-\vartheta}{2}, \quad \zeta' \coloneqq z_1 + \frac{a}{a'} (\zeta - z_1) , $$
and $a \leq a' \leq \frac12$.
\end{itemize}
\end{lemma}

\begin{proof}
(a) The first three claims are clear, as $q'$ is affine. Let
$\chi \coloneqq -q'(z_1 + \vartheta t)$, so that
$q'(z_1) = -\chi - \vartheta \bar\kappa t$. Then
$\tilde q(z_1 + t) = q(z_1) + q'(z_1) t + \frac12 \vartheta \bar\kappa t^2$ and
$q(z_1 + \vartheta t) = q(z_1) + q'(z_1) \vartheta t + \frac12 \bar\kappa \vartheta^2 t^2$,
hence
$$ f_{\tilde q}(z_1 + t) - f_q(z_1 + \vartheta t)
 = -(1-\vartheta) q'(z_1) t - \tfrac12 \vartheta (1-\vartheta) \bar\kappa t^2 - \chi (1-\vartheta) t
 = \tfrac12 \vartheta(1-\vartheta) \bar\kappa t^2 . $$

(b) Put $t = z - z_1$ and $D = \zeta - z_1$. By \eqref{stretch} and the
assumption,
$$ f_{\tilde q}(z) \geq B + \bar\kappa \Big[ a (\vartheta t - D)^2 + \frac{\vartheta(1-\vartheta)}{2} t^2 \Big]
 = B + \bar\kappa \Big[ \vartheta a' \Big( t - \frac{a}{a'} D \Big)^2 + a D^2 \Big( 1 - \frac{\vartheta a}{a'} \Big) \Big] , $$
and $a (1 - \vartheta a / a') = a(1-\vartheta)/(2a') = E(a)$.
\end{proof}

Consider now a row inserted with $q = \varphi$ at a point where its ratio is
$z_0 \coloneqq 1$, which then undergoes soft restarts at the ratios
$z_1, \dots, z_m$, and whose current ratio is $z$. Its \emph{effective drift}
is
\begin{equation}\label{effdrift}
 \hat e \coloneqq \sum_{k=1}^{m} \vartheta^{k-1} (z_k - z_{k-1}) + \vartheta^m (z - z_m) .
\end{equation}

\begin{lemma}[Bank of a row]\label{lem:bank}
Let $e_1 \in (0, 1/\eta)$ be such that
$c_f \coloneqq \inf_{0 < |e| \leq e_1} f_0(e)/e^2 > 0$ and
$a_0 \coloneqq c_f/\eta \leq \frac12$. For the row described above, assume
$|\hat e| \leq e_1$. Then its current quadratic $q$ has weight $\vartheta^m$
and slope $q'(z) = -(1 - \eta \hat e) < 0$, and its slack satisfies
\begin{equation}\label{bank}
 f_q(z) \geq c_1\, \eta \sum_{k=1}^m \vartheta^{k-1} (z_k - z_{k-1})^2 , \qquad c_1 \coloneqq \frac{E(a_0)}{2 + 2\vartheta} .
\end{equation}
\end{lemma}

\begin{proof}
Let $q^0 = \varphi$ and let $q^k$ be the soft restart of $q^{k-1}$ at $z_k$;
then $(q^k)'' = \eta \vartheta^k$. Let $\phi_k(z) \coloneqq z_k + \vartheta(z - z_k)$
and $\hat e_k(z) \coloneqq \phi_1 \circ \dots \circ \phi_k (z) - 1$; for
$k = m$ this is \eqref{effdrift}. By Lemma \ref{lem:stretch}(a) and
induction, $(q^k)'(z) = \varphi'(1 + \hat e_k(z))$, which gives the slope.
Let $J_k \coloneqq \{ z : |\hat e_k(z)| \leq e_1 \}$, so that
$\phi_k(J_k) = J_{k-1}$. On $J_0$ we have
$f_{q^0}(z) = f_0(z - 1) \geq a_0\, \eta\, (z-1)^2$. Applying Lemma
\ref{lem:stretch}(b) $m$ times we get numbers $a_k \in [a_0, \frac12]$,
$\zeta_k$ and $B_k$, with $\zeta_0 = 1$, $B_0 = 0$, such that
$f_{q^k}(z) \geq B_k + a_k \eta \vartheta^k (z - \zeta_k)^2$ on $J_k$ and
$$ B_k = B_{k-1} + \eta \vartheta^{k-1} E(a_{k-1}) D_k^2, \qquad D_k \coloneqq \zeta_{k-1} - z_k, $$
$$ \zeta_k = z_k + \varrho_k D_k, \qquad \varrho_k \coloneqq \frac{a_{k-1}}{a_k} \in (0,1] . $$
As $E$ is increasing, $f_{q^m}(z) \geq B_m \geq E(a_0)\, \eta \sum_{k \leq m} \vartheta^{k-1} D_k^2$
for $z \in J_m$. Finally, with $D_0 \coloneqq 0$ and $\varrho_0 \coloneqq 1$, we
have $D_k = \varrho_{k-1} D_{k-1} - (z_k - z_{k-1})$ for $1 \leq k \leq m$, hence
$(z_k - z_{k-1})^2 \leq 2 D_{k-1}^2 + 2 D_k^2$ and
$$ \sum_{k=1}^m \vartheta^{k-1} (z_k - z_{k-1})^2 \leq 2 \vartheta \sum_{k=2}^{m} \vartheta^{k-2} D_{k-1}^2 + 2 \sum_{k=1}^m \vartheta^{k-1} D_k^2 \leq (2\vartheta + 2) \sum_{k=1}^m \vartheta^{k-1} D_k^2 . \qedhere $$
\end{proof}

\subsection{Algorithm S}
The parameters are $\lambda, \mu, \eta$, the factor $\vartheta \in (0,1)$ and
a threshold $Q_1 > 0$. The state is a soft configuration $\cC$, a reference
point $p \in \Delta^\circ$, the matrix $C_p$, and the set of the rows
inserted since the last soft restart, called the \emph{cohort}.

\emph{Algorithm S.} Start from the empty configuration, with
$p \coloneqq w(\cC) = \one/d$, $C_p \coloneqq 0$ and an empty cohort. In round
$t$:
\begin{itemize}
\item[1.] play $w_t \coloneqq w(\cC)$, observe $x_t$, and insert the row
$y_t \coloneqq x_t / \ip{x_t}{w_t}$ with $q = \varphi$ and weight $1$, as in
Lemma \ref{lem:softstruct}(ii); add it to the cohort;
\item[2.] let $w \coloneqq w(\cC)$ and
$$ Q \coloneqq (w - p)^\top \big( C_p + \lambda D_p^{-2} \big) (w - p) + \sum_{s \in \text{cohort}} (m_s(w) - 1)^2 ; $$
\item[3.] if $Q \geq Q_1$, perform a \emph{soft restart at $w$}: replace
every $q_s$ by its soft restart at $m_s(w)$ and every weight $\varpi_s$ by
$\vartheta \varpi_s$; then put $p \coloneqq w$, $C_p \coloneqq C$ (the new
matrix), and empty the cohort.
\end{itemize}

A soft restart at $w$ replaces $\sum_s q_s(m_s(u))$ by
$\sum_s q_s(m_s(u)) - \frac{(1-\vartheta)\eta}{2} (u-w)^\top C (u-w)$ and $C$
by $\vartheta C$. Hence the algorithm only needs the three coefficients of
the quadratic $u \mapsto \sum_s q_s(m_s(u))$ (a number, a vector and the
matrix $C$), the point $p$, the matrix $C_p$, and for the cohort the number
of its rows, their sum and the matrix $\sum y_s y_s^\top$: at most
$3d^2 + 3d + 2$ real numbers, whatever $T$, and $d$ more if the current
minimizer is kept from one round to the next. The algorithm does not use
$T$.

\begin{theorem}[Two assets]\label{thm:two}
Let $d = 2$, $\eta = \frac12$, $\lambda = 5000$, $\mu = 2$,
$\vartheta = \frac{7}{10}$ and $Q_1 = 70$. For every $T \geq 2$, every
sequence $x_1, \dots, x_T$ and every $u \in \Delta$, Algorithm S satisfies
$$ \mathrm{Reg}_T(u) \leq (\lambda + 3\mu) \log T + 4 = 5006 \log T + 4 , $$
and its memory consists of $22$ real numbers.
\end{theorem}

As in Theorems \ref{thm:regret} and \ref{thm:compress}, the minimizers
$w(\cC)$ are assumed to be computed exactly. Here $F$, restricted to
$u = (1-\pi, \pi)$, is the sum of a polynomial of degree two in $\pi$, of
$-\lambda \log \pi - \lambda \log(1-\pi)$ and of
$\mu \log( c + \frac\lambda2 (\pi^{-2} + (1-\pi)^{-2}) )$: a strictly convex
function of one variable described by four numbers. We have not redone the
analysis of Section \ref{sec:inexact} for Algorithm S, and we do not claim
that a number of arithmetic operations independent of $T$ suffices in each
round.

\subsection{Proof of Theorem \ref{thm:two}}
From now on $d = 2$ and $A = (1,-1)^\top/\sqrt2$. For a symmetric matrix $C$
we write $c \coloneqq A^\top C A$, and
$b(u) \coloneqq \lambda A^\top D_u^{-2} A = \frac\lambda2 (u_1^{-2} + u_2^{-2})$,
so that $N(u) = c + b(u)$ is a number; for $\delta = \tau A$,
$\delta^\top C \delta = c\, \tau^2$ and
$\lambda \sum_i \delta_i^2/u_i^2 = b(u)\, \tau^2$.

\emph{Constants.} With $r_0 = \frac1{20}$, \eqref{softconsts} gives
$\eta_1 = \frac12$, $\beta = 1.0008$, $\rho < 0.5009$, $X_0 < 0.00321$. Let
\begin{equation}\label{epsmax}
 \epsilon_1 \coloneqq \frac{\sqrt{Q_1} + (1 + \sqrt{Q_1/\lambda}) \sqrt{X_0}}{\sqrt\lambda} < 0.1193, \qquad
 \epsilon_3 \coloneqq \frac{2\epsilon_1}{1 - \epsilon_1} < 0.2708, \qquad e_1 \coloneqq \frac45 .
\end{equation}
Then $c_f > 0.0768$ (the infimum is attained at $e = e_1$),
$a_0 > 0.1536$, $E(a_0) > 0.0894$, $c_1 > 0.0263$. Let
$$ c_R \coloneqq \mu \log\frac1\vartheta + \frac{4\mu^2(1-\vartheta)^2}{\lambda} < 0.7137, \qquad
 c_N \coloneqq \mu (1-\vartheta) + \frac{4\mu^2(1-\vartheta)^2}{\lambda} < 0.6003 . $$
The proof uses the following numerical facts; the script
\texttt{srn2\_constants.py} checks them:
\begin{align}
 & \lambda r_0 \eta_1 > 2 \beta, \qquad \rho < 1, \qquad \lambda > 8\mu, \label{H1} \\
 & \epsilon_3 + \frac{\vartheta\, \epsilon_1\, (1 + \epsilon_3)}{1 - \vartheta(1+\epsilon_1)} < 0.7605 \leq e_1 < \frac1\eta, \qquad \vartheta (1+\epsilon_1)^2 \leq 1, \label{H2} \\
 & \frac{(1+\epsilon_1)^2\, c_R}{c_1\, \eta} < 67.93 \leq Q_1, \label{H3} \\
 & c_N \Big( \frac{1+\epsilon_1}{1-\epsilon_1} \Big)^2 < 0.9693 < 0.9983 < (1 - \rho)\, \mu . \label{H4}
\end{align}

\emph{Periods.} Let $w^{(0)} \coloneqq \one/2$ and let
$w^{(1)}, w^{(2)}, \dots$ be the points at which the successive soft
restarts are performed. The \emph{period} $k \geq 1$ consists of the
configurations between the restart $k-1$ (or the start) and the restart
$k$; during it $p = w^{(k-1)}$. Its \emph{visited points} are the
minimizers of these configurations: the minimizer just after the restart
$k-1$, the minimizers after each insertion, and in particular $w^{(k)}$.
The play of every round is a visited point other than a restart point.

\begin{lemma}[Cost of a soft restart]\label{lem:cost}
Let $\cC$ be a soft configuration, $w = w(\cC)$, and let $\cC^\vartheta$ be
obtained from $\cC$ by a soft restart at $w$. Let $C = C_o + C_n$ with
$C_o, C_n$ positive semidefinite, and
$$ x_o \coloneqq \frac{c_o}{c_o + b(w)}, \qquad \Lambda \coloneqq \log\Big( 1 + \frac{c_n}{c_o + b(w)} \Big) . $$
Then $\Psi(\cC^\vartheta) \geq \Psi(\cC) - c_R\, x_o - c_N\, \Lambda$, and
$w^\vartheta \coloneqq w(\cC^\vartheta)$ satisfies
$(w^\vartheta - w)^\top (\vartheta C + \lambda D_w^{-2})(w^\vartheta - w) \leq 64 \mu^2 (1-\vartheta)^2/\lambda$.
\end{lemma}

\begin{proof}
Let $F$ and $F^\vartheta$ be the functions of $\cC$ and $\cC^\vartheta$. Then
$F^\vartheta(u) = F(u) - \frac{(1-\vartheta)\eta}{2}(u-w)^\top C(u-w) + \mu \log\frac{\vartheta c + b(u)}{c + b(u)}$.
In particular
$F^\vartheta(w) = \Psi(\cC) - \mu \log\frac{c + b(w)}{\vartheta c + b(w)}$. Let
$u = w + \tau A$, $r_i = (u_i - w_i)/w_i$. The derivative of
$\tau \mapsto b(w + \tau A)$ at $0$ is at most $2 b(w) \|r\|_\infty / |\tau|$ in
absolute value, and $\ip{\nabla F(w)}{u - w} = 0$, so
$$ \ip{\nabla F^\vartheta(w)}{u - w} \geq - 2\mu\, \Delta\, \|r\|_\infty, \qquad
 \Delta \coloneqq \frac{(1-\vartheta)\, c\, b(w)}{(\vartheta c + b(w))(c + b(w))} \leq (1-\vartheta)\, x, $$
where $x \coloneqq c/(c + b(w))$.
Let $\tilde Q \coloneqq (u-w)^\top(\vartheta C + \lambda D_w^{-2})(u-w)$. If
$\|r\|_\infty \leq 1$ then $\psi(r_i) \geq r_i^2/4$, and \eqref{softbreg} for
$\cC^\vartheta$, with $\eta \geq \frac12$ and
$\|r\|_\infty \leq \|r\|_2 \leq (\tilde Q/\lambda)^{1/2}$, gives
\begin{equation}\label{restartlow}
 F^\vartheta(u) - F^\vartheta(w) \geq \frac{\tilde Q}{4} - 2\mu \Delta \sqrt{\tilde Q/\lambda} \geq - \frac{4 \mu^2 \Delta^2}{\lambda} .
\end{equation}
If $\|r\|_\infty = 1$ then $\tilde Q \geq \lambda$ and the middle term of
\eqref{restartlow} is positive, because $\Delta \leq 1$ and
$\lambda > 8\mu$. By convexity, $\|r\|_\infty < 1$ at $u = w^\vartheta$; there
the left-hand side of \eqref{restartlow} is non-positive, which gives the
bound on $\tilde Q$, and
$\Psi(\cC^\vartheta) \geq F^\vartheta(w) - 4\mu^2(1-\vartheta)^2 x^2/\lambda$.

It remains to split. With $b = b(w)$,
$$ \log\frac{c + b}{\vartheta c + b} = - \log\Big( 1 - \frac{(1-\vartheta) c_n}{c + b} \Big) + \log\Big( 1 + \frac{(1-\vartheta) c_o}{\vartheta c_o + \vartheta c_n + b} \Big) . $$
By Bernoulli's inequality the first term is at most
$-(1-\vartheta) \log(1 - \frac{c_n}{c+b}) = (1-\vartheta) \Lambda$. The second
is at most $-\log(1 - (1-\vartheta) x_o) \leq x_o \log\frac1\vartheta$, by
convexity of $s \mapsto -\log(1 - (1-\vartheta)s)$ on $[0,1]$. Finally
$x^2 \leq x \leq x_o + \frac{c_n}{c+b} \leq x_o + \Lambda$.
\end{proof}

\begin{lemma}[A period]\label{lem:period}
Let $u, u'$ be visited points of a period with reference point $p$. Then
$|u_i/p_i - 1| \leq \epsilon_1$ for $i = 1, 2$. Consequently, for every
$y \in \R^2_{\geq 0} \setminus \{0\}$,
$$ 1 - \epsilon_1 \leq \frac{\ip{y}{u}}{\ip{y}{p}} \leq 1 + \epsilon_1, \qquad \Big| \frac{\ip{y}{u}}{\ip{y}{u'}} - 1 \Big| \leq \epsilon_3,
 \qquad \frac{b(p)}{(1+\epsilon_1)^2} \leq b(u) \leq \frac{b(p)}{(1-\epsilon_1)^2} . $$
\end{lemma}

\begin{proof}
For a point $u$ let $Q(u)$ be the quantity of step 2, so that
$Q(u) \geq \lambda \sum_i (u_i/p_i - 1)^2$. If $u$ is the minimizer after
an insertion that was not followed by a restart, $Q(u) < Q_1$. If $u$ is
the minimizer just after a restart, the cohort is empty and
$Q(u) \leq 64\mu^2(1-\vartheta)^2/\lambda < Q_1$ by Lemma \ref{lem:cost}; if
$u = w^{(0)}$, $Q(u) = 0$. In these cases
$|u_i/p_i - 1| \leq (Q_1/\lambda)^{1/2}$. The remaining visited point is the
restart point $w^{(k)}$ that ends the period. It is the minimizer obtained
by inserting a row at a visited point $u'$ of the previous kind, so that
$\lambda \sum_i (w^{(k)}_i/u'_i - 1)^2 \leq X_0$ by Lemma
\ref{lem:softstruct}(ii), and
$$ \Big| \frac{w^{(k)}_i}{p_i} - 1 \Big| \leq \Big| \frac{u'_i}{p_i} - 1 \Big| + \frac{u'_i}{p_i} \Big| \frac{w^{(k)}_i}{u'_i} - 1 \Big|
 \leq \sqrt{\frac{Q_1}{\lambda}} + \Big( 1 + \sqrt{\frac{Q_1}{\lambda}} \Big) \sqrt{\frac{X_0}{\lambda}} = \epsilon_1 . $$
The consequences follow, because $\ip{y}{u}/\ip{y}{p}$ is a weighted mean of
the numbers $u_i/p_i$, and $(1+\epsilon_1)/(1-\epsilon_1) - 1 = \epsilon_3$.
\end{proof}

\begin{lemma}[Validity]\label{lem:valid}
At every visited point $w$, every row $s$ of the current configuration has
an effective drift $|\hat e_s| \leq e_1$. Consequently
$1 - \eta e_1 \leq -q_s'(m_s(w)) \leq 1 + \eta e_1$, the bound \eqref{bank}
holds for its slack $f_s(w)$, which is non-negative, and
$\varpi_s\, m_s(w)^2 \leq (1+\epsilon_3)^2$.
\end{lemma}

\begin{proof}
Let the row be inserted during the period $k_0$, at a visited point where
its ratio is $z_0 = 1$, and let $z_j$ be its ratio at the restart point
$w^{(k_0 + j - 1)}$, for $1 \leq j \leq m$. By Lemma \ref{lem:period},
$|z_1 - 1| \leq \epsilon_3$ and $|z_{j+1} - z_j| \leq \epsilon_1 z_j$, hence
$z_j \leq (1 + \epsilon_3)(1+\epsilon_1)^{j-1}$; and the current ratio $z$
satisfies $|z - z_m| \leq \epsilon_1 z_m$ if $m \geq 1$, and
$|z - 1| \leq \epsilon_3$ if $m = 0$. By \eqref{effdrift},
$$ |\hat e_s| \leq \epsilon_3 + \sum_{j \geq 1} \vartheta^j\, \epsilon_1\, (1+\epsilon_3)(1+\epsilon_1)^{j-1}
 = \epsilon_3 + \frac{\vartheta\, \epsilon_1\, (1+\epsilon_3)}{1 - \vartheta(1+\epsilon_1)} \leq e_1 $$
by \eqref{H2}. The slope and \eqref{bank} are given by Lemma \ref{lem:bank}.
Finally $\varpi_s = \vartheta^m$ and
$z \leq (1+\epsilon_3)(1+\epsilon_1)^m$, so that
$\varpi_s z^2 \leq (1+\epsilon_3)^2 (\vartheta(1+\epsilon_1)^2)^m \leq (1+\epsilon_3)^2$
by \eqref{H2}.
\end{proof}

For the restart $k$, performed at $w^{(k)}$, we apply Lemma \ref{lem:cost}
with $C_o \coloneqq C_p$, the matrix of the rows that were present at the
restart $k-1$, and $C_n \coloneqq \sum_{s \in \text{cohort}} y_s y_s^\top$; we
denote by $x_{o,k}$ and $\Lambda_k$ the corresponding quantities.

\begin{lemma}[Financing]\label{lem:finance}
After any number $n$ of rounds, if $\kappa$ soft restarts have been
performed and $w$ is the current minimizer, then
$$ \sum_s f_s(w) \geq c_R \sum_{k \leq \kappa} x_{o,k} \qquad\text{and}\qquad
 (1 - \rho)\, \mu \sum_{t \leq n} \log(1 + \sigma_t) \geq c_N \sum_{k \leq \kappa} \Lambda_k , $$
where $\sigma_t$ is the leverage of the row $y_t$ at $w_t$ in the
configuration in which it is inserted.
\end{lemma}

\begin{proof}
\emph{First inequality.} We sum \eqref{bank} over the rows and group the
terms by restart. A row present at the restart $k-1$ has, during the period
$k$, a weight $\varpi_s$ equal to its factor $\vartheta^{j-1}$ in
\eqref{bank}, and its ratio varies by $\ip{y_s}{\delta}$ between the two
restart points, where $\delta \coloneqq w^{(k)} - w^{(k-1)} = \tau A$; a row
of the cohort has factor $1$ and its ratio varies from $1$ to
$m_s(w^{(k)})$. Hence $\sum_s f_s(w) \geq c_1 \eta \sum_{k \leq \kappa} Q^{\rm r}_k$
with
$$ Q^{\rm r}_k \coloneqq \delta^\top C_p\, \delta + \sum_{s \in \text{cohort}} (m_s(w^{(k)}) - 1)^2 = c_o \tau^2 + S . $$
The quantity of step 2 at the restart is $Q = c_o \tau^2 + b(p) \tau^2 + S \geq Q_1$.
With $x_p \coloneqq c_o/(c_o + b(p))$ we have
$Q^{\rm r}_k \geq x_p (c_o + b(p)) \tau^2 + x_p S = x_p Q \geq x_p Q_1$, and
$x_{o,k} \leq (1+\epsilon_1)^2 x_p$ because
$b(w^{(k)}) \geq b(p)/(1+\epsilon_1)^2$ (Lemma \ref{lem:period}). By
\eqref{H3}, $c_1 \eta\, Q^{\rm r}_k \geq c_R\, x_{o,k}$.

\emph{Second inequality.} Consider the cohort of the period $k$, with rows
$y_1, \dots, y_j$ inserted in this order at the visited points
$u_1, \dots, u_j$, and let $v_i \coloneqq A^\top y_i$. During the period the
weights of the other rows do not change, so the leverage of $y_i$ when it
is inserted is $v_i^2 / (c_o + \sum_{i' < i} v_{i'}^2 + b(u_i))$. Let
$\bar b \coloneqq b(p)/(1-\epsilon_1)^2 \geq b(u_i)$. Then
$$ \sum_{i \leq j} \log(1 + \sigma_i) \geq \sum_{i \leq j} \log \frac{c_o + \sum_{i' \leq i} v_{i'}^2 + \bar b}{c_o + \sum_{i' < i} v_{i'}^2 + \bar b}
 = \log\Big( 1 + \frac{c_n}{c_o + \bar b} \Big) \geq \Big( \frac{1 - \epsilon_1}{1+\epsilon_1} \Big)^2 \Lambda_k , $$
where the last step uses
$\bar b \leq (\frac{1+\epsilon_1}{1-\epsilon_1})^2\, b(w^{(k)})$ and the
concavity of the logarithm. We conclude by \eqref{H4}.
\end{proof}

\begin{lemma}[The minimizer stays inside]\label{lem:inside2}
After $n$ rounds, the current minimizer $w$ satisfies
$\min_i w_i \geq 1/(n + 8)$.
\end{lemma}

\begin{proof}
Let $M \coloneqq 1/\min_i w_i \geq 2$ and let $F$ be the function of the
current configuration, with $H \coloneqq \sum_s q_s(m_s(\cdot))$. As in the
proof of Lemma \ref{lem:inside}, there is a number $\nu$ with
$\partial_i F(w) = \nu$ for $i = 1,2$; here
$\partial_i H(w) = \sum_s q_s'(m_s(w)) y_s(i) \leq 0$ by Lemma
\ref{lem:valid}, $\partial_i V(w) \leq 0$ and
$\sum_i w_i \partial_i V(w) \geq -2$, so that
\begin{equation}\label{inside2a}
 \lambda M \leq - \nu = \sum_s \chi_s\, m_s(w) + 2\lambda - \mu \sum_i w_i \partial_i V(w) \leq \sum_s \chi_s\, m_s(w) + 2\lambda + 2\mu ,
\end{equation}
where $\chi_s = -q_s'(m_s(w)) \leq 1 + \eta e_1$. Since
$f_s(w) \geq 0$, \eqref{slackdef} gives
$\chi_s m_s(w) \leq 1 + \log(1 + \eta e_1) - q_s(m_s(w))$, hence
$\sum_s \chi_s m_s(w) \leq (1 + \log(1+\eta e_1))\, n - H(w)$. Next,
$H(w) = \Psi - K - \lambda R(w) - \mu V(w)$, where $\Psi$ and $K$ refer to
the current configuration and $K = \sum_{t \leq n} \ell_t(w_t)$. By
\eqref{softinsert}, Lemma \ref{lem:cost} and the second inequality of Lemma
\ref{lem:finance},
\begin{equation}\label{potential2}
 \Psi \geq \Psi_0 + K - c_R \sum_{k \leq \kappa} x_{o,k} \geq K - c_R\, n ,
\end{equation}
because $\Psi_0 > 0$, $x_{o,k} \leq 1$ and $\kappa \leq n$. Moreover
$R(w) \leq 2 \log M$, $b(w) \leq \lambda M^2$, and by Lemma \ref{lem:valid},
since $\|y_s\|_\infty \leq M\, m_s(w)$,
$$ c \leq \sum_s \varpi_s \|y_s\|_2^2 \leq 2 M^2 \sum_s \varpi_s\, m_s(w)^2 \leq 2 (1+\epsilon_3)^2\, n\, M^2 . $$
Altogether
$$ \lambda M \leq 2\lambda + 2\mu + \big( 1 + \log(1 + \eta e_1) + c_R \big) n + \mu \log\big( 2(1+\epsilon_3)^2 n + \lambda \big) + (2\lambda + 2\mu) \log M . $$
With the values of the theorem, the function
$M \mapsto \lambda M - (2\lambda + 2\mu) \log M$ is increasing on
$[3, \infty)$, and at $M = n + 8$ it exceeds the sum of the other terms of
the right-hand side, for every $n \geq 0$: the difference is larger than
$9000$ for $n = 0$, and its derivative in $n$ is positive. Hence
$M < n + 8$ (if $M < 3$ there is nothing to prove).
\end{proof}

\begin{proof}[Proof of Theorem \ref{thm:two}]
All the lemmas apply, by \eqref{H1} to \eqref{H4}. Let $\Psi_T$, $V_T$, $w$
refer to the configuration after $T$ rounds. By \eqref{potential2},
$\sum_{t \leq T} \ell_t(w_t) \leq \Psi_T - \Psi_0 + c_R \sum_k x_{o,k}$. By
Lemma \ref{lem:softstruct}(iii), whose hypothesis holds by Lemma
\ref{lem:valid}, and by the first inequality of Lemma \ref{lem:finance},
for every $\bar u \in \Delta^\circ$,
$$ \Psi_T \leq L_T(\bar u) + \lambda R(\bar u) + \mu V_T(\bar u) - c_R \sum_k x_{o,k} . $$
Hence $\sum_{t \leq T} \ell_t(w_t) \leq L_T(\bar u) + \lambda R(\bar u) + \mu V_T(\bar u) - \Psi_0$.
Take $\bar u = (1 - \frac1T) u + \frac{1}{2T} \one$, so that
$L_T(\bar u) - L_T(u) \leq 2$ and $b(\bar u) \leq 4 \lambda T^2$; one
coordinate of $\bar u$ is at least $\frac12$ and the other one at least
$\frac{1}{2T}$, so that $R(\bar u) \leq \log(2T) + \log 2$. As in the proof of Lemma \ref{lem:inside2},
and by this lemma, the matrix $C$ of the final configuration satisfies
$c \leq 2 (1+\epsilon_3)^2\, T\, (T+8)^2 \leq 83\, T^3$ for $T \geq 2$, so
that $V_T(\bar u) = \log(c + b(\bar u)) \leq \log(10083\, T^3)$. Finally
$\Psi_0 \geq 2 \lambda \log 2 + \mu \log \lambda$, as in the proof of
Theorem \ref{thm:regret}. Collecting,
$$ \mathrm{Reg}_T(u) \leq 2 + \lambda \log T + \mu \big( 3 \log T + \log 10083 - \log\lambda \big) \leq (\lambda + 3\mu) \log T + 4 . $$
The memory was counted after the description of the algorithm.
\end{proof}

\begin{remark}[More than two assets]\label{rem:dge3}
Algorithm S is defined for every $d$, and Lemmas \ref{lem:softstruct},
\ref{lem:stretch} and \ref{lem:bank} hold for every $d$. The proof uses
$d = 2$ in the scalar form of Lemmas \ref{lem:cost}, \ref{lem:period} and
\ref{lem:inside2}, and in an essential way in the first inequality of
Lemma \ref{lem:finance}: for two assets the tangent space is a line, so
that the share $x_p$ of the old rows is their share in the direction of
the move. For $d \geq 3$ the cost of a soft restart involves all the
directions in which the rows dominate the barrier in $N$, whereas the
slack gained by the rows only reflects the direction in which the minimizer
has moved, and we do not know whether Algorithm S has a logarithmic regret.
Section \ref{sec:quad} removes this difficulty, and the exact
minimizations, by a different treatment of the barrier, at the price of a
factor $d$ in the regret. Section \ref{sec:store} removes it in another
way and keeps the optimal order: there the restarts are triggered by the
rows alone and the rows of large leverage are kept individually; Section
\ref{sec:nomin} then removes the minimizations.
\end{remark}

\section{A quadratic barrier: memory and time independent of $T$, for every $d$}\label{sec:quad}

Algorithm S has two limitations: its plays are minimizers of a function
that contains the logarithmic barrier, and its analysis needs $d = 2$. Both
come from the barrier. In this section the barrier $\lambda R$ is itself
replaced by its expansion of degree two around the reference point $p$,
which is expanded again at every soft restart. The potential is then a
polynomial of degree two, so that the play of each round is the solution of
a linear system. Moreover each new expansion of the barrier \emph{increases}
the potential, by an amount proportional to the squared relative
displacement of the minimizer (Lemma \ref{lem:qrestart}); this pays for a
soft restart in all directions, for every $d$. The price is a
regularization $\lambda$ proportional to $d$, hence a regret
$O(d^2 \log T)$ instead of $O(d \log T)$.

In this section $\eta$ is an arbitrary number in $(\frac12, 1)$. The
notions of Section \ref{sec:soft} that do not involve the barrier are used
without change: soft rows, their slack \eqref{slackdef}, soft restarts of a
quadratic, the function $f_0$, the effective drift \eqref{effdrift}, and
Lemmas \ref{lem:stretch} and \ref{lem:bank}.

\subsection{Quadratic configurations}
Let $\mathcal H \coloneqq \{ u \in \R^d : \ip{\one}{u} = 1 \}$.

\begin{definition}
A \emph{quadratic configuration} $\mathcal Q$ consists of a number $K$, of
finitely many soft rows $(y_s, \varpi_s, q_s)$ as in Section
\ref{sec:soft}, and of a \emph{reference point} $p \in \Delta^\circ$. With
$C \coloneqq \sum_s \varpi_s y_s y_s^\top$ we put
$$ C^+ \coloneqq C + \lambda D_p^{-2}, \qquad V \coloneqq \log\det\big( A^\top C^+ A \big), \qquad
 R_p(u) \coloneqq \sum_{i=1}^d \Big[ -\log p_i + \varphi\Big( \frac{u_i}{p_i} \Big) \Big], $$
$$ F(u) \coloneqq K + \sum_s q_s(m_s(u)) + \lambda R_p(u) + \mu V \qquad (u \in \mathcal H) . $$
\end{definition}

Here $V$ is a number, and $F$ is a polynomial of degree two on
$\mathcal H$ whose Hessian is $\eta\, A^\top C^+ A$ in the coordinates given
by $A$, a positive definite matrix. We denote by $w(\mathcal Q)$ its
minimizer on $\mathcal H$, which may a priori lie outside $\Delta$, and by
$\Psi(\mathcal Q)$ its minimum. Explicitly, if
$\sum_s q_s(m_s(u)) = \alpha + \ip{g}{u} + \frac\eta2 u^\top C u$, then
\begin{equation}\label{qplay}
 w(\mathcal Q) = p - A \big( \eta\, A^\top C^+ A \big)^{-1} A^\top \big( g + \eta\, C p - \lambda D_p^{-1} \one \big) .
\end{equation}
The function $R_p$ is the expansion of $R$ at $p$ in which each
$-\log(u_i/p_i)$ is replaced by $\varphi(u_i/p_i)$; in other words
$\lambda R_p$ is the sum of the soft rows $e_i/p_i$, with weight $\lambda$,
that represent the functions $-\lambda \log u_i$, and the slack of the
$i$-th of them at $u$ is $\lambda f_0(u_i/p_i - 1)$. For
$e > -1$ let
$$ \xi(e) \coloneqq (1-\eta)\, e - \eta\, e^2, \qquad
 G(e) \coloneqq e - \log(1+e) - \frac\eta2 e^2 - \frac{\xi(e)^2}{2\eta} . $$
Near $0$ one has $G(e) = \frac{(1-\eta)(2\eta - 1)}{2\eta} e^2 + O(e^3)$,
which is why we need $\eta > \frac12$.

\begin{lemma}[Quadratic configurations]\label{lem:qstruct}
Let $\mathcal Q$ be a quadratic configuration and $w = w(\mathcal Q)$.
\begin{itemize}
\item[(i)] For every $u \in \mathcal H$,
$F(u) = \Psi(\mathcal Q) + \frac\eta2 (u - w)^\top C^+ (u - w)$.
\item[(ii)] Let $x \in \R^d_{\geq 0}$ with $a \coloneqq \ip{x}{w} > 0$,
$y \coloneqq x/a$, and let $\mathcal Q^+$ be $\mathcal Q$ with the
additional row $y$, with $q = \varphi$ and weight $1$, and with $K$
replaced by $K - \log a$. Let $v \coloneqq A^\top y$ and
$\sigma \coloneqq v^\top (A^\top C^+ A)^{-1} v$. Then
\begin{equation}\label{qinsert}
\begin{aligned}
 \Psi(\mathcal Q^+) &= \Psi(\mathcal Q) - \log a + \mu \log(1 + \sigma) - \frac{\sigma}{2\eta (1 + \sigma)} \\
 &\geq \Psi(\mathcal Q) - \log a + (1 - \rho)\, \mu \log(1+\sigma), \qquad \rho \coloneqq \frac{1}{2\eta\mu} ,
\end{aligned}
\end{equation}
and $\delta \coloneqq w(\mathcal Q^+) - w$ satisfies
$\delta^\top (C^+ + y y^\top) \delta \leq \sigma/\eta^2$. Moreover
$\sigma \leq \ip{y}{p}^2/\lambda$.
\item[(iii)] Assume that $K = -\sum_s \log a_s$ and $y_s = x_s/a_s$, where
$x_s$ are the returns of the rounds $s \leq n$. Assume also that
$w \in \Delta^\circ$, that $q_s'(m_s(w)) < 0$ for every $s$, and that
$e_i \coloneqq w_i/p_i - 1 < 1/\eta$ for every $i$. Then for every
$u \in \Delta^\circ$
\begin{equation}\label{qcompare}
 L_n(u) + \lambda R(u) + \mu V \geq \Psi(\mathcal Q) + \sum_s f_s(w) + \lambda \sum_i f_0(e_i) .
\end{equation}
\end{itemize}
\end{lemma}

\begin{proof}
(i) $F$ is a polynomial of degree two on $\mathcal H$ with Hessian
$\eta\, C^+$ and with minimizer $w$.

(ii) By the matrix determinant lemma the number $V$ increases by
$\log(1+\sigma)$. By (i), and since $\ip{y}{w} = 1$, for
$u = w + \delta \in \mathcal H$ the function of $\mathcal Q^+$ is
$$ F^+(u) = \Psi(\mathcal Q) - \log a + \mu \log(1+\sigma) - \ip{y}{\delta} + \frac\eta2\, \delta^\top (C^+ + y y^\top) \delta . $$
With $\delta = A t$ and $N \coloneqq A^\top C^+ A$, the minimum of
$-v^\top t + \frac\eta2 t^\top (N + v v^\top) t$ is
$-\frac{1}{2\eta} v^\top (N + v v^\top)^{-1} v = -\frac{\sigma}{2\eta(1+\sigma)}$,
attained at $t = \frac1\eta (N + vv^\top)^{-1} v$, for which
$t^\top (N + vv^\top) t = \frac{\sigma}{\eta^2(1+\sigma)}$. The inequality in
\eqref{qinsert} follows from $\frac{\sigma}{1+\sigma} \leq \log(1+\sigma)$.
Finally, as in the proof of Lemma \ref{lem:structure}(i),
$\sigma \leq y^\top (C^+)^{-1} y \leq \lambda^{-1} \sum_i y_i^2 p_i^2 \leq \ip{y}{p}^2/\lambda$.

(iii) For a row we argue as in the proof of Lemma \ref{lem:softstruct}(iii):
$-\log m_s(u) \geq q_s(m_s(u)) - \frac\eta2 \varpi_s (m_s(u) - m_s(w))^2 + f_s(w)$.
In the same way, for the $i$-th term of the barrier, whose quadratic has
slope $\varphi'(1 + e_i) < 0$ at the ratio $w_i/p_i$,
$$ -\log u_i \geq -\log p_i + \varphi\Big( \frac{u_i}{p_i} \Big) - \frac\eta2 \frac{(u_i - w_i)^2}{p_i^2} + f_0(e_i) . $$
Summing, the left-hand side of \eqref{qcompare} is at least
$F(u) - \frac\eta2 (u-w)^\top C^+ (u-w)$ plus the slacks, and we conclude by
(i).
\end{proof}

% keeps the heading with the statement that follows it
\needspace{7\baselineskip}
\subsection{A soft restart with a new expansion of the barrier}

\begin{lemma}[Restart]\label{lem:qrestart}
Let $\mathcal Q$ be a quadratic configuration with reference point $p$,
assume $w = w(\mathcal Q) \in \Delta^\circ$, and let
$e_i \coloneqq w_i/p_i - 1$. Let $\mathcal Q'$ be obtained from
$\mathcal Q$ by replacing every $q_s$ by its soft restart at $m_s(w)$,
every weight $\varpi_s$ by $\vartheta \varpi_s$, and the reference point by
$w$. Let $C = C_o + C_n$ with $C_o, C_n$ positive semidefinite, and
$$ L_n \coloneqq \log \frac{\det A^\top (C_o + C_n + \lambda D_p^{-2}) A}{\det A^\top (C_o + \lambda D_p^{-2}) A}, \qquad
 e_+ \coloneqq \max\big( 0, \max_i e_i \big) . $$
Then
\begin{equation}\label{qrestart}
 \Psi(\mathcal Q') \geq \Psi(\mathcal Q) + \lambda \sum_i G(e_i) - \mu \Big[ (1 - \vartheta) L_n + (d-1) \log\frac1\vartheta + 2(d-1) \log(1 + e_+) \Big] ,
\end{equation}
and $w' \coloneqq w(\mathcal Q')$ satisfies
$(w' - w)^\top (\vartheta C + \lambda D_w^{-2})(w' - w) \leq \frac{\lambda}{\eta^2} \sum_i \xi(e_i)^2$.
\end{lemma}

\begin{proof}
Let $F$, $V$ and $F'$, $V'$ refer to $\mathcal Q$ and $\mathcal Q'$, and
$z_i \coloneqq w_i/p_i$. For $u \in \mathcal H$,
$$ F'(u) = F(u) - \frac{(1-\vartheta)\eta}{2} (u-w)^\top C (u-w) + \lambda \big( R_w(u) - R_p(u) \big) + \mu (V' - V) . $$
Since $\varphi(1) = 0$,
$R_w(w) - R_p(w) = \sum_i [ -\log z_i - \varphi(z_i) ] = \sum_i [ e_i - \log(1 + e_i) - \frac\eta2 e_i^2 ]$.
The gradient of $\lambda (R_w - R_p)$ at $w$ is the vector $\mathfrak g$ with
$$ \mathfrak g_i = \lambda \Big[ \frac{\varphi'(1)}{w_i} - \frac{\varphi'(z_i)}{p_i} \Big] = \frac{\lambda}{w_i} \big[ -1 + (1 + e_i)(1 - \eta e_i) \big] = \frac{\lambda\, \xi(e_i)}{w_i} , $$
and the other terms of $F'$ have a gradient at $w$ that is orthogonal to
the directions of $\mathcal H$. As $F'$ is a polynomial of degree two with
Hessian $\eta (\vartheta C + \lambda D_w^{-2})$, with
$N' \coloneqq A^\top (\vartheta C + \lambda D_w^{-2}) A$ we get
$$ \Psi(\mathcal Q') = F'(w) - \frac{1}{2\eta} (A^\top \mathfrak g)^\top N'^{-1} A^\top \mathfrak g , $$
$$ (w' - w)^\top (\vartheta C + \lambda D_w^{-2}) (w'-w) = \frac{1}{\eta^2} (A^\top \mathfrak g)^\top N'^{-1} A^\top \mathfrak g , $$
and, as in the proof of Lemma \ref{lem:structure}(i),
$(A^\top \mathfrak g)^\top N'^{-1} A^\top \mathfrak g \leq \mathfrak g^\top (\lambda D_w^{-2})^{-1} \mathfrak g = \lambda \sum_i \xi(e_i)^2$.
This gives the last claim and
$\Psi(\mathcal Q') \geq \Psi(\mathcal Q) + \lambda \sum_i G(e_i) - \mu (V - V')$.

It remains to bound $V - V'$. We write $\det_A M$ for
$\det(A^\top M A)$ and $B \coloneqq \lambda D_p^{-2}$. Then
$$ V - V' = \log \frac{\det_A (C_o + C_n + B)}{\det_A (C_o + \vartheta C_n + B)}
 + \log \frac{\det_A (C_o + \vartheta C_n + B)}{\det_A (\vartheta C_o + \vartheta C_n + B)}
 + \log \frac{\det_A (\vartheta C + B)}{\det_A (\vartheta C + \lambda D_w^{-2})} . $$
For the first term let $m_j \geq 0$ be the eigenvalues of $A^\top C_n A$
relative to $A^\top (C_o + B) A$; the term equals
$\sum_j \log\frac{1 + m_j}{1 + \vartheta m_j} \leq (1 - \vartheta) \sum_j \log(1 + m_j) = (1-\vartheta) L_n$,
by Bernoulli's inequality $(1 + m)^\vartheta \leq 1 + \vartheta m$. For
the second term let $x_j \in [0,1)$ be the eigenvalues of $A^\top C_o A$
relative to $A^\top (C_o + \vartheta C_n + B) A$; the term equals
$-\sum_j \log(1 - (1-\vartheta) x_j) \leq (d-1) \log\frac1\vartheta$. For
the third term, $w_i \leq (1 + e_+) p_i$ gives
$\vartheta C + \lambda D_w^{-2} \succeq (1+e_+)^{-2} (\vartheta C + B)$, so
that the term is at most $2(d-1) \log(1 + e_+)$.
\end{proof}

\subsection{Algorithm Q}
The parameters are $\lambda$, $\mu$, $\eta$, $\vartheta$ and $Q_1$. The
state is a quadratic configuration $\mathcal Q$.

\emph{Algorithm Q.} Start from the configuration without row, with
$p \coloneqq \one/d$. In round $t$:
\begin{itemize}
\item[1.] play $w_t \coloneqq w(\mathcal Q)$, given by \eqref{qplay};
observe $x_t$ and insert the row $y_t \coloneqq x_t/\ip{x_t}{w_t}$ with
$q = \varphi$ and weight $1$, as in Lemma \ref{lem:qstruct}(ii);
\item[2.] let $w \coloneqq w(\mathcal Q)$ and
$Q \coloneqq \lambda \sum_i ( w_i/p_i - 1 )^2$;
\item[3.] if $Q \geq Q_1$, perform the restart of Lemma \ref{lem:qrestart}
at $w$: soft restart of every row at $m_s(w)$, weights multiplied by
$\vartheta$, new reference point $p \coloneqq w$.
\end{itemize}

Step 1 requires $\ip{x_t}{w_t} > 0$, which holds because the plays have
positive coordinates (Lemma \ref{lem:qperiod}). The plays depend on the
rows only through the vector $g$ and the matrix $C$ of \eqref{qplay}, and
the numbers $K$ and $V$ and the constant terms play no role. In terms of
$(g, C, p)$ the algorithm reads as follows: play $w$ given by
\eqref{qplay}; after observing $x$, put $y = x/\ip{x}{w}$ and replace $g$
by $g - (1+\eta)\, y$ and $C$ by $C + y y^\top$; compute the new point $w$
given by \eqref{qplay}, and if $\lambda \sum_i (w_i/p_i - 1)^2 \geq Q_1$,
replace $g$ by $g + (1-\vartheta) \eta\, C w$, then $C$ by $\vartheta C$
and $p$ by $w$. Its memory consists of $g$, $C$ and $p$, at most
$d^2 + 2d$ real numbers. A round consists in solving one or two linear
systems of size $d - 1$, whose matrices are positive definite, and in one
comparison: $O(d^3)$ additions, multiplications and divisions of real
numbers. The formula \eqref{qplay} does not depend on the choice of the
basis $A$ of the hyperplane $\ip{\one}{v} = 0$; with the columns
$e_i - e_d$, $i < d$, no square root is needed. The algorithm does not use
$T$.

\begin{theorem}[Every $d$]\label{thm:quad}
Let $d \geq 2$, $\eta = \frac{13}{20}$, $\mu = \frac{13}{10}$,
$\vartheta = \frac35$, $Q_1 = 14\,(d-1)$ and $\lambda = 700\,(d-1)$. For
every $T \geq 2$, every sequence $x_1, \dots, x_T$ and every
$u \in \Delta$, Algorithm Q satisfies
$$ \mathrm{Reg}_T(u) \leq (\lambda + 3\mu)(d-1) \log T + 4d = \big( 700\,(d-1)^2 + \tfrac{39}{10} (d-1) \big) \log T + 4d . $$
Its memory consists of at most $d^2 + 2d$ real numbers, and each round
takes $O(d^3)$ arithmetic operations.
\end{theorem}

\subsection{Proof of Theorem \ref{thm:quad}}
\emph{Constants.} Let $\rho = \frac{1}{2\eta\mu} = \frac{100}{169} < 0.5918$,
$e_1 \coloneqq \frac34$,
\begin{equation}\label{qeps}
 \epsilon_Q \coloneqq \sqrt{Q_1/\lambda} = 50^{-1/2}, \qquad
 \bar\epsilon \coloneqq \epsilon_Q + \frac{1}{455\,(1 - \epsilon_Q)} < 0.1440, \qquad
 \bar\epsilon_3 \coloneqq \frac{2\bar\epsilon}{1 - \bar\epsilon} < 0.3364 .
\end{equation}
Since $\lambda \eta \geq 455$, the number $\bar\epsilon$ is at least
$\epsilon_Q + \frac{1}{\lambda\eta(1-\epsilon_Q)}$ for every $d$. For these
$\eta$ and $e_1$ the function $f_0$ is non-negative on $[-e_1, e_1]$, with
$f_0(e_1) > 0.0018$; more precisely the constants of Lemma \ref{lem:bank}
satisfy $c_f > 0.0033$ and $a_0 \leq \frac12$, so that this lemma applies.
Let
$$ \kappa \coloneqq \inf_{0 < |e| \leq \bar\epsilon} \frac{G(e)}{e^2} > 0.0774, \qquad
 c_D \coloneqq \mu \Big( \log\frac1\vartheta + 2 \log(1 + \bar\epsilon) \Big) < 1.0139 . $$
The infimum $\kappa$ is attained at $e = -\bar\epsilon$. The proof uses
the following numerical facts, which the script
\texttt{aq3\_constants.py} checks:
\begin{align}
 & \rho \leq \vartheta, \qquad \bar\epsilon_3 + \frac{\vartheta\, \bar\epsilon\, (1 + \bar\epsilon_3)}{1 - \vartheta(1+\bar\epsilon)} < 0.7046 \leq e_1 < \frac1\eta, \qquad \vartheta (1+\bar\epsilon)^2 \leq 1, \label{QH1} \\
 & \Big( \frac{1 - \eta + \eta \bar\epsilon}{\eta} \Big)^2 \Big( \sqrt{Q_1} + \frac{1}{\eta \sqrt\lambda\, (1 - \epsilon_Q)} \Big)^2 < Q_1, \label{QH2} \\
 & c_D\, (d-1) \leq \kappa\, Q_1 \qquad (1.0139 < 0.0774 \times 14) . \label{QH3}
\end{align}
In \eqref{QH2} the left-hand side is largest for $d = 2$, where it is less
than $0.49\, Q_1$.

Periods and visited points are defined as in Section \ref{sec:soft}:
$w^{(0)} \coloneqq \one/d$, the restarts are performed at
$w^{(1)}, w^{(2)}, \dots$, and during the period $k$ the reference point is
$p = w^{(k-1)}$.

\begin{lemma}[A period]\label{lem:qperiod}
Every visited point $u$ of a period with reference point $p$ satisfies
$|u_i/p_i - 1| \leq \bar\epsilon$ for all $i$; in particular it lies in
$\Delta^\circ$. Consequently, for every
$y \in \R^d_{\geq 0} \setminus \{0\}$ and visited points $u, u'$ of the
same period, $|\ip{y}{u}/\ip{y}{p} - 1| \leq \bar\epsilon$ and
$|\ip{y}{u}/\ip{y}{u'} - 1| \leq \bar\epsilon_3$. Moreover, at a restart
point, the quantity $Q$ of step 2 is at most
$( \sqrt{Q_1} + \frac{1}{\eta\sqrt\lambda (1 - \epsilon_Q)} )^2$.
\end{lemma}

\begin{proof}
We argue by induction on the rounds; $w^{(0)} \in \Delta^\circ$. For a
point $u$ let
$$ Q(u) \coloneqq \lambda \sum_i \Big( \frac{u_i}{p_i} - 1 \Big)^2 . $$
A visited point $u$ that is neither a restart point nor the minimizer just
after a restart has $Q(u) < Q_1$, hence $|u_i/p_i - 1| < \epsilon_Q$. Let $w'$ be
the minimizer just after a restart performed at $p$, where the quantity of
step 2 was $Q^\ast$ and the relative displacements were $e_i$. By Lemma
\ref{lem:qrestart},
$$ Q(w') \leq (w' - p)^\top (\vartheta C + \lambda D_p^{-2})(w' - p) \leq \frac{\lambda}{\eta^2} \sum_i \xi(e_i)^2 \leq \Big( \frac{1 - \eta + \eta\bar\epsilon}{\eta} \Big)^2 Q^\ast , $$
because $|\xi(e)| \leq (1 - \eta + \eta |e|)\, |e|$ and
$\lambda \sum_i e_i^2 = Q^\ast$; this is less than $Q_1$ by \eqref{QH2} and
the last claim of the lemma for the previous period. Finally let
$w^{(k)}$ be the restart point that ends the period. It is the minimizer
obtained by inserting a row $y$ at a visited point $u'$ of one of the two
previous kinds. We have $\ip{y}{u'} = 1$ and
$u'_i \geq (1 - \epsilon_Q) p_i$, so $\ip{y}{p} \leq (1-\epsilon_Q)^{-1}$,
and Lemma \ref{lem:qstruct}(ii) gives, for $\delta \coloneqq w^{(k)} - u'$,
$$ \lambda \sum_i \frac{\delta_i^2}{p_i^2} \leq \delta^\top (C^+ + y y^\top) \delta \leq \frac{\sigma}{\eta^2} \leq \frac{1}{\lambda \eta^2 (1 - \epsilon_Q)^2} . $$
Hence $|\delta_i/p_i| \leq \frac{1}{\lambda\eta(1-\epsilon_Q)}$ and
$|w^{(k)}_i/p_i - 1| \leq \bar\epsilon$; and, by the triangle inequality in
$\R^d$,
$Q(w^{(k)})^{1/2} \leq Q(u')^{1/2} + (\lambda \sum_i \delta_i^2/p_i^2)^{1/2} \leq Q_1^{1/2} + \frac{1}{\eta \sqrt\lambda (1-\epsilon_Q)}$.
The consequences follow as in Lemma \ref{lem:period}.
\end{proof}

\begin{lemma}[Validity]\label{lem:qvalid}
At every visited point $w$, every row $s$ of the current configuration has
an effective drift $|\hat e_s| \leq e_1$. Consequently
$1 - \eta e_1 \leq -q_s'(m_s(w)) \leq 1 + \eta e_1$, the bound \eqref{bank}
holds for its slack, which is non-negative, and
$\varpi_s\, m_s(w)^2 \leq (1 + \bar\epsilon_3)^2$.
\end{lemma}

\begin{proof}
This is the proof of Lemma \ref{lem:valid}, with Lemma \ref{lem:qperiod} in
place of Lemma \ref{lem:period} and \eqref{QH1} in place of \eqref{H2}.
\end{proof}

For the restart $k$, performed at $w^{(k)}$ with reference point
$p = w^{(k-1)}$, let $C_o$ be the matrix $C$ just after the restart $k-1$
(or $0$ if $k = 1$), let $C_n$ be the sum of the $y_s y_s^\top$ over the
rows inserted during the period $k$, let $L_{n,k}$ be the number $L_n$ of
Lemma \ref{lem:qrestart}, and let $Q_k \geq Q_1$ be the value of $Q$ at the
restart.

\begin{lemma}[Financing]\label{lem:qfinance}
After $n$ rounds, let $\Psi$ and $K$ refer to the current configuration,
and let $\kappa_n$ be the number of restarts performed. Then
$$ \Psi - \Psi_0 - K \geq \sum_{k \leq \kappa_n} \big( \kappa\, Q_k - c_D (d-1) \big) \geq 0 . $$
\end{lemma}

\begin{proof}
Here $K = \sum_{t \leq n} \ell_t(w_t)$. By \eqref{qinsert}, the insertion of
round $t$ increases $\Psi - K$ by at least
$(1-\rho) \mu \log(1 + \sigma_t)$. During a period the matrix $C^+$ only
changes by the insertions, so by the matrix determinant lemma the sum of
$\log(1+\sigma_t)$ over the rows inserted during the period $k$ is exactly
$L_{n,k}$. By \eqref{qrestart} and Lemma \ref{lem:qperiod}, the restart $k$
changes $\Psi$ by at least
$\lambda \sum_i G(e_i) - \mu (1-\vartheta) L_{n,k} - c_D (d-1)$, where
$e_i = w^{(k)}_i/p_i - 1$, and
$\lambda \sum_i G(e_i) \geq \kappa\, \lambda \sum_i e_i^2 = \kappa\, Q_k$
because $|e_i| \leq \bar\epsilon$. As $1 - \rho \geq 1 - \vartheta$ by
\eqref{QH1}, the terms in $L_{n,k}$ are compensated. The last inequality
is \eqref{QH3}.
\end{proof}

\begin{lemma}[The reference point stays inside]\label{lem:qinside}
After $n$ rounds the reference point $p$ satisfies
$\min_i p_i \geq (3d + n/200)^{-1}$.
\end{lemma}

\begin{proof}
Let $w$ be the current minimizer, $e_i = w_i/p_i - 1$,
$M \coloneqq 1/\min_i p_i \geq d$ and $H \coloneqq \sum_s q_s(m_s(\cdot))$.
There is a number $\nu$ with $\partial_i F(w) = \nu$ for all $i$, that is
$-\sum_s \chi_s\, y_s(i) - \frac{\lambda}{p_i} (1 - \eta e_i) = \nu$, where
$\chi_s \coloneqq -q_s'(m_s(w)) \in (0, 1 + \eta e_1]$ by Lemma
\ref{lem:qvalid}. Multiplying by $w_i$ and summing,
$-\nu = \sum_s \chi_s\, m_s(w) + \lambda \sum_i (1 + e_i)(1 - \eta e_i)$, and
$(1+e)(1-\eta e) \leq 1 + (1-\eta)\bar\epsilon$ for
$|e| \leq \bar\epsilon$. Hence, for the index $i$ with $p_i = 1/M$,
$$ \lambda (1 - \eta\bar\epsilon)\, M \leq -\nu \leq \sum_s \chi_s\, m_s(w) + \lambda d\, (1 + (1-\eta)\bar\epsilon) . $$
As $f_s(w) \geq 0$, \eqref{slackdef} gives
$\sum_s \chi_s m_s(w) \leq (1 + \log(1 + \eta e_1))\, n - H(w)$, and
$H(w) = \Psi - K - \lambda R_p(w) - \mu V$. By Lemma \ref{lem:qfinance},
$\Psi - K \geq \Psi_0$, and
$\Psi_0 = \lambda d \log d + \mu (d-1) \log(\lambda d^2)$. Next,
$\varphi(1 + e) \leq \bar\epsilon + \frac12\bar\epsilon^2$ for
$|e| \leq \bar\epsilon$, so
$\lambda R_p(w) \leq \lambda d \log M + \lambda d (\bar\epsilon + \frac12 \bar\epsilon^2)$.
Finally $\|y_s\|_\infty \leq M\, m_s(p)$, and
$\varpi_s\, m_s(p)^2 \leq (1+\bar\epsilon_3)^2$ for every row: for a row
present at the last restart this is Lemma \ref{lem:qvalid} at the restart
point $p$, and for a row inserted since then, at a visited point
$u$, $m_s(p) \leq (1-\bar\epsilon)^{-1} m_s(u) \leq 1 + \bar\epsilon_3$.
Therefore
$\tr(A^\top C^+ A) \leq \sum_s \varpi_s \|y_s\|_2^2 + \lambda \sum_i p_i^{-2} \leq d\, ( (1+\bar\epsilon_3)^2 n + \lambda )\, M^2$
and $V \leq (d-1) \log \frac{d\, ((1+\bar\epsilon_3)^2 n + \lambda) M^2}{d-1}$.
Collecting,
\begin{multline*}
 \lambda (1 - \eta\bar\epsilon)\, M - (\lambda d + 2\mu(d-1)) \log M \leq
 \lambda d \big( 1 + (2-\eta) \bar\epsilon + \tfrac12 \bar\epsilon^2 - \log d \big) \\
 + \big( 1 + \log(1 + \eta e_1) \big)\, n + \mu (d-1) \log \frac{(1+\bar\epsilon_3)^2 n + \lambda}{\lambda\, d (d-1)} .
\end{multline*}
With the values of the theorem the left-hand side is a convex function
of $M$, increasing for $M \geq 2d$, and at $M = 3d + n/200$ it exceeds
the right-hand side for all $d \geq 2$ and $n \geq 0$. Indeed, for $n = 0$,
after division by $\lambda d$ the difference is at least
$3(1 - \eta\bar\epsilon) - (1 + \frac{13}{3500\, d}) \log(3d) - (1.205 - \log d) > 0.4$;
and the derivative in $n$ of the difference is at least
$\frac{\lambda}{200} (1 - \eta\bar\epsilon - 0.335) - 1.41 > 0$.
Hence $M < 3d + n/200$.
\end{proof}

\begin{proof}[Proof of Theorem \ref{thm:quad}]
By \eqref{QH1} to \eqref{QH3} all the lemmas apply. Let $\Psi_T$, $V_T$,
$p$ and $w$ refer to the configuration after $T$ rounds, and let
$\bar u = (1 - \frac1T) u + \frac{1}{dT} \one$. By Lemma \ref{lem:qstruct}(iii),
whose hypotheses hold by Lemmas \ref{lem:qperiod} and \ref{lem:qvalid}, and
since the slacks of the rows and of the barrier terms are non-negative
(Lemma \ref{lem:qvalid}, and $f_0 \geq 0$ on
$[-\bar\epsilon, \bar\epsilon]$),
$\Psi_T \leq L_T(\bar u) + \lambda R(\bar u) + \mu V_T$. With Lemma
\ref{lem:qfinance} this gives
$$ \sum_{t \leq T} \ell_t(w_t) = K \leq \Psi_T - \Psi_0 \leq L_T(\bar u) + \lambda R(\bar u) + \mu V_T - \Psi_0 . $$
As before $L_T(\bar u) - L_T(u) \leq 2$. One coordinate of $\bar u$ is at
least $\frac1d$ and the others are at least $\frac{1}{dT}$, hence
$R(\bar u) \leq \log d + (d-1) \log(dT)$ and
$\lambda R(\bar u) - \lambda d \log d \leq \lambda (d-1) \log T$. By the
proof of Lemma \ref{lem:qinside} and by this lemma, with
$M \leq 3d + T/200 \leq 3dT$,
$$ V_T - (d-1) \log(\lambda d^2) \leq (d-1) \log \frac{((1+\bar\epsilon_3)^2 T/\lambda + 1)\, M^2}{d(d-1)} \leq (d-1) \log \frac{9\, d\, T^3}{d-1} , $$
which is at most $(d-1)(3 \log T + \log 18)$;
here we used $(1+\bar\epsilon_3)^2 T/\lambda + 1 \leq T$. Therefore
$$ \mathrm{Reg}_T(u) \leq 2 + \lambda (d-1) \log T + \mu (d-1)(3 \log T + \log 18) \leq (\lambda + 3\mu)(d-1) \log T + 4d . $$
The memory and the number of operations were counted after the description
of the algorithm.
\end{proof}

\begin{remark}[Two assets]
For $d = 2$ Theorem \ref{thm:quad} gives
$\mathrm{Reg}_T(u) \leq 703.9 \log T + 8$ with $8$ numbers in memory and a
bounded number of arithmetic operations per round. Compared with Theorem
\ref{thm:two}, the constant is smaller and no minimization is needed; the
margin of the rows (Lemma \ref{lem:bank}) is not even used to pay for the
restarts, only its sign matters.
\end{remark}

\begin{remark}[The factor $d$]\label{rem:factord}
The regularization $\lambda$ is proportional to $d$ for one main reason: a soft
restart multiplies the curvature of all the rows by $\vartheta$, in all
the $d - 1$ directions of the tangent space, which costs up to
$\mu (d-1) \log\frac1\vartheta$ in \eqref{qrestart}, whereas the gain
$\kappa\, Q_k$ is proportional to the threshold $Q_1$; and the validity of
the rows requires $Q_1 \leq \bar\epsilon^2 \lambda$. A restart that would only reduce the
curvature along the directions in which the minimizer has moved would cost
$O(\mu)$, and $\lambda$ could then be independent of $d$. We could not
make this work: reductions of the curvature along different directions do
not commute, and when the directions of two successive restarts are close
but not equal, we could not show that the displacement along their
difference is contracted. Sections \ref{sec:store} and \ref{sec:nomin}
obtain the optimal order by another route, with a memory and a number of
operations per round independent of $T$, but with a number of stored rows
and constants that are far larger than those of Algorithm Q.
\end{remark}

\section{The optimal regret with a memory independent of $T$}\label{sec:store}

In this section we combine the stored rows of Section \ref{sec:compress}
with the soft restarts of Section \ref{sec:soft}. The rounds of large
leverage are kept individually, as active rows; all the others are merged
into an aggregate of quadratics. From time to time the curvature of the
aggregate is multiplied by a factor $\vartheta$ close to $1$. Three points
differ from Sections \ref{sec:soft} and \ref{sec:quad}. First, a restart is
triggered by the displacement of the rows of the aggregate only, and it is
paid by their slack (Lemma \ref{lem:bank}); the barrier is exact and its
weight $\lambda$ does not depend on $d$. Second, the rows of the aggregate
have a small leverage in the aggregate itself, so that the displacement of
each of them is controlled by the energy that triggers the restarts, as in
Lemma \ref{lem:folded}. Third, the number of stored rows is kept below a
bound that does not depend on $T$ by evictions, whose cost is charged to
the growth of a determinant. The result is Theorem \ref{thm:store}: the
regret is $O(d \log T)$ and the memory is $O(d^5)$ numbers.

The parameters $\eta, c, \varepsilon, \lambda, \mu$ are those of
\eqref{params}, and $h$, $\kappa$, $\varphi$, $\theta$, $c'$ are as in
Sections \ref{sec:potential} and \ref{sec:cert}. Since $\eta = \frac7{10}$
lies in $[\frac12, 1)$, the statements of Section \ref{sec:soft} on a
single quadratic (Lemma \ref{lem:stretch}, the function $f_0$) apply. As in
Section \ref{sec:soft}, the minimizers are assumed to be computed exactly.

% keeps the heading with the statement that follows it
\needspace{7\baselineskip}
\subsection{General configurations}

\begin{definition}
A \emph{general configuration} $\cC$ consists of a number $K$ and of
finitely many rows $y_s \in \R^d_{\geq 0} \setminus \{0\}$, each of which is
of one of three kinds:
\begin{itemize}
\item \emph{active}: then $h_s \coloneqq h$ and $k_s(u) \coloneqq \kappa(m_s(u))$;
\item \emph{soft}: then $h_s \coloneqq q_s$ is a quadratic polynomial with
$q_s'' = \eta \varpi_s$ for a \emph{weight} $\varpi_s \in (0,1]$, and
$k_s \coloneqq \varpi_s$;
\item a \emph{line}: then $h_s$ is an affine function and $k_s \coloneqq 0$.
\end{itemize}
With $m_s(u) = \ip{y_s}{u}$ we put, for $u \in \Delta^\circ$,
$$ N(u) \coloneqq A^\top \Big( \sum_s k_s(u)\, y_s y_s^\top + \lambda D_u^{-2} \Big) A, \qquad V \coloneqq \log\det N, $$
$$ G(u) \coloneqq K + \sum_s h_s(m_s(u)) + \mu V(u), \qquad F \coloneqq G + \lambda R, $$
and $w(\cC)$, $\Psi(\cC)$, $\ell_y(u)$ are defined as in Section
\ref{sec:potential}. We write
$C \coloneqq \sum_{s \text{ soft}} \varpi_s\, y_s y_s^\top$. For a soft row or
a line, the \emph{slack} $f_s(u)$ is defined by \eqref{slackdef} at the
points where $h_s'(m_s(u)) < 0$; for a line it does not depend on $u$.
\end{definition}

A configuration of Section \ref{sec:potential} is a general configuration
without line whose soft rows have $q_s = \varphi$ and $\varpi_s = 1$, and a
soft configuration of Section \ref{sec:soft} is a general configuration
without active row and without line. For an active row we keep the
notation $B_s(u,w) = h(m_s(u)) - h(m_s(w)) - h'(m_s(w)) \ip{y_s}{u - w}$.

\begin{lemma}[General configurations]\label{lem:general}
Assume $\theta \leq 1$, and let $\cC$ be a general configuration.
\begin{itemize}
\item[(i)] For $y \in \R^d_{\geq 0}$ and $u \in \Delta^\circ$,
$\ell_y(u) \leq \ip{y}{u}^2/\lambda$.
\item[(ii)] $F$ is strictly convex and tends to $+\infty$ at the relative
boundary of $\Delta$, so that $w(\cC)$ exists, is unique, and satisfies
$\ip{\nabla F(w(\cC))}{\delta} = 0$ whenever $\ip{\one}{\delta} = 0$. For all
$u, v \in \Delta^\circ$, with $r_i \coloneqq (u_i - v_i)/v_i$,
\begin{equation}\label{genbreg}
 F(u) - F(v) - \ip{\nabla F(v)}{u - v} \geq \frac\eta2 (u-v)^\top C (u-v) + (1-\theta) \sum_{s \text{ active}} B_s(u,v) + \lambda \sum_i \psi(r_i) .
\end{equation}
\item[(iii)] Under the hypotheses of Lemma \ref{lem:insert}, its
conclusions hold for $\cC$, the inserted row being active, with
$\kappa_s(m_s(w))$ replaced by $k_s(w)$ in \eqref{insert-disp}.
\item[(iv)] Let $\cA$ be a set of active rows such that $m_s(w(\cC)) < c$
for all $s \in \cA$, and let $\cC_q$ be obtained from $\cC$ by turning the
rows of $\cA$ into soft rows with $q_s = \varphi$ and weight $1$. Then
$w(\cC_q) = w(\cC)$ and $\Psi(\cC_q) = \Psi(\cC)$.
\item[(v)] Assume that $K = -\sum_s \log a_s$ and $y_s = x_s/a_s$ for some
$a_s > 0$, where $x_s$ are the returns of the rounds $s \leq n$, so that
$L_n(u) = K - \sum_s \log m_s(u)$. Let $w = w(\cC)$ and assume
$h_s'(m_s(w)) < 0$ for every soft row and every line. Then for every
$u \in \Delta^\circ$
\begin{equation}\label{gencompare}
 L_n(u) + \lambda R(u) + \mu V(u) \geq \Psi(\cC) + \sum_{s \text{ soft or line}} f_s(w) .
\end{equation}
\end{itemize}
\end{lemma}

\begin{proof}
(i) The proof of Lemma \ref{lem:structure}(i) applies, as the matrix
$\sum_s k_s y_s y_s^\top + \lambda D_u^{-2}$ is at least $\lambda D_u^{-2}$.

(ii) We repeat the proof of Lemma \ref{lem:structure}(ii) along the segment
from $v$ to $u$, with $\delta = u - v$. A line has $k_s = 0$: it does not
enter $N$ and is left out of the index set of that proof. For a soft row the
number $k_j$ is constant along the segment, so it does not contribute to the
first sum of \eqref{Vsecond}, and
$\frac{d^2}{d\tau^2} \sum_s h_s(m_s) = \sum_{s \text{ active}} h''(m_s) \dot z_s^2 + \eta\, \delta^\top C \delta$.
The estimate of that proof for the active rows whose ratio lies between
the breakpoints gives, outside of finitely many $\tau$,
$g''(\tau) \geq \eta\, \delta^\top C \delta + (1-\theta) \sum_{s \text{ active}} h''(m_s(v + \tau\delta))\, \dot z_s^2$.
Integrating as there, and adding the identity
$R(u) - R(v) - \ip{\nabla R(v)}{u-v} = \sum_i \psi(r_i)$, we get
\eqref{genbreg}. The other claims follow as in Lemma
\ref{lem:structure}(iii): each $h_s$ is bounded below on bounded subsets of
$(0,\infty)$, and $V \geq (d-1)\log\lambda$.

(iii) We go through the proof of Lemma \ref{lem:insert}. Step 1 is
unchanged. In Step 2 the soft rows and the lines have $\dot k_s = 0$, the
active rows and the coordinates are treated as there, and \eqref{gradI}
holds. In Step 3 we use \eqref{genbreg} for $\cC^+$ at the point $w$: for a
soft row the corresponding term is
$\frac\eta2 \varpi_s \dot z_s^2 \geq \frac12 c_{\rm lo} (1+r_0)^{-2} k_s(w) \dot z_s^2$,
because $c_{\rm lo} \leq \eta$, and a line contributes nothing to either
side. Hence the last terms of \eqref{step3} are at least
$\frac{\eta_1}{2} X$ with
$X \coloneqq \sum_{s \in \cC^+} k_s(w)\, \dot z_s^2 + \lambda \|r\|_2^2$, and
$(A^\top\delta)^\top N^+(w) A^\top\delta = X$ as before. The rest of Step 3
and Step 4 are unchanged.

(iv) This is the proof of Lemma \ref{lem:consistent}: $\varphi \geq h$ and
$1 \geq \kappa$, with equality on $(0,c]$, so $F_q \geq F$ with equality in
a neighbourhood of $w(\cC)$; hence $w(\cC)$ is a local minimizer of the
strictly convex function $F_q$, and the two minima are equal.

(v) Let $D(m) = -\log m - h(m) \geq 0$. For a soft row or a line, with
$z_s = m_s(w)$, \eqref{slackdef} gives for every $u$
$$ -\log m_s(u) \geq h_s(z_s) + h_s'(z_s)(m_s(u) - z_s) + f_s(w) = h_s(m_s(u)) - \frac\eta2 k_s\, (m_s(u) - z_s)^2 + f_s(w) . $$
Summing, and using $D \geq 0$ for the active rows,
$$ L_n(u) + \lambda R(u) + \mu V(u) \geq F(u) - \frac\eta2 (u-w)^\top C (u-w) + \sum_{s \text{ soft or line}} f_s(w), $$
and $F(u) - \frac\eta2 (u-w)^\top C(u-w) \geq F(w) = \Psi(\cC)$ by
\eqref{genbreg} with $v = w$, since $\ip{\nabla F(w)}{u - w} = 0$.
\end{proof}

\subsection{Reducing weights}
For a number $\varrho \in [0,1)$, the \emph{soft restart with factor
$\varrho$} of a quadratic $q$ at a ratio $z_1$ is
$\tilde q \coloneqq \varrho\, q + (1-\varrho)\big( q(z_1) + q'(z_1)(\cdot - z_1) \big)$;
for $\varrho = 0$ it is the tangent line of $q$ at $z_1$. Lemma
\ref{lem:stretch} and its proof hold with any $\varrho \in (0,1)$ in place
of $\vartheta$; we write
$E_\varrho(a) \coloneqq a(1-\varrho)/(2a\varrho + 1 - \varrho)$ for the
function $E$ of that lemma. The next lemma bounds the cost of such
operations in a general configuration. It does not localize the new
minimizer: the barrier is a sum of functions of one coordinate, and this
is enough.

\begin{lemma}[Reducing weights]\label{lem:reduce}
Assume $\theta \leq 1$ and $\lambda > 4\mu$. Let $\cC$ be a general
configuration, $w = w(\cC)$, and let $\cC'$ be obtained from $\cC$ in one of
the following two ways:
\begin{itemize}
\item[(1)] for every soft row $s$ of a set $\cA$, the quadratic $q_s$ is
replaced by its soft restart at $m_s(w)$ with a factor $\varrho_s \in [0,1)$,
and $\varpi_s$ by $\varrho_s \varpi_s$ (the row becomes a line if
$\varrho_s = 0$);
\item[(2)] one active row $s_0$ is replaced by the line
$h(z_0) + h'(z_0)(\cdot - z_0)$, where $z_0 \coloneqq m_{s_0}(w)$.
\end{itemize}
Let $N$ and $N'$ be the matrices of $\cC$ and $\cC'$ at the point $w$, and
$$ \Lambda \coloneqq \log\frac{\det N}{\det N'}, \qquad \Delta \coloneqq \tr\big( I - N' N^{-1} \big) . $$
Assume $\Delta \leq \frac12$. Then:
\begin{itemize}
\item[(a)] $\Psi(\cC') \geq \Psi(\cC) - \mu \Lambda - \dfrac{4\mu^2 \Delta}{\lambda - 2\mu}$;
\item[(b)] with $w' \coloneqq w(\cC')$, $\delta \coloneqq w' - w$,
$r_i \coloneqq \delta_i/w_i$, and $C'$ the matrix $C$ of $\cC'$,
$$ \frac\eta2\, \delta^\top C' \delta + \frac\lambda2 \sum_i \psi(r_i) \leq \frac{8\mu^2\Delta}{\lambda - 4\mu} ; $$
\item[(c)] if in (1) all the factors are equal to some
$\vartheta \in (0,1)$, then
$$ \Lambda \leq \xi \log\frac1\vartheta, \qquad \Delta = (1-\vartheta)\, \xi, \qquad \text{where} \quad
 \xi \coloneqq \tr\Big( N^{-1} A^\top \Big( \sum_{s \in \cA} \varpi_s y_s y_s^\top \Big) A \Big) \leq d - 1 ; $$
and if a single row $s$ is modified, in (1) or in (2), then with
$\tau \coloneqq k_s(w)\, \ell_{y_s}(w)$ we have $\tau < 1$,
$\Lambda \leq -\log(1 - \tau)$ and $\Delta \leq \tau$.
\end{itemize}
\end{lemma}

\begin{proof}
We index by $j$ the rows and the coordinates as in the proof of Lemma
\ref{lem:structure}, so that $N(u) = \sum_j k_j(u) v_j v_j^\top$, and we
write $k_j$ for $k_j(w)$. Let $F'$, $V'$ be the functions of $\cC'$ and
$\Phi \coloneqq V' - V$. In case (1),
$$ F'(u) = F(u) - \frac\eta2 \sum_{s \in \cA} (1 - \varrho_s)\varpi_s\, (m_s(u) - m_s(w))^2 + \mu \Phi(u), $$
and in case (2), $F'(u) = F(u) - B_{s_0}(u,w) + \mu\Phi(u)$. In both cases
the function subtracted from $F$ vanishes at $w$ together with its
gradient. Hence $F'(w) = \Psi(\cC) + \mu\Phi(w) = \Psi(\cC) - \mu\Lambda$,
and $\ip{\nabla F'(w)}{\delta} = \mu \ip{\nabla\Phi(w)}{\delta}$ for every
$\delta$ with $\ip{\one}{\delta} = 0$.

\emph{The gradient of $\Phi$.} Fix such a $\delta$, let $r_i = \delta_i/w_i$
and $\dot z_s = \ip{y_s}{\delta}$, and denote by a dot the derivative at
$t = 0$ along $u = w + t\delta$. Then
$\frac{d}{dt} \log\det N(u) = \sum_j \dot k_j\, v_j^\top N^{-1} v_j$, where
$\dot k_j = 0$ for the soft rows and the lines. In case (1) the matrices
of $\cC$ and $\cC'$ differ by a constant, so that
$$ \ip{\nabla\Phi(w)}{\delta} = \sum_j \frac{\dot k_j}{k_j}\, \pi_j, \qquad \pi_j \coloneqq k_j\, v_j^\top \big( N'^{-1} - N^{-1} \big) v_j \geq 0, $$
the sum being over the coordinates and the active rows. In case (2) the
matrix of $\cC'$ is $N(u) - k_{s_0}(u) v_{s_0} v_{s_0}^\top$ and, with
$\tau \coloneqq k_{s_0} v_{s_0}^\top N^{-1} v_{s_0}$,
$$ \ip{\nabla\Phi(w)}{\delta} = \sum_{j \neq s_0} \frac{\dot k_j}{k_j}\, \pi_j - \frac{\dot k_{s_0}}{k_{s_0}}\, \tau . $$
As in Step 2 of the proof of Lemma \ref{lem:insert},
$|\dot k_i/k_i| = 2|r_i|$ for a coordinate, and for an active row
$|\dot k_s/k_s| \leq 2|\dot z_s|/m_s(w) \leq 2 \sum_i \sigma_{s,i} |r_i|$,
where $\sigma_{s,i} \coloneqq y_s(i) w_i/m_s(w) \geq 0$ and
$\sum_i \sigma_{s,i} = 1$. Therefore
\begin{equation}\label{gradPhi}
 | \ip{\nabla\Phi(w)}{\delta} | \leq 2 \sum_i \hat\pi_i |r_i|, \qquad
 \hat\pi_i \coloneqq \pi_i + \sum_{s \text{ active},\, s \neq s_0} \pi_s \sigma_{s,i} + \tau\, \sigma_{s_0,i} ,
\end{equation}
the last term being present in case (2) only. Let $N_v$ be the sum of
$k_j v_j v_j^\top$ over the coordinates and the active rows other than
$s_0$. Then $N_v \preceq N'$, and $N'^{-1} - N^{-1} \succeq 0$ because
$N' \preceq N$, so that
$$ \sum_i \pi_i + \sum_{s \text{ active},\, s \neq s_0} \pi_s = \tr\big( N_v (N'^{-1} - N^{-1}) \big) \leq \tr\big( N' (N'^{-1} - N^{-1}) \big) = \Delta . $$
In case (2), $\tau = \tr( (N - N') N^{-1} ) = \Delta$. Hence
$\sum_i \hat\pi_i \leq 2\Delta \leq 1$, and in particular
$0 \leq \hat\pi_i \leq 1$ for every $i$.

\emph{A scalar inequality.} For $\Lambda_0 > a \geq 0$ and $r > -1$,
\begin{equation}\label{scalpsi}
 a |r| - \Lambda_0\, \psi(r) \leq \frac{a^2}{2(\Lambda_0 - a)} .
\end{equation}
Indeed, let $b = a/\Lambda_0 \in [0,1)$. On $[0,\infty)$ the concave
function $r \mapsto a r - \Lambda_0 (r - \log(1+r))$ is maximal at
$r = b/(1-b)$, where it equals
$\Lambda_0 (-b - \log(1-b)) = \Lambda_0 \sum_{k \geq 2} b^k/k \leq \Lambda_0 b^2/(2(1-b))$.
On $(-1,0]$ the concave function
$r \mapsto -a r - \Lambda_0(r - \log(1+r))$ is maximal at $r = -b/(1+b)$,
where it equals $\Lambda_0 (b - \log(1+b)) \leq \Lambda_0 b^2/2$.

\emph{Proof of (a) and (b).} Let $u \in \Delta^\circ$, $\delta = u - w$,
$r_i = \delta_i/w_i$. By \eqref{genbreg} for $\cC'$ with $v = w$, and by
\eqref{gradPhi},
\begin{equation}\label{reducelow}
 F'(u) - F'(w) \geq \frac\eta2\, \delta^\top C' \delta + \sum_i \big( \lambda\, \psi(r_i) - 2\mu \hat\pi_i |r_i| \big) .
\end{equation}
By \eqref{scalpsi} with $\Lambda_0 = \lambda$ and
$a = 2\mu\hat\pi_i \leq 2\mu$, each term of the last sum is at least
$-2\mu^2 \hat\pi_i^2/(\lambda - 2\mu)$, and
$\sum_i \hat\pi_i^2 \leq \sum_i \hat\pi_i \leq 2\Delta$. Taking $u = w'$
gives (a). At $u = w'$ the left-hand side of \eqref{reducelow} is
non-positive; writing $\lambda\psi = \frac\lambda2 \psi + \frac\lambda2\psi$
and applying \eqref{scalpsi} with $\Lambda_0 = \lambda/2$ we get
$$ \frac\eta2\, \delta^\top C'\delta + \frac\lambda2 \sum_i \psi(r_i) \leq \sum_i \frac{4\mu^2 \hat\pi_i^2}{\lambda - 4\mu} \leq \frac{8\mu^2\Delta}{\lambda - 4\mu} . $$

\emph{Proof of (c).} Let $X \coloneqq N^{-1/2}(N - N')N^{-1/2} \succeq 0$, so
that $N' = N^{1/2}(I - X)N^{1/2}$, $\Lambda = -\log\det(I - X)$ and
$\Delta = \tr X$; the eigenvalues of $X$ are smaller than $1$ because $N'$
is positive definite. If all the factors are equal to $\vartheta$, then
$$ X = (1-\vartheta)\, \Xi, \qquad \Xi \coloneqq N^{-1/2} A^\top \Big( \sum_{s \in \cA} \varpi_s y_s y_s^\top \Big) A N^{-1/2} , $$
and the eigenvalues $\xi_j$ of $\Xi$ lie in $[0,1]$ and add up to $\xi$. The function
$x \mapsto -\log(1 - (1-\vartheta)x)$ is convex, vanishes at $0$ and equals
$\log\frac1\vartheta$ at $1$, so
$\Lambda = \sum_j -\log(1 - (1-\vartheta)\xi_j) \leq \xi \log\frac1\vartheta$,
and $\Delta = (1-\vartheta)\xi$. If a single row is modified, $X$ has rank
one and its non-zero eigenvalue is $(1-\varrho_s)\tau$ in case (1) and
$\tau$ in case (2).
\end{proof}

\subsection{A row of the aggregate}
We restate Lemma \ref{lem:bank} for the histories that occur below. Fix
$\vartheta \in (0,1)$, numbers $e_0 > 0$ and $e_1 \in (0, 1/\eta)$ such that
\begin{equation}\label{cfgen}
 c_f \coloneqq \inf \Big\{ \frac{f_0(e)}{e^2} : -e_0 \leq e \leq e_1,\ e \neq 0 \Big\} > 0, \qquad a_0 \coloneqq \frac{c_f}{\eta} \leq \frac12 .
\end{equation}
Consider a quadratic which is first $\varphi$; which then, possibly,
undergoes a \emph{private} soft restart with a factor
$\varrho \in (0,1)$ at a ratio $z_f$; and which finally undergoes
\emph{common} soft restarts with the factor $\vartheta$ at the ratios
$z_1, \dots, z_m$, in this order. Let $\varpi^{(1)}$ be its weight before
the first common restart ($\varpi^{(1)} = 1$, or $\varpi^{(1)} = \varrho$ if
there was a private restart), and
$\varpi^{(k)} \coloneqq \vartheta^{k-1} \varpi^{(1)}$ its weight before the
$k$-th. Its \emph{centre} is
\begin{equation}\label{centre}
 \zeta \coloneqq 1 \ \text{ without private restart}, \qquad
 \zeta \coloneqq z_f + \frac{a_0}{a'} (1 - z_f), \quad a' \coloneqq \varrho\, a_0 + \frac{1-\varrho}{2}, \ \text{ otherwise.}
\end{equation}
If $q$ denotes the current quadratic and $z$ a ratio, the
\emph{effective drift} at $z$ is the number $\hat e$ defined by
$q'(z) = -(1 - \eta \hat e)$. By Lemma \ref{lem:stretch}(a) it is equal to
\begin{equation}\label{effdrift2}
 \hat e = (z_f - 1) + \sum_{k=0}^{m-1} \varpi^{(k+1)} (z_{k+1} - z_k) + \varpi^{(m+1)} (z - z_m), \qquad z_0 \coloneqq z_f,
\end{equation}
where, without private restart, $z_f$ is any number (the right-hand side
then does not depend on it, because $\varpi^{(1)} = 1$).

\begin{lemma}[Bank of a row, general form]\label{lem:bank2}
In the situation just described, assume $-e_0 \leq \hat e \leq e_1$ at the
current ratio $z$. Then $q'(z) < 0$ and
\begin{equation}\label{bank2}
 f_q(z) \geq c_1\, \eta\, \Big[ \varpi^{(1)} (z_1 - \zeta)^2 + \sum_{k=2}^m \varpi^{(k)} (z_k - z_{k-1})^2 \Big], \qquad c_1 \coloneqq \frac{E_\vartheta(a_0)}{2 + 2\vartheta} .
\end{equation}
\end{lemma}

\begin{proof}
We follow the proof of Lemma \ref{lem:bank}. Let
$J \coloneqq \{ z : -e_0 \leq \hat e(z) \leq e_1 \}$ for the current
quadratic, and define in the same way an interval for each of the earlier
quadratics; by Lemma \ref{lem:stretch}(a), a soft restart at $z_1$ with
factor $\varrho$ maps the new interval onto the old one by
$z \mapsto z_1 + \varrho(z - z_1)$. For $\varphi$ the interval is
$[1 - e_0, 1 + e_1]$, and on it
$f_\varphi(z) = f_0(z-1) \geq a_0\, \eta\, (z-1)^2$ by \eqref{cfgen}. If there
is a private restart, Lemma \ref{lem:stretch}(b), applied with the factor
$\varrho$, $B = 0$, $a = a_0$ and the centre $1$, shows that on its
interval the new quadratic $\tilde q$ satisfies
$f_{\tilde q}(z) \geq a'\, \varrho\, \eta\, (z - \zeta)^2$ with $a'$ and
$\zeta$ as in \eqref{centre}, and $a_0 \leq a' \leq \frac12$. Thus, before
the first common restart, the slack of the quadratic is at least
$a\, \eta \varpi^{(1)} (z - \zeta)^2$ on its interval, for some
$a \in [a_0, \frac12]$.

We now apply Lemma \ref{lem:stretch}(b) with the factor $\vartheta$ at
$z_1, \dots, z_m$. As in the proof of Lemma \ref{lem:bank} we obtain numbers
$\alpha_k \in [a_0, \frac12]$, $\zeta_k$ and $B_k$, with $\alpha_0 = a$,
$\zeta_0 = \zeta$ and $B_0 = 0$, such that the slack after the $k$-th common
restart is at least
$B_k + \alpha_k \eta\, \vartheta \varpi^{(k)} (z - \zeta_k)^2$ on its interval,
$$ B_k = B_{k-1} + \eta\, \varpi^{(k)} E_\vartheta(\alpha_{k-1})\, D_k^2, \qquad D_k \coloneqq \zeta_{k-1} - z_k, $$
$$ \zeta_k = z_k + \varkappa_k D_k, \qquad \varkappa_k \coloneqq \frac{\alpha_{k-1}}{\alpha_k} \in (0,1] . $$
Since $E_\vartheta$ is increasing,
$f_q(z) \geq B_m \geq E_\vartheta(a_0)\, \eta \sum_{k \leq m} \varpi^{(k)} D_k^2$.
Finally $D_1 = \zeta - z_1$ and, for $k \geq 2$,
$D_k = \varkappa_{k-1} D_{k-1} - (z_k - z_{k-1})$, hence
$(z_k - z_{k-1})^2 \leq 2 D_{k-1}^2 + 2 D_k^2$. As
$\varpi^{(k)} = \vartheta \varpi^{(k-1)}$, the bracket of \eqref{bank2} is at
most $(2\vartheta + 2) \sum_{k \leq m} \varpi^{(k)} D_k^2$. The slope is
negative because $\eta \hat e \leq \eta e_1 < 1$.
\end{proof}

\subsection{Algorithm R}\label{sec:algR}
The parameters are those of \eqref{params}, a factor $\vartheta \in (0,1)$,
a threshold $E_1 > 0$, a leverage $\tau_0 \in (0,1)$, a ratio
$c_0 \in (1, c)$, a number $\varsigma > 0$, an integer $M_{\rm cap} \geq 1$,
and the number $a_0$ of \eqref{cfgen}. We put
$\tau_0' \coloneqq \tau_0/(1 - \tau_0)$.

\emph{State.} The algorithm keeps a general configuration $\cC$ and its
minimizer $w$. The active rows are called the \emph{stored} rows; they are
kept individually. The soft rows and the lines enter $F$ only through the
coefficients of the polynomial
$u \mapsto \sum_{s \text{ soft or line}} h_s(m_s(u))$, of degree two (a
number, a vector, and a matrix, which is $\frac\eta2 C$); the constant $K$ plays no role and
is not kept. The algorithm also keeps a \emph{reference point} $p$, the
matrix $C_p$, and for the \emph{cohort}, which is the set of the rows that
became soft since the last common restart, the three quantities
$$ C_c \coloneqq \sum_{s \in \text{cohort}} \varpi_s\, y_s y_s^\top, \qquad b_c \coloneqq \sum_{s \in \text{cohort}} \varpi_s \zeta_s\, y_s, \qquad n_c \coloneqq \sum_{s \in \text{cohort}} \varpi_s \zeta_s^2 , $$
where $\zeta_s$ is the centre \eqref{centre} of the row. The \emph{energy}
at a point $u$ is
\begin{equation}\label{energy}
\begin{aligned}
 Q(u) &\coloneqq (u - p)^\top C_p (u - p) + \sum_{s \in \text{cohort}} \varpi_s\, (m_s(u) - \zeta_s)^2 \\
 &= (u-p)^\top C_p (u-p) + u^\top C_c u - 2 \ip{b_c}{u} + n_c .
\end{aligned}
\end{equation}
Let $M \coloneqq A^\top (C + \varsigma I) A$. A set $\cF$ of stored rows is
\emph{admissible} if every $s \in \cF$ satisfies
\begin{equation}\label{admissibleR}
 m_s(w) \leq c_0 \qquad \text{and} \qquad (A^\top y_s)^\top \Big[ M + \sum_{s' \in \cF} A^\top y_{s'} y_{s'}^\top A \Big]^{-1} A^\top y_s \leq \tau_0 .
\end{equation}
As in Section \ref{sec:compress}, the union of two admissible sets is
admissible, and the largest admissible set is obtained by successive
removals.

\emph{Operations.} Each of the following operations is performed at the
current minimizer $w$; after (I), (P) and (R) the point $w$ is replaced by
the minimizer of the new configuration.
\begin{itemize}
\item[(I)] \emph{Insertion.} Observe $x$, and add the active row
$y \coloneqq x/\ip{x}{w}$, as in Lemma \ref{lem:insert} with
$a = \ip{x}{w}$.
\item[(F)] \emph{Folding.} The rows of the largest admissible set become
soft rows with $q_s = \varphi$, weight $1$ and centre $\zeta_s = 1$, and
join the cohort.
\item[(P)] \emph{Eviction.} Let $s$ be a stored row for which
$k_s(w)\, \ell_{y_s}(w)$ is smallest (any of them in case of a tie), and
$z_f \coloneqq m_s(w)$. If
$z_f \leq c_0$, let
$\varsigma_s \coloneqq (A^\top y_s)^\top M^{-1} A^\top y_s$ and
$\varrho \coloneqq \min(1, \tau_0'/\varsigma_s)$: the row becomes a soft row
whose quadratic is the soft restart of $\varphi$ at $z_f$ with factor
$\varrho$, with weight $\varrho$ and centre \eqref{centre}, and it joins the
cohort. If $z_f > c_0$, the row is replaced by the line
$h(z_f) + h'(z_f)(\cdot - z_f)$.
\item[(R)] \emph{Common restart.} Every soft row $s$ has its quadratic
replaced by its soft restart at $m_s(w)$ with factor $\vartheta$, and its
weight multiplied by $\vartheta$. Then $p \coloneqq w$, $C_p \coloneqq C$
(the new matrix), and the cohort is emptied.
\end{itemize}
A common restart replaces the polynomial of the soft rows and lines by
itself minus $\frac{(1-\vartheta)\eta}{2}(u - w)^\top C (u-w)$, and $C$ by
$\vartheta C$; the three other operations are also carried out on the
stored numbers.

\emph{Algorithm R.} Start from the empty configuration, with
$w = p = \frac1d \one$, $C_p = 0$ and an empty cohort. In round $t$:
\begin{itemize}
\item[1.] play $w_t \coloneqq w$, observe $x_t$ and perform (I);
\item[2.] repeat, until none of the three cases applies:
(b) if $Q(w) \geq E_1$, perform (R); otherwise (c) if the largest admissible
set is not empty, perform (F); otherwise (d) if more than $M_{\rm cap}$ rows
are stored, perform (P).
\end{itemize}

Step 2 stops: each operation (F) or (P) decreases the number of stored
rows, and (R) cannot be performed twice in a row, because after (R) the
cohort is empty and $Q(w) < E_1$ at the new minimizer (see Lemma
\ref{lem:periodR}). When (P) is performed, the largest admissible set is
empty. In particular, if $z_f \leq c_0$ the set $\{s\}$ is not admissible,
which means $\varsigma_s/(1 + \varsigma_s) > \tau_0$, that is
$\varsigma_s > \tau_0'$ and $\varrho = \tau_0'/\varsigma_s < 1$. At the end of
every round at most $M_{\rm cap}$ rows are stored, and at most
$M_{\rm cap} + 1$ during a round. The memory is therefore at most
$(M_{\rm cap} + 1)\, d + 3d^2 + 3d + 2$ real numbers, and $d$ more if the
minimizer is kept from one round to the next. The algorithm does not use
$T$.

\subsection{The result}
For $d \geq 2$ we take
\begin{equation}\label{Rparams}
 \vartheta \coloneqq 1 - \frac{1}{2(d-1)}, \qquad c_0 \coloneqq \frac{11}{10}, \qquad \varsigma \coloneqq 1, \qquad e_1 \coloneqq \frac12, \qquad e_0 \coloneqq \frac75 ,
\end{equation}
the numbers $c_f$, $a_0$ of \eqref{cfgen} and $c_1$ of \eqref{bank2} for
these values, and
\begin{equation}\label{Rconst}
\begin{aligned}
 c_R &\coloneqq \mu \log\frac1\vartheta + \frac{4\mu^2(1-\vartheta)}{\lambda - 2\mu}, &
 E_1 &\coloneqq \frac{(d-1)\big( c_R + \log\frac1\vartheta \big)}{c_1\, \eta}, \\
 \epsilon_E &\coloneqq \frac25 \big( 1 - \sqrt\vartheta \big), &
 \tau_0 &\coloneqq \frac{\epsilon_E^2}{\big( 2\sqrt{E_1} + 2 \big)^2 + 2\varsigma}, \\
 \kappa_P &\coloneqq \frac{1}{1 - c^2 e^{2\varepsilon}/\lambda} + \frac{4\mu}{\lambda - 2\mu}, &
 M_{\rm cap} &\coloneqq \Big\lceil \frac{\kappa_P\, \mu\, (d-1)}{\log(1 + \tau_0')} \Big\rceil .
\end{aligned}
\end{equation}

\begin{theorem}[Every $d$, memory independent of $T$]\label{thm:store}
Let $d \geq 2$. With the parameters \eqref{params}, \eqref{Rparams} and
\eqref{Rconst}, Algorithm R satisfies, for every $T \geq 2$, every sequence
$x_1, \dots, x_T$ and every $u \in \Delta$,
$$ \mathrm{Reg}_T(u) \leq \big( \lambda d + (3\mu + 3)(d-1) \big) \log T + (d-1)\big( (4\mu + 6) \log d + 4 \big) + 2 , $$
that is $(200\, d + 9(d-1)) \log T + (d-1)(14 \log d + 4) + 2$. It stores at
most $M_{\rm cap} + 1$ rows at any time, and
$M_{\rm cap} \leq 5 \cdot 10^5\, (d-1)^4$. Its memory is at most
$(M_{\rm cap}+1)\, d + 3d^2 + 3d + 2$ real numbers, whatever $T$.
\end{theorem}

As in Theorem \ref{thm:two}, the minimizers are assumed to be computed
exactly; see Remark \ref{rem:timeR}.

\emph{Constants.} We use the constants of \eqref{consts} with
$r_0 = \frac3{100}$ and $\epsilon_0 = \frac1{100}$:
$\theta < 0.1851$, $\rho < 0.6356$, $X_0 < 0.1250$; also
$\omega_{\max} < 1.0322$ and $c' > 0.0622$. Let
$x \coloneqq 1 - \vartheta = \frac{1}{2(d-1)} \in (0, \frac12]$. Then
$\log\frac1\vartheta \leq \frac{x}{1-x} \leq 2x$, so that
\begin{equation}\label{cRbound}
 (d-1) \log\frac1\vartheta \leq 1, \qquad c_R\, (d-1) \leq \mu + \frac{2\mu^2}{\lambda - 2\mu} < 2.05 .
\end{equation}
The function $f_0$ for $\eta = \frac7{10}$ is positive on
$[-e_0, e_1] \setminus \{0\}$, with $f_0(e_1) > 0.0067$; one finds
$c_f > 0.0268$, the infimum being attained at $e = e_1$ because
$f_0(e)/e^2 = \frac\eta2 - \eta^2 \int_0^1 (1-s)(1 - s\eta e)^{-2}\, ds$
decreases with $e$, and $0.0383 < a_0 < 0.0384$. Further
$$ X_R \coloneqq \frac{16\mu^2 (1-\vartheta)(d-1)}{\eta(\lambda - 4\mu)} = \frac{8\mu^2}{\eta(\lambda - 4\mu)} < 0.2381, \qquad
 \tau_{\rm st} \coloneqq \frac{c^2 e^{2\varepsilon}}{\lambda} < 0.00955, $$
$$ \kappa_P < 1.0505, \qquad s_{\rm lin} \coloneqq \min\Big( \inf_{c_0 - 1 \leq e \leq c - 1} f_0(e),\ c' (c-1)^2 \Big) > 9.2 \cdot 10^{-4} . $$
In the definition of $s_{\rm lin}$ the infimum of $f_0$ is
$f_0(c_0 - 1)$, because
$f_0'(e) = \eta e\,(1 - \eta - \eta e)/(1 - \eta e) > 0$ for
$0 < e < (1-\eta)/\eta$, and $c - 1 < (1-\eta)/\eta$. The proof uses the
following facts, which the script \texttt{ar\_constants.py} checks for
$2 \leq d \leq 2000$ and for a few larger values:
\begin{align}
 & \theta < 1, \qquad \lambda r_0 \eta_1 > 2\beta(1+\epsilon_0), \qquad \rho < 1, \qquad \lambda > 4\mu, \label{RH1} \\
 & e_1 < \frac1\eta, \quad c_f > 0, \quad a_0 \leq \frac12, \quad (c_0 - 1) + \frac{\epsilon_E}{1 - \sqrt\vartheta} = e_1, \quad e_0 = 1 + e_1 - (c_0 - 1), \label{RH2} \\
 & c_1\, \eta\, E_1 = (d-1)\Big( c_R + \log\frac1\vartheta \Big), \qquad E_1 \geq 2, \qquad \max(X_0, X_R) \leq \tfrac14, \label{RH3} \\
 & \tau_{\rm st} \leq \tfrac12, \qquad \frac{\kappa_P\, \mu\, (d-1)}{M_{\rm cap}} \leq \log(1 + \tau_0'), \qquad \tau_0' \leq s_{\rm lin} . \label{RH4}
\end{align}
The first line contains the hypotheses of Lemma \ref{lem:insert} and of
Lemma \ref{lem:reduce}; the equalities of \eqref{RH2}, \eqref{RH3} and the
second inequality of \eqref{RH4} hold by definition. The two other facts
that depend on $d$ hold for every $d \geq 2$. Indeed
$E_\vartheta(a_0) < a_0$ and $\vartheta \geq \frac12$ give
$c_1 < a_0/3$, and $\log\frac1\vartheta \geq 1 - \vartheta$ gives
$(d-1)(c_R + \log\frac1\vartheta) \geq (\mu+1)(d-1)(1-\vartheta) = \frac{\mu+1}{2}$,
so that $E_1 > 3(\mu+1)/(2 a_0 \eta) > 167$; then
$\tau_0 < \epsilon_E^2/(4 E_1) \leq \frac{4}{25}\big( 1 - 2^{-1/2} \big)^2/(4 \cdot 167) < 2.1 \cdot 10^{-5}$,
hence $\tau_0' < s_{\rm lin}$. All the remaining facts are inequalities
between constants. For all $d \geq 2$ we also
have $E_1 \leq 525\,(d-1)$, $1/\tau_0 \leq 2.3 \cdot 10^5 (d-1)^3$ and
$M_{\rm cap} \leq 5 \cdot 10^5 (d-1)^4$. Indeed
$E_\vartheta(a_0) = a_0 x/(2a_0\vartheta + x) \geq a_0 x/(2a_0 + \frac12)$ and
$c_1 \geq E_\vartheta(a_0)/4$, so that by \eqref{cRbound}, written as
$c_R + \log\frac1\vartheta \leq 6.1\, x$,
$E_1 \leq 4 \cdot 6.1\, (2 a_0 + \frac12)(d-1)/(a_0 \eta) \leq 525\,(d-1)$;
next $\epsilon_E \geq \frac25 \cdot \frac x2 = \frac{1}{10(d-1)}$ and
$(2\sqrt{E_1} + 2)^2 + 2 \leq 2290\,(d-1)$; finally
$\log(1+\tau_0') \geq \tau_0 (1 - \tau_0/2)$ and $\kappa_P \mu < 2.11$. The
script gives the smaller values $E_1 \leq 255\,(d-1)$,
$1/\tau_0 \leq 8.5 \cdot 10^4 (d-1)^3$ and
$M_{\rm cap} \leq 1.8 \cdot 10^5 (d-1)^4$ for the values of $d$ it tests.

\subsection{Proof of Theorem \ref{thm:store}}
We call \emph{visited points} the successive values of $w$ during the run.
A \emph{period} consists of the operations performed between two
consecutive common restarts, or before the first one. During a period
$p$ and $C_p$ are fixed; its visited points are the values of $w$ from the
minimizer obtained right after the restart that opens it (or from
$\frac1d\one$) to the point at which the next restart is performed.

\begin{lemma}[Leverage of the soft rows]\label{lem:levR}
At every moment, every soft row $s$ satisfies
$$ \varpi_s\, (A^\top y_s)^\top M^{-1} A^\top y_s \leq \tau_0 , $$
where $M = A^\top (C + \varsigma I) A$ is the current matrix.
\end{lemma}

\begin{proof}
When rows become soft by (F), the new matrix is the one between the
brackets of \eqref{admissibleR}, and the inequality is the second
condition of \eqref{admissibleR}. When
a row $s$ becomes soft by (P), the new matrix is
$M + \varrho\, v v^\top$ with $v = A^\top y_s$, and by the Sherman-Morrison
formula
$\varrho\, v^\top (M + \varrho v v^\top)^{-1} v = \varrho \varsigma_s/(1 + \varrho\varsigma_s) = \tau_0'/(1 + \tau_0') = \tau_0$.
In both cases the matrix $M$ increases, so the quantities of the rows that
were already soft decrease. The matrix $M$ does not change in (I) and when
(P) creates a line. Finally (R) replaces $\varpi_s$ by $\vartheta\varpi_s$
and $M$ by $A^\top(\vartheta C + \varsigma I)A \succeq \vartheta M$, which
does not increase the quantity either.
\end{proof}

\begin{lemma}[A period]\label{lem:periodR}
Consider a period with reference point $p$, and let
$\epsilon_E$ be as in \eqref{Rconst}.
\begin{itemize}
\item[(a)] After a common restart at $p$, the new minimizer $w'$ satisfies
$$ Q(w') = (w' - p)^\top C_p (w' - p) \leq X_R < E_1 . $$
\item[(b)] Let $s$ be a row that is soft at the beginning of the period,
with weight $\varpi_s$ during the period, and let $u, u'$ be visited points
of the period, or $p$. Then
$\varpi_s\, (m_s(u) - m_s(u'))^2 \leq \epsilon_E^2$.
\item[(c)] Let $s$ be a row that becomes soft during the period, at the
visited point $w^f$ and with the weight $\varpi_s$, and let $u$ be a
visited point of the period reached after that moment. Then
$\varpi_s\, (m_s(u) - m_s(w^f))^2 \leq \epsilon_E^2$.
\end{itemize}
\end{lemma}

\begin{proof}
(a) By Lemma \ref{lem:reduce}(c), a common restart has
$\Delta = (1-\vartheta)\xi \leq (1-\vartheta)(d-1) = \frac12$, so Lemma
\ref{lem:reduce}(b) applies. The matrix $C'$ of the new configuration is
$C_p$, hence
$(w'-p)^\top C_p (w'-p) \leq \frac{2}{\eta} \cdot \frac{8\mu^2 \Delta}{\lambda - 4\mu} \leq X_R$,
and the cohort is empty.

\emph{Steps.} We number the operations of the period, other than the
restart that closes it. Let $u_0$ be the first visited point, and for
$j \geq 1$ let $u_j$ be the point after the $j$-th operation and $\cG_j$
the cohort after it, with $\cG_0 = \emptyset$. For a set $\cG$ of rows of the
cohort let
$Q_{\cG}(u) \coloneqq (u-p)^\top C_p(u-p) + \sum_{s \in \cG} \varpi_s (m_s(u) - \zeta_s)^2$.
Three facts hold. First, when the $j$-th operation is performed,
\begin{equation}\label{noRestart}
 Q_{\cG_{j-1}}(u_{j-1}) < E_1 ,
\end{equation}
because otherwise step 2 would perform (R) at $u_{j-1}$; for an insertion
this is the state at the end of the previous round, and for $j = 1$ after a
restart it is (a). Second, if the $j$-th operation moves the point, that is
if it is (I) or (P), then
\begin{equation}\label{stepE}
 (u_j - u_{j-1})^\top \Big( C_p + \sum_{s \in \cG_j} \varpi_s y_s y_s^\top \Big) (u_j - u_{j-1}) \leq \tfrac14 .
\end{equation}
Indeed the matrix in \eqref{stepE} is the matrix $C$ of the configuration
after the operation. For (I) the bound follows from \eqref{insert-disp},
in the form of Lemma \ref{lem:general}(iii), and $X_0 \leq \frac14$. For (P)
it follows from Lemma \ref{lem:reduce}(b), where
$\Delta \leq \tau \leq \tau_{\rm st} \leq \frac12$ (see the proof of Lemma
\ref{lem:ledger}), and from $X_R \leq \frac14$. Third, when a row joins the
cohort by (P) at the point $u_{j-1}$, its term in \eqref{energy} at this
point is
$\varrho\, (z_f - \zeta)^2 = \varrho\, (a_0/a')^2 (1 - z_f)^2 \leq 1$, since
$0 < z_f \leq c_0 < 2$ and $a_0 \leq a'$.

By the triangle inequality for the seminorm of the matrix of
\eqref{stepE}, and by \eqref{noRestart}, for all $i \leq j$
\begin{equation}\label{Qbound}
 Q_{\cG_i}(u_j)^{1/2} \leq \sqrt{E_1} + 1
\end{equation}
in each of the following cases. If $j > i$, then
$$ Q_{\cG_i}(u_j)^{1/2} \leq Q_{\cG_{j-1}}(u_j)^{1/2} \leq Q_{\cG_{j-1}}(u_{j-1})^{1/2} + \tfrac12 < \sqrt{E_1} + \tfrac12 . $$
If $j = i$ and the $i$-th operation is (I) or creates a line, the same
argument applies as $\cG_i = \cG_{i-1}$. If $j = i$ and the $i$-th operation
is (P) creating a soft row:
$Q_{\cG_i}(u_{i-1}) < E_1 + 1$ by the third fact, so
$Q_{\cG_i}(u_i)^{1/2} \leq \sqrt{E_1 + 1} + \frac12 \leq \sqrt{E_1} + 1$, as
$E_1 \geq 2$. The remaining case, $j = i$ and the $i$-th operation is (F),
is discussed in (c). In particular
$(u_j - p)^\top C_p (u_j - p) \leq (\sqrt{E_1} + 1)^2$ for every visited
point $u_j$, with the same proof and $\cG = \emptyset$; and this quantity
is $0$ at $u = p$.

(b) At the beginning of the period the matrix $M$ is
$M_p \coloneqq A^\top (C_p + \varsigma I) A$, so by Lemma \ref{lem:levR} the
row satisfies
$\varpi_s (A^\top y_s)^\top M_p^{-1} A^\top y_s \leq \tau_0$. With
$\delta \coloneqq u - u' = A A^\top \delta$, the Cauchy-Schwarz inequality
gives
$$ \varpi_s \ip{y_s}{\delta}^2 \leq \tau_0\, (A^\top\delta)^\top M_p\, A^\top\delta = \tau_0 \big( \delta^\top C_p \delta + \varsigma \|\delta\|^2 \big) \leq \tau_0 \Big( \big( 2\sqrt{E_1} + 2 \big)^2 + 2\varsigma \Big) = \epsilon_E^2 , $$
because $\|\delta\|^2 \leq 2$ and
$(\delta^\top C_p \delta)^{1/2} \leq ((u-p)^\top C_p (u-p))^{1/2} + ((u'-p)^\top C_p(u'-p))^{1/2}$.

(c) Let the row become soft by the $i$-th operation, so that
$w^f = u_{i-1}$ and $s \in \cG_i$, and let $u = u_j$ with $j \geq i$. If the
$i$-th operation is (F) and $Q_{\cG_i}(u_i) \geq E_1$, the restart is
performed at $u_i = u_{i-1}$, there is no later visited point in the
period, and the claim is trivial because $u = w^f$. Otherwise
\eqref{Qbound} holds for the pair $(i,j)$ (for an operation (F),
$u_i = u_{i-1}$ and $Q_{\cG_i}(u_i) < E_1$), and also
$Q_{\cG_i}(u_{i-1})^{1/2} \leq \sqrt{E_1 + 1} \leq \sqrt{E_1} + 1$. Just after
the $i$-th operation the matrix $M$ is
$M^f \coloneqq A^\top ( C_p + \sum_{s' \in \cG_i} \varpi_{s'} y_{s'} y_{s'}^\top + \varsigma I ) A$,
and Lemma \ref{lem:levR} gives the leverage bound for $M^f$. With
$\delta \coloneqq u_j - u_{i-1}$, as in (b),
$$ \varpi_s \ip{y_s}{\delta}^2 \leq \tau_0 \Big( \delta^\top C_p \delta + \sum_{s' \in \cG_i} \varpi_{s'} \ip{y_{s'}}{\delta}^2 + 2\varsigma \Big)
 \leq \tau_0 \Big( \big( Q_{\cG_i}(u_j)^{1/2} + Q_{\cG_i}(u_{i-1})^{1/2} \big)^2 + 2\varsigma \Big) \leq \epsilon_E^2 , $$
where the middle step is Minkowski's inequality: $\ip{y_{s'}}{\delta}$ is
the difference of $m_{s'}(u_j) - \zeta_{s'}$ and
$m_{s'}(u_{i-1}) - \zeta_{s'}$.
\end{proof}

\begin{lemma}[Validity]\label{lem:validR}
At every visited point $w$:
\begin{itemize}
\item[(a)] every soft row has an effective drift $\hat e \in (-e_0, e_1]$
at $m_s(w)$; hence its slope lies in
$[-(1 + \eta e_0), -(1 - \eta e_1)]$, its slack satisfies \eqref{bank2},
and $\varpi_s\, m_s(w)^2 \leq (1 + e_1)^2$;
\item[(b)] every line has a slope in $[-1, 0)$ and a slack at least
$s_{\rm lin}$.
\end{itemize}
\end{lemma}

\begin{proof}
(a) Let the row have become soft at the visited point $w^f$, where its
ratio was $z_f \in (0, c_0]$, let $z_1, \dots, z_m$ be its ratios at the
common restarts performed since, and $z = m_s(w)$. Its quadratic has the
history of Lemma \ref{lem:bank2}, without private restart if it was folded
and with the factor $\varrho$ if it was evicted. With $z_0 = z_f$,
$z_{m+1} = z$ and $\varpi^{(k)} = \vartheta^{k-1}\varpi^{(1)}$, Lemma
\ref{lem:periodR}(c) for $k = 0$ and Lemma \ref{lem:periodR}(b) for
$k \geq 1$ give
$\varpi^{(k+1)} (z_{k+1} - z_k)^2 \leq \epsilon_E^2$ for
$0 \leq k \leq m$: the two ratios are taken at two points of the same
period, the weight of the row during this period being $\varpi^{(k+1)}$.
By \eqref{effdrift2},
$$ | \hat e - (z_f - 1) | \leq \sum_{k=0}^{m} \varpi^{(k+1)} |z_{k+1} - z_k| \leq \epsilon_E \sum_{k \geq 0} \big( \vartheta^k \varpi^{(1)} \big)^{1/2} \leq \frac{\epsilon_E}{1 - \sqrt\vartheta} = e_1 - (c_0 - 1), $$
and $-1 < z_f - 1 \leq c_0 - 1$, so $-e_0 < \hat e \leq e_1$ by \eqref{RH2}.
The slope is $-(1 - \eta\hat e)$. Lemma \ref{lem:bank2} applies. Finally
$z = z_f + \sum_{k=0}^m (z_{k+1} - z_k)$ and
$(\varpi^{(m+1)})^{1/2} |z_{k+1} - z_k| \leq \vartheta^{(m-k)/2} \epsilon_E$,
hence
$(\varpi^{(m+1)})^{1/2} z \leq c_0 + \epsilon_E/(1 - \sqrt\vartheta) = 1 + e_1$.

(b) A line is created by (P) from an active row, at a ratio
$z_f > c_0$; it is $h(z_f) + h'(z_f)(\cdot - z_f)$ and never changes. Its
slope $h'(z_f)$ equals $-(1 - \eta(z_f - 1)) \in [-1, 0)$ if $z_f \leq c$ and
$-\omega/z_f \in [-1, 0)$ if $z_f \geq c$, since $\omega/c = 1 - \eta(c-1)$.
If $z_f \leq c$ the line is the tangent line of $\varphi$ at $z_f$, and its
slack is $f_0(z_f - 1) \geq \inf_{[c_0 - 1, c-1]} f_0$. If $z_f > c$, its
slack is, with the notation of the proof of Lemma \ref{lem:cert},
$$ \inf_{z' > 0} \big[ -\log z' - h(z_f) - h'(z_f)(z' - z_f) \big] = \inf_{z' > 0} \big[ D(z') + B(z', z_f) \big] \geq c'\, q(z_f) = c' (c-1)^2 $$
by \eqref{scal}, as $B \geq (1-\theta) B$.
\end{proof}

\begin{lemma}[The ledger]\label{lem:ledger}
Consider the configuration $\cC$ at the end of a round, after $n$ rounds.
Let $K_n = \sum_{t \leq n} \ell_t(w_t)$, let $n_R$ be the number of common
restarts performed so far, $n_P$ the number of evictions that created a
soft row, $M$ the current matrix and $M_0 = \varsigma I$ its initial
value. Then
\begin{equation}\label{ledger}
 \Psi(\cC) + \sum_{s \text{ soft or line}} f_s(w) \ \geq\ \Psi_0 + K_n - \log\frac{\det M}{\det M_0} .
\end{equation}
Moreover $\Psi(\cC) \geq K_n - 4.2\, n$.
\end{lemma}

\begin{proof}
\emph{Costs.} By Lemma \ref{lem:general}(iii), (I) increases the potential
by at least the loss of the round. (F) does not change it, by Lemma
\ref{lem:general}(iv), as $c_0 < c$. For (R), Lemma \ref{lem:reduce}(a)
and (c) give a decrease of at most
$\mu \xi \log\frac1\vartheta + \frac{4\mu^2(1-\vartheta)\xi}{\lambda - 2\mu} = c_R\, \xi \leq c_R (d-1)$.
For (P), let $\tau = k_s(w)\ell_{y_s}(w)$ for the evicted row. The numbers
$k_{s'}(w)\ell_{y_{s'}}(w)$ of the stored rows are diagonal entries of the
projection $\Pi$ of the proof of Lemma \ref{lem:structure}, so their sum is
at most $d - 1$; as more than $M_{\rm cap}$ rows are stored and $\tau$ is
the smallest, $\tau < (d-1)/M_{\rm cap}$. Also
$\tau \leq \kappa(z_f) z_f^2/\lambda \leq \tau_{\rm st}$ by Lemma
\ref{lem:general}(i) and Lemma \ref{lem:scalar}(e). If $z_f \leq c_0$ the row
is first turned into a soft row with $\varphi$ and weight $1$, which
changes nothing by Lemma \ref{lem:general}(iv), and then Lemma
\ref{lem:reduce} is applied in case (1) to this single row; if $z_f > c_0$
it is applied in case (2). In both cases $\Delta \leq \tau \leq \frac12$ and
the decrease is at most
$$ -\mu \log(1 - \tau) + \frac{4\mu^2\tau}{\lambda - 2\mu} \leq \mu\tau \Big( \frac{1}{1 - \tau_{\rm st}} + \frac{4\mu}{\lambda - 2\mu} \Big) = \kappa_P\, \mu\, \tau < \frac{\kappa_P\, \mu\, (d-1)}{M_{\rm cap}} \leq \log(1 + \tau_0') $$
by \eqref{RH4}. Hence, with $n_L$ the number of lines,
\begin{equation}\label{ledgerA}
 \Psi(\cC) \geq \Psi_0 + K_n - c_R (d-1)\, n_R - (n_P + n_L) \log(1 + \tau_0') .
\end{equation}

\emph{Slack of the soft rows.} By Lemma \ref{lem:validR}(a) every soft row
satisfies \eqref{bank2} at $w$. We sum over the soft rows and group the
terms by restart. At a restart performed at a point $w^*$, a row that was
in the cohort contributes $\varpi_s (m_s(w^*) - \zeta_s)^2$, and a row that
was soft at the previous restart contributes
$\varpi_s (m_s(w^*) - m_s(p))^2$, where $\varpi_s$ is its weight just before
this restart and $p$ the reference point. By \eqref{energy} the sum of
these contributions is the energy $Q(w^*) \geq E_1$ that triggered the
restart, and a soft row remains soft. Therefore, by \eqref{RH3},
$$ \sum_{s \text{ soft}} f_s(w) \geq c_1 \eta\, E_1\, n_R = (d-1) \Big( c_R + \log\frac1\vartheta \Big) n_R . $$
\emph{Slack of the lines.} By Lemma \ref{lem:validR}(b) and \eqref{RH4}
it is at least $n_L\, s_{\rm lin} \geq n_L \log(1 + \tau_0')$.

\emph{The determinant.} $\log\det M$ is unchanged by (I) and by an
eviction that creates a line; it does not decrease in (F); it increases by
$\log(1 + \varrho\varsigma_s) = \log(1 + \tau_0')$ at an eviction that
creates a soft row; and it decreases by at most
$(d-1)\log\frac1\vartheta$ in (R), because
$A^\top(\vartheta C + \varsigma I)A \succeq \vartheta M$. Hence
$n_P \log(1+\tau_0') \leq \log(\det M/\det M_0) + n_R (d-1) \log\frac1\vartheta$.
Adding the four estimates gives \eqref{ledger}.

\emph{The last claim.} A restart is always preceded by an operation (I),
(F) or (P). There are $n$ insertions, and at most $n$ operations (F) or
(P), since each of them removes at least one row from the stored rows.
Hence $n_R \leq 2n$ and $n_P + n_L \leq n$, and \eqref{ledgerA},
\eqref{cRbound} and $\Psi_0 > 0$ give
$\Psi(\cC) \geq K_n - (2 \cdot 2.05 + \tau_0')\, n \geq K_n - 4.2\, n$.
\end{proof}

\begin{lemma}[The minimizer stays inside]\label{lem:insideR}
At the end of a round, after $n$ rounds, the minimizer $w$ satisfies
$\min_i w_i \geq 1/\big( d\,(n + d^2 + 8) \big)$.
\end{lemma}

\begin{proof}
Let $M_w \coloneqq 1/\min_i w_i \geq d$, and
$H \coloneqq \sum_s h_s(m_s(\cdot))$. As in the proof of Lemma
\ref{lem:inside}, there is a number $\nu$ with $\partial_i F(w) = \nu$ for
all $i$, and $\partial_i V(w) \leq 0$,
$\sum_i w_i \partial_i V(w) \geq -2(d-1)$: the soft rows and the lines do
not contribute to $\partial_i V$. All the slopes $h_s'(m_s(w))$ are
negative, by Lemma \ref{lem:validR} for the soft rows and the lines, so
$\partial_i H(w) \leq 0$ and
$$ \lambda M_w \leq -\nu = \sum_s \chi_s\, m_s(w) + \lambda d - \mu \sum_i w_i \partial_i V(w) \leq \sum_s \chi_s\, m_s(w) + \lambda d + 2\mu(d-1) , $$
with $\chi_s \coloneqq -h_s'(m_s(w)) > 0$. For an active row
$\chi_s m_s(w) \leq \omega_{\max}$ by Lemma \ref{lem:scalar}(a). For a soft
row or a line $f_s(w) \geq 0$ and $\chi_s \leq 1 + \eta e_0$ (Lemma
\ref{lem:validR}), so \eqref{slackdef} gives
$\chi_s m_s(w) \leq 1 + \log(1 + \eta e_0) - h_s(m_s(w))$. Now
$$ - \sum_{s \text{ soft or line}} h_s(m_s(w)) = -\Psi(\cC) + K_n + \sum_{s \text{ active}} h(m_s(w)) + \lambda R(w) + \mu V(w) , $$
where $-\Psi(\cC) + K_n \leq 4.2\, n$ by Lemma \ref{lem:ledger},
$h \leq 1 + \frac\eta2$ on $(0,\infty)$ because $h$ is decreasing, and
$R(w) \leq d \log M_w$. Since $y_s(i) w_i \leq m_s(w)$ we have
$\|y_s\|^2 \leq d M_w^2 m_s(w)^2$, and $k_s(w) m_s(w)^2 \leq \frac94$ for every
row: for an active row by Lemma \ref{lem:scalar}(e), as
$c^2 e^{2\varepsilon} < \frac94$, and for a soft row by Lemma
\ref{lem:validR}(a). Hence the trace of $N(w)$ is at most
$d M_w^2 (\frac94 n + \lambda)$ and
$V(w) \leq (d-1) \log\big( d M_w^2 (\frac94 n + \lambda)/(d-1) \big)$.
Altogether, as $\omega_{\max} + 1 + \frac\eta2 < 2.39$ and
$1 + \log(1 + \eta e_0) < 1.69$,
$$ \lambda M_w \leq \lambda d + 2\mu(d-1) + 6.6\, n + \lambda d \log M_w + \mu (d-1) \log\frac{d M_w^2 (\frac94 n + \lambda)}{d-1} . $$
With the values \eqref{params}, and
$\log\frac{d M_w^2 (\frac94 n + \lambda)}{d-1} \leq 2\log M_w + \log(2\lambda) + \frac{9n}{4\lambda}$,
this reads
$200\, M_w - 204\, d \log M_w \leq 216\, d + (6.6 + 0.0225\, d)\, n$. The
function $M \mapsto 200\, M - 204\, d\log M$ is increasing on
$[2d, \infty)$, and at $M = d(n + d^2 + 8)$ it exceeds the right-hand
side: for $n = 0$ the difference is
$d\,(200\, d^2 + 1384 - 204 \log(d^3 + 8d)) > 0$, and its derivative in
$n$ is at least $200\, d - 17\, d - 6.6 - 0.0225\, d > 0$. Hence
$M_w < d(n + d^2 + 8)$.
\end{proof}

\begin{proof}[Proof of Theorem \ref{thm:store}]
The bounds on the memory were obtained after the description of the
algorithm, and the bound on $M_{\rm cap}$ with the constants. Let
$\cC$ be the configuration after round $T$, $w$ its minimizer, and
$\bar u \coloneqq (1 - \frac1T)u + \frac{1}{dT}\one$. By Lemma
\ref{lem:validR} the hypotheses of Lemma \ref{lem:general}(v) hold, and
with Lemma \ref{lem:ledger}
$$ \sum_{t \leq T} \ell_t(w_t) = K_T \leq L_T(\bar u) + \lambda R(\bar u) + \mu V(\bar u) - \Psi_0 + \log\frac{\det M}{\det M_0} , $$
where $V$ and $M$ refer to $\cC$. As in the proof of Theorem
\ref{thm:regret}, $L_T(\bar u) \leq L_T(u) + 2$,
$R(\bar u) \leq d\log(dT)$ and
$\Psi_0 = \lambda d \log d + \mu(d-1)\log(\lambda d^2)$; the last equality
holds because the minimizer of the empty configuration is $\frac1d\one$.

We may assume $\max_i x_s(i) = 1$ for every $s$. By Lemma
\ref{lem:insideR}, $M_w \leq d(T + d^2 + 8) \leq dT(d^2 + 9)$. For a soft
row, as in the proof of that lemma,
$\varpi_s \|y_s\|^2 \leq \frac94\, d\, M_w^2 \leq \frac94\, d^3 T^2 (d^2+9)^2$.
For an active row,
$\kappa(m_s(\bar u)) \|y_s\|^2 \leq c^2 e^{2\varepsilon} d^3 T^2$ as in the
proof of Theorem \ref{thm:regret}, which is smaller. Hence
$\tr C \leq \frac94\, d^3 T^3 (d^2+9)^2$, and with
$d^3/(d-1) \leq 2d^2$ and $d^2 + 9 \leq \frac{13}{4} d^2$,
$$ \log\frac{\det M}{\det M_0} \leq (d-1) \log\Big( 1 + \frac{\tr C}{(d-1)\varsigma} \Big) \leq (d-1) \log( 48\, d^6 T^3 ) \leq (d-1)(3\log T + 6\log d + 4) . $$
Similarly the trace of $N(\bar u)$ is at most
$\frac94 d^3 T^3 (d^2+9)^2 + \lambda d^3 T^2 \leq 2.85\, d^3 T^3 (d^2+9)^2$,
because $\lambda/(T (d^2+9)^2) \leq \frac{200}{338}$, and
$$ \mu V(\bar u) - \mu(d-1)\log(\lambda d^2) \leq \mu(d-1) \log\frac{2.85 \cdot 2 \cdot (13/4)^2\, d^4 T^3}{\lambda} \leq \mu(d-1)(3\log T + 4\log d) . $$
Collecting,
$\mathrm{Reg}_T(u) \leq 2 + \lambda d\log T + \mu(d-1)(3\log T + 4\log d) + (d-1)(3\log T + 6\log d + 4)$.
\end{proof}

\begin{remark}[Computation]\label{rem:timeR}
In each round Algorithm R computes at most $M_{\rm cap} + 4$ minimizers:
one after the insertion; one after an eviction, of which there is at most
one in a round, because at most $M_{\rm cap} + 1$ rows are stored after the
insertion; and one after each common restart, of which there are at most
$M_{\rm cap} + 2$, because a restart follows an insertion, a folding or an
eviction, and each folding or eviction removes a stored row. The
function to minimize is described by the stored rows and by a polynomial
of degree two, so that its value, its gradient and its Hessian cost a
number of arithmetic operations, logarithms and exponentials that is
polynomial in $d$ and does not depend on $T$; the same holds for the
largest admissible set. With the ellipsoid method of Section
\ref{sec:inexact}, and an accuracy that is a power of $1/T$, the number of
operations per round would grow like $\log T$. Section \ref{sec:nomin}
removes the minimizations altogether: a fixed number of gradient steps
after each operation suffices, their error being paid by the surplus
$(1-\rho)\mu\log(1+\sigma)$ of the insertions, which Theorem
\ref{thm:store} does not use.
\end{remark}

\begin{remark}[Constants and variants]\label{rem:constR}
The constants of Theorem \ref{thm:store} are large because every
inequality of the proof was given room, and because the proof uses the
worst case twice: in the bank of a row, through $c_f$, and in the
displacement of a row, through the leverage $\tau_0$. In the runs of
Section \ref{sec:num}, which use $\vartheta = \frac34$, the slack of the
aggregate is at least six times the bound \eqref{bank2}; this ratio
depends on $\vartheta$ and on the sequence, and it can be much closer to
$1$. The exponent of $d$ in $M_{\rm cap}$ can be lowered.
The factor $\vartheta$ is taken close to $1$ so that a restart moves the
minimizer by a bounded amount in every row (Lemma \ref{lem:periodR}(a)); a
fixed factor, reached through $O(d)$ sub-steps in the same round, gives
$1/\tau_0 = O(d)$ and $M_{\rm cap} = O(d^2)$: this is the variant of Section
\ref{v:sec:variants}.
\end{remark}

\begin{remark}[What is used from the earlier sections]
The proof of Theorem \ref{thm:store} uses Lemmas \ref{lem:scalar},
\ref{lem:structure}, \ref{lem:insert} and \ref{lem:consistent} through
Lemma \ref{lem:general}, the scalar inequality \eqref{scal}, Lemma
\ref{lem:stretch}, and the proof of Lemma \ref{lem:bank}; it also uses
Lemma \ref{lem:scalar}(a) and (e) directly, the proof of Lemma
\ref{lem:inside}, and the bounds on the traces of the proof of Theorem
\ref{thm:regret}. It does not use
the restart rule of Section \ref{sec:cert}, nor Sections \ref{sec:inexact}
and \ref{sec:quad}, nor the lemmas of Section \ref{sec:soft} that concern
Algorithm S.
\end{remark}

\section{Without minimization}\label{sec:nomin}

Theorem \ref{thm:store} assumes that the minimizer of the potential is
computed exactly after each operation. In this section the minimization is
replaced by a fixed number $k$ of steps of a scaled gradient iteration,
\begin{equation}\label{gstep}
 v \ \longmapsto\ v^+ \coloneqq v - \frac{1}{L_1}\, A\, N(v)^{-1} A^\top \nabla F(v) ,
\end{equation}
where $N(v)$ is the matrix of the current configuration at the current
point $v$. Every operation of Algorithm R is then performed at a point
which is only close to the minimizer. Three facts make this possible.
First, on a box of fixed relative size around $v$ the second derivative of
$F$ lies between two fixed multiples of the quadratic form of $N(v)$
(Lemma \ref{lem:hess}), so that one step divides the distance to the
minimum of $F$ by a constant (Lemma \ref{lem:step}). Second, an operation
performed at a point where $F$ exceeds its minimum by $g$ increases this
excess by a bounded amount, and a common restart or an eviction costs at
most a multiple of $g$ more than at the minimizer (Lemmas
\ref{lem:insertv} and \ref{lem:reducev}). Third,
the loss due to an inexact play is at most
$\sqrt{2\sigma g/\eta_1}$, where $\sigma$ is the leverage of the new row;
after $k$ steps $g$ is a small multiple of the previous leverages, and
the sum of these losses is paid by the surplus
$(1-\rho)\mu\log(1+\sigma)$ of the insertions, which Theorem
\ref{thm:store} did not use. The result is Theorem \ref{thm:nomin}: the
regret, the memory and the number of operations per round are those of an
algorithm that depends on $d$ only.

We keep the parameters \eqref{params}, the constants
$r_0 = \frac{3}{100}$, $\epsilon_0 = \frac1{100}$ and
$\eta_1, \beta, \rho, X_0$ of \eqref{consts}, and the notation of Section
\ref{sec:store}. For a general configuration $\cC$, a point
$v \in \Delta^\circ$ and a vector $\delta$ with $\ip{\one}{\delta} = 0$ we
write
$$ X_v(\delta) \coloneqq \sum_s k_s(v) \ip{y_s}{\delta}^2 + \lambda \sum_i \frac{\delta_i^2}{v_i^2} = (A^\top\delta)^\top N(v)\, A^\top\delta , $$
$$ \mathcal B(v) \coloneqq \{ u \in \Delta : |u_i - v_i| \leq r_0 v_i \text{ for all } i \} , $$
and $\|a\|_{v,*} \coloneqq (a^\top N(v)^{-1} a)^{1/2}$ for $a \in \R^{d-1}$. The
\emph{gap} of a point $v$ is $F(v) - \Psi(\cC) \geq 0$. Let
\begin{equation}\label{L1}
 L_1 \coloneqq \frac{1 + 6\mu/\lambda}{(1 - r_0)^2} < 1.1267, \qquad \hat q \coloneqq 1 - \frac{\eta_1}{L_1} < 0.6317, \qquad g_{\max} \coloneqq \frac{\eta_1 \lambda r_0^2}{2} > 0.0373 .
\end{equation}

% keeps the heading with the statement that follows it
\needspace{7\baselineskip}
\subsection{One step}

\begin{lemma}[Second derivatives]\label{lem:hess}
Assume $\theta \leq 1$. Let $\cC$ be a general configuration and
$v \in \Delta^\circ$. For all $u, u' \in \mathcal B(v)$, with
$\delta \coloneqq u' - u$,
\begin{equation}\label{hess}
\begin{aligned}
 & \frac{\eta_1}{2}\, X_v(\delta) \ \leq\ F(u') - F(u) - \ip{\nabla F(u)}{\delta} \ \leq\ \frac{L_1}{2}\, X_v(\delta), \\
 & \big\| A^\top ( \nabla F(u') - \nabla F(u) ) \big\|_{v,*} \leq L_1\, X_v(\delta)^{1/2} .
\end{aligned}
\end{equation}
\end{lemma}

\begin{proof}
Let $g(\tau) \coloneqq F(u + \tau\delta)$ for $\tau \in [0,1]$; the points
$\bar u = u + \tau\delta$ lie in the convex set $\mathcal B(v)$. As in the
proof of Lemma \ref{lem:structure}(ii), $g$ is of class $C^1$ and, outside
of finitely many $\tau$, twice differentiable with
$$ g''(\tau) = \sum_s h_s''(m_s(\bar u))\, \dot z_s^2 + \lambda \sum_i \frac{\delta_i^2}{\bar u_i^2} + \mu \frac{d^2}{d\tau^2} V , \qquad \dot z_s = \ip{y_s}{\delta} . $$
\emph{Lower bound.} By the proof of Lemma \ref{lem:general}(ii),
$$ g''(\tau) \geq \eta\, \delta^\top C\delta + (1-\theta) \sum_{s \text{ active}} h''(m_s(\bar u))\, \dot z_s^2 + \lambda \sum_i \frac{\delta_i^2}{\bar u_i^2} . $$
As in Step 3 of the proof of Lemma \ref{lem:insert},
$h''(m_s(\bar u)) \geq c_{\rm lo} (1+r_0)^{-2} \kappa(m_s(v))$ for an active
row, and $\bar u_i^{-2} \geq (1+r_0)^{-2} v_i^{-2}$. Since
$\eta_1 \leq (1-\theta) c_{\rm lo}(1+r_0)^{-2} \leq \min(\eta, (1+r_0)^{-2})$,
we get $g''(\tau) \geq \eta_1 X_v(\delta)$.

\emph{Upper bound.} With the notation of the proof of Lemma
\ref{lem:structure}(ii) at the point $\bar u$,
$$ \frac{d^2}{d\tau^2} V = \sum_j \ddot k_j\, v_j^\top N^{-1} v_j - \tr\big( N^{-1} \dot N N^{-1} \dot N \big) \leq \sum_j \frac{\ddot k_j}{k_j}\, \Pi_{jj} , $$
the sum being over the coordinates and the active rows. For a coordinate,
$\ddot k_i/k_i = 6\, \delta_i^2/\bar u_i^2$ and $\Pi_{ii} \leq 1$. For an
active row, $\ddot k_s = \kappa''(m_s) \dot z_s^2$ and, with
$t = \log(m/c)$, $\kappa''(m) = \kappa(m) (\zeta'(t)^2 + \zeta'(t) - \zeta''(t))/m^2 \leq 6 \kappa(m)/m^2$
away from the breakpoints, because $0 \leq \zeta' \leq 2$ and
$\zeta'' \geq 0$; moreover
$\Pi_{ss} = \kappa(m_s) \ell_{y_s}(\bar u) \leq \kappa(m_s) m_s^2/\lambda$ by
Lemma \ref{lem:general}(i). Hence
$\mu \frac{d^2}{d\tau^2} V \leq \frac{6\mu}{\lambda} X_{\bar u}(\delta)$.
Next $h_s'' \leq k_s$ for every row: for a soft row
$h_s'' = \eta\varpi_s$; for an active row $h'' = \eta \leq 1 = \kappa$ on
$(0,c)$, and on $(c,\infty)$, by the proof of Lemma \ref{lem:scalar}(f),
$h''/\kappa = \omega c^{-2} \exp(\zeta(t) - 2t) \leq \omega/c^2 \leq 1$. So
$g''(\tau) \leq (1 + 6\mu/\lambda)\, X_{\bar u}(\delta)$. Finally
$X_{\bar u}(\delta) \leq (1-r_0)^{-2} X_v(\delta)$: this is clear for the
coordinates, and for an active row Lemma \ref{lem:scalar}(e) gives
$\kappa(m_s(\bar u)) \leq \kappa(m_s(v)) \max(1, m_s(v)^2/m_s(\bar u)^2) \leq (1-r_0)^{-2} \kappa(m_s(v))$.
Thus $g''(\tau) \leq L_1 X_v(\delta)$.

The first part of \eqref{hess} follows from
$g(1) - g(0) - g'(0) = \int_0^1 (1-\tau) g''(\tau)\, d\tau$. For the second
part, let $e$ be a vector with $\ip{\one}{e} = 0$. The function
$\tau \mapsto \ip{\nabla F(u + \tau\delta)}{e}$ is continuous and piecewise
of class $C^1$, and outside of finitely many $\tau$ its derivative is
$H_\tau(\delta, e)$, where $H_\tau$ is the symmetric bilinear form given by
the formulas above for the second derivative of $F$ at $\bar u$: its
quadratic form $e' \mapsto H_\tau(e', e')$ is the expression of $g''$ with
$e'$ in place of $\delta$. If an active row has a ratio that is constant
along the segment and equal to a breakpoint, we take for it the second
derivatives of $h$ and $\kappa$ from the left: this row does not
contribute to $H_\tau(\delta, \cdot)$, because $\ip{y_s}{\delta} = 0$, and
the inequalities of Lemma \ref{lem:scalar} used above hold for these
one-sided values. The two bounds above did not depend on the direction,
so $0 \leq H_\tau(e', e') \leq L_1 X_v(e')$ for every $e'$; hence, by the
Cauchy-Schwarz inequality for $H_\tau$,
$|H_\tau(\delta, e)| \leq L_1 X_v(\delta)^{1/2} X_v(e)^{1/2}$. Integrating,
$|\ip{\nabla F(u') - \nabla F(u)}{e}| \leq L_1 X_v(\delta)^{1/2} X_v(e)^{1/2}$
for every such $e$, which is the claim.
\end{proof}

\begin{lemma}[One step]\label{lem:step}
Assume $\theta \leq 1$. Let $\cC$ be a general configuration,
$w = w(\cC)$, and let $v \in \Delta^\circ$ have a gap
$g \coloneqq F(v) - \Psi(\cC) \leq g_{\max}$. Then the point $v^+$ of
\eqref{gstep} lies in $\mathcal B(v)$, and
$$ F(v^+) - \Psi(\cC) \leq \hat q\, g . $$
\end{lemma}

\begin{proof}
\emph{The minimizer is in the box.} By \eqref{genbreg} with base point
$w$, $\lambda \sum_i \psi(r_i) \leq g$ with $r_i = (v_i - w_i)/w_i$. As in
the proof of Lemma \ref{lem:approx}, $g/\lambda < 0.0945$ gives
$|r_i| \leq \frac12$ and then $r_i^2 \leq 3g/\lambda$. Hence
$|w_i - v_i| = |r_i| v_i/(1 + r_i) \leq r_0 v_i$, because
$\sqrt{3g/\lambda} \leq r_0/(1+r_0)$: indeed
$3 g_{\max}/\lambda = \frac32 \eta_1 r_0^2 \leq r_0^2/(1+r_0)^2$, as
$\eta_1 < 0.42$. So
$w \in \mathcal B(v)$.

\emph{The step stays in the box.} By \eqref{hess} for the pair $(w, v)$,
and since $\ip{\nabla F(w)}{v - w} = 0$,
$g \geq \frac{\eta_1}{2} X_v(v - w)$ and
$\| A^\top \nabla F(v) \|_{v,*} \leq L_1 X_v(v-w)^{1/2} \leq L_1 (2g/\eta_1)^{1/2}$.
As $A^\top(v^+ - v) = -L_1^{-1} N(v)^{-1} A^\top\nabla F(v)$,
$$ \lambda \sum_i \frac{(v^+_i - v_i)^2}{v_i^2} \leq X_v(v^+ - v) = \frac{\| A^\top\nabla F(v) \|_{v,*}^2}{L_1^2} \leq \frac{2g}{\eta_1} \leq \lambda r_0^2 , $$
so $v^+ \in \mathcal B(v)$; it lies in the hyperplane
$\ip{\one}{u} = 1$ because $A^\top\one = 0$.

\emph{Decrease.} By the upper bound of \eqref{hess} for the pair
$(v, v^+)$,
$$ F(v^+) \leq F(v) + \ip{\nabla F(v)}{v^+ - v} + \frac{L_1}{2} X_v(v^+ - v) = F(v) - \frac{1}{2L_1} \| A^\top\nabla F(v) \|_{v,*}^2 . $$
By the lower bound of \eqref{hess} for the pair $(v, w)$,
$$ \Psi(\cC) = F(w) \geq F(v) + \ip{\nabla F(v)}{w - v} + \frac{\eta_1}{2} X_v(w - v) \geq F(v) - \frac{1}{2\eta_1} \| A^\top\nabla F(v) \|_{v,*}^2 , $$
the last step being the minimization of a quadratic. Hence
$\| A^\top\nabla F(v) \|_{v,*}^2 \geq 2\eta_1 g$ and
$F(v^+) - \Psi(\cC) \leq g - \frac{\eta_1}{L_1} g$.
\end{proof}

\subsection{Operations at a point close to the minimizer}
Fix a number $\hat g \in (0, g_{\max}]$ and let
\begin{equation}\label{epshat}
 \hat\epsilon \coloneqq \sqrt{3 \hat g/\lambda}, \qquad \tilde\epsilon \coloneqq \frac{\hat\epsilon}{1 - \hat\epsilon} , \qquad \sigma_{\max} \coloneqq \frac{(1+\epsilon_0)^2}{\lambda} .
\end{equation}
We assume $\tilde\epsilon \leq \epsilon_0$; then also
$\tilde\epsilon \leq r_0$.

\begin{lemma}[Near the minimizer]\label{lem:near}
Assume $\theta \leq 1$. Let $\cC$ be a general configuration,
$w = w(\cC)$, and let $v \in \Delta^\circ$ have a gap $g \leq \hat g$. Then:
\begin{itemize}
\item[(a)] $|v_i/w_i - 1| \leq \hat\epsilon$ and
$|w_i/v_i - 1| \leq \tilde\epsilon$ for all $i$; hence
$(1 - \hat\epsilon) \ip{y}{w} \leq \ip{y}{v} \leq (1 + \hat\epsilon) \ip{y}{w}$
for every $y \in \R^d_{\geq 0}$;
\item[(b)] $X_w(v - w) \leq 2g/\eta_1$ and
$\frac\eta2 (v-w)^\top C (v-w) \leq g$;
\item[(c)] $N(v) \succeq (1+\hat\epsilon)^{-2} N(w)$,
$N(w) \succeq (1+\tilde\epsilon)^{-2} N(v)$, and
$k_s(w) \leq (1+\hat\epsilon)^2 k_s(v)$ for every row. Consequently
$\ell_y(v) \leq (1+\hat\epsilon)^2 \ell_y(w)$ for every $y$, and
$k_s(w) \ell_{y_s}(w) \leq (1+\hat\epsilon)^2 (1+\tilde\epsilon)^2\, k_s(v) \ell_{y_s}(v)$
for every row.
\end{itemize}
\end{lemma}

\begin{proof}
(a) is the first step of the proof of Lemma \ref{lem:step}, with
$\hat g$ in place of $g_{\max}$. (b) By (a), $v \in \mathcal B(w)$, and
\eqref{hess} with the box of $w$ gives
$g = F(v) - F(w) - \ip{\nabla F(w)}{v-w} \geq \frac{\eta_1}{2} X_w(v-w)$;
the second inequality is \eqref{genbreg}. (c) For a coordinate,
$\lambda v_i^{-2} \geq (1+\hat\epsilon)^{-2} \lambda w_i^{-2}$ by (a). For an
active row, $m_s(v) \leq (1+\hat\epsilon) m_s(w)$ and Lemma
\ref{lem:scalar}(e) give
$\kappa(m_s(v)) \geq (1+\hat\epsilon)^{-2} \kappa(m_s(w))$; the weights of
the soft rows do not depend on the point. This gives the first inequality
and the bound on $k_s(w)$; the second inequality is obtained in the same
way from $|w_i/v_i - 1| \leq \tilde\epsilon$. The consequences follow, since
$\ell_y(u) = (A^\top y)^\top N(u)^{-1} A^\top y$.
\end{proof}

\begin{lemma}[Insertion at a point close to the minimizer]\label{lem:insertv}
Assume the hypotheses of Lemma \ref{lem:insert}. Let $\cC$ be a general
configuration, $w = w(\cC)$, and let $v \in \Delta^\circ$ have a gap
$g \leq \hat g$. Let $x \in \R^d_{\geq 0} \setminus \{0\}$,
$a \coloneqq \ip{x}{v}$, $y \coloneqq x/a$, and let $\cC^+$ be $\cC$ with the
additional active row $y$ and with $K$ replaced by $K - \log a$. Let
$\sigma \coloneqq \ell_y(w)$. Then $\sigma \leq \sigma_{\max}$,
\begin{equation}\label{insertv}
 \Psi(\cC^+) \geq \Psi(\cC) - \log a - \sqrt{2\sigma g/\eta_1} + (1-\rho)\, \mu \log(1+\sigma) ,
\end{equation}
\begin{equation}\label{insertgap}
 F^+(v) - \Psi(\cC^+) \leq 2g + c_\sigma\, \sigma, \qquad
 c_\sigma \coloneqq \frac{1}{2\eta_1} + \mu \Big( (1+\hat\epsilon)^2 - (1-\rho)\big( 1 - \tfrac12 \sigma_{\max} \big) \Big) ,
\end{equation}
and \eqref{insert-disp} holds for $\delta = w(\cC^+) - w$.
\end{lemma}

\begin{proof}
Let $m_0 \coloneqq \ip{x}{w}/a = \ip{y}{w}$. By Lemma \ref{lem:near}(a),
$m_0 \in [\frac{1}{1+\hat\epsilon}, \frac{1}{1-\hat\epsilon}] \subseteq [1-\epsilon_0, 1+\epsilon_0]$,
so Lemma \ref{lem:insert} applies, in the form of Lemma
\ref{lem:general}(iii): $\sigma \leq \sigma_{\max}$, \eqref{insert-disp}
holds, and
$\Psi(\cC^+) \geq \Psi(\cC) - \log a + h(m_0) + (1-\rho)\mu\log(1+\sigma)$
by \eqref{insert-id} and \eqref{insert-lag}. As $h$ is convex with
$h(1) = 0$ and $h'(1) = -1$, and as $\ip{y}{v} = 1$,
$h(m_0) \geq -(m_0 - 1) = -\ip{y}{w - v}$. By the Cauchy-Schwarz inequality
and Lemma \ref{lem:near}(b),
$\ip{y}{w-v}^2 \leq \ell_y(w)\, X_w(v-w) \leq 2\sigma g/\eta_1$. This proves
\eqref{insertv}.

By the first step of the proof of Lemma \ref{lem:insert},
$F^+(v) = F(v) - \log a + h(1) + \mu\log(1 + \kappa(1)\ell_y(v)) = \Psi(\cC) + g - \log a + \mu\log(1 + \ell_y(v))$,
and $\log(1+\ell_y(v)) \leq (1+\hat\epsilon)^2 \sigma$ by Lemma
\ref{lem:near}(c). With \eqref{insertv} and
$\log(1+\sigma) \geq \sigma(1 - \frac12\sigma_{\max})$,
$$ F^+(v) - \Psi(\cC^+) \leq g + \sqrt{2\sigma g/\eta_1} + \mu\sigma \Big( (1+\hat\epsilon)^2 - (1-\rho)\big( 1 - \tfrac12\sigma_{\max} \big) \Big) , $$
and $\sqrt{2\sigma g/\eta_1} \leq g + \sigma/(2\eta_1)$.
\end{proof}

\begin{lemma}[Reducing weights at a point close to the minimizer]\label{lem:reducev}
Assume $\theta \leq 1$ and $\lambda > 4\mu$. Let $\cC$ be a general
configuration, $w = w(\cC)$, and let $v \in \Delta^\circ$ have a gap
$g \leq \hat g$. Let $\cC'$ be obtained from $\cC$ in one of the following
ways, and $w' \coloneqq w(\cC')$.
\begin{itemize}
\item[(R)] Every soft row $s$ has its quadratic replaced by its soft
restart at $m_s(v)$ with a factor $\vartheta \in [\frac12, 1)$ such that
$c_2 \coloneqq (1-\vartheta)(d-1) \leq \frac12$. Then, with
$\xi \coloneqq \tr( N(w)^{-1} A^\top C A ) \leq d-1$ and
$c_R \coloneqq \mu\log\frac1\vartheta + 4\mu^2(1-\vartheta)/(\lambda - 2\mu)$,
which is the number $c_R$ of \eqref{Rconst} for this value of $\vartheta$,
\begin{align}
 & \Psi(\cC') \geq \Psi(\cC) - c_R\, \xi - \frac{1-\vartheta}{\vartheta}\, g , \label{Rv-cost} \\
 & F'(v) - \Psi(\cC') \leq 2g + D_R, \qquad D_R \coloneqq \frac{4\mu^2 c_2}{\lambda - 2\mu} + 2\mu\, c_2\, \tilde\epsilon , \label{Rv-gap} \\
 & (w' - w)^\top C' (w' - w) \leq \hat X_R \coloneqq \frac4\eta \Big( \frac{4\mu^2 c_2}{\lambda - 4\mu} + \frac{2(1-\vartheta)^2}{\vartheta}\, \hat g \Big) . \label{Rv-disp}
\end{align}
\item[(P)] One row $s$ is modified, and
$\tau \coloneqq k_s(w)\ell_{y_s}(w) \leq \frac14$. Either $s$ is a soft row
with $q_s = \varphi$ and weight $1$, with $m_s(v) \leq c_0$, and $q_s$ is
replaced by its soft restart at $m_s(v)$ with a factor $\varrho \in [0,1)$;
or $s$ is an active row, and it is replaced by the line tangent to $h$ at
$m_s(v)$. Let
\begin{equation}\label{cx}
 c_x \coloneqq (1+\tilde\epsilon)^2\, c\, e^{\varepsilon} \sqrt{2\tau \hat g/\eta_1}, \qquad
 \kappa_1 \coloneqq \frac{1}{1-\tau} + \frac{(1+\tilde\epsilon)^2 \hat g}{\mu\, \eta_1} + \frac{4\mu + 4 c_x + (1+\tilde\epsilon)^4 c^2 e^{2\varepsilon} \hat g/(\mu\eta_1)}{\lambda - 2\mu - c_x} ,
\end{equation}
and assume $6\mu + 3 c_x \leq \lambda$. Then
\begin{align}
 & \Psi(\cC') \geq \Psi(\cC) - \kappa_1\, \mu\, \tau , \label{Pv-cost} \\
 & F'(v) - \Psi(\cC') \leq g + \kappa_1\, \mu\, \tau , \qquad (w'-w)^\top C' (w'-w) \leq \frac{8 (\kappa_1 - 1)\, \mu\, \tau}{\eta} . \label{Pv-gap}
\end{align}
\end{itemize}
\end{lemma}

\begin{proof}
Let $F'$, $V'$ refer to $\cC'$ and $\Phi \coloneqq V' - V$. We apply
\eqref{genbreg} to $\cC'$ with the base point $w$, which is the minimizer
of $F$ but not of $F'$: for $u \in \Delta^\circ$, $\delta = u - w$ and
$r_i = \delta_i/w_i$,
\begin{equation}\label{vbase}
 F'(u) \geq F'(w) + \ip{\nabla F'(w)}{\delta} + \frac\eta2\, \delta^\top C'\delta + \lambda\sum_i \psi(r_i) .
\end{equation}
In all cases $F' - \mu\Phi - F$ vanishes at $v$, so that
\begin{equation}\label{vvalue}
 F'(v) = F(v) + \mu\Phi(v) = \Psi(\cC) + g + \mu\Phi(v) .
\end{equation}
The computation of the gradient of $\Phi$ in the proof of Lemma
\ref{lem:reduce} did not use that the point is a minimizer. It gives, at
any point $u_0 \in \Delta^\circ$ and for $\ip{\one}{e} = 0$,
\begin{equation}\label{gradPhiv}
 |\ip{\nabla\Phi(u_0)}{e}| \leq 2 \sum_i \hat\pi_i(u_0)\, \frac{|e_i|}{u_{0,i}}, \qquad \hat\pi_i(u_0) \geq 0, \qquad \sum_i \hat\pi_i(u_0) \leq \Delta(u_0) \ \text{or}\ 2\Delta(u_0) ,
\end{equation}
where $\Delta(u_0) \coloneqq \tr(I - N'(u_0) N(u_0)^{-1})$, the factor $2$
occurring only when an active row is replaced by a line. In case (R),
$\Delta(u_0) = (1-\vartheta) \tr(N(u_0)^{-1} A^\top C A) \leq c_2 \leq \frac12$
at every point; in case (P) we use \eqref{gradPhiv} at $u_0 = w$ only,
where $\Delta(w) \leq \tau \leq \frac14$ by Lemma \ref{lem:reduce}(c). In
both cases $\hat\pi_i \leq \sum_i \hat\pi_i \leq 1$ at the points
considered.

\emph{Case (R).} Here
$F'(u) = F(u) - \frac{\eta}{2}(1-\vartheta)(u - v)^\top C (u-v) + \mu\Phi(u)$,
so that, by Lemma \ref{lem:near}(b),
$F'(w) \geq \Psi(\cC) - (1-\vartheta) g + \mu\Phi(w)$, and
$\ip{\nabla F'(w)}{\delta} = -\eta(1-\vartheta)(w-v)^\top C\delta + \mu\ip{\nabla\Phi(w)}{\delta}$.
With $t \coloneqq (\delta^\top C'\delta)^{1/2}$ and $C' = \vartheta C$, the
Cauchy-Schwarz inequality and Lemma \ref{lem:near}(b) give
$\eta(1-\vartheta) |(w-v)^\top C\delta| \leq (1-\vartheta) (2\eta g/\vartheta)^{1/2}\, t$.
By \eqref{vbase}, \eqref{gradPhiv} and \eqref{scalpsi},
$$ F'(u) - F'(w) \geq \frac\eta2 t^2 - (1-\vartheta)\Big( \frac{2\eta g}{\vartheta} \Big)^{1/2} t + \sum_i \big( \lambda\psi(r_i) - 2\mu\hat\pi_i |r_i| \big)
 \geq - \frac{(1-\vartheta)^2}{\vartheta}\, g - \frac{4\mu^2 \Delta(w)}{\lambda - 2\mu} . $$
As $-\Phi(w) \leq \xi\log\frac1\vartheta$ and $\Delta(w) = (1-\vartheta)\xi$
by Lemma \ref{lem:reduce}(c), and
$(1-\vartheta) + (1-\vartheta)^2/\vartheta = (1-\vartheta)/\vartheta$, this
is \eqref{Rv-cost}. For \eqref{Rv-gap} we use \eqref{vvalue}:
$$ F'(v) - \Psi(\cC') \leq g + \mu (\Phi(v) - \Phi(w)) + \frac{4\mu^2 c_2}{\lambda - 2\mu} + \frac{1-\vartheta}{\vartheta}\, g , $$
where $(1-\vartheta)/\vartheta \leq 1$, and, integrating \eqref{gradPhiv}
along the segment from $w$ to $v$, on which
$|v_i - w_i| \leq \tilde\epsilon\, u_{0,i}$ by Lemma \ref{lem:near}(a),
$|\Phi(v) - \Phi(w)| \leq 2 c_2 \tilde\epsilon$. For \eqref{Rv-disp} we take
$u = w'$ in the display above, where the left-hand side is non-positive,
keep $\frac\eta4 t^2$ and $\frac\lambda2\sum_i\psi(r_i)$, and use
\eqref{scalpsi} with $\Lambda_0 = \lambda/2$:
$\frac\eta4 t^2 \leq \frac{2(1-\vartheta)^2}{\vartheta} g + \frac{4\mu^2\Delta(w)}{\lambda - 4\mu}$.

\emph{Case (P).} Let $z_v \coloneqq m_s(v)$, $z_w \coloneqq m_s(w)$ and
$b \coloneqq z_w - z_v$. By the Cauchy-Schwarz inequality and Lemma
\ref{lem:near}(b), $b^2 \leq \ell_{y_s}(w)\, X_w(v-w) \leq 2 \ell_{y_s}(w)\, g/\eta_1$.
If $s$ is a soft row with $q_s = \varphi$ and weight $1$, then
$k_s(w) = 1$, we put $\bar k \coloneqq 1$, and
$F'(u) = F(u) - \frac\eta2(1-\varrho)(m_s(u) - z_v)^2 + \mu\Phi(u)$;
moreover $z_w \leq (1+\tilde\epsilon) z_v \leq (1+\tilde\epsilon)\, c$ by
Lemma \ref{lem:near}(a), because $z_v \leq c_0 < c$. If $s$ is an active
row, then $k_s(w) = \kappa(z_w)$, we let $\bar k$ be the supremum of
$\kappa$ on the interval between $z_v$ and $z_w$, so that
$\bar k \leq (1+\tilde\epsilon)^2 \kappa(z_w)$ by Lemma \ref{lem:near}(a)
and Lemma \ref{lem:scalar}(e), and
$F'(u) = F(u) - \big[ h(m_s(u)) - h(z_v) - h'(z_v)(m_s(u) - z_v) \big] + \mu\Phi(u)$,
where $h'' \leq \kappa$ as in the proof of Lemma \ref{lem:hess}. In both
cases the function subtracted from $F$ is at most $\frac12 \bar k\, b^2$
at $w$, and its derivative at $w$ in the direction $\delta$ is at most
$\bar k\, |b|\, |\ip{y_s}{\delta}|$ in absolute value, where
$|\ip{y_s}{\delta}| \leq z_w \|r\|_\infty$. Since
$k_s(w)\, \ell_{y_s}(w) = \tau$, and since
$\kappa(z_w) z_w^2 \leq c^2 e^{2\varepsilon}$ in the second case, we get in
both cases
$$ \tfrac12 \bar k\, b^2 \leq \frac{(1+\tilde\epsilon)^2\, \tau\, g}{\eta_1}, \qquad \bar k\, |b|\, z_w \leq (1+\tilde\epsilon)^2\, c\, e^{\varepsilon} \Big( \frac{2\tau g}{\eta_1} \Big)^{1/2} \leq c_x . $$
Let $i^*$ be an index with $|r_{i^*}| = \|r\|_\infty$ and
$a_i \coloneqq 2\mu\hat\pi_i(w) + c_x$ if $i = i^*$,
$a_i \coloneqq 2\mu\hat\pi_i(w)$ otherwise. By \eqref{vbase},
\eqref{gradPhiv} and \eqref{scalpsi},
$$ F'(u) - F'(w) \geq \frac\eta2\, \delta^\top C'\delta + \sum_i \big( \lambda\psi(r_i) - a_i |r_i| \big) \geq - \sum_i \frac{a_i^2}{2(\lambda - 2\mu - c_x)} , $$
and, as $\hat\pi_i \leq 1$ and $\sum_i \hat\pi_i(w) \leq 2\tau$,
$\sum_i a_i^2 \leq 4\mu^2 \cdot 2\tau + 4\mu c_x \cdot 2\tau + c_x^2$, with
$c_x^2 \leq (1+\tilde\epsilon)^4 c^2 e^{2\varepsilon}\, 2\tau \hat g/\eta_1$.
Together with $F'(w) \geq \Psi(\cC) - \frac12\bar k b^2 + \mu\Phi(w)$ and
$-\Phi(w) \leq -\log(1-\tau) \leq \tau/(1-\tau)$ (Lemma
\ref{lem:reduce}(c)), this gives \eqref{Pv-cost}. The first bound of
\eqref{Pv-gap} follows from \eqref{vvalue}, \eqref{Pv-cost} and
$\Phi(v) \leq 0$, which holds because the matrix of $\cC'$ at $v$ is at
most that of $\cC$. For the second bound we take $u = w'$, where the
left-hand side of the last display is non-positive, write
$\lambda\psi = \frac\lambda2\psi + \frac\lambda2\psi$ and use
\eqref{scalpsi} with $\Lambda_0 = \lambda/2$, which is larger than
$a_i$:
$$ \frac\eta2\, \delta^\top C'\delta \leq \sum_i \frac{a_i^2}{\lambda - 4\mu - 2c_x} \leq 4 \sum_i \frac{a_i^2}{2(\lambda - 2\mu - c_x)} \leq 4 (\kappa_1 - 1)\, \mu\, \tau , $$
because $\lambda - 4\mu - 2c_x \geq \frac12 (\lambda - 2\mu - c_x)$, which
is the assumption $6\mu + 3c_x \leq \lambda$, and because the last sum is
the third term of $\kappa_1 \mu\tau$, while the first term of $\kappa_1$
is at least $1$.
\end{proof}

\subsection{Algorithm $\hat{\mathrm R}$ and the result}\label{sec:algRhat}
\emph{Algorithm $\hat{\mathrm R}$} is Algorithm R of Section
\ref{sec:store} with one change: it keeps a point $v \in \Delta^\circ$ in
place of the minimizer, and after each operation (I), (P) or (R) it
replaces $v$ by the result of $k$ successive steps \eqref{gstep} for the
new configuration, starting from the current point. All the operations are
performed at $v$: in round $t$ the algorithm plays $w_t \coloneqq v$ and
inserts the row $x_t/\ip{x_t}{v}$; the energy \eqref{energy}, the ratios
in \eqref{admissibleR}, the leverage $k_s(v)\ell_{y_s}(v)$ and the ratio
$z_f = m_s(v)$ of an eviction, and the ratios $m_s(v)$ and the reference
point $p \coloneqq v$ of a common restart, are all taken at the current
point. Initially $v = \frac1d\one$. The algorithm never evaluates $F$: a
step \eqref{gstep} uses the matrix $N(v)$ and the gradient of $F$ at $v$,
that is, with the notation of the proof of Lemma \ref{lem:structure}, the
numbers $h_s'(m_s(v))$, $\kappa(m_s(v))$, $\kappa'(m_s(v))$ and
$\partial_i V(v) = \sum_{s \text{ active}} \kappa'(m_s(v))\, \ell_{y_s}(v)\, y_s(i) - 2\Pi_{ii}/v_i$.

For $d \geq 2$ the parameters are those of \eqref{params},
$c_0 = \frac{11}{10}$, $\varsigma = 1$, $e_1 = \frac12$, $e_0 = \frac75$,
the constants $c_f$, $a_0$ of \eqref{cfgen}, and
\begin{equation}\label{Nparams}
 \vartheta \coloneqq 1 - \frac{1}{4(d-1)}, \qquad k \coloneqq 12, \qquad \hat g \coloneqq \frac{1}{4000}, \qquad e_1' \coloneqq \frac{12}{25} ,
\end{equation}
with $\hat\epsilon$, $\tilde\epsilon$, $\sigma_{\max}$ as in \eqref{epshat},
$c_\sigma$ as in \eqref{insertgap}, $c_2 = (1-\vartheta)(d-1) = \frac14$ and
$D_R$ as in \eqref{Rv-gap}. Let $\tau_{\rm st} = c^2 e^{2\varepsilon}/\lambda$
as in Section \ref{sec:store}, let $\bar\kappa_1$ and $\bar c_x$ be the
values of $\kappa_1$ and $c_x$ in \eqref{cx} for $\tau = \tau_{\rm st}$,
and
\begin{equation}\label{Nconst1}
\begin{aligned}
 & \hat\gamma \coloneqq \hat q^{\,k}, \qquad s_1 \coloneqq (1-\rho)\mu\big( 1 - \tfrac12\sigma_{\max} \big), \qquad \alpha \coloneqq \frac{s_1}{2}, \qquad
 \iota \coloneqq \frac{\hat\gamma}{2\eta_1\alpha(1 - 2\hat\gamma)}, \\
 & \bar D \coloneqq \max\big( c_\sigma\sigma_{\max},\ D_R,\ \bar\kappa_1\mu\tau_{\rm st} \big) ,
\end{aligned}
\end{equation}
\begin{equation}\label{Nconst2}
\begin{aligned}
 B_R &\coloneqq c_R\,(d-1) + \hat g + \iota D_R, &
 E_1 &\coloneqq \frac{B_R + (d-1)\log\frac1\vartheta}{c_1\, \eta}, \\
 \epsilon_E &\coloneqq \frac{19}{50}\big( 1 - \sqrt\vartheta \big), &
 \tau_0 &\coloneqq \frac{\epsilon_E^2}{\big( 2\sqrt{E_1} + 2 \big)^2 + 2\varsigma}, \\
 \hat\kappa_P &\coloneqq (1+\iota)(1+\hat\epsilon)^2(1+\tilde\epsilon)^2\, \bar\kappa_1, &
 M_{\rm cap} &\coloneqq \Big\lceil \frac{\hat\kappa_P\, \mu\, (d-1)}{\log(1 + \tau_0')} \Big\rceil ,
\end{aligned}
\end{equation}
where $c_R$ and $c_1$ are given by \eqref{Rconst} and \eqref{bank2} for
the value \eqref{Nparams} of $\vartheta$.

\begin{theorem}[No minimization]\label{thm:nomin}
Let $d \geq 2$. With the parameters \eqref{params}, \eqref{Nparams},
\eqref{Nconst1} and \eqref{Nconst2}, Algorithm $\hat{\mathrm R}$, which
does not need to know $T$ and performs no minimization, satisfies for
every $T \geq 2$, every sequence $x_1, \dots, x_T$ and every $u \in \Delta$
$$ \mathrm{Reg}_T(u) \leq \big( \lambda d + (3\mu + 3)(d-1) \big) \log T + (d-1)\big( (4\mu + 6) \log d + 4 \big) + 2 . $$
It stores at most $M_{\rm cap} + 1$ rows at any time, with
$M_{\rm cap} \leq 9 \cdot 10^5 (d-1)^4$, and its state consists of at most
$(M_{\rm cap} + 1)\, d + 3d^2 + 4d + 2$ real numbers, to which the
computations add a working memory of $O(d^2 + M_{\rm cap})$ numbers. In
each round it performs at most $M_{\rm cap} + 4$ operations (I), (P) or (R)
(one insertion, at most one eviction and at most $M_{\rm cap} + 2$ common
restarts), each followed by $12$ steps \eqref{gstep}, and it determines at
most $M_{\rm cap} + 2$ largest admissible sets. A step \eqref{gstep} takes
$O(M_{\rm cap} d^2 + d^3)$ arithmetic operations and comparisons and at
most $2 M_{\rm cap} + 2$ evaluations of a logarithm or an exponential. The
number of operations of a round is therefore bounded by a polynomial in
$d$, whatever $T$: for the program of Section \ref{sec:machine}, a round
takes at most $2 \cdot 10^{19} (d-1)^{14}$ arithmetic operations and
comparisons, and the first $N$ rounds together at most
$5 \cdot 10^{13} (d-1)^{10} N$; for the program of that section which
never divides by zero, these two numbers are multiplied by five.
\end{theorem}

\emph{Constants.} With \eqref{params} and \eqref{Nparams} one finds
$\hat\gamma < 0.00404$, $\hat\epsilon < \tilde\epsilon < 0.00195$,
$\sigma_{\max} < 0.00511$, $s_1 > 0.726$, $c_\sigma < 2.486$,
$c_\sigma \sigma_{\max} < 0.0127$, $D_R < 0.0224$,
$\tau_{\rm st} < 0.00955$, $\bar c_x < 0.0048$, $\bar\kappa_1 < 1.051$,
$\bar\kappa_1\mu\tau_{\rm st} < 0.0201$, $\iota < 0.01346$ and
$\hat\kappa_P < 1.0736$. For the value \eqref{Nparams} of
$\vartheta$, $(d-1)\log\frac1\vartheta \leq \frac13$ and
$c_R (d-1) \leq \frac13\mu + \frac{\mu^2}{\lambda - 2\mu} < 0.69$, so that
$B_R < 0.7$; the number $\hat X_R$ of \eqref{Rv-disp} is less than $0.12$. The
proof uses the following facts, which the script
\texttt{an\_constants.py} checks for $2 \leq d \leq 2000$ and for a few
larger values:
\begin{align}
 & \text{the hypotheses \eqref{RH1}}, \qquad \tilde\epsilon \leq \epsilon_0, \qquad (1 + \tilde\epsilon)\, c_0 < c, \label{NH1} \\
 & 2\hat g + \bar D \leq g_{\max}, \qquad \hat\gamma\,( 2\hat g + \bar D ) \leq \hat g, \qquad 2\hat\gamma \leq 1, \qquad \alpha + \iota\, c_\sigma \leq s_1, \label{NH2} \\
 & e_1' + \tfrac32\tilde\epsilon \leq e_1 < \frac1\eta, \qquad c_f > 0, \qquad a_0 \leq \tfrac12, \qquad (c_0 - 1) + \frac{\epsilon_E}{1 - \sqrt\vartheta} = e_1', \label{NH3} \\
 & c_1 \eta E_1 = B_R + (d-1)\log\frac1\vartheta, \qquad E_1 \geq 2, \notag \\
 & \max\Big( X_0, \hat X_R, \frac{8(\bar\kappa_1 - 1)\mu\tau_{\rm st}}{\eta} \Big)^{1/2} + 2\Big( \frac{2\hat g}{\eta} \Big)^{1/2} + \frac{1}{100} \leq \frac35, \label{NH4} \\
 & \tau_{\rm st} \leq \tfrac14, \qquad 6\mu + 3\bar c_x \leq \lambda, \qquad \frac{2\tau_{\rm st}\hat g}{\eta_1} \leq 10^{-4}, \notag \\
 & \frac{\hat\kappa_P\, \mu\, (d-1)}{M_{\rm cap}} \leq \log(1 + \tau_0'), \qquad \tau_0' \leq s_{\rm lin} . \label{NH5}
\end{align}
Most of these facts are inequalities between constants or hold by
definition. Those that depend on $d$ hold for every $d \geq 2$: we have
seen $B_R < 0.7$; next $(1-\vartheta)^2/\vartheta \leq \frac{1}{12}$ gives
$\hat X_R < 0.12 < X_0$; since $E_\vartheta(a_0) < a_0$ and
$\vartheta \geq \frac34$ we have $c_1 < \frac27 a_0$, and
$B_R + (d-1)\log\frac1\vartheta \geq (\mu+1)(d-1)(1-\vartheta) = \frac{\mu+1}{4}$,
so that $E_1 > 7(\mu+1)/(8 a_0 \eta) > 97$; finally
$\tau_0 < \epsilon_E^2/(4E_1) \leq \big( \tfrac{19}{50} \big)^2 \big( 1 - \tfrac{\sqrt3}{2} \big)^2/(4 \cdot 97) < 7 \cdot 10^{-6}$,
hence $\tau_0' < s_{\rm lin}$.
As in Section \ref{sec:store} one also checks that, for all $d \geq 2$,
$E_1 \leq 201\,(d-1)$, $1/\tau_0 \leq 4.1 \cdot 10^5 (d-1)^3$ and
$M_{\rm cap} \leq 9 \cdot 10^5 (d-1)^4$: here $x = 1 - \vartheta = \frac{1}{4(d-1)}$,
$B_R + (d-1)\log\frac1\vartheta < 0.688 + \frac13 < 1.03$ (because
$c_R(d-1) < 0.6872$ and $\hat g + \iota D_R < 0.0006$),
$c_1 \geq a_0 x/(4(2a_0 + \frac14))$,
$\epsilon_E \geq \frac{19}{100} x$,
$(2\sqrt{E_1} + 2)^2 + 2 \leq 924\,(d-1)$, $\log(1+\tau_0') \geq \tau_0$ and
$\hat\kappa_P\, \mu < 2.15$. The script gives
$E_1 \leq 142\,(d-1)$, $1/\tau_0 \leq 2.6 \cdot 10^5 (d-1)^3$ and
$M_{\rm cap} \leq 5.6 \cdot 10^5 (d-1)^4$ for the values of $d$ it tests.

\subsection{Proof of Theorem \ref{thm:nomin}}
The \emph{visited points} are now the initial point and the values of $v$
after each operation, that is, after the $k$ steps that follow it if it is
(I), (P) or (R); periods are defined as in Section \ref{sec:store}. At any
moment we write $\cC$ for the current configuration, $w = w(\cC)$ for its minimizer, which the algorithm does not
compute, and $g = F(v) - \Psi(\cC)$ for the gap of the current point.

\begin{lemma}[Gaps]\label{lem:gaps}
Whenever an operation is performed, and at the end of every round, the gap
of the current point is at most $\hat g$. Moreover, let $g_t$ be the gap at
the moment of the play of round $t$ and $\sigma_t$ the leverage of Lemma
\ref{lem:insertv} in round $t$, let $n_R$ be the number of common restarts
performed during the first $n$ rounds, and $D_P$ the sum over the evictions
of these rounds of the numbers $\kappa_1\mu\tau$ of \eqref{Pv-gap}. Then
\begin{equation}\label{gapsum}
 \sum_{t \leq n} g_t \leq \frac{\hat\gamma}{1 - 2\hat\gamma} \Big( c_\sigma \sum_{t < n} \sigma_t + D_R\, n_R + D_P \Big) .
\end{equation}
\end{lemma}

\begin{proof}
Initially $v = \frac1d\one$ is the minimizer and the gap is $0$. Suppose
that an operation is performed at a point $v$ of gap $g \leq \hat g$. A
folding does not move the point; it does not change the value of $F$ at
$v$, because the folded rows have $m_s(v) \leq c_0 < c$, and
$\varphi = h$, $\kappa = 1$ on $(0, c]$; and it does not change $\Psi$, by
Lemma \ref{lem:general}(iv), because
$m_s(w) \leq (1+\tilde\epsilon)\, c_0 < c$ for the folded rows by Lemma
\ref{lem:near}(a) and \eqref{NH1}. So the gap is unchanged. After (I), (R)
or (P), and before the steps, the gap for the new configuration is at most
$2g + D$, where $D$ is $c_\sigma\sigma$, $D_R$ or $\kappa_1\mu\tau$
respectively, by \eqref{insertgap}, \eqref{Rv-gap} and \eqref{Pv-gap}. In
the last case $\tau = k_s(w)\ell_{y_s}(w) \leq \tau_{\rm st}$ by Lemma
\ref{lem:general}(i) and Lemma \ref{lem:scalar}(e), so that
$\kappa_1 \leq \bar\kappa_1$ and the hypotheses of Lemma
\ref{lem:reducev}(P) hold by \eqref{NH5}; if $m_s(v) \leq c_0$ the row is
first turned into a soft row with $\varphi$ and weight $1$, which changes
neither $F(v)$ nor $\Psi$, as for a folding. In all cases
$2g + D \leq 2\hat g + \bar D \leq g_{\max}$ by \eqref{NH2}, so Lemma
\ref{lem:step} applies to each of the $k$ steps, the gaps being
decreasing, and the gap after the steps is at most
$\hat\gamma\,(2g + D) \leq \hat\gamma (2\hat g + \bar D) \leq \hat g$. This proves
the first claim by induction.

Consider round $t$, and let $D_1 = c_\sigma\sigma_t, D_2, \dots, D_r$ be the
numbers $D$ of its operations other than foldings, in order. If $h_j$ is
the gap after the $j$-th of them and its steps, then
$h_1 \leq \hat\gamma(2 g_t + D_1)$ and
$h_j \leq \hat\gamma(2 h_{j-1} + D_j) \leq h_{j-1} + \hat\gamma D_j$, because
$2\hat\gamma \leq 1$. Hence
$g_{t+1} = h_r \leq 2\hat\gamma g_t + \hat\gamma \sum_{j \leq r} D_j$. Summing over
$t < n$, with $g_1 = 0$, gives
$(1 - 2\hat\gamma) \sum_{t \leq n} g_t \leq \hat\gamma ( c_\sigma \sum_{t<n}\sigma_t + D_R n_R + D_P )$.
\end{proof}

\begin{lemma}[A period]\label{lem:periodN}
Lemma \ref{lem:levR} holds for Algorithm $\hat{\mathrm R}$, and Lemma
\ref{lem:periodR} holds with the following changes: in (a), the first
visited point $v'$ of a period satisfies
$Q(v') = (v' - p)^\top C_p (v'-p) \leq \frac{9}{25} < E_1$; and in (b) and
(c) the visited points are those of Algorithm $\hat{\mathrm R}$, and
$\epsilon_E$, $\tau_0$, $E_1$ are those of \eqref{Nconst2}.
\end{lemma}

\begin{proof}
The proof of Lemma \ref{lem:levR} does not involve the points. In the
proofs of Lemmas \ref{lem:periodR} and \ref{lem:validR} the points enter in
two ways. First, through the quantities that the algorithm evaluates: the
energy that decides a common restart, the ratios of \eqref{admissibleR},
and the ratio $z_f$ and the centre of an evicted row. Algorithm
$\hat{\mathrm R}$ evaluates all of them at its current point $v$, which is
the visited point; hence \eqref{noRestart}, the third fact of the proof of
Lemma \ref{lem:periodR}, and the inequalities $z_f \leq c_0$ for a row that
becomes soft and $z_f > c_0$ for a line hold as they stand. Second,
through the two estimates that used a minimizer, namely (a) and the bound
\eqref{stepE} on a step; we show that both hold with
$\frac{9}{25}$ in place of $X_R$ and of $\frac14$. Then \eqref{Qbound}
holds as before: its proof uses a step of length at most $\frac35$ in place
of $\frac12$, and $\sqrt{E_1 + 1} + \frac35 \leq \sqrt{E_1} + 1$ because
$E_1 \geq 2$; and the proofs of (b) and (c) are unchanged.

Consider an operation (I), (P) or (R), performed at a visited point $v$,
let $w$ and $w'$ be the minimizers of the configurations before and after
it, $C'$ the matrix $C$ after it, and $v'$ the point after the steps. By
Lemma \ref{lem:gaps} the gaps of $v$ and of $v'$ are at most $\hat g$, so
that Lemma \ref{lem:near}(b) gives
$(v'-w')^\top C'(v'-w') \leq 2\hat g/\eta$ and
$(v - w)^\top C (v-w) \leq 2\hat g/\eta$. The matrix $C'$ is $C$ for (I)
and when (P) creates a line, it is $\vartheta C$ for (R), and it is
$C + \varrho\, y_s y_s^\top$ when (P) creates a soft row. In this last case
$m_s(w) < c$, so that $k_s(w) = 1$ and
$\ell_{y_s}(w) = \tau \leq \tau_{\rm st}$, and by the Cauchy-Schwarz
inequality and \eqref{NH5}
$\ip{y_s}{v - w}^2 \leq \ell_{y_s}(w) X_w(v-w) \leq 2\tau_{\rm st}\hat g/\eta_1 \leq 10^{-4}$.
Hence in all cases
$((v-w)^\top C'(v-w))^{1/2} \leq (2\hat g/\eta)^{1/2} + \frac{1}{100}$.
Finally $(w'-w)^\top C'(w'-w)$ is at most $X_0$ for (I), by
\eqref{insert-disp}, at most $\hat X_R$ for (R), by \eqref{Rv-disp}, and at most
$8(\bar\kappa_1 - 1)\mu\tau_{\rm st}/\eta$ for (P), by \eqref{Pv-gap}. By the
triangle inequality for the seminorm of $C'$ and by \eqref{NH4},
$$ \big( (v'-v)^\top C' (v'-v) \big)^{1/2} \leq \Big( \frac{2\hat g}{\eta} \Big)^{1/2} + \max\Big( X_0, \hat X_R, \frac{8(\bar\kappa_1 - 1)\mu\tau_{\rm st}}{\eta} \Big)^{1/2} + \Big( \frac{2\hat g}{\eta} \Big)^{1/2} + \frac{1}{100} \leq \frac35 . $$
For (I) and (P) this is \eqref{stepE} with $\frac{9}{25}$. For (R) we have
$v = p$ and $C' = C_p$, and this is (a).
\end{proof}

\begin{lemma}[Validity]\label{lem:validN}
Let $v$ be a visited point of Algorithm $\hat{\mathrm R}$, $\cC$ the
configuration at that moment and $w = w(\cC)$; by Lemma \ref{lem:gaps} the
gap of $v$ is at most $\hat g$.
\begin{itemize}
\item[(a)] Every soft row has an effective drift in
$(-e_0 + \frac{1}{50}, e_1']$ at $m_s(v)$ and in $(-e_0, e_1]$ at
$m_s(w)$. Hence at $w$ its slope lies in
$[-(1+\eta e_0), -(1 - \eta e_1)]$, its slack satisfies \eqref{bank2}, and
$\varpi_s m_s(w)^2 \leq (1+e_1)^2$.
\item[(b)] Every line has a slope in $[-1, 0)$ and a slack at least
$s_{\rm lin}$.
\end{itemize}
\end{lemma}

\begin{proof}
(a) The proof of Lemma \ref{lem:validR}(a), with Lemma \ref{lem:periodN} in
place of Lemma \ref{lem:periodR}, gives at the point $v$: the ratio $z_f$
at which the row became soft is in $(0, c_0]$, the effective drift
$\hat e_v$ at $m_s(v)$ satisfies
$|\hat e_v - (z_f - 1)| \leq \epsilon_E/(1-\sqrt\vartheta) = e_1' - (c_0 - 1)$,
and $\varpi_s^{1/2} m_s(v) \leq 1 + e_1'$. Hence
$-1 - e_1' + (c_0 - 1) < \hat e_v \leq e_1'$, and
$-1 - e_1' + (c_0-1) = -e_0 + \frac1{50}$. The quadratic of the row has the
curvature $\eta\varpi_s$, so the effective drift at $m_s(w)$ is
$\hat e_v + \varpi_s (m_s(w) - m_s(v))$, and by Lemma \ref{lem:near}(a)
$\varpi_s |m_s(w) - m_s(v)| \leq \tilde\epsilon\, \varpi_s m_s(v) \leq \tilde\epsilon (1 + e_1') \leq \frac32\tilde\epsilon$.
By \eqref{NH3}, $\frac32\tilde\epsilon \leq e_1 - e_1' = \frac{1}{50}$, so
the effective drift at $m_s(w)$ lies in $(-e_0, e_1]$.
Lemma \ref{lem:bank2} applies at $m_s(w)$, the ratios of the restarts being
those at the points where the algorithm performed them. Finally
$\varpi_s^{1/2} m_s(w) \leq (1+\tilde\epsilon)(1 + e_1') \leq 1 + e_1$.

(b) The proof of Lemma \ref{lem:validR}(b) applies: a line is the tangent
line of $h$ at a ratio $z_f = m_s(v) > c_0$.
\end{proof}

\begin{lemma}[The ledger]\label{lem:ledgerN}
Consider the configuration $\cC$ of Algorithm $\hat{\mathrm R}$ at the end
of a round, after $n$ rounds, and let $w = w(\cC)$,
$K_n = \sum_{t \leq n} \ell_t(w_t)$ the cumulative loss of the points
played, $M$ the current matrix and $M_0 = \varsigma I$. Then
\begin{equation}\label{ledgerN}
 \Psi(\cC) + \sum_{s \text{ soft or line}} f_s(w) \ \geq\ \Psi_0 + K_n - \log\frac{\det M}{\det M_0} ,
\end{equation}
and $\Psi(\cC) \geq K_n - 2n$.
\end{lemma}

\begin{proof}
\emph{Costs.} We follow the potential $\Psi$ of the successive
configurations. By Lemma \ref{lem:gaps} every operation is performed at a
point of gap at most $\hat g$. In round $t$ the insertion increases $\Psi$
by at least
$\ell_t(w_t) - \sqrt{2\sigma_t g_t/\eta_1} + (1-\rho)\mu\log(1+\sigma_t)$, by
\eqref{insertv}. A folding does not change it. A common restart decreases
it by at most $c_R(d-1) + \hat g$, by \eqref{Rv-cost} and
$(1-\vartheta)/\vartheta \leq 1$. For an eviction, let
$\tau = k_s(w)\ell_{y_s}(w)$ and $\tau_v = k_s(v)\ell_{y_s}(v)$ for the
evicted row. As in the proof of Lemma \ref{lem:ledger},
$\tau_v < (d-1)/M_{\rm cap}$, the sum of the numbers $k_{s'}(v)\ell_{y_{s'}}(v)$
over the stored rows being at most $d-1$; by Lemma \ref{lem:near}(c),
$\tau \leq (1+\hat\epsilon)^2(1+\tilde\epsilon)^2 \tau_v$; and
$\tau \leq \tau_{\rm st} \leq \frac14$ as in the proof of Lemma
\ref{lem:gaps}. If $m_s(v) \leq c_0$ the row is first turned into a soft
row with $\varphi$ and weight $1$, which changes nothing because
$m_s(w) < c$; then Lemma \ref{lem:reducev}(P) applies. If $m_s(v) > c_0$ it
applies directly. In both cases the decrease is at most
$\kappa_1\mu\tau \leq \bar\kappa_1\mu\tau$, as $\kappa_1$ increases with
$\tau$.

\emph{The inexact plays.} Since
$\sqrt{2\sigma g/\eta_1} \leq \alpha\sigma + g/(2\eta_1\alpha)$ and
$(1-\rho)\mu\log(1+\sigma) \geq s_1\sigma$ for $\sigma \leq \sigma_{\max}$,
Lemma \ref{lem:gaps} and \eqref{NH2} give
$$ \sum_{t \leq n} \Big( \sqrt{2\sigma_t g_t/\eta_1} - (1-\rho)\mu\log(1+\sigma_t) \Big)
 \leq (\alpha + \iota c_\sigma - s_1) \sum_{t \leq n} \sigma_t + \iota\,( D_R n_R + D_P ) \leq \iota\,( D_R n_R + D_P ) , $$
where $D_P$ is at most the sum of the numbers $\bar\kappa_1\mu\tau$ over
the evictions. Altogether, with $n_P$ and $n_L$ the numbers of evictions
that created a soft row and a line,
\begin{align*}
 \Psi(\cC) &\geq \Psi_0 + K_n - n_R \big( c_R(d-1) + \hat g + \iota D_R \big) - \sum_{\text{evictions}} (1+\iota)\, \bar\kappa_1\mu\tau \\
 &\geq \Psi_0 + K_n - n_R B_R - (n_P + n_L) \log(1 + \tau_0') ,
\end{align*}
because $(1+\iota)\bar\kappa_1\mu\tau \leq \hat\kappa_P\mu\tau_v < \hat\kappa_P\mu(d-1)/M_{\rm cap} \leq \log(1+\tau_0')$
by \eqref{NH5}.

\emph{Slacks and determinant.} By Lemma \ref{lem:validN} the slacks at $w$
satisfy \eqref{bank2}, and the grouping by restart of the proof of Lemma
\ref{lem:ledger} applies, the energies $Q \geq E_1$ being those computed by
the algorithm at the points where it performed the restarts. Thus the
slack of the soft rows is at least
$c_1\eta E_1 n_R = n_R ( B_R + (d-1)\log\frac1\vartheta )$, that of the
lines at least $n_L s_{\rm lin} \geq n_L\log(1+\tau_0')$, and
$n_P\log(1+\tau_0') \leq \log(\det M/\det M_0) + n_R(d-1)\log\frac1\vartheta$
as before. Adding these estimates gives \eqref{ledgerN}. The last claim
follows from $n_R \leq 2n$, $n_P + n_L \leq n$, $B_R < 0.7$ and
$\Psi_0 > 0$.
\end{proof}

\begin{lemma}[The minimizer stays inside]\label{lem:insideN}
At the end of a round, after $n$ rounds, the minimizer $w$ of the current
configuration satisfies $\min_i w_i \geq 1/(d(n + d^2 + 8))$, and the
current point satisfies $v_i \geq (1 - \hat\epsilon) w_i$ for all $i$.
\end{lemma}

\begin{proof}
The proof of Lemma \ref{lem:insideR} applies to $w$, with Lemmas
\ref{lem:validN} and \ref{lem:ledgerN} in place of Lemmas \ref{lem:validR}
and \ref{lem:ledger}; the constant $4.2$ is replaced by $2$, which only
improves the inequality. The second claim is Lemma \ref{lem:near}(a).
\end{proof}

\begin{proof}[Proof of Theorem \ref{thm:nomin}]
Let $\cC$ be the configuration after round $T$ and $w = w(\cC)$. The rows
are $y_s = x_s/a_s$ with $a_s = \ip{x_s}{w_s}$, where $w_s$ is the point
played in round $s$, so that $K = -\sum_s \log a_s = K_T$ is the cumulative
loss of the algorithm and Lemma \ref{lem:general}(v) applies, its
hypotheses on the slopes being given by Lemma \ref{lem:validN}. With Lemma
\ref{lem:ledgerN},
$$ K_T \leq L_T(\bar u) + \lambda R(\bar u) + \mu V(\bar u) - \Psi_0 + \log\frac{\det M}{\det M_0} , $$
and the rest of the proof of Theorem \ref{thm:store} applies without
change: it uses only the bound of Lemma \ref{lem:insideN} on the minimizer
$w$, the inequality $k_s(w) m_s(w)^2 \leq \frac94$ and the normalization
$\max_i x_s(i) = 1$, and none of them depends on the anchors $a_s$.

\emph{Memory and operations.} The state is that of Algorithm R, and the
point $v$; a step, or the search for the largest admissible set, uses in
addition a few matrices of size $d$ and one number per stored row. A step
\eqref{gstep} requires the ratios $m_s(v)$ of the stored rows, the numbers $h_s'$, $\kappa$, $\kappa'$ at these ratios (at most one
logarithm and one exponential per stored row), the matrix $N(v)$, the
solution of linear systems with this matrix of size $d-1$, and the
leverages $\ell_{y_s}(v)$ of the stored rows for the gradient of $V$:
$O(M_{\rm cap} d^2 + d^3)$ arithmetic operations. The largest admissible
set is found by at most $M_{\rm cap} + 1$ removals, each of which
recomputes the quadratic forms of \eqref{admissibleR}. In a round there
are one insertion; at most one eviction, because at most $M_{\rm cap} + 1$
rows are stored after the insertion; at most $M_{\rm cap} + 1$ foldings and
evictions altogether, since each of them removes a stored row; and at most
one common restart after each of these operations, hence at most
$M_{\rm cap} + 2$. This gives the counts of the theorem, and a
number of operations per round which is $O(M_{\rm cap}^3 d^2 + M_{\rm cap}^2 d^3)$,
independent of $T$. Over $n$ rounds there are at most $n$ foldings or
evictions and $2n$ restarts, so that the total number of operations is
$O\big( n\, (M_{\rm cap}^2 d^2 + M_{\rm cap} d^3) \big)$. These counts are
proved formally, with explicit constants, for a program that runs on a
machine with real registers (Section \ref{sec:machine}).
\end{proof}

\begin{remark}[What the steps do in practice]\label{rem:steps}
The factor $\hat q < 0.6317$ of Lemma \ref{lem:step} is a worst case. In all
the tests of Section \ref{sec:num} a step divides the gap by more than
$4$, because $N(v)$ is close to the second derivative of $F$, and after
the twelve steps the gap is at the level of the rounding errors. The
number $k = 12$ and the bound $\hat g$ were chosen so that the hypotheses
\eqref{NH2} hold with the constants of the note, not for efficiency.
\end{remark}

\begin{remark}[What remains]\label{rem:remains}
Theorem \ref{thm:nomin} gives the optimal order $d\log T$ of the regret
with a memory and a number of operations per round that depend on $d$
only. Its constants are far from usable: the cap on the number of stored
rows is about $5.5 \cdot 10^5$ for $d = 2$ and grows like $(d-1)^4$, the
number of operations of a round is bounded by a multiple of $d^{14}$ only,
and the coefficient of $\log T$ in the regret is
$\lambda d + (3\mu+3)(d-1) < 209\, d$, against
$\frac{d-1}{2}$ for the universal portfolio with the Dirichlet
$(\frac12, \dots, \frac12)$ prior \cite{CO96}, and $d - 1$ with the uniform
prior of \cite{Cov91}, by \cite[Theorem 1]{CO96}. Section
\ref{v:sec:variants} gives a variant that stores a number of rows of the
order of $d^2$ and whose rounds take $O(d^5)$ operations, and Section
\ref{v:sec:bounded} a variant that stores a row only for a round with an
extreme return; their constants are still large. Whether the same can be
done with constants of a reasonable size, or with a number of stored rows of
the order of $d$, is open; so is the question of a regret
$(1 + o(1)) \frac{d-1}{2} \log T$ at this cost. Finally the operations
are exact operations on real numbers, including logarithms and
exponentials, and the memory is counted in real numbers; the effect of
rounding is not analysed.
\end{remark}

\section{Formal verification}\label{sec:lean}
Theorem \ref{thm:nomin} has been checked with the proof assistant Lean 4
(version 4.36.0) and its library Mathlib: its regret bound, its bound on
the stored rows, its counts of the operations (I), (P), (R) and of the
steps of a round, and its bounds on the memory and on the number of
arithmetic operations of a round, which are proved for one program that
runs on a machine with real registers defined in the development, and for
a second program, obtained from the first by testing every divisor and
every argument of a logarithm, which never divides by zero. The
regret bound of Algorithm A (Theorem \ref{thm:regret-intro}) has been
checked as well. This section says what was checked, and what was not. The
files are in the folder \texttt{lean} that accompanies this note. The two
variants of Sections \ref{v:sec:variants} and \ref{v:sec:bounded} have
their own developments in the same folder, described in Section
\ref{v:sec:lean}: their regret bounds and their bounds on the stored rows
are checked, and the machine of Section \ref{sec:machine} is not adapted to
them.

\subsection{The statements}
The development writes $d = n + 1$ and numbers the rounds from $0$. It
defines a state, whose content is described below, a function that maps a
state and a vector of returns to the next state, and the function
\texttt{playR} that maps a sequence $x = (x_0, x_1, \dots)$ and a round $t$ to
the current point of the state reached after the rounds $0, \dots, t-1$.
The definition does not refer to a horizon, and the theorem
\texttt{playR\_congr} states that $\texttt{playR}\; x\; t$ depends on
$x_0, \dots, x_{t-1}$ only.

The theorem \texttt{regret\_Rhat\_finite} is the following statement. Let
$n \geq 1$ and $T \geq 2$, let $x_0, \dots, x_{T-1}$ be non-zero vectors of
$\R^{n+1}$ with non-negative entries, and let
$u \in \Delta$ be such that $\ip{x_t}{u} > 0$ for all $t < T$. Then, with
$w_t \coloneqq \texttt{playR}\; x\; t$,
$$ \sum_{t < T} -\log \ip{x_t}{w_t} \ - \sum_{t < T} -\log \ip{x_t}{u}
 \ \leq\ \big( 200\,(n+1) + 9\,n \big) \log T + n \big( 14 \log (n+1) + 4 \big) + 2 . $$
This is the regret bound of Theorem \ref{thm:nomin} with the values
\eqref{params} of $\lambda$ and $\mu$; the same statement with the letters
$\lambda$ and $\mu$ in place of the numbers, for an infinite sequence, is
the theorem \texttt{regret\_Rhat}. The condition on $u$ excludes the
comparators of infinite loss, for which there is nothing to prove. The
theorem \texttt{playR\_mem} states that every $w_t$ lies in the open
simplex, so that the losses of the algorithm are finite.

The state (structure \texttt{AState}) consists of the stored rows, each
with the number of its round, of an $n \times n$ matrix, of two vectors of
$\R^n$, of a number, of the current point and of the number of rounds
played. The theorem \texttt{stateR\_card} states that at most $M_{\rm cap}$
rows are stored at the end of every round, with the value \eqref{Nconst2} of
$M_{\rm cap}$; the theorem \texttt{stateR\_ins\_card} that at most
$M_{\rm cap} + 1$ rows are stored right after the insertion of a round,
after which the loop only removes rows; and the theorem \texttt{McapP\_le}
that $M_{\rm cap} \leq 9 \cdot 10^5\, (d-1)^4$.

The theorem \texttt{stateR\_roundOps} states that a round performs, after
its insertion, at most one eviction, at most $M_{\rm cap} + 1$ foldings and
evictions altogether and at most $M_{\rm cap} + 2$ common restarts, and
that its loop makes at most $M_{\rm cap} + 2$ turns, each of which
determines one largest admissible set. The theorem
\texttt{stateR\_roundSteps} states that a round makes at most
$12\,(M_{\rm cap} + 4)$ steps \eqref{gstep}. The numbers of evictions,
foldings, common restarts and turns are returned by a copy of the loop that
counts them, and the theorem \texttt{loopC\_fst} states that this copy
computes the same state; the number of steps is twelve times the number of
insertions, evictions and common restarts, because each of these operations
ends with twelve steps and no other step is made. These are the counts of
Theorem \ref{thm:nomin}. Finally the theorem \texttt{PSD.removals\_st}
states that successive removals determine the largest admissible set:
starting from the set of all the stored rows and removing, as long as there
is one, a row that violates \eqref{admissibleR} written for the current
set, one obtains the largest admissible set after at most as many removals
as there are stored rows. The theorem holds when the matrix $C$ of the
state is symmetric and positive semidefinite, which is the case along the
run (theorem \texttt{stateR\_PSD}).

For Algorithm A the theorem \texttt{regret\_A} is the bound of Theorem
\ref{thm:regret-intro}, with exact minimizers.

\subsection{The machine and the cost of a round}\label{sec:machine}
In this section $n$ denotes $d - 1$, as in the development. Its file
\texttt{Machine/Model.lean} defines a model of computation. The machine has
finitely many registers, each
of which holds an exact real number. An instruction loads a constant into a
register, copies a register into another, or applies one of the operations
$+$, $-$, $\times$, $/$, opposite, logarithm, exponential to the contents
of registers and writes the result into a register. A program is a finite
tree: it stops with a result, or it executes an instruction and goes on, or
it compares the contents of two registers and goes on according to the
answer. A program has no other access to the registers, so that every
dependence of a computation on real numbers goes through instructions and
comparisons. The cost of a run is the number of instructions and
comparisons on the branch that it follows, each of them counting for one,
and the logarithms and exponentials among them are also counted
separately. This is the model of computation trees \cite{BO83}, with the
logarithm and the exponential among the operations. In such a program the
loops are unrolled, and what a program with loops would keep in integer
variables, such as the slots that are occupied, the rows that are still
candidates or the counters of the loops, is the position reached in the
tree, which the answers to the comparisons determine. The size of the tree
is not bounded here, and following the tree is not counted: this
bookkeeping is elementary, but no theorem of the development bounds it. Division and logarithm are the total functions of Lean, with
$x/0 = 0$, $\log 0 = 0$ and $\log x = \log |x|$ for $x < 0$. The statements
do not rest on this convention. The file \texttt{Machine/Strict.lean}
defines, for every program, the program in which each division is preceded
by a test of its divisor and each logarithm by a test of its argument, on a
machine with two more registers. It proves that this guarded program
computes the same results, executes at most five times as many
instructions and comparisons and no more logarithms and exponentials, and
never divides by zero nor takes the logarithm of a number that is not
positive, whatever the registers contain (theorem \texttt{guard\_spec}).
The end of this section states the main theorem for the guarded program.

The registers (file \texttt{Machine/Addr.lean}) depend on $d$ and on a
number $K$ of slots for stored rows, and between two rounds the machine
keeps nothing but its registers. The state of the algorithm occupies $K d + d^2 + d$ of them: $K$
rows of $d$ numbers, the matrix $C$, the two vectors, the number $q_c$ and
the current point. For each slot one more register holds the number of the
round of the row that the slot holds, or $-1$ if the slot is free, and one
register holds the number of rounds played; these $K + 1$ registers hold
integers at most equal to the number of rounds played, and the bounds below
are on the number of registers, not on a number of bits. Altogether
$K(d+1) + d^2 + d + 1$ registers are kept from one round to the next
(theorem \texttt{card\_kept}). The return vector of the round occupies $d$
registers and the working memory $4K + 2(d-1)^2 + 3d + 16$ registers, so
that the machine has $K(d+5) + 3d^2 + d + 19$ registers in all (theorem
\texttt{card\_addr}). In the terms of Theorem \ref{thm:nomin}, for
$K = M_{\rm cap} + 1$ the registers of the state are fewer than the
$(M_{\rm cap} + 1)\, d + 3d^2 + 4d + 2$ numbers of its statement, and the
other registers, among which the $K + 1$ registers of the rounds, are
$O(d^2 + M_{\rm cap})$ in number. Before the first round all the registers hold zero,
except those of the current point, which hold $1/d$, and those of the
rounds, which hold $-1$; at the start of a round its return vector is
placed in its $d$ registers; and the point played is read in the registers
of the current point. These transfers are not counted.

The machine runs one program, the same in every round. This program,
\texttt{pRoundU} in the file \texttt{Machine/Progs.lean}, depends on $d$
and $K$ only, and so do the constants that it loads. It first finds the occupied slots, by
comparing the register of the round of each slot with zero; it records the
round of the new row and counts the round; it then follows Section
\ref{sec:nomin}, with the insertion and twelve steps \eqref{gstep}, then
the loop of step 2; and it finally marks the slots that the round has
freed. A step computes the ratios of the stored rows, their weights, the
matrix $N(v)$, its inverse, the leverages, the gradient and the new point.
The inverse of a positive definite matrix is computed by conjugate
directions (theorem \texttt{conjInv\_eq\_inv}), with at most
$12 n^3 + 10 n^2 + 2n$ instructions (theorem \texttt{inv\_spec}); the
largest admissible set is determined by successive removals; and the
evicted row is found by one scan of the scores, in which equal scores are
separated by a comparison of the registers of the rounds.

The theorem \texttt{mrun\_spec} states that, when $K > M_{\rm cap}$, the
registers hold the state of Algorithm $\hat{\mathrm R}$ after every round:
the registers of the rounds say which slots hold a row and of which round,
and the function \texttt{dec} then reads the state in the registers of the
state, without any computation (by the theorem \texttt{dec\_congr} it
depends on these registers only). The step from one round to the next is
the theorem \texttt{roundU\_sat}, which holds whatever the working
registers contain. Hence the registers of the current point hold the point
played by the algorithm (theorem \texttt{mplay\_eq}), and the regret bound
displayed above holds for the points played by the machine (theorem
\texttt{regret\_machine}).

The theorem \texttt{machine\_Rhat} gathers the statements for
$K = M_{\rm cap} + 1 \leq 900001\, n^4$. Let $n \geq 1$ and $T \geq 2$, and
let $x_0, \dots, x_{T-1}$ and $u$ be as above. Then the points held by the
machine are portfolios with positive entries (theorem \texttt{mplay\_mem})
and satisfy the regret bound displayed above; each of the rounds
$0, \dots, T-1$ executes at most $2 \cdot 10^{19}\, n^{14}$ instructions
and comparisons, among which at most $5 \cdot 10^{13}\, n^{8}$ logarithms
and exponentials; these $T$ rounds together execute at most
$5 \cdot 10^{13}\, n^{10}\, T$ instructions and comparisons; and the
machine has at most $7 \cdot 10^{6}\, n^{5}$ registers. The bounds on a
round, on the average of a round and on the number of registers depend on
$d$ only. The theorems \texttt{mcost\_le} and \texttt{mcost\_sum\_le} give
the bounds before this simplification. A round executes at most
$$ c_{\rm wrap} + (8n + 10) + 12\, c_{\rm step}(M_{\rm cap} + 1) + (M_{\rm cap} + 2)\, c_{\rm turn}(M_{\rm cap} + 1) $$
instructions and comparisons. Here
$c_{\rm wrap} = (K + 2) + 6 + 2\,(M_{\rm cap} + 1)$ counts the search for
the occupied slots, the recording of the round and the marks of the freed
slots;
$c_{\rm step}(L) = L\,(20 n^2 + 47 n + 33) + 14 n^3 + 42 n^2 + 58 n + 8$
bounds the cost of a step \eqref{gstep} with $L$ stored rows; and
$c_{\rm turn}(L)$, a polynomial of degree two in $L$ and of degree three in
$n$ whose leading terms are $18 n^2 L^2 + 12 n^3 L$ (it is written in the
file \texttt{Machine/TurnSpec.lean}), bounds the cost of a turn of the
loop. The first $T$ rounds execute at most
$T\,\big( c_{\rm wrap} + (8n + 10) + 12\, c_{\rm step}(M_{\rm cap} + 1) + 2\, c_{\rm turn}(M_{\rm cap} + 1) \big)$
of them, because their loops make at most $2T$ turns altogether (theorem
\texttt{stateR\_turns\_sum}). A step evaluates at most $2L$ logarithms and
exponentials. These are the orders
$O(M_{\rm cap}^3 d^2 + M_{\rm cap}^2 d^3)$ and
$O\big( T\, (M_{\rm cap}^2 d^2 + M_{\rm cap} d^3) \big)$ of the proof of
Theorem \ref{thm:nomin}, and its bound $2 M_{\rm cap} + 2$ on the
logarithms and exponentials of a step.

The theorem \texttt{machine\_Rhat\_strict} is the same statement for the
guarded program of a round, which the machine with two more registers runs
in every round. Under the same hypotheses, the points that this machine
holds are those of Algorithm $\hat{\mathrm R}$ (theorem
\texttt{gplay\_eq}): they are portfolios with positive entries, and they
satisfy the regret bound. On every sequence the machine never divides by
zero and never takes the logarithm of a number that is not positive
(theorem \texttt{gstrict}), so that the statement does not depend on the
meaning given to these two operations. Each of the rounds $0, \dots, T-1$
executes at most $10^{20}\, n^{14}$ instructions and comparisons, among
which at most $5 \cdot 10^{13}\, n^{8}$ logarithms and exponentials; these
$T$ rounds together execute at most $2.5 \cdot 10^{14}\, n^{10}\, T$
instructions and comparisons; and the machine has at most
$7 \cdot 10^{6}\, n^{5}$ registers. This is the statement quoted in the
introduction.

\subsection{The algorithm of the development}
The formal algorithm is Algorithm $\hat{\mathrm R}$ of Section
\ref{sec:nomin} with the parameters of Theorem \ref{thm:nomin}. Its
description differs from the one of Section \ref{sec:store} on the
following points of presentation.
\begin{itemize}
\item[1.] Vectors of the hyperplane $\ip{\one}{\cdot} = 0$ are written in
the basis $e_i - e_d$, $i < d$, and the matrices $N(v)$, $C$ and $M$ are
the matrices of the corresponding quadratic forms in this basis. The step
\eqref{gstep}, the leverages and the ratios of determinants do not depend
on the basis.
\item[2.] The polynomial of the soft rows and of the lines is kept through
the matrix $C$ and the constant part of its gradient. In place of $p$,
$C_p$ and of the three quantities of the cohort, the state keeps a vector
$q_b$ and a number $q_c$ such that the energy \eqref{energy} is
$Q(u) = \xi^\top C \xi + 2\ip{q_b}{\xi} + q_c$, where $\xi$ is the vector of
the first $d-1$ coordinates of $u$. This is the same function $Q$, because
the quadratic part of \eqref{energy} is always $C$.
\item[3.] Each stored row carries the number of its round, which keeps
equal vectors apart.
\item[4.] In step 2 of a round, the energy is not tested again right after a
common restart. The development proves that the energy is then below
$E_1$, so that the operations performed are the same; the loop then removes
a stored row at each turn, and its termination needs no argument.
\item[5.] The largest admissible set is defined as the union of the
admissible sets of stored rows, and the development proves that this union
is admissible. The evicted row is the stored row of smallest leverage,
and the one of earliest round among the rows of smallest leverage; the
proof of the regret bound only uses that its leverage is the smallest.
\item[6.] The number $a_0$ is defined as $f_0(e_1)/(\eta e_1^2)$, which is
the value of the infimum in \eqref{cfgen}, and $\varsigma = 1$.
\end{itemize}
The development contains a second description of the same run, in which
every row is kept with its quadratic and its weight and the operations of
Section \ref{sec:store} are applied row by row, and it proves that the
quantities kept in the state are, after each operation and at the end of
each round, the corresponding sums over these rows (lemmas
\texttt{Cons.ins}, \texttt{Cons.rst}, \texttt{Cons.fold},
\texttt{Cons.evict} and theorem \texttt{cons\_stateG}). As a further check of the
reading, a program that follows the description of Sections \ref{sec:store}
and \ref{sec:nomin} and a program transcribed from the formal definitions
were run side by side on 29 sequences, for $2 \leq d \leq 5$, with other
values of $E_1$, $\tau_0$ and $M_{\rm cap}$ (and, in fourteen of them, of
$\lambda$, $\mu$ or $c_0$) so that all the operations occur: they performed
the same operations and produced the same plays up to the rounding errors.
Seven errors introduced on purpose in the second program were all detected.
The programs and their output are in the folder \texttt{checks}.

\subsection{What is not formalized}
Theorem \ref{thm:store}, in which the minimizers are exact, and the
theorems of Sections \ref{sec:cert} to \ref{sec:quad} are not formalized:
after Sections \ref{sec:potential} to \ref{sec:regretA} the development
goes to Section \ref{sec:nomin} directly, with the scalar lemmas on soft
restarts of Section \ref{sec:soft} and the lemmas of Section
\ref{sec:store} in the form that Section \ref{sec:nomin} uses. The machine
computes with real numbers: a register holds an exact real number, a
logarithm or an exponential is one instruction, and the constants of the
algorithm, which depend on $d$ only, are loaded as constants. The effect of
a finite precision is not studied, here as in the rest of the note.

\subsection{The formal proof}
The formal proof follows Sections \ref{sec:potential} to
\ref{sec:regretA}, \ref{sec:store} and \ref{sec:nomin}, with the following differences of
method, so that what is checked is the statement, by a proof that is not
line by line the one written above.
\begin{itemize}
\item[1.] No derivative of $V$ is used. The derivative of $F$ at a point in
a direction is defined by its expression with the leverages, and all the
arguments go through three inequalities between the values of $F$ at two
points: \eqref{genbreg}, which follows from the inequality between the
arithmetic and the geometric means of the eigenvalues, and a lower and an
upper bound in a box around the first point, which play the role of Lemma
\ref{lem:hess}. The first-order condition at a minimizer is deduced from
the upper bound.
\item[2.] Lemma \ref{lem:step} is proved without a Lipschitz bound on the
gradient: if the step left the box of the current point, the step scaled
to the boundary of the box would contradict the upper bound.
\item[3.] In Lemma \ref{lem:reducev}(R), the bound on
$\Phi(v) - \Phi(w)$ is not obtained by integrating a gradient but from an
inequality between ratios of determinants, proved by a simultaneous
diagonalization.
\item[4.] The periods of Lemma \ref{lem:periodN} are replaced by invariants
attached to each soft row: its bank, the point at which it became soft or
at which the last common restart was performed, and the set of the soft
rows present at that moment. The invariants are proved for each operation
and then along the run.
\end{itemize}
The development has 82 files and about 27\,900 lines. Every file is
accepted by Lean, and the command \texttt{\#print axioms} shows that the
47 statements listed in the file \texttt{Verify.lean}, among which are the
theorems named above, depend only on the three axioms \texttt{propext},
\texttt{Classical.choice} and \texttt{Quot.sound} of the logic of Lean and
Mathlib. Two further checks were made. The object files of the 82 modules
were replayed through the kernel of Lean by the program
\texttt{leanchecker}. The 47 statements were then exported together
with everything they depend on, in the development and in Mathlib, and the
export, $47\,343$ declarations, was checked by \texttt{nanoda}, a type
checker for Lean 4 written independently of Lean, with no other axiom
permitted. Lean checks the proofs of the statements as they are written in
the development; that these statements and definitions are the ones of the
note is a matter of reading, for which the comparison above is meant.

\section{Numerical checks}\label{sec:num}

The statements of Sections \ref{sec:potential} to \ref{sec:soft} were
tested with programs written for this note (Python with NumPy, double
precision). They are checks, not proofs. In our programs the minimizer is
computed by Newton's method with a line search; the value of $F$ is then
minimal up to an error close to the rounding error, and the minimizer itself
is accurate to about $10^{-8}$ in relative value. The statements of Sections
\ref{sec:potential} to \ref{sec:inexact} were also tested with a second
implementation, written independently from the definitions (different basis
$A$, potential evaluated row by row), on its own configurations and
sequences; it includes the ellipsoid method of Proposition
\ref{prop:ellipsoid}, which our own programs do not use. Its results are
quoted where they add something.

\emph{Scalar facts.} The inequalities of Lemma \ref{lem:scalar} and the
inequality \eqref{scal} were evaluated on logarithmic grids (two million
points of $[10^{-9}, 10^{9}]$ for the former, $1601^2$ points of
$[10^{-4}, 10^{4}]^2$ for the latter). The smallest values found for the
quantities that must be non-negative are $0$ up to rounding, and the
constants are those quoted after \eqref{consts} and \eqref{cprime}.

\emph{Algorithm A on sequences.} With the parameters \eqref{params},
$d = 5$ and $T = 6000$, on five families of sequences (independent returns,
one winner per round with a change of law at $T/2$, a sequence that visits
the faces of the simplex, nearly uninformative rounds, and a mixture), the
identity \eqref{insert-id} holds with an error below $6 \cdot 10^{-12}$, and
the ratio of the two sides of \eqref{insert-lag}, which the lemma bounds by
$\rho < 0.6356$, never exceeds $0.39$. The regret at $T = 6000$ is
$24.5$, $320.2$, $100.5$, $57.7$ and $18.9$ respectively, far below the
bound of Theorem \ref{thm:regret-intro}, which is about $8942$ here. Up to
$1943$ rows have a ratio above $c$ at the same time, with ratios up to
$4.96$. With the small values $\lambda = 3$, $\mu = 1$, for which the
hypotheses of Lemma \ref{lem:insert} do not hold, the inequality
$\Psi^+ \geq \Psi - \log a$ was still never violated (the ratio of the lag
to the volumetric gain reaches $0.85$); this was run on the second and third
families only, with $T = 3000$, where the final regret is $-112$ and $-7$.

\emph{Random configurations.} Lemmas \ref{lem:structure}, \ref{lem:insert}
and \ref{lem:cert} hold for arbitrary rows, so they can be tested on
configurations that the algorithm would not produce. On $3300$ random
configurations (three runs of $300$, $1500$ and $1500$) with
$2 \leq d \leq 7$, up to $400$ rows, and ratios at the
minimizer ranging up to $10^{18}$: the second difference of $F$ along $6$
random chords was never negative; the identity \eqref{insert-id} holds to
$4 \cdot 10^{-14}$ in relative value; the largest ratio of the two sides of
\eqref{insert-lag} is $0.334$; the largest value of the left-hand side of
\eqref{insert-disp} is $0.034\, X_0$; and \eqref{cert} was never violated at
$11$ points $u$ per configuration. On $400$ further configurations the new
row was anchored with an error of one percent ($m_0 = 0.99$, $1.01$ or a
random value in between): the identity holds to $10^{-15}$, the largest
ratio in \eqref{insert-lag} is $0.303$ and the largest displacement is
$0.033\, X_0$.

\emph{Algorithm B.} With the parameters of Theorem \ref{thm:memory-intro}
the threshold $\tau_0$ is very small (about $7.5 \cdot 10^{-8}$ for $d = 3$
and $T = 2000$). Rows are then folded only if they are nearly identical:
with these true parameters, $1960$ of $2000$ rows are folded on returns of
the form $1 + 10^{-4} \times$ noise, and none on independent returns. To
exercise the mechanism on the five families we used artificially small
values $S^* = 4$ and $S^* = 10$, with $\tau_0$ given by \eqref{tau0}; the
restarts are then not free, but Lemma \ref{lem:folded} applies and the
equality of the plays of Algorithms A$'$ and B can be tested. With
$\lambda = 200$, $\mu = 2$, $c_0 = \frac{11}{10}$, $\varsigma = 1$, $d = 4$
and $T = 8000$, Algorithm A$'$ (run with all the rows and its own
certificate) and Algorithm B restart in exactly the same rounds on the five
families ($0$, $28$, $18$, $0$, $15$ restarts for $S^* = 4$ and $0$, $15$,
$9$, $0$, $7$ for $S^* = 10$), and their plays agree with a relative error
below $10^{-8}$. For $S^* = 4$ the numbers of folded rows are $7895$, $0$,
$0$, $8000$ and $3178$ out of $8000$; on the second and third families the
restarts are too frequent for any row to be folded. The largest ratio ever
taken by a folded row at a later minimizer is $1.003$, below $c = 1.25$ as
Lemma \ref{lem:folded} asserts. The second implementation gave the same
conclusions (plays equal to $6 \cdot 10^{-14}$, identical restart rounds,
between $55$ and $100$ percent of the rows folded on the runs with folds,
including two adaptive sequences aimed at the folded row of largest ratio).

The size of $\tau_0$ and the restart rule both matter. With $S^* = 40$ but
$\tau_0 = 0.005$, which is $38$ times larger than \eqref{tau0} allows, and
$T = 40000$: on the two stationary families all the rows are folded and
their ratios stay below $1.01$; on the three other families the folded rows
reach the ratios $1.36$, $1.23$ and $1.46$, so that the threshold $c$ is
exceeded on two of them. Without any restart, with $\tau_0 = 0.02$ and
$T = 6000$, the folded rows reach the ratios $2.63$, $3.00$ and $2.10$ on
the three non-stationary families, and the plays of Algorithm B differ from
those of Algorithm A by up to $13$ percent, while on independent returns
they still agree to $4 \cdot 10^{-9}$.

\emph{Inexact minimizers.} We ran Algorithm $\tilde{\mathrm B}$ with points
obtained from the computed minimizers by a random relative perturbation of
at most $0.45/T$ in each coordinate, with $S^* = 40$, the restart rule
4$'$, a threshold $\tilde\tau_0$ slightly below \eqref{tau0t}, $d = 4$ and
$T = 6000$, and compared its points with the exact minimizers of the
configuration formed by the rows it had produced. On the five families the
relative distance never exceeds $1.3 \cdot 10^{-4}$, below
$\epsilon = 1.7 \cdot 10^{-4}$, and the folded rows, which occur on two
families only, keep a ratio below $1.002$ at the exact minimizers. The
second implementation tested Lemma \ref{lem:folded-inexact} more severely:
points chosen on the level set $\min F_q + \epsilon'$ so as to maximize one
relative error, $S^* = 4$, sequences adapted to the folded row of largest
ratio, and between $6200$ and $7200$ folded rows per run. There item (a)
holds with at most $0.74\, \epsilon$, the folded rows stay below the ratio
$1.10$, the true certificate stays below $B^* + 1.001$ in the absence of a
restart and is at least $B^* + 1$ at the restarts; with a threshold $300$
times larger a folded row reaches the ratio $1.49$ and item (a) fails. It
also found the bound of Lemma \ref{lem:approx} attained up to a factor
$0.93$, and ran the ellipsoid method on states of the algorithm for
$d = 3, 4, 5$: the accuracy $\epsilon'$ is reached within about $200$
iterations, and the prescribed number of iterations gives $10^{-12}$.

\emph{Section \ref{sec:soft}.} The script \texttt{srn2\_constants.py}
evaluates the constants of Section \ref{sec:soft} and the inequalities
\eqref{H1} to \eqref{H4}. With the parameters of Theorem \ref{thm:two} we ran
Algorithm S for $T = 300000$ on five sequences of two assets
(\texttt{srn2\_test.py}): a small coordinate of the minimizer made to
oscillate by a factor $1.4$; a coordinate pushed down, then up by a factor
$4$, repeatedly; blocks of $5000$ to $25000$ rounds that favour one asset,
then the other; and the families ``hard switch'' and ``targets''. The first
two sequences are adaptive. Between $10$ and $208$ soft restarts occur. The
quantities of the proof behave as follows. The ratio of
$\Psi(\cC^+) - \Psi(\cC) + \log a$ to $\mu \log(1+\sigma)$ is at least
$0.527$ in every round, where \eqref{softinsert} guarantees
$1 - \rho > 0.499$. The effective drifts and the slacks of all rows were
examined every $200$ rounds: the largest effective drift is $0.505$, below
the bound $0.7605$ of \eqref{H2}, and the smallest slack is
$-2.2 \cdot 10^{-16}$, a rounding error. The cost of a soft restart is at most
$0.982$ times the bound of Lemma \ref{lem:cost}, and the largest relative
displacement of a coordinate within a period is $0.118$, where Lemma
\ref{lem:period} gives $\epsilon_1 < 0.1193$. In Lemma \ref{lem:finance}, the
sum of the slacks is between $11$ and $72$ times
$c_1 \eta \sum_k Q^{\rm r}_k$, which is between $1.39$ and $1.58$ times
$c_R \sum_k x_{o,k}$, and the left-hand side of the second inequality is at
least $2.3$ times its right-hand side when the measured increase of the
potential is used in place of $(1-\rho)\mu\log(1+\sigma_t)$. The regret is
between $-8315$ and $4459$, for a bound of about $6.3 \cdot 10^4$: with
$\lambda = 5000$ the algorithm moves slowly, and these runs test the
inequalities of the proof rather than the size of the regret.

\emph{Section \ref{sec:quad}.} The script \texttt{aq3\_constants.py}
evaluates the constants of Section \ref{sec:quad} and checks \eqref{QH1} to
\eqref{QH3} and the inequality of Lemma \ref{lem:qinside} for $d$ between
$2$ and $1000$. The identity \eqref{qinsert} and the inequality
\eqref{qrestart} were tested on $6000$ random quadratic configurations with
$2 \leq d \leq 6$ (\texttt{aq\_lemma\_check.py}): on well-conditioned
configurations the identity holds up to $2 \cdot 10^{-15}$ in relative
value, and the left-hand side of \eqref{qrestart} exceeds the right-hand
side by at least $0.033$. With the parameters of Theorem \ref{thm:quad} we
ran Algorithm Q with \texttt{aq3\_test.py} for $d = 2$ and $d = 3$
($T = 10^6$), $d = 5$ ($T = 5 \cdot 10^5$) and $d = 10$
($T = 3 \cdot 10^5$), on twenty sequences in all: the five kinds of
sequences above, the family ``mixed'', and two more adaptive ones (an
oscillation with mixed
returns, and returns that pull the minimizer towards a target performing a
random walk). An audit keeps all the rows. In parallel, a second program
keeps only $(g, C, p)$ and follows literally the description given after
the algorithm; its plays agree with those of the audited program up to
$5 \cdot 10^{-13}$ in relative value. Between $20$ and $608$ restarts
occur. In every round the left-hand side of \eqref{qinsert} exceeds its
right-hand side up to $10^{-9}$, which is the rounding error on $\Psi$ at
this size. The largest relative displacement of a coordinate within a
period is $0.1427$, where Lemma \ref{lem:qperiod} gives
$\bar\epsilon < 0.1440$; the largest effective drift of a row, examined
every $200$ rounds, is $0.543$, below $e_1 = 0.75$, and the smallest slack
is $-2.2 \cdot 10^{-16}$. At every restart the change of the potential
exceeds the right-hand side of \eqref{qrestart} by at least $0.008$, and
$\lambda \sum_i G(e_i) \geq 1.001\, \kappa\, Q_k$. The quantity
$\Psi - \Psi_0 - K$ of Lemma \ref{lem:qfinance} ends between $43$ and
$2072$, and $(3d + n/200) \min_i p_i \geq 2.9$ throughout. The regret is
negative on all the sequences with $d \leq 5$, and at most
$8.1 \cdot 10^4$ for $d = 10$, where the bound of the theorem is
$7.2 \cdot 10^5$: as for Algorithm S, these runs test the inequalities of
the proof and not the size of the regret.

\emph{Section \ref{sec:store}.} The script \texttt{ar\_constants.py}
evaluates the constants of Section \ref{sec:store} and checks \eqref{RH1} to
\eqref{RH4} for $2 \leq d \leq 2000$ and for
$d = 5000, 10^4, 10^5, 10^6$. With the parameters of Theorem
\ref{thm:store} the cap $M_{\rm cap}$ is about $1.8 \cdot 10^5$ for $d = 2$
and $1.9 \cdot 10^6$ for $d = 3$, so that only the lemmas, and runs with
smaller parameters, could be tested. Lemma \ref{lem:reduce} was tested on
$300$ random general configurations with $2 \leq d \leq 6$, up to $39$
active rows, up to $399$ soft rows of random weights and a few lines, which
are not produced by the algorithm (\texttt{reduce\_check.py}): in $182$ of
them the weights of a random family of soft rows are multiplied by a factor
chosen so that $\Delta \leq \frac12$, in $118$ an active row is replaced by
its tangent line. The identity $F'(w) = \Psi(\cC) - \mu\Lambda$ and the
bounds (a), (b), (c) hold in all cases; the decrease of the potential
beyond $\mu\Lambda$ is at most $3.8\%$ of the term
$4\mu^2\Delta/(\lambda - 2\mu)$ of (a), and the left-hand side of (b) at
most $0.9\%$ of its right-hand side. Lemma \ref{lem:bank2} was tested on
$388305$ random histories, half of them with a private restart, with up to
seven common restarts and factors $\vartheta$ between $0.05$ and $0.999$
(\texttt{bank2\_check.py}): the slack exceeds the right-hand side of
\eqref{bank2} in all of them.

We then ran Algorithm R (\texttt{algr4.py}, with an audit that keeps all
the rows) for $d = 3$ and $T = 20000$ on the four adaptive sequences used
for Algorithm Q, with $\vartheta = \frac34$, $E_1 = 40$, $c_0 = \frac{11}{10}$
and two choices of the other parameters. With $\tau_0 = 10^{-3}$ and
$M_{\rm cap} = 4200$, which satisfies the second condition of \eqref{RH4},
between $2$ and $24$ common restarts occur and up to $4168$ evictions. The
insertion increases the potential by at least the loss in every round; the
soft rows have a slack at least $-1.1 \cdot 10^{-16}$, a slope at most
$-0.71$ and an effective drift at most $0.41$; their leverage in $M$ never
exceeds $\tau_0$ by more than a rounding error; the quantity
$\varpi_s (m_s(u) - m_s(u'))^2$ of Lemma \ref{lem:periodR}, measured between
the reference point of a row and the current point, is at most $0.36$
times $\epsilon_E^2$; the cost of a restart is at most $0.95$ times the
bound $c_R\, \xi$, and the cost of an eviction at most
$\mu\, k_s \ell_{y_s}$ up to rounding; the evictions cost $0.17$ in total,
for an increase of $\log\det M$ of $4.17$; the slack of the soft rows is
between $6$ and $13$ times $c_1 \eta \sum_k Q_k$; the comparison
\eqref{gencompare}, tested at the minimizer and at random points every
$500$ rounds, holds; and the left-hand side of \eqref{ledger} exceeds
$\Psi_0 + K_n$ by $7.4$ to $36.5$. The regret is between $-59$ and $106$.
With $\tau_0 = 1.3 \cdot 10^{-5}$, for which the bound of Lemma
\ref{lem:validR} on the effective drift is $0.4961 < e_1$, and with
$M_{\rm cap} = 400$, which violates \eqref{RH4} by a factor $800$, all the
inequalities above still hold, with an effective drift at most $0.10$ and
lines of slack at least $9.3 \cdot 10^{-4}$, but the evictions now cost up
to $55.6$ for an increase of $\log\det M$ of $0.25$, and the left-hand side
of \eqref{ledger} falls below $\Psi_0 + K_n$ by up to $8.3$, so that
\eqref{ledger} fails: the cap of Theorem \ref{thm:store} cannot simply be
lowered. With the first choice of parameters we also ran the three
families ``hard switch'', ``targets'' and ``mixed'' for $d = 3$ and
$T = 20000$ (up to $3620$ evictions to soft rows and $256$ to lines, $3$
to $7$ restarts), and the four adaptive sequences for $d = 5$,
$T = 12000$ and $M_{\rm cap} = 8400$ (up to $3595$ evictions, $0$ to $5$
restarts). All the inequalities listed above hold in these seven runs: the
effective drift is at most $0.43$, the lines have a slack at least
$9.3 \cdot 10^{-4}$, the cost of a restart is at most $0.95$ times its
bound, the evictions cost at most $0.86$ in total for an increase of
$\log\det M$ of $3.6$, the slack of the soft rows is at least $7$ times
$c_1 \eta \sum_k Q_k$, and the left-hand side of \eqref{ledger} exceeds
$\Psi_0 + K_n$ by $2.1$ to $290$. These runs test the mechanism of the
proof, not the theorem with its constants. With the parameters of the
theorem for $d = 2$ ($\tau_0 = 1.19 \cdot 10^{-5}$,
$M_{\rm cap} = 176537$), on a sequence that favours one asset and then the
other by blocks of $20000$ to $60000$ rounds, no row is folded and none is
evicted during the first $60000$ rounds: on such horizons Algorithm R
keeps every round, as Algorithm A does.

Algorithm R was also run with a second implementation, written
independently in order to check this section ($42$ runs with $d$ between
$2$ and $14$, $\tau_0 = 10^{-2}$ or $10^{-3}$, $E_1$ between $10$ and $40$
and $M_{\rm cap}$ between $40$ and $600$, about $6 \cdot 10^5$ rounds in
total; and $7$ runs with the values of $\vartheta$ and $E_1$ of the
theorem, $\tau_0$ of the order of $10^{-4}$ and the smallest cap allowed by
\eqref{RH4}). The inequalities of the proof that do not depend on the
parameters (cost of an insertion, of a restart and of an eviction, leverage
of the soft rows, Cauchy-Schwarz bounds of Lemma \ref{lem:periodR}) were
never violated. The validity of the soft rows, which rests on the
smallness of $\tau_0$, is another matter. With $\tau_0 = 10^{-2}$ soft rows
became invalid in $8$ of the $42$ runs, with a slack down to $-1.9$ and an
effective drift up to $1.4$, and with $\tau_0 = 9 \cdot 10^{-4}$ and the
values of $\vartheta$ and $E_1$ of the theorem for $d = 2$ the drift
reached $1.03$. In the $7$ runs with $\tau_0$ of the order of $10^{-4}$ the
drift stays between $-0.68$ and $0.38$ and \eqref{ledger} holds; and in a
run with the exact parameters of the theorem for $d = 2$ and $T = 200000$
($4$ restarts, $140529$ folded rows, no eviction) it stays between
$-0.12$ and $0.11$. The leverage threshold of the theorem cannot simply be
raised either.

\emph{Section \ref{sec:nomin}.} The script \texttt{an\_constants.py}
evaluates the constants of Section \ref{sec:nomin} and checks \eqref{NH1}
to \eqref{NH5} for $2 \leq d \leq 2000$ and for
$d = 5000, 10^4, 10^5, 10^6$; for $d = 2$ it gives $E_1 = 141.7$,
$1/\tau_0 = 2.58 \cdot 10^5$ and $M_{\rm cap} = 5.53 \cdot 10^5$. The two
bounds of Lemma \ref{lem:hess} were tested on $400$ random general
configurations (\texttt{sandwich\_check.py}): at random points $u$ of the
box of a random point $v$, the eigenvalues of the second derivative of $F$
at $u$ relative to $N(v)$ lie between $0.700$ and $1.084$, inside
$[\eta_1, L_1]$. Lemmas \ref{lem:step}, \ref{lem:near}, \ref{lem:insertv}
and \ref{lem:reducev} were tested on $1790$ random general configurations
of the same kind as for Lemma \ref{lem:reduce}
(\texttt{near\_check.py}): the minimizer $w$ is computed, then a point $v$
whose gap is prescribed between $2.5 \cdot 10^{-7}$ and $\hat g$, in a
random direction or in the direction that is extremal for the
Cauchy-Schwarz inequality of the proofs; an insertion, a common restart
with $\vartheta = 1 - \frac{1}{4(d-1)}$ and an eviction ($983$ to a soft
row with a random factor, $807$ to a line) are performed at $v$, and the
new minimizers are computed. All the inequalities of the four lemmas hold
in all cases. A step \eqref{gstep}, started from gaps up to $g_{\max}$,
multiplies the gap by at most $0.121$ and moves a coordinate by at most
$1.6\%$; the smallest margins are of the order of the rounding errors for
\eqref{insertv} and \eqref{Pv-cost}, which are nearly equalities when the
leverage is small, and the right-hand sides of \eqref{Rv-gap} and
\eqref{Rv-disp} are never approached. Ten further configurations were set
aside before the test: for nine of them the rounding noise of the
evaluation of $F$ at $w$ exceeds $10^{-10}$, and for one the minimizer was
not obtained to the required accuracy.

Finally we ran Algorithm $\hat{\mathrm R}$ (\texttt{algrh.py}, where the
exact minimizer is computed for the audit only) with $k = 12$,
$c_0 = \frac{11}{10}$ and $\tau_0 = 10^{-2}$ on four sequences in each of
three settings: $d = 2$, $T = 6000$, $\vartheta = \frac34$, $E_1 = 8$,
$M_{\rm cap} = 100$; $d = 3$, $T = 4000$, $\vartheta = \frac34$, $E_1 = 8$,
$M_{\rm cap} = 150$; and $d = 5$, $T = 3000$, $\vartheta = \frac{15}{16}$,
$E_1 = 16$, $M_{\rm cap} = 300$. In these twelve runs there are up to $29$
common restarts, between $1188$ and $5784$ foldings and between $82$ and
$1512$ evictions. The gap is at most $2.2 \cdot 10^{-3}$ just after an
operation and at most $2.4 \cdot 10^{-11}$ after the twelve steps, each
step multiplying it by at most $0.140$; the inequality \eqref{insertv}
holds in every round, with a margin at least $9.8 \cdot 10^{-6}$; at the
end of the run the soft rows have a non-negative slack at the exact
minimizer, the comparison \eqref{gencompare} holds at the minimizer and at
random points, and the left-hand side of \eqref{ledgerN} exceeds
$\Psi_0 + K_T$ by $3.2$ to $69.8$. The regret is between $-199$ and $806$.
As for Algorithm R, these parameters are not those of the theorem (a run
with the constants of the theorem is reported at the end of this section);
and
with $\tau_0 = 10^{-2}$ the validity of the soft rows is observed in these
runs, not guaranteed, as the runs of Algorithm R reported above show.

The lemmas of Section \ref{sec:nomin} and Algorithm $\hat{\mathrm R}$ were
also tested with two further implementations, written independently of
ours and of each other in order to check that section. The five lemmas
hold on $2200$ and on $1750$ random general configurations, the second
set being built around a prescribed minimizer, with ratios at and near the
breakpoints and with several hundred identical rows; there a step
multiplies the gap by at most $0.22$, and a search for the extreme values
of the second derivative of $F$ relative to $N(v)$ finds $0.509$ and
$1.095$, inside $[\eta_1, L_1]$. The algorithm was run $81$ and $27$ times
($647000$ and $219000$ rounds, $d$ between $2$ and $10$) with an audit of
every inequality of the proofs: with $k = 12$ and practical parameters;
with $k = 1, 2, 3$ steps, where the gap at the operations reaches
$1.9 \cdot 10^{-4}$ and stays below $\hat g$; with the point moved after
each operation to the largest gap that the proof of Lemma \ref{lem:gaps}
allows, which tests the accounting of Lemma \ref{lem:ledgerN} with gaps
far larger than those the twelve steps leave; with the values of
$\vartheta$ and $E_1$ of the theorem, $\tau_0$ of the order of $10^{-4}$
and the smallest cap allowed by \eqref{NH5} ($21$ restarts and $13070$
evictions, effective drifts between $-0.47$ and $0.45$); and with the
exact parameters of the theorem on short horizons, where neither a
restart nor an eviction occurs. No inequality whose hypotheses held was
violated. In all these tests the measured gaps had to be separated from
the rounding noise of $F$, which can reach $10^{-8}$ on badly conditioned
configurations. None of these audited runs has the constants of the
theorem in a regime where restarts and evictions occur; in the runs where all the hypotheses of the ledger hold, restarts
and evictions were not obtained together in the same run; and with
$\tau_0 = 10^{-2}$ the validity of the soft rows is not guaranteed, and it
fails on violent sequences, as for Algorithm R.

\emph{A run with the constants of the theorem.} For two assets the
constants of Theorem \ref{thm:nomin} are $\vartheta = \frac34$,
$E_1 = 141.67$, $1/\tau_0 = 257\,699.4$ and $M_{\rm cap} = 553\,160$, and
Algorithm $\hat{\mathrm R}$ can be run with them. The program
\texttt{fast2.py} follows the formal definition of the algorithm for
$d = 2$, with two identities that keep the cost of a round small: the
stored rows whose ratio is at most $c$ enter the matrix $N$ and the
gradient through four moments, the other rows being treated one by one;
and, the tangent space being a line, the largest admissible set is an
initial segment of the candidate rows sorted by leverage. It was compared
with the two programs of Section \ref{sec:lean} on $23$ runs with
smaller thresholds ($11\,711$ rounds in all, with foldings,
evictions of both kinds, common restarts and steps in which rows are above
$c$): the operations are the same, on the same rows, and the plays agree
up to $1.3 \cdot 10^{-14}$. With the constants of the theorem it was run on an
adaptive sequence of $T = 882\,813$ rounds (\texttt{scenario.py}), chosen
round by round from the state of the algorithm so that every operation
occurs. The sequence has five phases: rows of equal leverage, which stay
stored until enough of them are admissible together; rows that move the
point until the energy of the folded rows reaches $E_1$, three times; rows
whose leverage is just above what the folding rule accepts, so that none
is folded and the store fills; the same rows, all on one side; and
independent log-normal returns, some with a zero entry. In this run
$277\,737$ rows were folded, $257\,650$ of them at once
in round $257\,650$; $6$ common restarts occurred; the
number of stored rows reached $M_{\rm cap} + 1 = 553\,161$ in
round $830\,811$, and $51\,916$
evictions followed, $47\,708$ to soft rows and
$4\,208$ to lines, with common restarts among them; up
to $42\,222$ stored rows had a ratio above $c$
in the same step. No round made more than $2$
turns of the loop. The regret against the best constant portfolio of the
whole sequence is $-2191.7$, for a bound of $5615$ in Theorem
\ref{thm:nomin}, and the squared scaled gradient before the last of the
twelve steps never exceeded $7.7 \cdot 10^{-14}$.
Every $2000$ rounds the quantities obtained from the moments were
recomputed by direct sums over the rows (relative difference at most
$2.1 \cdot 10^{-13}$) and the largest admissible set by a direct computation
(always the same set). The run takes about $38$ minutes on a laptop.
It is an illustration: the guarantee of the theorem is its proof, and the
inequalities of the proof were not audited in this run.

\section{Remarks}

\begin{remark}[Where the constants come from]
The volumetric term is not convex where the weight $\kappa$ starts to
decrease; this is compensated by the curvature of $h$, at the price of the
condition $\theta < 1$. The value $\lambda = 200$ is not the smallest one
allowed by the hypotheses of Lemma \ref{lem:insert}: they also hold for
$(\lambda, \mu, r_0) = (95, 2, 0.09)$, for instance. The memory
bound combines three losses: the restart threshold is $S^* = B^*/c'$ with
$c' \approx 0.06$; the leverage threshold is
$\tau_0 \approx (c-c_0)^2/(4 S^*)$ with $(c - c_0)^2 \approx 0.02$; and the
determinant argument costs another factor $2\log(2Y^2/\tau_0)$. None of
these steps was optimized.
\end{remark}

\begin{remark}[What remains open]
Algorithm $\tilde{\mathrm B}$ does not answer the question in its strict
form: its memory grows like $\log^2 T$. The rows it keeps are those of large
leverage with respect to the merged rows. The threshold on the leverage has
to be of the order of the inverse of the regret bound, because a restart is
free only when every fixed portfolio is behind by that much; this is the
source of one factor $\log T$. The other factor $\log (dT)$ counts the
scales of the anchors $\ip{x_s}{w_s}$. Algorithm S of Section \ref{sec:soft}
avoids both, since it keeps no row: a row is protected by the logarithmic
barrier, whatever the scale of its anchor, because the restarts are
triggered in a norm that contains the barrier. For $d = 2$ this gives a
memory independent of $T$ (Theorem \ref{thm:two}), under exact
one-dimensional minimizations. Algorithm Q of Section \ref{sec:quad}
extends this to every $d$ and removes the minimizations, with a regret
$O(d^2 \log T)$. Algorithm R of Section \ref{sec:store} keeps the optimal
order for every $d$ with a memory independent of $T$: its restarts are
soft, so that their threshold is of the order of $d$ instead of the regret
bound, and the rows it keeps are capped in number, the scales being
handled by the evictions. Algorithm $\hat{\mathrm R}$ of Section
\ref{sec:nomin} replaces its minimizations by a fixed number of gradient
steps, so that the number of operations per round does not depend on $T$
either. The variants of Sections \ref{v:sec:variants} and
\ref{v:sec:bounded} store a number of rows of the order of $d^2$, and the
second one stores none for the rounds without extreme return. What remains
open is listed in
Remark \ref{rem:remains}: constants of a reasonable size, a number of
stored rows of the order of $d$, the constant $\frac{d-1}{2}$ of the
universal portfolio
with the Dirichlet $(\frac12, \dots, \frac12)$ prior, and
the effect of rounding.
\end{remark}

\begin{remark}[An earlier variant without stored rows]
Before Algorithm S we experimented with an algorithm that keeps no row at all: every round
is merged at once as a pure quadratic, and, when a coordinate of the
minimizer has risen by a factor $1.4$ above its smallest value since the
last such event, the matrix of the merged rounds is halved while the tangent
plane of their sum at the minimizer is kept. Its memory is $O(d^2)$. On the
five families ($T = 20000$, $d = 5$, $\lambda = 20$, $\mu = 2$) its regret
is $65$, $-4199$, $-1602$, $87$ and $-1679$, while without the halving rule
the regret on the second family is $4919$. But against an adaptive sequence
that makes a small coordinate oscillate, with $d = 3$, its regret is $23$,
$26$, $32$, $43$ and $44$ at $T = 2000$, $4000$, $8000$, $14000$ and
$20000$, while the regret of Algorithm A on the same sequence decreases from
$23$ to $15$. This variant differs from Algorithms S and Q by its trigger
and by its exact barrier; we have no bound for it.
\end{remark}

\section{Two variants: fewer stored rounds, and none after ordinary returns}\label{v:sec:variants}

This section and the next two describe two variants of Algorithm
$\hat{\mathrm R}$ of Theorem \ref{thm:nomin}, with the same regret bound.
The first one stores a number of rows of the order of $d^2$ instead of
$d^4$, and its rounds take $O(d^5)$ arithmetic operations. The second one
stores a row only for a round in which some asset beat the portfolio played
by more than $25\,\%$. They use the notation, the parameters \eqref{params}
and the general configurations of Section \ref{sec:store}. They were
obtained after the rest of the note: the earlier sections do not depend on
them, and the statements of Section \ref{sec:lean} on the machine concern
Algorithm $\hat{\mathrm R}$ only.

\begin{theorem}\label{v:thm:second}
Let $d \geq 2$. Algorithm $\hat{\mathrm R}_2$ of Section \ref{v:sec:alg}, which
does not need to know $T$ and performs no minimization, satisfies for every
$T \geq 2$, every sequence $x_1, \dots, x_T$ of non-negative non-zero return
vectors and every $u \in \Delta$
$$ \mathrm{Reg}_T(u) \leq \big( \lambda d + (3\mu+3)(d-1) \big) \log T + (d-1)\big( (4\mu+6)\log d + 4 \big) + 2 , $$
that is $(200\, d + 9(d-1)) \log T + (d-1)(14 \log d + 4) + 2$. It stores at
most $M_{\rm cap}$ rows at the end of every round and at most
$M_{\rm cap} + 1$ at any time, with
$$ M_{\rm cap} \leq 57\,000\, (d-1)^2 . $$
In each round it performs one insertion, one test of the stored rows for
folding, at most one eviction, and at most two common restarts. An insertion
and an eviction are followed by $12$ steps \eqref{gstep}; a common restart consists
of $67(d-1)$ sub-steps of $12$ steps each. A round therefore makes at most
$24 + 1608\,(d-1)$ steps, and it takes
$O(M_{\rm cap}\, d^3 + d^4) = O(d^5)$ arithmetic operations and comparisons
and $O(M_{\rm cap}\, d) = O(d^3)$ evaluations of a logarithm or of an
exponential.
\end{theorem}

\begin{theorem}\label{v:thm:third}
Let $d \geq 2$. Algorithm $\hat{\mathrm R}_3$ of Section \ref{v:sec:bounded},
which does not need to know $T$ and performs no minimization, satisfies the
regret bound of Theorem \ref{v:thm:second}, and it stores at most
$M_{\rm cap}$ rows at the end of every round, with the same $M_{\rm cap}$.
Moreover, if the row of the round $s$ is stored at the end of a round, then
\begin{equation}\label{v:jump}
 \max_i x_s(i) > \tfrac54\, \ip{x_s}{w_s} ,
\end{equation}
where $w_s$ is the portfolio played in the round $s$: some asset beat the
portfolio played by more than $25\,\%$ in that round. Hence the number of
rows stored at the end of the round $t$ is at most the number of the rounds
$s \leq t$ that satisfy \eqref{v:jump}, and at most $M_{\rm cap}$. As long as
no round satisfies \eqref{v:jump}, the state of the algorithm consists of the
row of the current round and of $3d^2 + 4d + 2$ numbers; a round then makes
$12$ steps and takes $O(d^3)$ arithmetic operations and comparisons if it
contains no common restart, and it contains at most one, in which case it
makes $12 + 804\,(d-1)$ steps and takes $O(d^4)$ arithmetic operations and
comparisons. Two common restarts are then at least $18\sqrt{d-1}$ rounds
apart, so that a round takes $O(d^{3.5})$ operations on average.
\end{theorem}

Theorem \ref{v:thm:third} does not improve the bounds of Theorem
\ref{v:thm:second} for an arbitrary sequence. It says that the memory and the
computation of the algorithm follow the sequence: a row is kept only for a
round with an extreme return.

The regret bound is the one of Theorem \ref{thm:nomin}. Table \ref{v:tab:cap}
compares the caps on the number of stored rows.

\begin{table}[ht]
\centering
\begin{tabular}{rrrr}
\toprule
$d$ & $M_{\rm cap}$ of $\hat{\mathrm R}$ & $M_{\rm cap}$ of $\hat{\mathrm R}_2$, $\hat{\mathrm R}_3$ & sub-steps of a restart \\
\midrule
$2$ & $553\,160$ & $56\,240$ & $67$ \\
$3$ & $5\,829\,359$ & $219\,128$ & $134$ \\
$5$ & $65\,983\,437$ & $860\,328$ & $268$ \\
$10$ & $1\,273\,834\,717$ & $4\,290\,412$ & $603$ \\
$100$ & $1.37 \cdot 10^{13}$ & $508\,320\,812$ & $6633$ \\
\bottomrule
\end{tabular}
\caption{The cap on the number of stored rows, for the algorithm of
Theorem \ref{thm:nomin} and for Algorithms $\hat{\mathrm R}_2$ and
$\hat{\mathrm R}_3$.}\label{v:tab:cap}
\end{table}

\emph{What has been checked formally.} For each of the two algorithms, the
regret bound, the fact that the plays are in the open simplex, the bound
$M_{\rm cap}$ on the number of rows stored at the end of a round and the
inequality $M_{\rm cap} \leq 57\,000\,(d-1)^2$ have been checked in Lean 4
(Section \ref{v:sec:lean}); for Algorithm $\hat{\mathrm R}_3$, so have the fact
that a stored row satisfies \eqref{v:jump} and the two bounds of Proposition
\ref{v:prop:fine}. The numbers of operations have not:
they are obtained in Section \ref{v:sec:ops} by counting, as in the proof of
Theorem \ref{thm:nomin} before its formalization.

\emph{Where the gain comes from.} In Algorithm $\hat{\mathrm R}$ the factor $\vartheta$ of a common
restart is $1 - \frac{1}{4(d-1)}$, because Lemma \ref{lem:reducev} bounds the cost of a
restart and the displacement of the minimizer only when
$(1-\vartheta)(d-1) \leq \frac12$. The weights of the soft rows then decrease
slowly: a soft row goes through about $2.8\,(d-1)$ periods before its weight
is halved, its ratio can move in each of them, and the leverage $\tau_0$ that
keeps the total drift bounded is of the order of $(d-1)^{-3}$. Lemma
\ref{v:lem:any} below bounds the cost of a restart with any factor, with no
hypothesis on the displacement of the minimizer, and bounds this
displacement by the cost. With a fixed factor a soft row loses a fixed
fraction of its weight in each period, the drift is a geometric sum, and
$\tau_0$ is of the order of $(d-1)^{-1}$. The displacement of the minimizer
in such a restart is not small, and Lemma \ref{lem:step} no longer applies to
the point of the restart; the point is taken to the new minimizer through
sub-steps, each of which is a restart with a factor close to $1$ at the same
point (Lemma \ref{v:lem:sub}).

For Theorem \ref{v:thm:third}: in Algorithms $\hat{\mathrm R}$ and $\hat{\mathrm R}_2$ a
row is folded when its leverage in the matrix of the soft rows is at most
$\tau_0$, so that its ratio cannot move much as long as the energy is below
$E_1$. As $\tau_0$ is small, on a sequence whose rows all satisfy
$|A^\top y_s|^2 > \tau_0'$ no row is folded as long as no row is soft, and
the first $M_{\rm cap} + 1$ rows are stored. For a row that satisfies the
opposite of \eqref{v:jump} no such condition is needed: its ratio is at most
$c = \frac54$ on the whole simplex, and this bounds its effective drift for
ever (Lemma \ref{v:lem:bdd}).

\subsection{Algorithm $\hat{\mathrm R}_2$}\label{v:sec:alg}

The state is the one of Algorithm $\hat{\mathrm R}$ (Sections \ref{sec:algR} and \ref{sec:algRhat}): the stored rows, the coefficients of the polynomial of the soft rows
and of the lines, the reference point $p$, the matrix $C_p$, the three
quantities of the cohort, and the current point $v$. The operations (I) and
(P) are unchanged. The parameters are those of Section \ref{sec:algRhat}, namely
$c_0 = \frac{11}{10}$, $\varsigma = 1$, $e_1 = \frac12$, $e_0 = \frac75$,
and $k = 12$, $\hat g = \frac1{4000}$, $e_1' = \frac{12}{25}$ of \eqref{Nparams},
except for the factor:
\begin{equation}\label{v:params2}
 \vartheta \coloneqq \frac1{16}, \qquad m \coloneqq 67\,(d-1), \qquad \vartheta_s \coloneqq \vartheta^{1/m} .
\end{equation}
The number $\vartheta_s = \exp(-\log 16/m)$ is a constant of the algorithm
for the dimension $d$.

\emph{(R$_2$) Common restart.} Let $p \coloneqq v$ be the current point and
$\cC^{(0)}$ the current configuration. For $0 \leq j \leq m$ let $\cC^{(j)}$
be the configuration obtained from $\cC^{(0)}$ by replacing the quadratic of
every soft row $s$ by its soft restart at $m_s(p)$ with the factor
$\vartheta_s^{\,j}$, and its weight $\varpi_s$ by $\vartheta_s^{\,j} \varpi_s$.
The configuration becomes $\cC^{(m)}$: every soft row is restarted at
$m_s(p)$ with the factor $\vartheta$, the reference point is $p$, the matrix
$C_p$ is the new matrix $\vartheta C$, and the cohort is emptied. The point is
obtained by $m$ sub-steps: for $j = 1, \dots, m$, the point $v$ is replaced
by the result of $k$ steps \eqref{gstep} for the configuration $\cC^{(j)}$,
starting from the current $v$.

If $P$ denotes the polynomial of the soft rows and of the lines of
$\cC^{(0)}$ and $C$ its matrix, the polynomial of $\cC^{(j)}$ is
$P - \frac\eta2 (1 - \vartheta_s^{\,j}) (u-p)^\top C (u-p)$ and its matrix is
$\vartheta_s^{\,j} C$; the sub-steps need $p$, $P$ and $C$ only.

\emph{(F$_1$) Folding.} The stored rows $s$ such that
\begin{equation}\label{v:fold1}
 m_s(v) \leq c_0 \qquad \text{and} \qquad (A^\top y_s)^\top \big[ M + A^\top y_s y_s^\top A \big]^{-1} A^\top y_s \leq \tau_0
\end{equation}
become soft rows with $q_s = \varphi$, weight $1$ and centre $1$, and join the
cohort. The second condition is
$(A^\top y_s)^\top M^{-1} A^\top y_s \leq \tau_0'$: each row is tested alone,
in one pass over the stored rows.

\emph{Algorithm $\hat{\mathrm R}_2$.} Start as Algorithm $\hat{\mathrm R}$.
In round $t$:
\begin{itemize}
\item[1.] play $w_t \coloneqq v$, observe $x_t$, perform (I) and make $k$ steps;
\item[2.] if $Q(v) \geq E_1$, perform (R$_2$);
\item[3.] if some stored row satisfies \eqref{v:fold1}, perform (F$_1$);
otherwise, if more than $M_{\rm cap}$ rows are stored, perform (P) and make
$k$ steps;
\item[4.] if $Q(v) \geq E_1$, perform (R$_2$).
\end{itemize}
After step 1 at most $M_{\rm cap} + 1$ rows are stored, and step 3 then
removes at least one of them if there are more than $M_{\rm cap}$. So at most
$M_{\rm cap}$ rows are stored at the end of a round.

\emph{Constants.} Let $c_\sigma$, $\sigma_{\max}$, $\bar\kappa_1$,
$\tau_{\rm st}$, $\hat\gamma$, $\iota$, $\hat\kappa_P$ be as in Section \ref{sec:nomin} (the last three are defined in \eqref{Nconst1} and \eqref{Nconst2}), and
\begin{equation}\label{v:const2}
\begin{aligned}
 & D \coloneqq \frac{47}{2000}, \qquad \bar D \coloneqq \max\big( c_\sigma \sigma_{\max},\ D,\ \bar\kappa_1 \mu \tau_{\rm st} \big), \qquad
 c_A \coloneqq \mu (d-1) \log\frac1\vartheta + \frac{1-\vartheta}{\vartheta}\, \hat g, \\
 & B_R \coloneqq c_A + \iota\, (2\hat g + D), \qquad c_1 \coloneqq \frac{E_\vartheta(a_0)}{(1 + \sqrt\vartheta)^2}, \qquad
 E_1 \coloneqq \frac{B_R + (d-1)\log\frac1\vartheta}{c_1\, \eta}, \\
 & \epsilon_E \coloneqq \frac{19}{50} \big( 1 - \sqrt\vartheta \big) = \frac{57}{200}, \qquad
 \tau_0 \coloneqq \frac{\epsilon_E^2}{\big( 2\sqrt{E_1} + 2 \big)^2 + 2\varsigma}, \qquad
 M_{\rm cap} \coloneqq \Big\lceil \frac{\hat\kappa_P\, \mu\, (d-1)}{\log(1 + \tau_0')} \Big\rceil ,
\end{aligned}
\end{equation}
so that $c_A = 2(d-1)\log 16 + 15\,\hat g$. One finds
$0.024438 < c_1 < 0.024445$, and for every $d \geq 2$
\begin{equation}\label{v:vals}
 486\,(d-1) \leq E_1 \leq 486.5\,(d-1), \qquad \tau_0 < 4.2 \cdot 10^{-5}, \qquad \frac1{\tau_0} \leq 26\,212\,(d-1) .
\end{equation}
The last inequality gives $M_{\rm cap} \leq 57\,000\,(d-1)^2$, because
$\log(1 + \tau_0') \geq \tau_0$ and $\hat\kappa_P \mu < 2.15$.

\subsection{A restart with any factor}

The first lemma replaces Lemma \ref{lem:reduce} and Lemma \ref{lem:reducev}(R) for the cost of
a common restart and for the displacement of the minimizer. It has no
hypothesis on the factor, and none on the point of the restart.

\begin{lemma}[A restart with any factor at any point]\label{v:lem:any}
Assume $\theta \leq 1$. Let $\cC$ be a general configuration, $w = w(\cC)$,
$p \in \Delta^\circ$ and $\varrho \in (0,1)$. Let $\cC'$ be obtained from
$\cC$ by replacing, for every soft row $s$, the quadratic $q_s$ by its soft
restart at $m_s(p)$ with the factor $\varrho$, and $\varpi_s$ by
$\varrho\varpi_s$. Let $C$ be the matrix of $\cC$, $C' = \varrho\, C$ the one of
$\cC'$, $w' = w(\cC')$ and
$$ G \coloneqq \frac\eta2\, (w - p)^\top C\, (w - p) . $$
Then:
\begin{itemize}
\item[(a)] for every $u \in \Delta^\circ$,
$F(u) - \frac\eta2 (1-\varrho) (u-p)^\top C (u-p) - \mu (d-1) \log\frac1\varrho \leq F'(u) \leq F(u)$;
\item[(b)] $\Psi(\cC') \geq \Psi(\cC) - \mu\,(d-1) \log\dfrac1\varrho - \dfrac{1-\varrho}{\varrho}\, G$;
\item[(c)] $\dfrac\eta2\, (w' - w)^\top C' (w' - w) \leq \Psi(\cC) - \Psi(\cC')$.
\end{itemize}
If the gap of $p$ is $g$, then $G \leq g$ by \eqref{genbreg}.
\end{lemma}

\begin{proof}
(a) The soft restart of $q_s$ at $z_s = m_s(p)$ is
$q_s - (1-\varrho) \frac{\eta\varpi_s}{2} (\cdot - z_s)^2$, and the lines and
the active rows are not changed, so that, with $\Phi \coloneqq V' - V$,
$$ F'(u) = F(u) - \frac\eta2 (1-\varrho)\, (u-p)^\top C\, (u-p) + \mu\, \Phi(u) . $$
The matrix of $\cC'$ at $u$ is $N'(u) = N(u) - (1-\varrho) A^\top C A$. Since
$A^\top C A \preceq N(u)$, we have $\varrho\, N(u) \preceq N'(u) \preceq N(u)$,
hence $-(d-1) \log\frac1\varrho \leq \Phi(u) \leq 0$. This gives (a).

(b) Let $u \in \Delta^\circ$. By \eqref{genbreg} with $v = w$,
$F(u) \geq \Psi(\cC) + \frac\eta2 (u-w)^\top C (u-w)$. For the seminorm of
$C$ and any $s > 0$, $\|a + b\|^2 \leq (1+s)\|a\|^2 + (1 + \frac1s)\|b\|^2$;
with $a = u - w$, $b = w - p$ and $s = \varrho/(1-\varrho)$,
$$ (1-\varrho)\, (u-p)^\top C (u-p) \leq (u-w)^\top C (u-w) + \frac{1-\varrho}{\varrho}\, (w-p)^\top C (w-p) . $$
By the first inequality of (a),
$F'(u) \geq \Psi(\cC) - \frac{1-\varrho}{\varrho} G - \mu(d-1)\log\frac1\varrho$,
and we take $u = w'$.

(c) By \eqref{genbreg} for $\cC'$ with $v = w'$, at the point $w$:
$F'(w) - \Psi(\cC') \geq \frac\eta2 (w - w')^\top C' (w - w')$. By the second
inequality of (a), $F'(w) \leq F(w) = \Psi(\cC)$.
\end{proof}

\begin{remark}
Lemma \ref{lem:reduce} gives, for a restart at the minimizer with
$\Delta = (1-\vartheta)\xi \leq \frac12$, the cost
$\mu\,\xi \log\frac1\vartheta + \frac{4\mu^2 \Delta}{\lambda - 2\mu}$, where
$\xi \leq d-1$ is a trace. Theorems \ref{thm:store} and \ref{thm:nomin} use it with $\xi$ replaced
by $d - 1$. Lemma \ref{v:lem:any}(b) gives $\mu (d-1)\log\frac1\varrho$
directly, for every factor. In the tests of Section \ref{v:sec:num} its bound is
attained up to one per cent on configurations in which the soft rows dominate
the matrix $N$.
\end{remark}

\subsection{A sub-step}

The second lemma is Lemma \ref{lem:reducev}(R) for a restart at a point $p$ which
is not the current point. It is used for the sub-steps of (R$_2$), where $p$
is the point at which the restart began and $v$ follows the minimizer.

\begin{lemma}[A restart at another point, with a factor close to $1$]\label{v:lem:sub}
Assume $\theta \leq 1$ and $\lambda > 4\mu$. Let $\cC$ be a general
configuration, $w = w(\cC)$, and let $v \in \Delta^\circ$ have a gap
$g \leq \hat g$. Let $p \in \Delta^\circ$ and $\vartheta_1 \in (0,1)$ with
$c_2 \coloneqq (1-\vartheta_1)(d-1) \leq \frac12$, let $\cC'$ be obtained from
$\cC$ by restarting every soft row at $m_s(p)$ with the factor $\vartheta_1$
(its weight is multiplied by $\vartheta_1$), let $C$ be the matrix of $\cC$
and $G = \frac\eta2 (w-p)^\top C (w-p)$. Then
\begin{equation}\label{v:subgap}
 F'(v) - \Psi(\cC') \leq 2g + \frac{2\,(1-\vartheta_1)^2}{\vartheta_1 (2 - \vartheta_1)}\, G + \frac{4\mu^2 c_2}{\lambda - 2\mu} + 2\mu\, c_2\, \tilde\epsilon .
\end{equation}
\end{lemma}

\begin{proof}
We follow the proof of Lemma \ref{lem:reducev}(R), in which the point of the
restart was $v$. Here
$F'(u) = F(u) - \frac\eta2 (1-\vartheta_1)(u-p)^\top C (u-p) + \mu\Phi(u)$,
so that $F'(w) = \Psi(\cC) - (1-\vartheta_1) G + \mu\Phi(w)$ and, for
$\ip{\one}{\delta} = 0$,
$\ip{\nabla F'(w)}{\delta} = -\eta (1-\vartheta_1)(w-p)^\top C \delta + \mu \ip{\nabla\Phi(w)}{\delta}$.
With $t \coloneqq (\delta^\top C' \delta)^{1/2}$ and $C' = \vartheta_1 C$, the
Cauchy-Schwarz inequality gives
$\eta(1-\vartheta_1) |(w-p)^\top C \delta| \leq (1-\vartheta_1)(2\eta G/\vartheta_1)^{1/2}\, t$.
The function $\Phi$ does not depend on the point of the restart, so that
\eqref{gradPhiv} holds as there, with $\Delta(u_0) \leq c_2 \leq \frac12$ at every
point. By \eqref{vbase}, \eqref{gradPhiv} and \eqref{scalpsi}, for every $u \in \Delta^\circ$,
$$ F'(u) - F'(w) \geq \frac\eta2 t^2 - (1-\vartheta_1) \Big( \frac{2\eta G}{\vartheta_1} \Big)^{1/2} t + \sum_i \big( \lambda \psi(r_i) - 2\mu \hat\pi_i |r_i| \big) \geq - \frac{(1-\vartheta_1)^2}{\vartheta_1}\, G - \frac{4\mu^2 c_2}{\lambda - 2\mu} . $$
Hence
$\Psi(\cC') \geq \Psi(\cC) - \frac{1-\vartheta_1}{\vartheta_1} G + \mu\Phi(w) - \frac{4\mu^2 c_2}{\lambda - 2\mu}$.
On the other hand
$F'(v) = \Psi(\cC) + g - \frac\eta2 (1-\vartheta_1)(v-p)^\top C (v-p) + \mu\Phi(v)$,
and $\mu |\Phi(v) - \Phi(w)| \leq 2\mu c_2 \tilde\epsilon$ as there. So
$$ F'(v) - \Psi(\cC') \leq g + (1-\vartheta_1) \Big[ \frac{G}{\vartheta_1} - \frac\eta2 (v-p)^\top C (v-p) \Big] + \frac{4\mu^2 c_2}{\lambda - 2\mu} + 2\mu c_2 \tilde\epsilon . $$
Let $x = 1 - \vartheta_1$. With $a = v - p$, $b = w - v$ and $s = x$ in the
inequality on $\|a + b\|^2$ used above,
$(w-p)^\top C (w-p) \leq (1 + x)(v-p)^\top C (v-p) + \frac{1+x}{x} (w-v)^\top C (w-v)$,
and $\frac\eta2 (w-v)^\top C (w-v) \leq g$ by Lemma \ref{lem:near}(b). Therefore
$\frac\eta2 (v-p)^\top C (v-p) \geq \frac{G}{1+x} - \frac{g}{x}$ and
$$ x \Big[ \frac{G}{\vartheta_1} - \frac\eta2 (v-p)^\top C (v-p) \Big] \leq x\, G \Big( \frac{1}{1-x} - \frac{1}{1+x} \Big) + g = \frac{2x^2}{(1-x)(1+x)}\, G + g , $$
which is \eqref{v:subgap}, since $1 + x = 2 - \vartheta_1$.
\end{proof}

% keeps the heading with the statement that follows it
\needspace{7\baselineskip}
\subsection{The bank of a row, with a sharper constant}

\begin{lemma}\label{v:lem:bank3}
In Lemma \ref{lem:bank2}, the inequality \eqref{bank2} holds with
$c_1 \coloneqq E_\vartheta(a_0)/(1 + \sqrt\vartheta)^2$ in place of
$E_\vartheta(a_0)/(2 + 2\vartheta)$.
\end{lemma}

\begin{proof}
The proof of Lemma \ref{lem:bank2} shows
$f_q(z) \geq E_\vartheta(a_0)\, \eta \sum_{k \leq m} \varpi^{(k)} D_k^2$, with
$D_1 = \zeta - z_1$ and
$D_k = \varkappa_{k-1} D_{k-1} - (z_k - z_{k-1})$, $0 < \varkappa_{k-1} \leq 1$.
For every $s > 0$ this gives
$(z_k - z_{k-1})^2 \leq (1 + \frac1s) D_{k-1}^2 + (1 + s) D_k^2$. As
$\varpi^{(k)} = \vartheta \varpi^{(k-1)}$, the bracket of \eqref{bank2} is at most
$\big( 1 + s + \vartheta (1 + \frac1s) \big) \sum_{k \leq m} \varpi^{(k)} D_k^2$,
and $1 + s + \vartheta(1 + \frac1s) = (1 + \sqrt\vartheta)^2$ for
$s = \sqrt\vartheta$.
\end{proof}

For $\vartheta = \frac1{16}$ the constant $(1+\sqrt\vartheta)^2$ is
$\frac{25}{16}$, against $2 + 2\vartheta = \frac{17}{8}$.

\subsection{Proof of Theorem \ref{v:thm:second}}\label{v:sec:proof}

The proof is the one of Theorem \ref{thm:nomin}, with the following changes. The
visited points are the initial point and the values of $v$ after each
operation, that is, after the $k$ steps that follow (I) or (P) and after the
$m$ sub-steps of (R$_2$); the points between two sub-steps are not visited
points. Periods are defined as in Section \ref{sec:store}.

\emph{Numerical facts.} The proof uses \eqref{NH1}, the last two inequalities of
\eqref{NH2}, \eqref{NH3} with the value \eqref{v:params2} of $\vartheta$, the three
inequalities on $\tau_{\rm st}$ and $\bar c_x$ displayed before \eqref{NH5}, and
the following facts, which hold for every $d \geq 2$; the inequality
$E_1 \geq 2$, which the proof of Lemma \ref{lem:periodR} uses, follows from \eqref{v:H5}. With $x \coloneqq 1 - \vartheta_s$,
$c_2 \coloneqq x\,(d-1)$ and
$G_{\max} \coloneqq \frac{101}{100}\, c_A + 101\, \hat g$:
\begin{align}
 & \vartheta_s^{\,m} = \vartheta, \qquad \tfrac12 \leq \vartheta_s < 1, \qquad c_2 \leq \frac{\log 16}{67} < \frac1{24}, \label{v:H1} \\
 & \frac{2x^2}{\vartheta_s (2 - \vartheta_s)}\, G_{\max} + \frac{4\mu^2 c_2}{\lambda - 2\mu} + 2\mu\, c_2\, \tilde\epsilon \leq D, \label{v:H2} \\
 & 2\hat g + \bar D \leq g_{\max}, \qquad \hat\gamma\,( 2\hat g + \bar D ) \leq \hat g, \label{v:H3} \\
 & \max\Big( X_0, \frac{8(\bar\kappa_1 - 1)\mu\tau_{\rm st}}{\eta} \Big)^{1/2} + 2\Big( \frac{2\hat g}{\eta} \Big)^{1/2} + \frac1{100} \leq \frac35, \label{v:H4} \\
 & X_a \coloneqq \frac{101}{100} \cdot \frac{2 c_A}{\eta} + 101 \cdot \frac{17}{4} \cdot \frac{\hat g}{\eta} < 17\,(d-1) < E_1, \label{v:H5} \\
 & c_1\, \eta\, E_1 = B_R + (d-1)\log\frac1\vartheta, \qquad \frac{\hat\kappa_P \mu (d-1)}{M_{\rm cap}} \leq \log(1 + \tau_0'), \qquad \tau_0' \leq s_{\rm lin} . \label{v:H6}
\end{align}
For \eqref{v:H2}: $1 - e^{-t} \leq t$ gives
$x\,(d-1) \leq \frac{\log 16}{67} < 0.041382$; then
$G_{\max} \leq 5.63\,(d-1)$ and $\vartheta_s (2 - \vartheta_s) = 1 - x^2 \geq 0.998$,
so that the first term is at most $0.0194$ and the two others at most
$0.0037$. Inequality \eqref{v:H4} is \eqref{NH4} without the term $\hat X_R$.

\begin{lemma}[Gaps]\label{v:lem:gaps2}
Whenever an operation is performed, at the end of every round, and at the
beginning of every sub-step of (R$_2$) for the configuration reached by the
previous sub-step, the gap of the current point is at most $\hat g$. After
(R$_2$) it is at most $\hat\gamma\,(2\hat g + D)$. The inequality \eqref{gapsum}
holds with $2\hat g + D$ in place of $D_R$.
\end{lemma}

\begin{proof}
For (I), (F$_1$) and (P) the proof of Lemma \ref{lem:gaps} applies; a folding by
(F$_1$) changes neither $F(v)$ nor $\Psi$, because the folded rows have
$m_s(v) \leq c_0$.

Consider (R$_2$), performed at a point $p$ whose gap for $\cC^{(0)}$ is
$g_0 \leq \hat g$. Let $w^{(j)} \coloneqq w(\cC^{(j)})$, let $v_j$ be the
point after $j$ sub-steps, $v_0 = p$, and $h_j$ the gap of $v_j$ for
$\cC^{(j)}$, so that $h_0 = g_0$. Two soft restarts of a quadratic at the
same ratio compose, the factors being multiplied, because a soft restart
changes neither the value nor the slope of the quadratic at this ratio; hence
$\cC^{(j)}$ is obtained from $\cC^{(j-1)}$ by restarting every soft row at
$m_s(p)$ with the factor $\vartheta_s$, and from $\cC^{(0)}$ with the factor
$\vartheta_s^{\,j} \in [\vartheta, 1]$.

\emph{The energy of $w^{(j)} - p$.} Let $C^{(j)} = \vartheta_s^{\,j} C$. By
Lemma \ref{v:lem:any}(b) and (c) for $\cC^{(0)}$, the point $p$ and the factor
$\vartheta_s^{\,j}$ (for $j \geq 1$), and since
$\frac\eta2 (w^{(0)} - p)^\top C (w^{(0)} - p) \leq g_0$,
$$ \frac\eta2 (w^{(j)} - w^{(0)})^\top C^{(j)} (w^{(j)} - w^{(0)}) \leq \Psi(\cC^{(0)}) - \Psi(\cC^{(j)}) \leq \mu(d-1)\log\frac1\vartheta + \frac{1-\vartheta}{\vartheta}\, g_0 \leq c_A , $$
because $\varrho \mapsto \log\frac1\varrho$ and
$\varrho \mapsto \frac{1-\varrho}{\varrho}$ decrease. Also
$\frac\eta2 (w^{(0)} - p)^\top C^{(j)} (w^{(0)} - p) \leq \vartheta_s^{\,j} g_0 \leq \hat g$.
With $s = \frac1{100}$ in the inequality on $\|a+b\|^2$,
$$ G_j \coloneqq \frac\eta2 (w^{(j)} - p)^\top C^{(j)} (w^{(j)} - p) \leq \frac{101}{100}\, c_A + 101\, \hat g = G_{\max} , $$
and $G_0 \leq g_0 \leq \hat g \leq G_{\max}$.

\emph{Induction.} Assume $h_{j-1} \leq \hat g$. By Lemma \ref{v:lem:sub} for
$\cC^{(j-1)}$, the point $v_{j-1}$, the point $p$ and the factor
$\vartheta_s$, and by \eqref{v:H1}, \eqref{v:H2}, the gap of $v_{j-1}$ for
$\cC^{(j)}$ is at most $2 h_{j-1} + D \leq 2\hat g + \bar D \leq g_{\max}$.
Lemma \ref{lem:step} applies to each of the $k$ steps, and
$h_j \leq \hat\gamma\,(2 h_{j-1} + D) \leq \hat\gamma\,(2\hat g + D) \leq \hat g$
by \eqref{v:H3}. In particular the gap after (R$_2$) is
$h_m \leq \hat\gamma\,(2\hat g + D)$, which is at most
$\hat\gamma\,(2 h + 2\hat g + D)$ for the gap $h$ before it: in the second
part of the proof of Lemma \ref{lem:gaps}, the restart counts as an operation with
the number $2\hat g + D$.
\end{proof}

\begin{lemma}[A period]\label{v:lem:period2}
Lemma \ref{lem:levR} holds for Algorithm $\hat{\mathrm R}_2$, and Lemma \ref{lem:periodN} holds
with the following change in (a): the first visited point $v'$ of a period
satisfies $Q(v') = (v'-p)^\top C_p (v'-p) \leq X_a < E_1$.
\end{lemma}

\begin{proof}
\emph{Leverage.} When rows become soft by (F$_1$), the new matrix $M'$
dominates $M + A^\top y_s y_s^\top A$ for each of them, and a leverage
decreases when the matrix increases; so the second condition of
\eqref{v:fold1} gives the inequality of Lemma \ref{lem:levR} in $M'$. For (P), an
eviction is performed only when no stored row satisfies \eqref{v:fold1}; if
$z_f \leq c_0$ this means $\varsigma_s > \tau_0'$, and the proof of Lemma
\ref{lem:levR} applies. For (R$_2$) the weights and the matrix are multiplied as in
(R), with $\vartheta$.

(a) Let $w$ and $w'$ be the minimizers of $\cC^{(0)}$ and $\cC^{(m)}$, and
$C' = C_p = \vartheta C$. By Lemma \ref{v:lem:any}(b) and (c),
$\frac\eta2 (w'-w)^\top C' (w'-w) \leq c_A$. By Lemma \ref{v:lem:gaps2} and
Lemma \ref{lem:near}(b), $\frac\eta2 (v'-w')^\top C' (v'-w') \leq \hat g$ and
$\frac\eta2 (w-p)^\top C' (w-p) \leq \vartheta\, \hat g$. Writing
$v' - p = (w'-w) + \big( (v'-w') + (w-p) \big)$ and applying the inequality on
$\|a+b\|^2$ with $s = \frac1{100}$, then with $s = 1$,
$$ (v'-p)^\top C' (v'-p) \leq \frac{101}{100} \cdot \frac{2 c_A}{\eta} + 101 \Big( \frac{4\hat g}{\eta} + \frac{4\vartheta \hat g}{\eta} \Big) = X_a , $$
and $X_a < E_1$ by \eqref{v:H5}.

(b), (c). The proofs of Lemma \ref{lem:periodR} and Lemma \ref{lem:periodN} apply, because the three
facts on which they rest hold here. First, when an operation (I), (F$_1$)
or (P) is performed, $Q(v) < E_1$: otherwise step 4 of the previous round, or
step 2 of the same round, would have performed (R$_2$), after which
$Q \leq X_a < E_1$ by (a). Second, the $k$ steps that follow (I) or (P)
move the point by at most $\frac35$ in the seminorm of the matrix $C$, by
\eqref{v:H4}. Third, a
row that joins the cohort by (P) adds at most $1$ to the energy. When
(F$_1$) raises the energy to $E_1$ or more, the restart of step 4 is
performed at the same point, as in the proof of Lemma \ref{lem:periodR}.
\end{proof}

\emph{Validity.} Lemma \ref{lem:validN} holds with the same proof: by \eqref{v:const2},
$\epsilon_E/(1 - \sqrt\vartheta) = \frac{19}{50} = e_1' - (c_0 - 1)$.

\emph{The ledger.} Lemma \ref{lem:ledgerN} holds with $B_R$ and $c_1$ as in
\eqref{v:const2}, and with the lower bound
$\Psi(\cC) \geq K_n - 12\,(d-1)\, n$ in place of $K_n - 2n$. Indeed, a common
restart at a point of gap $g \leq \hat g$ decreases $\Psi$ by at most
$\mu(d-1)\log\frac1\vartheta + \frac{1-\vartheta}{\vartheta}\, g \leq c_A$, by
Lemma \ref{v:lem:any}(b); the inexact plays add $\iota\,(2\hat g + D)$ per
restart, by Lemma \ref{v:lem:gaps2}, hence the number $B_R$; the slack of the
soft rows is at least $c_1 \eta E_1 n_R$ by Lemma \ref{v:lem:bank3}; the
determinant of $M$ decreases by at most $(d-1)\log\frac1\vartheta$ in a
restart; and the evictions and the lines are treated as in Lemma \ref{lem:ledgerN}, with
\eqref{v:H6}. A round contains at most two restarts and one eviction, so
$n_R \leq 2n$ and $n_P + n_L \leq n$, and
$2 B_R + \tau_0' \leq 12\,(d-1)$.

\emph{The minimizer stays inside.} Lemma \ref{lem:insideN} holds: in the proof of Lemma
\ref{lem:insideR} the inequality becomes
$200\, M_w - 204\, d \log M_w \leq 216\, d + \big( 12(d-1) + 2.39 + 0.0225\, d \big)\, n$,
and the conclusion $M_w < d\,(n + d^2 + 8)$ follows as there, because the
derivative in $n$ of the left-hand side at $M = d\,(n + d^2 + 8)$ is at
least $183\, d$, which is larger than $12(d-1) + 2.39 + 0.0225\, d$.

The end of the proof of Theorem \ref{thm:nomin} applies without change, and gives the
regret bound. The bound on $M_{\rm cap}$ was obtained after \eqref{v:vals}.

\section{Rounds that are never stored}\label{v:sec:bounded}

A row is $y = x/\ip{x}{w}$, where $x$ is the return vector of its round and
$w$ the portfolio played in that round. We call it \emph{bounded} if
\begin{equation}\label{v:bdd}
 \max_i y(i) \leq c = \tfrac54 , \qquad \text{that is,} \qquad \max_i x(i) \leq \tfrac54\, \ip{x}{w} .
\end{equation}

\begin{lemma}[Bounded rows]\label{v:lem:bdd}
Let $y$ be a bounded row.
\begin{itemize}
\item[(a)] $\ip{y}{u} \leq c$ for every $u \in \Delta$.
\item[(b)] Let $\cC$ be a general configuration in which $y$ is an active
row, and $\cC_q$ the configuration obtained by turning it into a soft row
with $q = \varphi$ and weight $1$. Then the functions $F$ of $\cC$ and of
$\cC_q$ coincide on $\Delta^\circ$. In particular $w(\cC_q) = w(\cC)$,
$\Psi(\cC_q) = \Psi(\cC)$, and every point of $\Delta^\circ$ has the same gap
for $\cC$ and for $\cC_q$.
\item[(c)] Let $q$ be obtained from $\varphi$ by finitely many soft
restarts, with factors in $(0,1)$ and at ratios in $[0, c]$, and let
$\varpi \in (0,1]$ be the product of the factors, so that $q'' = \eta\varpi$.
Then the effective drift $\hat e$ of $q$ satisfies
$-1 \leq \hat e \leq c - 1 = \frac14$ at every ratio $z \in [0, c]$.
Consequently, at every such ratio, $-e_0 < \hat e \leq e_1$, the slope of
$q$ lies in $[-(1 + \eta e_0), -(1 - \eta e_1)]$ and
$\varpi z^2 \leq (1 + e_1)^2$. If moreover all the factors are equal to
$\vartheta$, the slack of $q$ at every such ratio satisfies \eqref{bank2}, with
$\zeta = 1$ and $\varpi^{(1)} = 1$, and with the constant of Lemma
\ref{v:lem:bank3}.
\end{itemize}
\end{lemma}

\begin{proof}
(a) $\ip{y}{u} = \sum_i y(i) u_i \leq c \sum_i u_i$.

(b) On $(0, c]$ we have $h = \varphi$, by the definition \eqref{defh} of $h$,
and $\kappa = 1$ (Lemma \ref{lem:scalar}(e)). By
(a) the ratio of the row lies in $(0, c]$ on $\Delta^\circ$, so that the
term of the row in $G$ and its term in the matrix $N$ are the same in $\cC$
and in $\cC_q$ at every point of $\Delta^\circ$.

(c) The effective drift of a quadratic $q$ with $q'' = \eta\varpi$ is an
affine function of the ratio with slope $\varpi$; let
$D(q) \coloneqq \hat e_q(1)$, so that $\hat e_q(z) = D(q) + \varpi (z - 1)$.
For $\varphi$ we have $\varpi = 1$ and $D = 0$. A soft restart of $q$ at a
ratio $z_1$ with a factor $\varrho$ keeps the slope of the quadratic at
$z_1$, hence its effective drift at $z_1$, and multiplies the weight by
$\varrho$ (Lemma \ref{lem:stretch}(a)); so the new quadratic $\tilde q$ has
$$ D(\tilde q) = \hat e_q(z_1) + \varrho\varpi (1 - z_1) = D(q) + (1 - \varrho)\, \varpi\, (z_1 - 1) . $$
As $-1 \leq z_1 - 1 \leq c - 1$, it follows by induction on the number of
restarts that
$$ -(1 - \varpi) \leq D(q) \leq (1 - \varpi)(c - 1) : $$
if this holds for $q$, then
$D(\tilde q) \geq -(1 - \varpi) - (1 - \varrho)\varpi = -(1 - \varrho\varpi)$
and
$D(\tilde q) \leq (1 - \varpi)(c-1) + (1-\varrho)\varpi (c-1) = (1 - \varrho\varpi)(c-1)$.
For $z \in [0, c]$ we get
$-1 \leq D(q) + \varpi(z - 1) \leq c - 1$. The other claims follow:
$c - 1 = \frac14 \leq e_1$ and $-1 > -e_0$; the slope is
$-(1 - \eta\hat e)$; and $\varpi z^2 \leq c^2 < (1 + e_1)^2$. If all the
factors are equal to $\vartheta$, the quadratic has the history of Lemma
\ref{lem:bank2}, without private restart, and that lemma and Lemma
\ref{v:lem:bank3} require nothing else than $-e_0 \leq \hat e \leq e_1$ at the
current ratio.
\end{proof}

Part (c) makes no assumption on the leverage of the row, on the points at
which the restarts are performed, or on their number. For the rows that are
not bounded, the corresponding statement is Lemma \ref{lem:validN}(a), which rests
on the leverage $\tau_0$ and on the energy $E_1$.

\emph{Algorithm $\hat{\mathrm R}_3$.} It is Algorithm $\hat{\mathrm R}_2$ with
one more operation.
\begin{itemize}
\item[(B)] \emph{Folding of the bounded rows.} Every stored row that is
bounded becomes a soft row with $q_s = \varphi$, weight $1$ and centre $1$,
and joins the cohort.
\end{itemize}
In round $t$: 1. play $w_t \coloneqq v$, observe $x_t$, perform (I) and make
$k$ steps; 1$'$. perform (B); then the steps 2, 3 and 4 of Algorithm
$\hat{\mathrm R}_2$. The test \eqref{v:bdd} is made on the row itself: it uses
neither the current point nor the matrix $M$. A stored row is bounded or not
once and for all; so (B) can only concern the row of the current round.

\begin{proof}[Proof of Theorem \ref{v:thm:third}]
We call \emph{bounded soft rows} the soft rows created by (B). They are
never evicted, and (R$_2$) restarts them like the other soft rows, at the
ratios $m_s(p) \in (0, c]$, by Lemma \ref{v:lem:bdd}(a).

\emph{The operation (B)} does not move the point, and by Lemma
\ref{v:lem:bdd}(b) it changes neither $\Psi$ nor the gap of the current point.
The matrix $M$ increases, hence $\log\det M$ does not decrease, and the
energy does not decrease. So Lemma \ref{v:lem:gaps2} holds, with (B) treated
like (F$_1$).

\emph{Leverage and periods.} Lemma \ref{lem:levR} and the parts (b) and (c) of Lemma
\ref{lem:periodN} are now statements on the soft rows that are not bounded, and Lemma
\ref{v:lem:period2} holds for them with the same proof. Indeed the leverage of
such a row is taken in the matrix $M$ at the time when it became soft, and
$M$ only increases when other rows become soft, by (B) as by (F$_1$); and
the proofs of (b) and (c) use, of the other soft rows, only the energy $Q$,
which is the sum over all the soft rows, bounded or not. Of the three facts
of the proof of Lemma \ref{v:lem:period2}, the second and the third are
unchanged, and the first one holds for (I), (F$_1$) and (P): when one of
them is performed, $Q(v) < E_1$, because the energy at the end of a round is
below $E_1$ and (R$_2$) is performed in step 2 otherwise. The operation (B)
is performed right after the steps of (I), at a point where the energy may
be $E_1$ or more. But (B) does not move the point, and it adds its row to no
earlier cohort: for a soft row that is not bounded and the cohort $\cG_i$ at
the time when it became soft, the bound on $Q_{\cG_i}$ at the point after
(B) is the one that the proof gives for the point after (I). If the energy
is $E_1$ or more after (B), (R$_2$) follows at the same point. Part (a) of
Lemma \ref{v:lem:period2} does not involve the rows individually.

\emph{Validity.} For the soft rows that are not bounded, Lemma \ref{lem:validN}(a)
holds as before. For a bounded soft row, its conclusions hold at every
visited point and at every minimizer by Lemma \ref{v:lem:bdd}(a) and (c),
since these points are in $\Delta^\circ$; its history is the one of Lemma
\ref{lem:bank2} without private restart, because it is never evicted and
(R$_2$) is for it one restart with the factor $\vartheta$ at the ratio
$m_s(p)$.

\emph{The ledger.} The operation (B) costs nothing. The slack of every soft
row, bounded or not, satisfies \eqref{bank2} with the constant $c_1$, so that the
sum of the slacks is at least $c_1 \eta$ times the sum of the energies at
the restarts, that is at least $c_1 \eta E_1 n_R$. The determinant of $M$ is
treated as before. So Lemma \ref{lem:ledgerN} holds as in Section \ref{v:sec:proof}, and
the proof of Lemma \ref{lem:insideN} and the end of the proof of Theorem \ref{thm:nomin} apply,
because they use the properties of the soft rows that Lemma
\ref{v:lem:bdd}(c) gives for the bounded ones.

\emph{The stored rows.} At most $M_{\rm cap} + 1$ rows are stored after step
1, and (B) only removes stored rows, so the count of Section \ref{v:sec:alg}
applies. The row of the round $s$ is stored at the end of the round $s$ only
if it was not folded in step 1$'$, that is, only if it is not bounded, which
is \eqref{v:jump}; and a row that is not stored at the end of a round is never
stored again.

\emph{Without stored row.} Assume that no round up to $t$ satisfies
\eqref{v:jump}. Then at most one row is stored at any time of the round $t$,
no eviction is performed, and the state is the row of the round, the
coefficients of the polynomial of the soft rows, the reference point, the
matrices $C$ and $C_p$, the quantities of the cohort and the point:
$3d^2 + 4d + 2$ numbers in the form of Section \ref{v:sec:alg}, as in Theorem
\ref{thm:nomin}. (In the form used by the Lean development it is one matrix of
size $d-1$, two vectors of size $d-1$ and a number, the point and the
number of rounds.) A common restart needs in addition the point $p$ and the
polynomial before the restart. No row is stored after step 1$'$, so step 3
does nothing, and step 4 performs no restart: if step 2 performed none, then
$Q(v) < E_1$ and nothing has changed since; if it performed one, then
$Q(v) \leq X_a < E_1$. So the round contains at most one common restart. The
count of the operations is in Section \ref{v:sec:ops}.
\end{proof}

\begin{remark}[What the property says, and what it does not]
On a sequence without any round \eqref{v:jump}, Algorithm $\hat{\mathrm R}_3$
makes scaled gradient steps for a quadratic model of the past losses with
the two barriers. The Online Newton Step of \cite{HAK07} is a method of
Newton type for a quadratic model without barrier; it keeps a matrix of
size $d$, and it has a regret logarithmic in $T$ when the returns are
bounded away from zero, with a constant that depends on this bound. The
content of Theorem \ref{v:thm:third} is that one algorithm keeps $O(d^2)$
numbers and makes $O(d^3)$ operations in a round without common restart,
and $O(d^{3.5})$ per round on average, on the sequences without round
\eqref{v:jump}, which include those with
$\max_i x(i) \leq \frac54 \min_i x(i)$ in every round; keeps a row only
after an extreme return; and satisfies the same regret bound $O(d \log T)$
on every sequence, with a memory that never exceeds the cap. The threshold
$\frac54$ is the constant $c$ of \eqref{params}, below which the substitute $h$ is the
quadratic $\varphi$.
\end{remark}

% keeps the heading with the statement that follows it
\needspace{7\baselineskip}
\subsection{The regret before the last step of the proof}\label{v:sec:fine}

\begin{proposition}\label{v:prop:fine}
Let $d \geq 2$, $T \geq 2$, $u \in \Delta$ and
$\bar u \coloneqq (1 - \frac1T)\, u + \frac{1}{dT} \one$. Algorithms
$\hat{\mathrm R}$, $\hat{\mathrm R}_2$ and $\hat{\mathrm R}_3$ satisfy, for
every sequence $x_1, \dots, x_T$,
\begin{equation}\label{v:fine}
 \mathrm{Reg}_T(u) \leq \lambda \sum_{i} \log\frac{1}{d\, \bar u_i} + (3\mu+3)(d-1) \log T + (d-1)\big( (4\mu+6)\log d + 4 \big) + 2 .
\end{equation}
The first term is $0$ for the uniform portfolio. If $u_i \geq \delta/d$ for
every $i$, with $0 < \delta \leq 1$, it is at most
$\lambda\, d \log\frac1\delta$, so that
$$ \mathrm{Reg}_T(u) \leq 200\, d \log\frac1\delta + 9\,(d-1) \log T + (d-1)(14 \log d + 4) + 2 . $$
\end{proposition}

\begin{proof}
The proof of Theorem \ref{thm:store}, which is also the end of the proofs of
Theorem \ref{thm:nomin} and of Theorems \ref{v:thm:second} and \ref{v:thm:third}, shows
$$ \mathrm{Reg}_T(u) \leq 2 + \lambda\, \big( R(\bar u) - d \log d \big) + \mu(d-1)(3\log T + 4 \log d) + (d-1)(3 \log T + 6 \log d + 4) , $$
and then uses $R(\bar u) \leq d \log(dT)$. Now
$R(\bar u) - d\log d = \sum_i \log\frac{1}{d\,\bar u_i}$, which is
\eqref{v:fine}. If $u = \frac1d\one$ then $\bar u = \frac1d\one$. If
$u_i \geq \delta/d$ then
$d\, \bar u_i \geq (1 - \frac1T)\delta + \frac1T \geq \delta$.
\end{proof}

The coefficient $\lambda d = 200\, d$ of $\log T$ in the theorems is thus the
price of the portfolios that give some asset a weight close to $0$; for the
others the coefficient of $\log T$ is $9\,(d-1)$. For comparison, the
coefficient of the universal portfolio with the Dirichlet
$(\frac12, \dots, \frac12)$ prior is $\frac{d-1}{2}$ \cite{CO96}, which is
optimal \cite{OC98}.

\subsection{The number of operations of the two variants}\label{v:sec:ops}

Let $K \leq M_{\rm cap} + 1$ be the number of stored rows. As in the proof
of Theorem \ref{thm:nomin}, a step \eqref{gstep} takes $O(K d^2 + d^3)$ arithmetic
operations and comparisons and at most $2K$ evaluations of a logarithm or of
an exponential. The test \eqref{v:fold1} inverts $M$ and evaluates one
quadratic form per stored row, and the folding (F$_1$) adds the folded rows
to the polynomial: $O(K d^2 + d^3)$ operations. The eviction (P) computes
the leverages of the stored rows in $N(v)$: $O(K d^2 + d^3)$ operations. A
sub-step of (R$_2$) updates the coefficients of the polynomial, $O(d^2)$
operations, and makes $k$ steps. The energy costs $O(d^2)$ operations. A
round of Algorithm $\hat{\mathrm R}_2$ makes at most
$k\,(2 + 2m) = 24 + 1608\,(d-1)$ steps, one test \eqref{v:fold1}, at most one
folding or one eviction, and two evaluations of the energy, hence
$O\big( d\,(K d^2 + d^3) \big) = O(d^5)$ arithmetic operations and
comparisons and $O(d K) = O(d^3)$ evaluations of a logarithm or of an
exponential, whatever $T$. The number $\vartheta_s$ of \eqref{v:params2} is
computed once.

In Algorithm $\hat{\mathrm R}_3$ the test \eqref{v:bdd} is made on the row of
the current round, with $d$ comparisons, and (B) takes $O(d^2)$ operations
for a folded row. As long as no round satisfies \eqref{v:jump} we have
$K \leq 1$ and no eviction, so a step takes $O(d^3)$ arithmetic operations
and comparisons, and at most two evaluations of a logarithm or of an
exponential, for the row of the round; a round without common restart makes
$k$ steps and takes $O(d^3)$ operations; and a round contains at most one
common restart (proof of Theorem \ref{v:thm:third}), hence at most
$k\,(1 + m) = 12 + 804\,(d-1)$ steps and $O(d^4)$ operations.

\emph{Common restarts.} Between two common restarts the energy grows from at
most $X_a$ to at least $E_1$. The $k$ steps that follow (I) or (P) increase
the square root of the energy by at most $\frac35$, and a row that joins the
cohort
adds at most $1$ to the energy: this is the third fact of the proof of Lemma
\ref{v:lem:period2} for (P), and for (F$_1$) and (B) the row joins with the
term $(m_s(v) - 1)^2 \leq 1$, as $0 < m_s(v) \leq c$. So if $n_s$
insertions and evictions have been performed and $J$ rows have joined the
cohort since the last common restart, then
$$ \sqrt{Q(v)} \leq \sqrt{X_a + J} + \tfrac35\, n_s , $$
because $\sqrt{r^2 + 1} + a \geq \sqrt{(r+a)^2 + 1}$ for $r, a \geq 0$. With
$X_a < 17\,(d-1)$ and $E_1 \geq 486\,(d-1)$: a common restart is preceded,
since the previous one, by at least $18\sqrt{d-1}$ insertions and evictions,
unless at least $100\,(d-1)$ rows have joined the cohort in the meantime.
In Algorithm $\hat{\mathrm R}_3$ on a sequence without any round
\eqref{v:jump}, one row joins the cohort in each round and there is no
eviction, so two common restarts are at least $18\sqrt{d-1}$ rounds apart,
and a round takes $O(d^3 + d^4/\sqrt{d}) = O(d^{3.5})$ operations on
average.

\section{Checks of the two variants}\label{v:sec:checks}

\subsection{Numerical checks}\label{v:sec:num}

The programs are in the folder \texttt{checks/variants} that accompanies this note.

\emph{The two lemmas.} \texttt{lemma\_checks.py} and
\texttt{lemma\_checks2.py} evaluate the inequalities of Lemma \ref{v:lem:any}(b),
(c) and of Lemma \ref{v:lem:sub} on configurations reached by the algorithm
with small thresholds and on configurations built so that the soft rows
dominate, for $2$ to $8$ assets, with factors from $\frac1{100}$ to $\frac12$
and points $p$ close to and far from the minimizer: $4\,752$ instances of
Lemma \ref{v:lem:any} and $42\,768$ of Lemma \ref{v:lem:sub}, where
$\tilde\epsilon$ is computed from the gap of the point. All the inequalities
hold. The largest ratio between the two sides is $0.992$ for Lemma
\ref{v:lem:any}(b) and $0.69$ for \eqref{v:subgap}.

\emph{Two implementations.} \texttt{algr2.py} keeps every row individually
and computes exact minimizers for its audits; \texttt{r2fast.py} keeps the
state of the algorithm, with moments for the stored rows whose ratio is at
most $c$. On $93$ runs with small thresholds, for $2$ to $5$ assets, they
perform the same operations and their plays differ by at most
$1.3 \cdot 10^{-14}$ in relative value (\texttt{validate\_r2.py}).

\emph{A run of Algorithm $\hat{\mathrm R}_2$ with the constants of the
theorem.} For two assets ($M_{\rm cap} = 56\,240$, $m = 67$,
$1/\tau_0 = 26\,200.5$, and $E_1 = 486.42355$: the program used an earlier
evaluation of $B_R$, which gives $E_1$ smaller than the value $486.42459$ of
\eqref{v:const2} by $2 \cdot 10^{-6}$ in relative value and the same
$M_{\rm cap}$), \texttt{run\_full2.py} runs the algorithm on a sequence
chosen round by round from its state (\texttt{scenario2.py}) so that every
operation occurs:
$524\,621$ rounds, $4$ common restarts, $216\,178$ foldings of $272\,418$
rows in all, $56\,241$ of them at once, $193\,166$ evictions to soft rows and
$2\,797$ to lines; the number of stored rows reaches $M_{\rm cap} + 1$. At
$2\,230$ audits with exact minimizers, the inequality \eqref{ledgerN} of the ledger
holds with a margin of at least $0.09$, the leverages of the soft rows are
at most $\tau_0$ up to rounding (the largest is
$(1 + 1.2 \cdot 10^{-14})\, \tau_0$), their displacements inside a period
are at most $0.2\, \epsilon_E^2$, and their effective drifts lie in
$[-0.13, 0.13]$. The gap of the point played, computed at $2\,099$ plays and
at the audits, is below $10^{-9}$. The regret against the best constant
portfolio is $-4446.9$, for a bound of $5402.4$. The run takes $35$ minutes.

\emph{Algorithm $\hat{\mathrm R}_3$ on simulated returns.}
\texttt{r3fast.py} adds the operation (B) to \texttt{r2fast.py}, and
\texttt{run\_market3.py} runs it with the constants of the theorem on
simulated returns: independent rounds, a common factor, and a volatility of
about $2\,\%$ a round (``calm''), the same with Student shocks with three
degrees of freedom (``heavy''), the same as ``calm'' where in one round out
of $500$ on average one asset is multiplied by $1.6$, $2.5$ or $0.5$
(``jumps''), and a volatility of about $15\,\%$ a round (``wild''). Table
\ref{v:tab:market} gives, for each run, the number of rounds that satisfy
\eqref{v:jump}, the largest number of rows stored at the end of a round, and
the time of a round in Python with NumPy on a laptop on which other programs
were running.

\begin{table}[ht]
\centering
\begin{tabular}{lrrrrr}
\toprule
returns & $d$ & rounds & rounds \eqref{v:jump} & rows stored & time of a round \\
\midrule
calm & $10$ & $100\,000$ & $0$ & $0$ & $0.6$ ms \\
heavy & $10$ & $100\,000$ & $42$ & $42$ & $0.8$ ms \\
jumps & $10$ & $100\,000$ & $153$ & $153$ & $1.0$ ms \\
wild & $5$ & $20\,000$ & $2\,333$ & $2\,333$ & $1.7$ ms \\
calm & $30$ & $20\,000$ & $0$ & $0$ & $2.6$ ms \\
calm & $10$ & $1\,000\,000$ & $0$ & $0$ & $0.8$ ms \\
\bottomrule
\end{tabular}
\caption{Algorithm $\hat{\mathrm R}_3$ with the constants of the theorem on
simulated returns.}\label{v:tab:market}
\end{table}

In these runs the rows stored at the end of a round are exactly those of
the rounds \eqref{v:jump}: no row that is not bounded is folded, because its
leverage in $M$ stays above $\tau_0$, and no eviction occurs, since
$M_{\rm cap}$ is not reached. This is not a general fact: in Algorithm
$\hat{\mathrm R}_3$ the matrix $M$ contains the bounded rows, and a row that
is not bounded is folded by (F$_1$) once $M$ is large enough in its
direction, whatever the number of stored rows. No common restart occurs: the
energy stays below $0.08$, for $E_1 = 4376$ when $d = 10$. In
the first five runs every soft row is also kept by the program, for audits
with exact minimizers, $20$ per run: the inequality \eqref{ledgerN} of the ledger
holds with a margin of at least $6.7$, and the gap of the current point is at
most $6 \cdot 10^{-11}$. At $13\,792$ operations (B) the program evaluates
the function $F$ before and after the operation, at the current point and at
three random points of the simplex: the relative difference is at most
$1.4 \cdot 10^{-13}$, as Lemma \ref{v:lem:bdd}(b) says. The regrets against the
best constant portfolio are $21.8$, $19.1$, $16.1$, $1.9$ and $6.1$ in the
first five runs, for bounds between $10^4$ and $6.4 \cdot 10^4$. In the last
run the state of the algorithm consists of $3d^2 + 4d + 2 = 342$ numbers.

\emph{A run of Algorithm $\hat{\mathrm R}_3$ with the constants of the
theorem in which every operation occurs.} For two assets, with the
thresholds of \eqref{v:const2} ($E_1 = 486.42459$,
$\tau_0 = 3.8167156 \cdot 10^{-5}$, $M_{\rm cap} = 56\,240$, $m = 67$),
\texttt{run\_full3.py} runs the algorithm on the sequence of
\texttt{scenario2.py} with larger return vectors, so that the rows of three
of its phases are not bounded: $518\,237$ rounds, $89\,512$ rows folded by
(B), $3$ common restarts, $63\,429$ foldings by (F$_1$) of $119\,669$ rows in
all, $56\,241$ of them at once, $250\,522$ evictions to soft rows and
$2\,294$ to lines; the number of stored rows reaches $M_{\rm cap} + 1$. At
$2\,816$ audits with exact minimizers, the inequality \eqref{ledgerN} of the ledger
holds with a margin of at least $0.66$; the leverages of the soft rows that
are not bounded are at most $\tau_0$ up to rounding, their displacements
inside a period are at most $0.09\, \epsilon_E^2$, and their effective
drifts lie in $[-0.47, 0.12]$; the effective drifts of the bounded soft rows
lie in $[-0.07, 0.07]$, and their ratios at the minimizer are at most
$1.13$. The decrease of $\Psi$ at the three restarts is $3.11$, $2.18$ and
$1.78$, for a bound $\mu \log 16 = 5.55$. The gap of the point played,
computed at $2\,073$ plays and at the audits, is below $10^{-9}$. The regret
against the best constant portfolio is $-3032.5$, for a bound of $5397.4$.
The run takes $58$ minutes.

\subsection{The Lean development}\label{v:sec:lean}

The folders \texttt{CoverUP/V2} and \texttt{CoverUP/V3} of the folder
\texttt{lean} contain a development for each of the two variants, with the
versions of Lean and Mathlib of the development of Section \ref{sec:lean}
(Lean 4.36.0, Mathlib v4.36.0). They use the files
of the development of Algorithm $\hat{\mathrm R}$ for everything that does
not depend on the algorithm, and \texttt{V3} uses the five files of
\texttt{V2} that are not in \texttt{V2/Run}.

\emph{Algorithm $\hat{\mathrm R}_2$} (\texttt{V2}).
\begingroup\raggedright
\begin{itemize}
\item \texttt{RestartA.lean}: Lemma \ref{v:lem:any}, in the two statements
\texttt{restart\_cost\_any} and \texttt{restart\_energy}, and the
composition of two restarts at the same point.
\item \texttt{RestartB.lean}: Lemma \ref{v:lem:sub} (\texttt{RstP.gap}).
\item \texttt{Bank2.lean}: Lemma \ref{v:lem:bank3} (\texttt{Inv2.bank}).
\item \texttt{Constants2.lean}, \texttt{Run/Inv.lean},
\texttt{Run/McapBound.lean}: the constants \eqref{v:const2} and the facts
\eqref{v:vals} and \eqref{v:H1} to \eqref{v:H6}, for every $d \geq 2$. For
\eqref{v:H4}
the development uses \eqref{NH4}, which implies it; the second fact of
\eqref{v:H6} is used in the form
$\hat\kappa_P \mu (d-1) < \log(1 + \tau_0')\,(M_{\rm cap} + 1)$, as an
eviction is performed when at least $M_{\rm cap} + 1$ rows are stored.
\item \texttt{Run/Alg.lean}: the algorithm on its state, and
\texttt{stateR\_card}: at most $M_{\rm cap}$ rows are stored at the end of
a round.
\item \texttt{Run/OpRst.lean}: the common restart with its sub-steps
preserves the invariant (\texttt{Burst.gaps}, \texttt{Burst.energy},
\texttt{AInv.rst}). The other files of \texttt{Run} are those of the
development of Algorithm $\hat{\mathrm R}$, adapted.
\item \texttt{Run/Main.lean}: \texttt{regret\_R2\_explicit}, the regret bound
of Theorem \ref{v:thm:second} for every $d \geq 2$, every $T \geq 2$, every
sequence of non-negative non-zero return vectors and every portfolio $u$ of
the simplex with $\ip{x_t}{u} > 0$ for $t \leq T$ (a hypothesis that only
gives a meaning to the logarithms of the comparator); and
\texttt{playR\_mem}: the plays are in the open simplex.
\item \texttt{Run/McapBound.lean}:
$M_{\rm cap} \leq 57\,000\,(d-1)^2$ (\texttt{McapP\_le}).
\end{itemize}
\endgroup

\emph{Algorithm $\hat{\mathrm R}_3$} (\texttt{V3}). The files of
\texttt{V3/Run} are those of \texttt{V2/Run} with the operation (B).
\begingroup\raggedright
\begin{itemize}
\item \texttt{Bounded.lean}: Lemma \ref{v:lem:bdd}(a) (\texttt{dot\_le\_of\_bdd})
and (c): the invariant \texttt{BdRow} of a bounded soft row,
\texttt{BdRow.restart}, \texttt{BdRow.at\_min}.
\item \texttt{Run/Alg.lean}: the algorithm (\texttt{AState.bdd},
\texttt{AState.foldB}, \texttt{AState.round}), and
\texttt{stateR\_not\_bounded}: a row stored at the end of a round has a
coordinate above $\frac54$; \texttt{stateR\_card}, the bound $M_{\rm cap}$
on the rows stored at the end of a round.
\item \texttt{Run/OpFold.lean}: \texttt{AInv.foldB}, the operation (B)
preserves the invariant, whatever the energy is; it uses Lemma
\ref{v:lem:bdd}(b) in the form of the lemmas of the development of
Algorithm $\hat{\mathrm R}$ on the folding of rows whose ratio is at most
$c$.
\item \texttt{Run/Inv.lean}: the invariant. A soft row created by (B)
satisfies \texttt{BdRow}; the bounds on the leverage, on the effective drift
at the anchor and on the displacement are required of the other soft rows.
\item \texttt{Fine.lean}: Proposition \ref{v:prop:fine}
(\texttt{final\_bound\_fine}, \texttt{sum\_log\_inv\_ubar\_le}).
\item \texttt{Run/Main.lean}: the regret bound of Theorem \ref{v:thm:third}
(\texttt{regret\_R3\_explicit}), with the hypotheses of the statement for
Algorithm $\hat{\mathrm R}_2$; the two bounds of Proposition
\ref{v:prop:fine} for Algorithm $\hat{\mathrm R}_3$
(\texttt{regret\_R3\_fine}, \texttt{regret\_R3\_interior}); the number of
stored rows is at most the number of the past rounds \eqref{v:jump}
(\texttt{stateR\_card\_le}, \texttt{stateR\_st\_empty});
\texttt{playR\_mem}, the plays are in the open simplex.
\texttt{Run/McapBound.lean}: \texttt{McapP\_le}, the inequality
$M_{\rm cap} \leq 57\,000\,(d-1)^2$.
\end{itemize}
\endgroup
These statements depend on the axioms \texttt{propext},
\texttt{Classical.choice} and \texttt{Quot.sound} only, and no file contains
an admitted step. Each development has been elaborated again from its
sources, into an empty directory. For \texttt{V2}: the $68$ files that its
two main files depend on, those of the development of Algorithm
$\hat{\mathrm R}$ included. For
\texttt{V3}: its $18$ files, with the object files of the first build for
the $52$ files that they import. The axioms above are those printed after
these two builds. Each of the $39$ modules of the two developments
has then been replayed by the kernel of Lean with \texttt{leanchecker},
against these object files, without failure. The statements listed in the files
\texttt{VerifyV2.lean} and \texttt{VerifyV3.lean}, with everything they
depend on in the developments and in Mathlib, have been exported and checked
by the external checker \texttt{nanoda}: $46\,108$ and $46\,171$
declarations, no error and no other axiom.
The machine with real registers of Section \ref{sec:machine} has not been adapted to these algorithms, and Proposition
\ref{v:prop:fine} has been formalized for Algorithm $\hat{\mathrm R}_3$ only.

\subsection{What the variants leave open}\label{v:sec:open}

\emph{The cap.} The number of stored rows of a sequence made of rounds
\eqref{v:jump} is of the order of $(d-1)/\tau_0$, and $\tau_0$ is of the order
of $\epsilon_E^2 / (4 E_1)$, where $E_1$, the energy that pays for a common
restart, is proportional to $d - 1$ because a restart lowers the determinant
in $d - 1$ directions. The same count with restarts along one direction at a
time gives the same order: a row of leverage $\tau_0$ can drift in $d - 1$
directions. So $d^2$ stored rows seems to be what this method gives, and
whether $O(d)$ rows suffice is open. The constant is still large:
$M_{\rm cap}/(d-1)^2$ tends to $51\,400$, the product of
$\hat\kappa_P \mu \approx 2.15$, of $4 E_1/(d-1) \approx 1945$, which
contains the factor $1/(c_1 \eta) \approx 58$ of the bank, and of
$1/\epsilon_E^2 \approx 12.3$; the value $56\,240$ for $d = 2$ contains in
addition the terms $8\sqrt{E_1} + 6$ of $(2\sqrt{E_1} + 2)^2 + 2$.

\emph{The regret.} The coefficient $\lambda = 200$ is unchanged, and it is
large (for comparison, the bound of \cite{JOG22} has the coefficient
$30\,(d-1)$ with exact minimizers and $564\, d$ with approximate ones, for
an algorithm whose rounds cost of the order of $d^2 T$ operations, up to a
logarithmic factor). With these constants the portfolio played moves away from the uniform
portfolio slowly: in the runs of Section \ref{v:sec:num} with $d = 10$ its
weights stay within $0.0015$ of $\frac1d = 0.1$ over $10^5$ rounds and
within $0.017$ over $10^6$ rounds. In the six runs the largest deviation is
within $9\,\%$ of $\Delta/(\lambda d^2)$, where $\Delta$ is the largest
value over the run of the cumulated excess
$\big| \sum_s ( y_s(i) - 1 ) \big|$ of an asset, the rows being taken for
the uniform portfolio; this is the first-order condition of the
potential near the uniform portfolio, and it is an estimate, not a proved
statement. By this estimate a relative change of a weight by $1\,\%$ takes a
cumulated excess of $2d$. Proposition \ref{v:prop:fine} shows that $\lambda$
weighs on the portfolios close to the boundary only. The hypotheses of the
insertion lemma (Lemma \ref{lem:insert}) leave room for a factor of about two; a
coefficient of the order of the optimal one requires another proof of that
lemma, where the hypothesis $\lambda r_0 \eta_1 > 2\beta(1 + \epsilon_0)$
localizes the new minimizer. On the sequences where the rounds \eqref{v:jump}
are rare the memory is no longer the obstacle to a use; the coefficient
$\lambda$ is.

\emph{The model.} The operations are still exact operations on real
numbers, and the counts of Section \ref{v:sec:ops} have not been formalized.

\section*{Acknowledgments}
Claude (Anthropic) was used as an assistant throughout this research,
including for the proofs, the Lean development and the writing of this
note. The authors are responsible for its content.

\end{document}